\documentclass[11pt]{article}

\usepackage[a4paper,margin=30mm]{geometry}
\usepackage[round,authoryear]{natbib}
\usepackage{microtype}
\usepackage{pp-manuscript}
\usepackage[hidelinks]{hyperref}
\usepackage[capitalise,noabbrev]{cleveref}

\newcommand{\papertitle}{Beyond Sentiment: Common Risk Factors from
Language-Model Representations}

\newcommand{\paperauthors}{Marcus Gawronsky, Chun-Sung Huang}
\newcommand{\paperaffiliations}{Department of Finance and Tax, University of Cape
Town}

\newcommand{\paperdate}{December 2026}

\ppDeclareValue{p2-negative-inertia-pct}{0.00}
\ppDeclareValue{p2-w1-negative-inertia-pct}{0.00}
\ppDeclareValue{p2-sector-fit}{0.196}
\ppDeclareValue{p2-axis-null}{0.050}
\ppDeclareValue{p2-w1-u-fit}{0.134}
\ppDeclareValue{p2-w1-s-fit}{0.271}
\ppDeclareValue{p2-firms}{100}
\ppDeclareValue{p2-days}{2435}
\ppDeclareValue{p2-bridge-months}{105}
\ppDeclareValue{p2-monthly-months}{117}
\ppDeclareValue{p2-article-draws}{200}
\ppDeclareValue{p2-spectrum-null-draws}{99}
\ppDeclareValue{p2-spectrum-null-ranks}{30}
\ppDeclareValue{p2-spectrum-k-min}{30}
\ppDeclareValue{p2-b0-lambda}{5.12866e-06}
\ppDeclareValue{p2-b0-active-rows}{33}
\ppDeclareValue{p2-b0-characteristics}{33}
\ppDeclareValue{p2-budget}{20}
\ppDeclareValue{p2-vol-target}{10}
\ppDeclareValue{p2-labelled-extremes}{3}
\ppDeclareValue{p2-extraction-estimate}{-0.132}
\ppDeclareValue{p2-extraction-lower-95}{-0.137}
\ppDeclareValue{p2-extraction-upper-95}{-0.089}
\ppDeclareValue{p2-principal-estimate}{-0.009}
\ppDeclareValue{p2-principal-lower-95}{-0.017}
\ppDeclareValue{p2-principal-upper-95}{-0.001}
\ppDeclareValue{p2-supervised-estimate}{0.005}
\ppDeclareValue{p2-supervised-lower-95}{-0.000}
\ppDeclareValue{p2-supervised-upper-95}{0.011}
\ppDeclareValue{p2-w1-principal-estimate}{-0.007}
\ppDeclareValue{p2-w1-principal-lower-95}{-0.016}
\ppDeclareValue{p2-w1-principal-upper-95}{0.002}
\ppDeclareValue{p2-w1-supervised-estimate}{0.006}
\ppDeclareValue{p2-w1-supervised-lower-95}{0.001}
\ppDeclareValue{p2-w1-supervised-upper-95}{0.013}
\ppDeclareValue{p2-ho-firms}{100}
\ppDeclareValue{p2-ho-quarters}{35}
\ppDeclareValue{p2-ho-max-articles}{128}
\ppDeclareValue{p2-ho-min-articles}{32}
\ppDeclareValue{p2-ho-window-months}{12}
\ppDeclareValue{p2-ho-folds}{10}
\ppDeclareValue{p2-ho-null-draws}{199}
\ppDeclareValue{p2-ho-null-floor}{0.005}
\ppDeclareValue{p2-ho-boot-draws}{399}
\ppDeclareValue{p2-ho-block-days}{21}
\ppDeclareValue{p2-ho-res-window-days}{252}
\ppDeclareValue{p2-ho-res-min-days}{126}
\ppDeclareValue{p2-ho-train-days}{1489}
\ppDeclareValue{p2-ho-eval-days}{820}
\ppDeclareValue{p2-ho-train-start}{2017-02-02}
\ppDeclareValue{p2-ho-train-end}{2022-12-30}
\ppDeclareValue{p2-ho-eval-start}{2023-01-03}
\ppDeclareValue{p2-ho-eval-end}{2026-04-10}
\ppDeclareValue{p2-ho-gower-err-max}{5.6e-16}
\ppDeclareValue{p2-ho-max-negative-inertia}{6.2e-17}
\ppDeclareValue{p2-ho-fast-diff}{1.7e-14}
\ppDeclareValue{p2-ho-ref-total-articles}{12800}
\ppDeclareValue{p2-ho-ref-min-raw}{352}
\ppDeclareValue{p2-ho-ref-med-raw}{440}
\ppDeclareValue{p2-ho-ref-max-raw}{556}
\ppDeclareValue{p2-ho-ref-pole-recon-err}{2.5e-16}
\ppDeclareValue{p2-ho-w1-u5-train-r2}{0.022}
\ppDeclareValue{p2-ho-w1-u5-train-lo}{0.018}
\ppDeclareValue{p2-ho-w1-u5-train-hi}{0.027}
\ppDeclareValue{p2-ho-w1-u5-train-ff-r2}{0.028}
\ppDeclareValue{p2-ho-w1-u5-train-p}{0.005}
\ppDeclareValue{p2-ho-w1-u5-eval-r2}{0.021}
\ppDeclareValue{p2-ho-w1-u5-eval-lo}{0.017}
\ppDeclareValue{p2-ho-w1-u5-eval-hi}{0.026}
\ppDeclareValue{p2-ho-w1-u5-eval-ff-r2}{0.027}
\ppDeclareValue{p2-ho-w1-u5-eval-p}{0.005}
\ppDeclareValue{p2-ho-w1-s5-train-r2}{0.047}
\ppDeclareValue{p2-ho-w1-s5-train-lo}{0.035}
\ppDeclareValue{p2-ho-w1-s5-train-hi}{0.058}
\ppDeclareValue{p2-ho-w1-s5-train-ff-r2}{0.053}
\ppDeclareValue{p2-ho-w1-s5-train-p}{0.005}
\ppDeclareValue{p2-ho-w1-s5-eval-r2}{0.035}
\ppDeclareValue{p2-ho-w1-s5-eval-lo}{0.030}
\ppDeclareValue{p2-ho-w1-s5-eval-hi}{0.040}
\ppDeclareValue{p2-ho-w1-s5-eval-ff-r2}{0.040}
\ppDeclareValue{p2-ho-w1-s5-eval-p}{0.005}
\ppDeclareValue{p2-ho-w2-u5-train-r2}{0.016}
\ppDeclareValue{p2-ho-w2-u5-train-lo}{0.011}
\ppDeclareValue{p2-ho-w2-u5-train-hi}{0.020}
\ppDeclareValue{p2-ho-w2-u5-train-ff-r2}{0.022}
\ppDeclareValue{p2-ho-w2-u5-train-p}{0.005}
\ppDeclareValue{p2-ho-w2-u5-eval-r2}{0.014}
\ppDeclareValue{p2-ho-w2-u5-eval-lo}{0.009}
\ppDeclareValue{p2-ho-w2-u5-eval-hi}{0.019}
\ppDeclareValue{p2-ho-w2-u5-eval-ff-r2}{0.020}
\ppDeclareValue{p2-ho-w2-u5-eval-p}{0.005}
\ppDeclareValue{p2-ho-w2-s5-train-r2}{0.049}
\ppDeclareValue{p2-ho-w2-s5-train-lo}{0.035}
\ppDeclareValue{p2-ho-w2-s5-train-hi}{0.061}
\ppDeclareValue{p2-ho-w2-s5-train-ff-r2}{0.055}
\ppDeclareValue{p2-ho-w2-s5-train-p}{0.005}
\ppDeclareValue{p2-ho-w2-s5-eval-r2}{0.035}
\ppDeclareValue{p2-ho-w2-s5-eval-lo}{0.029}
\ppDeclareValue{p2-ho-w2-s5-eval-hi}{0.041}
\ppDeclareValue{p2-ho-w2-s5-eval-ff-r2}{0.040}
\ppDeclareValue{p2-ho-w2-s5-eval-p}{0.005}
\ppDeclareValue{p2-ho-cent-u5-train-r2}{-0.008}
\ppDeclareValue{p2-ho-cent-u5-train-lo}{-0.014}
\ppDeclareValue{p2-ho-cent-u5-train-hi}{-0.002}
\ppDeclareValue{p2-ho-cent-u5-train-ff-r2}{-0.002}
\ppDeclareValue{p2-ho-cent-u5-train-p}{0.005}
\ppDeclareValue{p2-ho-cent-u5-eval-r2}{-0.009}
\ppDeclareValue{p2-ho-cent-u5-eval-lo}{-0.014}
\ppDeclareValue{p2-ho-cent-u5-eval-hi}{-0.003}
\ppDeclareValue{p2-ho-cent-u5-eval-ff-r2}{-0.003}
\ppDeclareValue{p2-ho-cent-u5-eval-p}{0.005}
\ppDeclareValue{p2-ho-cent-s5-train-r2}{0.047}
\ppDeclareValue{p2-ho-cent-s5-train-lo}{0.025}
\ppDeclareValue{p2-ho-cent-s5-train-hi}{0.069}
\ppDeclareValue{p2-ho-cent-s5-train-ff-r2}{0.053}
\ppDeclareValue{p2-ho-cent-s5-train-p}{0.005}
\ppDeclareValue{p2-ho-cent-s5-eval-r2}{0.032}
\ppDeclareValue{p2-ho-cent-s5-eval-lo}{0.022}
\ppDeclareValue{p2-ho-cent-s5-eval-hi}{0.042}
\ppDeclareValue{p2-ho-cent-s5-eval-ff-r2}{0.037}
\ppDeclareValue{p2-ho-cent-s5-eval-p}{0.005}
\ppDeclareValue{p2-ho-sector-train-r2}{0.034}
\ppDeclareValue{p2-ho-sector-train-lo}{0.020}
\ppDeclareValue{p2-ho-sector-train-hi}{0.048}
\ppDeclareValue{p2-ho-sector-train-ff-r2}{0.040}
\ppDeclareValue{p2-ho-sector-train-p}{0.005}
\ppDeclareValue{p2-ho-sector-eval-r2}{0.022}
\ppDeclareValue{p2-ho-sector-eval-lo}{0.011}
\ppDeclareValue{p2-ho-sector-eval-hi}{0.033}
\ppDeclareValue{p2-ho-sector-eval-ff-r2}{0.027}
\ppDeclareValue{p2-ho-sector-eval-p}{0.005}
\ppDeclareValue{p2-ho-sec-w1-u5-train-r2}{0.024}
\ppDeclareValue{p2-ho-sec-w1-u5-train-lo}{0.005}
\ppDeclareValue{p2-ho-sec-w1-u5-train-hi}{0.041}
\ppDeclareValue{p2-ho-sec-w1-u5-train-ff-r2}{0.030}
\ppDeclareValue{p2-ho-sec-w1-u5-train-p}{0.005}
\ppDeclareValue{p2-ho-sec-w1-u5-eval-r2}{0.011}
\ppDeclareValue{p2-ho-sec-w1-u5-eval-lo}{0.000}
\ppDeclareValue{p2-ho-sec-w1-u5-eval-hi}{0.024}
\ppDeclareValue{p2-ho-sec-w1-u5-eval-ff-r2}{0.017}
\ppDeclareValue{p2-ho-sec-w1-u5-eval-p}{0.005}
\ppDeclareValue{p2-ho-evol-u5-train-r2}{-0.000}
\ppDeclareValue{p2-ho-evol-u5-train-lo}{-0.006}
\ppDeclareValue{p2-ho-evol-u5-train-hi}{0.006}
\ppDeclareValue{p2-ho-evol-u5-train-ff-r2}{0.006}
\ppDeclareValue{p2-ho-evol-u5-train-p}{0.005}
\ppDeclareValue{p2-ho-evol-u5-eval-r2}{0.004}
\ppDeclareValue{p2-ho-evol-u5-eval-lo}{-0.002}
\ppDeclareValue{p2-ho-evol-u5-eval-hi}{0.011}
\ppDeclareValue{p2-ho-evol-u5-eval-ff-r2}{0.010}
\ppDeclareValue{p2-ho-evol-u5-eval-p}{0.005}
\ppDeclareValue{p2-ho-qwen-w1-u5-train-r2}{0.036}
\ppDeclareValue{p2-ho-qwen-w1-u5-train-lo}{0.029}
\ppDeclareValue{p2-ho-qwen-w1-u5-train-hi}{0.043}
\ppDeclareValue{p2-ho-qwen-w1-u5-train-ff-r2}{0.042}
\ppDeclareValue{p2-ho-qwen-w1-u5-train-p}{0.005}
\ppDeclareValue{p2-ho-qwen-w1-u5-eval-r2}{0.032}
\ppDeclareValue{p2-ho-qwen-w1-u5-eval-lo}{0.027}
\ppDeclareValue{p2-ho-qwen-w1-u5-eval-hi}{0.038}
\ppDeclareValue{p2-ho-qwen-w1-u5-eval-ff-r2}{0.038}
\ppDeclareValue{p2-ho-qwen-w1-u5-eval-p}{0.005}
\ppDeclareValue{p2-ho-qwen-w1-s5-train-r2}{0.066}
\ppDeclareValue{p2-ho-qwen-w1-s5-train-lo}{0.051}
\ppDeclareValue{p2-ho-qwen-w1-s5-train-hi}{0.079}
\ppDeclareValue{p2-ho-qwen-w1-s5-train-ff-r2}{0.072}
\ppDeclareValue{p2-ho-qwen-w1-s5-train-p}{0.005}
\ppDeclareValue{p2-ho-qwen-w1-s5-eval-r2}{0.051}
\ppDeclareValue{p2-ho-qwen-w1-s5-eval-lo}{0.045}
\ppDeclareValue{p2-ho-qwen-w1-s5-eval-hi}{0.057}
\ppDeclareValue{p2-ho-qwen-w1-s5-eval-ff-r2}{0.056}
\ppDeclareValue{p2-ho-qwen-w1-s5-eval-p}{0.005}
\ppDeclareValue{p2-ho-qwen-sec-w1-u5-train-r2}{-0.001}
\ppDeclareValue{p2-ho-qwen-sec-w1-u5-train-lo}{-0.022}
\ppDeclareValue{p2-ho-qwen-sec-w1-u5-train-hi}{0.020}
\ppDeclareValue{p2-ho-qwen-sec-w1-u5-train-ff-r2}{0.005}
\ppDeclareValue{p2-ho-qwen-sec-w1-u5-train-p}{0.005}
\ppDeclareValue{p2-ho-qwen-sec-w1-u5-eval-r2}{-0.023}
\ppDeclareValue{p2-ho-qwen-sec-w1-u5-eval-lo}{-0.036}
\ppDeclareValue{p2-ho-qwen-sec-w1-u5-eval-hi}{-0.009}
\ppDeclareValue{p2-ho-qwen-sec-w1-u5-eval-ff-r2}{-0.017}
\ppDeclareValue{p2-ho-qwen-sec-w1-u5-eval-p}{0.055}
\ppDeclareValue{p2-ho-w1-u1-eval-r2}{0.002}
\ppDeclareValue{p2-ho-w1-u3-eval-r2}{0.013}
\ppDeclareValue{p2-ho-w1-u10-eval-r2}{0.040}
\ppDeclareValue{p2-ho-w1-s10-eval-r2}{0.032}
\ppDeclareValue{p2-ho-w1-s30-eval-r2}{0.048}
\ppDeclareValue{p2-ho-c-w1-cent-u5-train-est}{0.031}
\ppDeclareValue{p2-ho-c-w1-cent-u5-train-lo}{0.028}
\ppDeclareValue{p2-ho-c-w1-cent-u5-train-hi}{0.033}
\ppDeclareValue{p2-ho-c-w1-cent-u5-eval-est}{0.030}
\ppDeclareValue{p2-ho-c-w1-cent-u5-eval-lo}{0.028}
\ppDeclareValue{p2-ho-c-w1-cent-u5-eval-hi}{0.032}
\ppDeclareValue{p2-ho-c-w1-w2-u5-train-est}{0.007}
\ppDeclareValue{p2-ho-c-w1-w2-u5-train-lo}{0.005}
\ppDeclareValue{p2-ho-c-w1-w2-u5-train-hi}{0.008}
\ppDeclareValue{p2-ho-c-w1-w2-u5-eval-est}{0.007}
\ppDeclareValue{p2-ho-c-w1-w2-u5-eval-lo}{0.006}
\ppDeclareValue{p2-ho-c-w1-w2-u5-eval-hi}{0.008}
\ppDeclareValue{p2-ho-c-w1-w2-s5-train-est}{-0.002}
\ppDeclareValue{p2-ho-c-w1-w2-s5-train-lo}{-0.003}
\ppDeclareValue{p2-ho-c-w1-w2-s5-train-hi}{0.000}
\ppDeclareValue{p2-ho-c-w1-w2-s5-eval-est}{0.000}
\ppDeclareValue{p2-ho-c-w1-w2-s5-eval-lo}{-0.001}
\ppDeclareValue{p2-ho-c-w1-w2-s5-eval-hi}{0.001}
\ppDeclareValue{p2-ho-c-s5-u5-w1-train-est}{0.025}
\ppDeclareValue{p2-ho-c-s5-u5-w1-train-lo}{0.016}
\ppDeclareValue{p2-ho-c-s5-u5-w1-train-hi}{0.034}
\ppDeclareValue{p2-ho-c-s5-u5-w1-eval-est}{0.014}
\ppDeclareValue{p2-ho-c-s5-u5-w1-eval-lo}{0.011}
\ppDeclareValue{p2-ho-c-s5-u5-w1-eval-hi}{0.017}
\ppDeclareValue{p2-ho-c-s5-u5-w2-train-est}{0.033}
\ppDeclareValue{p2-ho-c-s5-u5-w2-train-lo}{0.023}
\ppDeclareValue{p2-ho-c-s5-u5-w2-train-hi}{0.044}
\ppDeclareValue{p2-ho-c-s5-u5-w2-eval-est}{0.021}
\ppDeclareValue{p2-ho-c-s5-u5-w2-eval-lo}{0.017}
\ppDeclareValue{p2-ho-c-s5-u5-w2-eval-hi}{0.025}
\ppDeclareValue{p2-ho-c-s5-u5-cent-train-est}{0.056}
\ppDeclareValue{p2-ho-c-s5-u5-cent-train-lo}{0.037}
\ppDeclareValue{p2-ho-c-s5-u5-cent-train-hi}{0.073}
\ppDeclareValue{p2-ho-c-s5-u5-cent-eval-est}{0.040}
\ppDeclareValue{p2-ho-c-s5-u5-cent-eval-lo}{0.032}
\ppDeclareValue{p2-ho-c-s5-u5-cent-eval-hi}{0.048}
\ppDeclareValue{p2-ho-c-w1-u5-sector-train-est}{-0.012}
\ppDeclareValue{p2-ho-c-w1-u5-sector-train-lo}{-0.023}
\ppDeclareValue{p2-ho-c-w1-u5-sector-train-hi}{0.002}
\ppDeclareValue{p2-ho-c-w1-u5-sector-eval-est}{-0.001}
\ppDeclareValue{p2-ho-c-w1-u5-sector-eval-lo}{-0.010}
\ppDeclareValue{p2-ho-c-w1-u5-sector-eval-hi}{0.008}
\ppDeclareValue{p2-ho-c-w1-s5-sector-train-est}{0.013}
\ppDeclareValue{p2-ho-c-w1-s5-sector-train-lo}{0.006}
\ppDeclareValue{p2-ho-c-w1-s5-sector-train-hi}{0.020}
\ppDeclareValue{p2-ho-c-w1-s5-sector-eval-est}{0.013}
\ppDeclareValue{p2-ho-c-w1-s5-sector-eval-lo}{0.004}
\ppDeclareValue{p2-ho-c-w1-s5-sector-eval-hi}{0.022}
\ppDeclareValue{p2-ho-c-sec-plus-w1-train-est}{-0.010}
\ppDeclareValue{p2-ho-c-sec-plus-w1-train-lo}{-0.016}
\ppDeclareValue{p2-ho-c-sec-plus-w1-train-hi}{-0.006}
\ppDeclareValue{p2-ho-c-sec-plus-w1-eval-est}{-0.010}
\ppDeclareValue{p2-ho-c-sec-plus-w1-eval-lo}{-0.015}
\ppDeclareValue{p2-ho-c-sec-plus-w1-eval-hi}{-0.006}
\ppDeclareValue{p2-ho-c-evol-fixed-u5-train-est}{0.037}
\ppDeclareValue{p2-ho-c-evol-fixed-u5-train-lo}{-0.010}
\ppDeclareValue{p2-ho-c-evol-fixed-u5-train-hi}{0.119}
\ppDeclareValue{p2-ho-c-evol-fixed-u5-eval-est}{-0.017}
\ppDeclareValue{p2-ho-c-evol-fixed-u5-eval-lo}{-0.020}
\ppDeclareValue{p2-ho-c-evol-fixed-u5-eval-hi}{-0.014}
\ppDeclareValue{p2-ho-c-chrono-qwen-u5-train-est}{-0.014}
\ppDeclareValue{p2-ho-c-chrono-qwen-u5-train-lo}{-0.018}
\ppDeclareValue{p2-ho-c-chrono-qwen-u5-train-hi}{-0.010}
\ppDeclareValue{p2-ho-c-chrono-qwen-u5-eval-est}{-0.011}
\ppDeclareValue{p2-ho-c-chrono-qwen-u5-eval-lo}{-0.015}
\ppDeclareValue{p2-ho-c-chrono-qwen-u5-eval-hi}{-0.008}
\ppDeclareValue{p2-ho-w1-rank5-frob-err}{0.874}
\ppDeclareValue{p2-ho-cov-w1-u5-train-maxcorr}{0.092}
\ppDeclareValue{p2-ho-cov-w1-u5-train-semtrace}{0.015}
\ppDeclareValue{p2-ho-cov-w1-u5-eval-maxcorr}{0.090}
\ppDeclareValue{p2-ho-cov-w1-u5-eval-semtrace}{0.015}
\ppDeclareValue{p2-ho-perm-cent-r2}{0.350}
\ppDeclareValue{p2-ho-perm-w2-r2}{0.157}
\ppDeclareValue{p2-ho-perm-w1-r2}{0.125}
\ppDeclareValue{p2-ho-perm-w1-null}{0.081}
\ppDeclareValue{p2-ho-perm-w1-f}{1.620}
\ppDeclareValue{p2-ho-perm-w1-p}{0.001}
\ppDeclareValue{p2-ho-perm-w1-disp-p}{0.001}
\ppDeclareValue{p2-ho-perm-n-draws}{999}
\ppDeclareValue{p2-ho-w1-share-1}{3.60}
\ppDeclareValue{p2-ho-w1-share-2}{2.62}
\ppDeclareValue{p2-ho-w1-share-3}{2.46}
\ppDeclareValue{p2-ho-w1-share-4}{1.98}
\ppDeclareValue{p2-ho-w1-share-5}{1.84}
\ppDeclareValue{p2-ho-w1-share-6}{1.68}
\ppDeclareValue{p2-ho-w1-share-12}{6.23}
\ppDeclareValue{p2-ho-w1-share-15}{12.51}
\ppDeclareValue{p2-ho-w1-share-16}{14.19}

\IfFileExists{generated/common_risk_numbers.tex}{%
\ppDeclareValue{p2-common-risk-firms}{100}
\ppDeclareValue{p2-common-risk-dates}{820}
\ppDeclareValue{p2-common-risk-date-start}{2023-01-03}
\ppDeclareValue{p2-common-risk-date-end}{2026-04-10}
\ppDeclareValue{p2-common-risk-null-draws}{999}
\ppDeclareValue{p2-common-risk-boot-draws}{999}
\ppDeclareValue{p2-common-risk-block-days}{21}
\ppDeclareValue{p2-sector-r2-pct}{15.67}
\ppDeclareValue{p2-topics-r2-pct}{31.40}
\ppDeclareValue{p2-operator-r2-pct}{33.48}
\ppDeclareValue{p2-joint-r2-pct}{44.59}
\ppDeclareValue{p2-ind-r2-pct}{48.90}
\ppDeclareValue{p2-ind-joint-r2-pct}{69.02}
\ppDeclareValue{p2-topics-partial-r2-pct}{18.65}
\ppDeclareValue{p2-topics-diag-r2-pct}{14.58}
\ppDeclareValue{p2-topics-cov-r2-pct}{4.08}
\ppDeclareValue{p2-topics-cov-null-pct}{$-$1.11}
\ppDeclareValue{p2-topics-cov-null-p}{0.001}
\ppDeclareValue{p2-common-risk-partial-r2-pct}{21.13}
\ppDeclareValue{p2-common-risk-diag-r2-pct}{14.48}
\ppDeclareValue{p2-common-risk-cov-r2-pct}{6.64}
\ppDeclareValue{p2-common-risk-cov-null-pct}{$-$0.98}
\ppDeclareValue{p2-common-risk-cov-null-p}{0.001}
\ppDeclareValue{p2-common-risk-null-p}{0.001}
\ppDeclareValue{p2-op-minus-top-partial-r2-pct}{2.47}
\ppDeclareValue{p2-op-minus-top-ci-lo}{1.52}
\ppDeclareValue{p2-op-minus-top-ci-hi}{3.42}
\ppDeclareValue{p2-op-minus-top-diag-pct}{$-$0.09}
\ppDeclareValue{p2-op-minus-top-cov-pct}{2.56}
\ppDeclareValue{p2-op-minus-top-cov-lo}{2.11}
\ppDeclareValue{p2-op-minus-top-cov-hi}{3.00}
\ppDeclareValue{p2-op-given-top-rem-rank}{10}
\ppDeclareValue{p2-op-given-top-partial-r2-pct}{19.22}
\ppDeclareValue{p2-op-given-top-ci-lo}{18.49}
\ppDeclareValue{p2-op-given-top-ci-hi}{19.96}
\ppDeclareValue{p2-op-given-top-diag-pct}{16.66}
\ppDeclareValue{p2-op-given-top-cov-pct}{2.57}
\ppDeclareValue{p2-op-given-top-cov-lo}{1.99}
\ppDeclareValue{p2-op-given-top-cov-hi}{3.17}
\ppDeclareValue{p2-op-given-top-cov-null-pct}{$-$2.16}
\ppDeclareValue{p2-op-given-top-cov-excess-pct}{4.73}
\ppDeclareValue{p2-op-given-top-cov-p}{0.001}
\ppDeclareValue{p2-op-given-top-common-cov-pct}{2.09}
\ppDeclareValue{p2-top-given-op-partial-r2-pct}{16.69}
\ppDeclareValue{p2-top-given-op-cov-pct}{$-$0.60}
\ppDeclareValue{p2-top-given-op-cov-null-pct}{$-$2.90}
\ppDeclareValue{p2-top-given-op-cov-p}{0.001}
\ppDeclareValue{p2-joint-partial-r2-pct}{34.29}
\ppDeclareValue{p2-joint-cov-r2-pct}{6.17}
\ppDeclareValue{p2-op-given-lda31-partial-r2-pct}{19.97}
\ppDeclareValue{p2-op-given-lda31-null-p}{0.010}
\ppDeclareValue{p2-op-given-lda31-cov-pct}{$-$4.06}
\ppDeclareValue{p2-op-given-lda31-cov-null-pct}{$-$5.39}
\ppDeclareValue{p2-op-given-lda31-cov-excess-pct}{1.33}
\ppDeclareValue{p2-op-given-lda31-cov-p}{0.038}
\ppDeclareValue{p2-overlap-grassmann}{0.632}
\ppDeclareValue{p2-overlap-max-corr}{0.980}
\ppDeclareValue{p2-overlap-min-angle}{11.5}
\ppDeclareValue{p2-topics-evr15-pct}{76.40}
\ppDeclareValue{p2-common-risk-rank}{10}
\ppDeclareValue{p2-pairs-within-count}{748}
\ppDeclareValue{p2-pairs-q25-count}{187}
\ppDeclareValue{p2-pairs-ind-diff-dist}{0.455}
\ppDeclareValue{p2-pairs-ind-same-dist}{0.382}
\ppDeclareValue{p2-pairs-ind-auroc}{0.652}
\ppDeclareValue{p2-pairs-ind-auroc-null}{0.498}
\ppDeclareValue{p2-pairs-ind-auroc-p}{0.001}
\ppDeclareValue{p2-pairs-ind-slope}{0.0621}
\ppDeclareValue{p2-pairs-ind-slope-p}{0.001}
\ppDeclareValue{p2-pairs-q25-auroc}{0.638}
\ppDeclareValue{p2-pairs-q25-auroc-null}{0.491}
\ppDeclareValue{p2-pairs-q25-auroc-p}{0.001}
\ppDeclareValue{p2-fred-n-months}{39}
\ppDeclareValue{p2-fred-min-p}{0.000}
\ppDeclareValue{p2-fred-min-q}{0.000}
\ppDeclareValue{p2-common-risk-n-sectors}{9}
\ppDeclareValue{p2-common-risk-n-industries}{35}
\ppDeclareValue{p2-common-risk-ind-cov-r2-pct}{$-$0.21}
\ppDeclareValue{p2-common-risk-ind-cov-null-p}{0.001}
\ppDeclareValue{p2-op-given-top-ind-cov-pct}{$-$3.37}
\ppDeclareValue{p2-op-given-top-ind-cov-p}{0.001}
\ppDeclareValue{p2-op-given-top-ind-cov-null-pct}{$-$6.98}
\ppDeclareValue{p2-op-given-top-ind-partial-r2-pct}{23.91}
\ppDeclareValue{p2-op-given-top-ind-cov-excess-pct}{3.61}
}{}
\IfFileExists{generated/rolling_numbers.tex}{%
\ppDeclareValue{p2-roll-n-firms}{100}
\ppDeclareValue{p2-roll-n-dates}{2079}
\ppDeclareValue{p2-roll-n-years}{9}
\ppDeclareValue{p2-roll-date-start}{2018-01-02}
\ppDeclareValue{p2-roll-date-end}{2026-04-10}
\ppDeclareValue{p2-roll-grassmann-mean}{0.880}
\ppDeclareValue{p2-roll-k10-top-cov}{4.15}
\ppDeclareValue{p2-roll-k10-op-cov}{7.17}
\ppDeclareValue{p2-roll-k10-diff-cov}{3.02}
\ppDeclareValue{p2-roll-k10-inc-part}{19.22}
\ppDeclareValue{p2-roll-k10-inc-cov}{3.39}
\ppDeclareValue{p2-roll-k10-inc-ci-lo}{2.48}
\ppDeclareValue{p2-roll-k10-inc-ci-hi}{4.20}
\ppDeclareValue{p2-roll-k10-inc-null}{$-$2.43}
\ppDeclareValue{p2-roll-k10-inc-excess}{5.81}
\ppDeclareValue{p2-roll-k10-inc-p}{0.001}
\ppDeclareValue{p2-roll-k10-rev-cov}{$-$0.33}
\ppDeclareValue{p2-roll-k10-rev-p}{0.001}
\ppDeclareValue{p2-roll-k10-jnt-cov}{6.91}
\ppDeclareValue{p2-roll-k10-ind-cov}{$-$2.90}
\ppDeclareValue{p2-roll-k10-ind-p}{0.001}
\ppDeclareValue{p2-roll-k10-lda31-cov}{$-$1.63}
\ppDeclareValue{p2-roll-k10-lda31-p}{0.001}
\ppDeclareValue{p2-roll-k5-top-cov}{1.97}
\ppDeclareValue{p2-roll-k5-op-cov}{4.40}
\ppDeclareValue{p2-roll-k5-inc-cov}{3.71}
\ppDeclareValue{p2-roll-k5-inc-p}{0.001}
\ppDeclareValue{p2-macro-n-months-max}{99}
\ppDeclareValue{p2-macro-op-sig-q05}{0}
\ppDeclareValue{p2-macro-top-sig-q05}{0}
\ppDeclareValue{p2-macro-inc-sig-q05}{0}
\ppDeclareValue{p2-macro-op-sig-q10}{0}
\ppDeclareValue{p2-macro-inc-sig-q10}{0}
\ppDeclareValue{p2-sdf-ff-sr-is}{0.85}
\ppDeclareValue{p2-sdf-op-sr-is}{1.05}
\ppDeclareValue{p2-sdf-op-dsr2}{0.39}
\ppDeclareValue{p2-sdf-op-grs-p}{0.978}
\ppDeclareValue{p2-sdf-ff-sr-oos}{0.29}
\ppDeclareValue{p2-sdf-op-sr-oos}{$-$0.13}
\ppDeclareValue{p2-sdf-op-oos-p}{0.068}
\ppDeclareValue{p2-sdf-top-sr-oos}{0.21}
\ppDeclareValue{p2-sdf-top-grs-p}{0.449}
\ppDeclareValue{p2-sdf-inc-dsr2}{0.77}
\ppDeclareValue{p2-sdf-inc-grs-p}{0.798}
\ppDeclareValue{p2-sdf-inc-oos-p}{0.661}
\ppDeclareValue{p2-sdf-op-turnover-pct}{67.1}
\ppDeclareValue{p2-sdf-top-turnover-pct}{91.9}
\ppDeclareValue{p2-macro-gpr-op-r2}{5.7}
\ppDeclareValue{p2-macro-gpr-op-q}{0.901}
\ppDeclareValue{p2-macro-gpr-top-r2}{4.2}
\ppDeclareValue{p2-macro-gpr-inc-dr2}{10.4}
\ppDeclareValue{p2-macro-gpr-inc-q}{0.693}
\ppDeclareValue{p2-macro-gprt-op-r2}{5.9}
\ppDeclareValue{p2-macro-gprt-op-q}{0.901}
\ppDeclareValue{p2-macro-gprt-top-r2}{3.3}
\ppDeclareValue{p2-macro-gprt-inc-dr2}{7.9}
\ppDeclareValue{p2-macro-gprt-inc-q}{0.812}
\ppDeclareValue{p2-macro-gpra-op-r2}{10.1}
\ppDeclareValue{p2-macro-gpra-op-q}{0.831}
\ppDeclareValue{p2-macro-gpra-top-r2}{10.5}
\ppDeclareValue{p2-macro-gpra-inc-dr2}{16.4}
\ppDeclareValue{p2-macro-gpra-inc-q}{0.268}
\ppDeclareValue{p2-macro-usepuindxm-op-r2}{11.1}
\ppDeclareValue{p2-macro-usepuindxm-op-q}{0.886}
\ppDeclareValue{p2-macro-usepuindxm-top-r2}{12.8}
\ppDeclareValue{p2-macro-usepuindxm-inc-dr2}{12.6}
\ppDeclareValue{p2-macro-usepuindxm-inc-q}{0.518}
\ppDeclareValue{p2-macro-gepucurrent-op-r2}{5.7}
\ppDeclareValue{p2-macro-gepucurrent-op-q}{0.901}
\ppDeclareValue{p2-macro-gepucurrent-top-r2}{8.3}
\ppDeclareValue{p2-macro-gepucurrent-inc-dr2}{8.3}
\ppDeclareValue{p2-macro-gepucurrent-inc-q}{0.736}
\ppDeclareValue{p2-macro-eputrade-op-r2}{13.6}
\ppDeclareValue{p2-macro-eputrade-op-q}{0.625}
\ppDeclareValue{p2-macro-eputrade-top-r2}{18.0}
\ppDeclareValue{p2-macro-eputrade-inc-dr2}{8.6}
\ppDeclareValue{p2-macro-eputrade-inc-q}{0.610}
\ppDeclareValue{p2-macro-cpu-op-r2}{14.0}
\ppDeclareValue{p2-macro-cpu-op-q}{0.625}
\ppDeclareValue{p2-macro-cpu-top-r2}{13.4}
\ppDeclareValue{p2-macro-cpu-inc-dr2}{13.3}
\ppDeclareValue{p2-macro-cpu-inc-q}{0.305}
\ppDeclareValue{p2-macro-vixcls-op-r2}{21.4}
\ppDeclareValue{p2-macro-vixcls-op-q}{0.382}
\ppDeclareValue{p2-macro-vixcls-top-r2}{24.3}
\ppDeclareValue{p2-macro-vixcls-inc-dr2}{7.2}
\ppDeclareValue{p2-macro-vixcls-inc-q}{0.610}
\ppDeclareValue{p2-macro-baa10ym-op-r2}{23.5}
\ppDeclareValue{p2-macro-baa10ym-op-q}{0.831}
\ppDeclareValue{p2-macro-baa10ym-top-r2}{25.1}
\ppDeclareValue{p2-macro-baa10ym-inc-dr2}{19.8}
\ppDeclareValue{p2-macro-baa10ym-inc-q}{0.268}
\ppDeclareValue{p2-macro-dcoilwtico-op-r2}{16.1}
\ppDeclareValue{p2-macro-dcoilwtico-op-q}{0.886}
\ppDeclareValue{p2-macro-dcoilwtico-top-r2}{11.5}
\ppDeclareValue{p2-macro-dcoilwtico-inc-dr2}{23.5}
\ppDeclareValue{p2-macro-dcoilwtico-inc-q}{0.180}
\ppDeclareValue{p2-macro-dgs10-op-r2}{22.7}
\ppDeclareValue{p2-macro-dgs10-op-q}{0.382}
\ppDeclareValue{p2-macro-dgs10-top-r2}{14.5}
\ppDeclareValue{p2-macro-dgs10-inc-dr2}{17.8}
\ppDeclareValue{p2-macro-dgs10-inc-q}{0.180}
\ppDeclareValue{p2-macro-rsafs-op-r2}{15.1}
\ppDeclareValue{p2-macro-rsafs-op-q}{0.534}
\ppDeclareValue{p2-macro-rsafs-top-r2}{6.1}
\ppDeclareValue{p2-macro-rsafs-inc-dr2}{23.0}
\ppDeclareValue{p2-macro-rsafs-inc-q}{0.180}
\ppDeclareValue{p2-macro-ipg334s-op-r2}{9.8}
\ppDeclareValue{p2-macro-ipg334s-op-q}{0.892}
\ppDeclareValue{p2-macro-ipg334s-top-r2}{5.8}
\ppDeclareValue{p2-macro-ipg334s-inc-dr2}{18.2}
\ppDeclareValue{p2-macro-ipg334s-inc-q}{0.337}
\ppDeclareValue{p2-macro-busloans-op-r2}{12.9}
\ppDeclareValue{p2-macro-busloans-op-q}{0.886}
\ppDeclareValue{p2-macro-busloans-top-r2}{11.0}
\ppDeclareValue{p2-macro-busloans-inc-dr2}{20.7}
\ppDeclareValue{p2-macro-busloans-inc-q}{0.301}
\ppDeclareValue{p2-macro-wuiusa-op-r2}{24.0}
\ppDeclareValue{p2-macro-wuiusa-op-q}{0.278}
\ppDeclareValue{p2-macro-wuiusa-top-r2}{26.1}
\ppDeclareValue{p2-macro-wuiusa-inc-dr2}{26.4}
\ppDeclareValue{p2-macro-wuiusa-inc-q}{0.500}
\ppDeclareValue{p2-pit-n-dates}{2011}
\ppDeclareValue{p2-pit-k10-op-cov}{5.49}
\ppDeclareValue{p2-pit-k10-inc-cov}{2.30}
\ppDeclareValue{p2-pit-k10-inc-p}{0.001}
\ppDeclareValue{p2-pit-k5-inc-cov}{2.14}
\ppDeclareValue{p2-pit-k5-inc-p}{0.001}
\ppDeclareValue{p2-lad-qwen8b-4096-op-cov}{6.64}
\ppDeclareValue{p2-lad-qwen8b-4096-pcoa-cov}{6.20}
\ppDeclareValue{p2-lad-qwen8b-4096-cov}{2.57}
\ppDeclareValue{p2-lad-qwen8b-4096-p}{0.001}
\ppDeclareValue{p2-lad-qwen8b-4096-k5-cov}{3.23}
\ppDeclareValue{p2-lad-qwen8b-4096-auroc}{0.652}
\ppDeclareValue{p2-lad-qwen8b-1024-op-cov}{6.70}
\ppDeclareValue{p2-lad-qwen8b-1024-pcoa-cov}{6.16}
\ppDeclareValue{p2-lad-qwen8b-1024-cov}{2.73}
\ppDeclareValue{p2-lad-qwen8b-1024-p}{0.001}
\ppDeclareValue{p2-lad-qwen8b-1024-k5-cov}{3.23}
\ppDeclareValue{p2-lad-qwen8b-1024-auroc}{0.653}
\ppDeclareValue{p2-lad-qwen8b-256-op-cov}{6.35}
\ppDeclareValue{p2-lad-qwen8b-256-pcoa-cov}{5.59}
\ppDeclareValue{p2-lad-qwen8b-256-cov}{2.51}
\ppDeclareValue{p2-lad-qwen8b-256-p}{0.001}
\ppDeclareValue{p2-lad-qwen8b-256-k5-cov}{3.30}
\ppDeclareValue{p2-lad-qwen8b-256-auroc}{0.638}
\ppDeclareValue{p2-lad-qwen8b-64-op-cov}{6.37}
\ppDeclareValue{p2-lad-qwen8b-64-pcoa-cov}{5.53}
\ppDeclareValue{p2-lad-qwen8b-64-cov}{2.67}
\ppDeclareValue{p2-lad-qwen8b-64-p}{0.001}
\ppDeclareValue{p2-lad-qwen8b-64-k5-cov}{2.57}
\ppDeclareValue{p2-lad-qwen8b-64-auroc}{0.648}
\ppDeclareValue{p2-lad-qwen8b-32-op-cov}{5.69}
\ppDeclareValue{p2-lad-qwen8b-32-pcoa-cov}{5.29}
\ppDeclareValue{p2-lad-qwen8b-32-cov}{2.25}
\ppDeclareValue{p2-lad-qwen8b-32-p}{0.001}
\ppDeclareValue{p2-lad-qwen8b-32-k5-cov}{2.54}
\ppDeclareValue{p2-lad-qwen8b-32-auroc}{0.636}
\ppDeclareValue{p2-lad-qwen4b-2560-op-cov}{6.66}
\ppDeclareValue{p2-lad-qwen4b-2560-pcoa-cov}{6.30}
\ppDeclareValue{p2-lad-qwen4b-2560-cov}{2.56}
\ppDeclareValue{p2-lad-qwen4b-2560-p}{0.001}
\ppDeclareValue{p2-lad-qwen4b-2560-k5-cov}{3.39}
\ppDeclareValue{p2-lad-qwen4b-2560-auroc}{0.651}
\ppDeclareValue{p2-lad-qwen06b-1024-op-cov}{6.71}
\ppDeclareValue{p2-lad-qwen06b-1024-pcoa-cov}{6.11}
\ppDeclareValue{p2-lad-qwen06b-1024-cov}{2.52}
\ppDeclareValue{p2-lad-qwen06b-1024-p}{0.001}
\ppDeclareValue{p2-lad-qwen06b-1024-k5-cov}{3.18}
\ppDeclareValue{p2-lad-qwen06b-1024-auroc}{0.648}
\ppDeclareValue{p2-lad-bge-large-1024-op-cov}{6.21}
\ppDeclareValue{p2-lad-bge-large-1024-pcoa-cov}{5.80}
\ppDeclareValue{p2-lad-bge-large-1024-cov}{2.22}
\ppDeclareValue{p2-lad-bge-large-1024-p}{0.001}
\ppDeclareValue{p2-lad-bge-large-1024-k5-cov}{2.61}
\ppDeclareValue{p2-lad-bge-large-1024-auroc}{0.658}
\ppDeclareValue{p2-lad-bge-m3-1024-op-cov}{6.53}
\ppDeclareValue{p2-lad-bge-m3-1024-pcoa-cov}{5.77}
\ppDeclareValue{p2-lad-bge-m3-1024-cov}{2.31}
\ppDeclareValue{p2-lad-bge-m3-1024-p}{0.001}
\ppDeclareValue{p2-lad-bge-m3-1024-k5-cov}{2.85}
\ppDeclareValue{p2-lad-bge-m3-1024-auroc}{0.639}
\ppDeclareValue{p2-lad-gemma-300m-768-op-cov}{6.46}
\ppDeclareValue{p2-lad-gemma-300m-768-pcoa-cov}{5.79}
\ppDeclareValue{p2-lad-gemma-300m-768-cov}{2.55}
\ppDeclareValue{p2-lad-gemma-300m-768-p}{0.001}
\ppDeclareValue{p2-lad-gemma-300m-768-k5-cov}{2.86}
\ppDeclareValue{p2-lad-gemma-300m-768-auroc}{0.656}
\ppDeclareValue{p2-lad-chronobert-2022-768-op-cov}{3.72}
\ppDeclareValue{p2-lad-chronobert-2022-768-pcoa-cov}{4.04}
\ppDeclareValue{p2-lad-chronobert-2022-768-cov}{1.28}
\ppDeclareValue{p2-lad-chronobert-2022-768-p}{0.001}
\ppDeclareValue{p2-lad-chronobert-2022-768-k5-cov}{1.67}
\ppDeclareValue{p2-lad-chronobert-2022-768-auroc}{0.608}
\ppDeclareValue{p2-lad-qwen8b-4096-energy-op-cov}{5.53}
\ppDeclareValue{p2-lad-qwen8b-4096-energy-pcoa-cov}{5.02}
\ppDeclareValue{p2-lad-qwen8b-4096-energy-cov}{1.13}
\ppDeclareValue{p2-lad-qwen8b-4096-energy-p}{0.001}
\ppDeclareValue{p2-lad-qwen8b-4096-energy-k5-cov}{2.00}
\ppDeclareValue{p2-lad-qwen8b-4096-energy-auroc}{0.669}
\ppDeclareValue{p2-lad-tfidf-4096-op-cov}{5.30}
\ppDeclareValue{p2-lad-tfidf-4096-pcoa-cov}{5.12}
\ppDeclareValue{p2-lad-tfidf-4096-cov}{1.77}
\ppDeclareValue{p2-lad-tfidf-4096-p}{0.001}
\ppDeclareValue{p2-lad-tfidf-4096-k5-cov}{1.96}
\ppDeclareValue{p2-lad-tfidf-4096-auroc}{0.651}
\ppDeclareValue{p2-lad-pretrain-clm-1152-op-cov}{6.39}
\ppDeclareValue{p2-lad-pretrain-clm-1152-pcoa-cov}{6.95}
\ppDeclareValue{p2-lad-pretrain-clm-1152-cov}{1.58}
\ppDeclareValue{p2-lad-pretrain-clm-1152-p}{0.001}
\ppDeclareValue{p2-lad-pretrain-clm-1152-k5-cov}{2.70}
\ppDeclareValue{p2-lad-pretrain-clm-1152-auroc}{0.590}
\ppDeclareValue{p2-lad-pretrain-mlm30-1152-op-cov}{6.01}
\ppDeclareValue{p2-lad-pretrain-mlm30-1152-pcoa-cov}{5.71}
\ppDeclareValue{p2-lad-pretrain-mlm30-1152-cov}{1.05}
\ppDeclareValue{p2-lad-pretrain-mlm30-1152-p}{0.001}
\ppDeclareValue{p2-lad-pretrain-mlm30-1152-k5-cov}{2.24}
\ppDeclareValue{p2-lad-pretrain-mlm30-1152-auroc}{0.555}
\ppDeclareValue{p2-lad-pretrain-mlm40-1152-op-cov}{5.80}
\ppDeclareValue{p2-lad-pretrain-mlm40-1152-pcoa-cov}{5.63}
\ppDeclareValue{p2-lad-pretrain-mlm40-1152-cov}{0.63}
\ppDeclareValue{p2-lad-pretrain-mlm40-1152-p}{0.001}
\ppDeclareValue{p2-lad-pretrain-mlm40-1152-k5-cov}{2.61}
\ppDeclareValue{p2-lad-pretrain-mlm40-1152-auroc}{0.557}
\ppDeclareValue{p2-lad-pretrain-mlm50-1152-op-cov}{5.98}
\ppDeclareValue{p2-lad-pretrain-mlm50-1152-pcoa-cov}{5.82}
\ppDeclareValue{p2-lad-pretrain-mlm50-1152-cov}{0.97}
\ppDeclareValue{p2-lad-pretrain-mlm50-1152-p}{0.001}
\ppDeclareValue{p2-lad-pretrain-mlm50-1152-k5-cov}{2.66}
\ppDeclareValue{p2-lad-pretrain-mlm50-1152-auroc}{0.561}
\ppDeclareValue{p2-vmx-eff-raw}{27.7}
\ppDeclareValue{p2-vmx-eff-rot}{11.0}
\ppDeclareValue{p2-vmx-v1-hml-sn-r}{+0.55}
\ppDeclareValue{p2-vmx-v1-hml-dn-r}{+0.73}
\ppDeclareValue{p2-vmx-v1-hml-dn-r2-pct}{52.9}
\ppDeclareValue{p2-vmx-v2-wti-sn-r}{+0.01}
\ppDeclareValue{p2-vmx-v2-wti-dn-r}{+0.51}
\ppDeclareValue{p2-vmx-v2-wti-dn-r2-pct}{25.6}
\ppDeclareValue{p2-vmx-v3-mkt-dn-r}{-0.54}
\ppDeclareValue{p2-vmx-v3-mkt-dn-r2-pct}{28.8}
\ppDeclareValue{p2-vmx-v3-vix-dn-r}{+0.45}
\ppDeclareValue{p2-vmx-v3-vix-dn-r2-pct}{20.2}
\ppDeclareValue{p2-vmx-term-min}{0.56}
\ppDeclareValue{p2-vmx-term-max}{1.05}
\ppDeclareValue{p2-vmx-v5-term}{1.05}
\ppDeclareValue{p2-vmx-v8-term}{0.56}
}{}
\IfFileExists{generated/probe_decomposition_numbers.tex}{%
\ppDeclareValue{p2-probe-n-firms}{100}
\ppDeclareValue{p2-probe-n-eval-dates}{2079}
\ppDeclareValue{p2-probe-date-start}{2018-01-02}
\ppDeclareValue{p2-probe-date-end}{2026-04-10}
\ppDeclareValue{p2-probe-q8-firm-day-obs}{156814}
\ppDeclareValue{p2-probe-window-days}{126}
\ppDeclareValue{p2-probe-step-days}{21}
\ppDeclareValue{p2-probe-n-rebalances}{93}

\ppDeclareValue{p2-probe-a-q8-n-obs}{156814}
\ppDeclareValue{p2-probe-a-q8-tot-id-oos-pct}{11.2853}
\ppDeclareValue{p2-probe-a-q8-tot-b10-oos-pct}{6.8039}
\ppDeclareValue{p2-probe-a-q8-tot-dev-oos-pct}{88.7147}
\ppDeclareValue{p2-probe-a-q8-tot-id-in-pct}{13.7300}
\ppDeclareValue{p2-probe-a-q8-tot-b10-of-id-pct}{55.8608}
\ppDeclareValue{p2-probe-a-q8-tot-sec-of-id-pct}{35.3926}
\ppDeclareValue{p2-probe-a-q8-tot-secb10-of-id-pct}{65.0146}
\ppDeclareValue{p2-probe-a-q8-pc5-cap-pct}{12.6595}
\ppDeclareValue{p2-probe-a-q8-pc5-id-oos-pct}{32.7726}
\ppDeclareValue{p2-probe-a-q8-pc5-b10-oos-pct}{27.9410}
\ppDeclareValue{p2-probe-a-q8-pc5-dev-oos-pct}{67.2274}
\ppDeclareValue{p2-probe-a-q8-pc5-id-in-pct}{36.6385}
\ppDeclareValue{p2-probe-a-q8-pc5-b10-of-id-pct}{82.8884}
\ppDeclareValue{p2-probe-a-q8-pc10-cap-pct}{19.1778}
\ppDeclareValue{p2-probe-a-q8-pc10-id-oos-pct}{31.2421}
\ppDeclareValue{p2-probe-a-q8-pc10-b10-oos-pct}{25.0606}
\ppDeclareValue{p2-probe-a-q8-pc10-dev-oos-pct}{68.7579}
\ppDeclareValue{p2-probe-a-q8-pc10-id-in-pct}{34.8363}
\ppDeclareValue{p2-probe-a-q8-pc10-b10-of-id-pct}{77.5913}
\ppDeclareValue{p2-probe-a-q8-pc25-cap-pct}{30.9915}
\ppDeclareValue{p2-probe-a-q8-pc25-id-oos-pct}{28.4385}
\ppDeclareValue{p2-probe-a-q8-pc25-b10-oos-pct}{20.6980}
\ppDeclareValue{p2-probe-a-q8-pc25-dev-oos-pct}{71.5615}
\ppDeclareValue{p2-probe-a-q8-pc25-id-in-pct}{31.4086}
\ppDeclareValue{p2-probe-a-q8-pc25-b10-of-id-pct}{70.0937}
\ppDeclareValue{p2-probe-a-q8-pc50-cap-pct}{41.3712}
\ppDeclareValue{p2-probe-a-q8-pc50-id-oos-pct}{24.1827}
\ppDeclareValue{p2-probe-a-q8-pc50-b10-oos-pct}{16.1590}
\ppDeclareValue{p2-probe-a-q8-pc50-dev-oos-pct}{75.8173}
\ppDeclareValue{p2-probe-a-q8-pc50-id-in-pct}{26.8922}
\ppDeclareValue{p2-probe-a-q8-pc50-b10-of-id-pct}{63.7984}
\ppDeclareValue{p2-probe-a-mrl256-n-obs}{156814}
\ppDeclareValue{p2-probe-a-mrl256-tot-id-oos-pct}{12.9306}
\ppDeclareValue{p2-probe-a-mrl256-tot-b10-oos-pct}{8.1155}
\ppDeclareValue{p2-probe-a-mrl256-tot-dev-oos-pct}{87.0694}
\ppDeclareValue{p2-probe-a-mrl256-tot-id-in-pct}{15.4210}
\ppDeclareValue{p2-probe-a-mrl256-tot-b10-of-id-pct}{58.3163}
\ppDeclareValue{p2-probe-a-mrl256-tot-sec-of-id-pct}{36.3997}
\ppDeclareValue{p2-probe-a-mrl256-tot-secb10-of-id-pct}{67.2389}
\ppDeclareValue{p2-probe-a-mrl256-pc5-cap-pct}{16.6991}
\ppDeclareValue{p2-probe-a-mrl256-pc5-id-oos-pct}{32.4889}
\ppDeclareValue{p2-probe-a-mrl256-pc5-b10-oos-pct}{27.3263}
\ppDeclareValue{p2-probe-a-mrl256-pc5-dev-oos-pct}{67.5111}
\ppDeclareValue{p2-probe-a-mrl256-pc5-id-in-pct}{35.6856}
\ppDeclareValue{p2-probe-a-mrl256-pc5-b10-of-id-pct}{80.7303}
\ppDeclareValue{p2-probe-a-mrl256-pc10-cap-pct}{25.8269}
\ppDeclareValue{p2-probe-a-mrl256-pc10-id-oos-pct}{29.7557}
\ppDeclareValue{p2-probe-a-mrl256-pc10-b10-oos-pct}{23.5302}
\ppDeclareValue{p2-probe-a-mrl256-pc10-dev-oos-pct}{70.2443}
\ppDeclareValue{p2-probe-a-mrl256-pc10-id-in-pct}{32.8660}
\ppDeclareValue{p2-probe-a-mrl256-pc10-b10-of-id-pct}{75.9328}
\ppDeclareValue{p2-probe-a-mrl256-pc25-cap-pct}{42.5198}
\ppDeclareValue{p2-probe-a-mrl256-pc25-id-oos-pct}{25.0113}
\ppDeclareValue{p2-probe-a-mrl256-pc25-b10-oos-pct}{17.9823}
\ppDeclareValue{p2-probe-a-mrl256-pc25-dev-oos-pct}{74.9887}
\ppDeclareValue{p2-probe-a-mrl256-pc25-id-in-pct}{27.9257}
\ppDeclareValue{p2-probe-a-mrl256-pc25-b10-of-id-pct}{68.7846}
\ppDeclareValue{p2-probe-a-mrl256-pc50-cap-pct}{58.2103}
\ppDeclareValue{p2-probe-a-mrl256-pc50-id-oos-pct}{20.3330}
\ppDeclareValue{p2-probe-a-mrl256-pc50-b10-oos-pct}{13.6322}
\ppDeclareValue{p2-probe-a-mrl256-pc50-dev-oos-pct}{79.6670}
\ppDeclareValue{p2-probe-a-mrl256-pc50-id-in-pct}{23.0501}
\ppDeclareValue{p2-probe-a-mrl256-pc50-b10-of-id-pct}{63.4554}
\ppDeclareValue{p2-probe-a-bge-n-obs}{156814}
\ppDeclareValue{p2-probe-a-bge-tot-id-oos-pct}{11.5966}
\ppDeclareValue{p2-probe-a-bge-tot-b10-oos-pct}{7.2569}
\ppDeclareValue{p2-probe-a-bge-tot-dev-oos-pct}{88.4034}
\ppDeclareValue{p2-probe-a-bge-tot-id-in-pct}{13.9074}
\ppDeclareValue{p2-probe-a-bge-tot-b10-of-id-pct}{58.2926}
\ppDeclareValue{p2-probe-a-bge-tot-sec-of-id-pct}{36.8416}
\ppDeclareValue{p2-probe-a-bge-tot-secb10-of-id-pct}{66.5669}
\ppDeclareValue{p2-probe-a-bge-pc5-cap-pct}{15.5283}
\ppDeclareValue{p2-probe-a-bge-pc5-id-oos-pct}{28.6488}
\ppDeclareValue{p2-probe-a-bge-pc5-b10-oos-pct}{23.3865}
\ppDeclareValue{p2-probe-a-bge-pc5-dev-oos-pct}{71.3512}
\ppDeclareValue{p2-probe-a-bge-pc5-id-in-pct}{32.9130}
\ppDeclareValue{p2-probe-a-bge-pc5-b10-of-id-pct}{79.0871}
\ppDeclareValue{p2-probe-a-bge-pc10-cap-pct}{23.3574}
\ppDeclareValue{p2-probe-a-bge-pc10-id-oos-pct}{28.7689}
\ppDeclareValue{p2-probe-a-bge-pc10-b10-oos-pct}{22.7951}
\ppDeclareValue{p2-probe-a-bge-pc10-dev-oos-pct}{71.2311}
\ppDeclareValue{p2-probe-a-bge-pc10-id-in-pct}{32.1330}
\ppDeclareValue{p2-probe-a-bge-pc10-b10-of-id-pct}{76.5580}
\ppDeclareValue{p2-probe-a-bge-pc25-cap-pct}{37.1354}
\ppDeclareValue{p2-probe-a-bge-pc25-id-oos-pct}{25.4252}
\ppDeclareValue{p2-probe-a-bge-pc25-b10-oos-pct}{18.5193}
\ppDeclareValue{p2-probe-a-bge-pc25-dev-oos-pct}{74.5748}
\ppDeclareValue{p2-probe-a-bge-pc25-id-in-pct}{28.3099}
\ppDeclareValue{p2-probe-a-bge-pc25-b10-of-id-pct}{69.9610}
\ppDeclareValue{p2-probe-a-bge-pc50-cap-pct}{49.2903}
\ppDeclareValue{p2-probe-a-bge-pc50-id-oos-pct}{21.4780}
\ppDeclareValue{p2-probe-a-bge-pc50-b10-oos-pct}{14.4837}
\ppDeclareValue{p2-probe-a-bge-pc50-dev-oos-pct}{78.5220}
\ppDeclareValue{p2-probe-a-bge-pc50-id-in-pct}{24.0859}
\ppDeclareValue{p2-probe-a-bge-pc50-b10-of-id-pct}{64.3629}
\ppDeclareValue{p2-probe-a-pit-n-obs}{151195}
\ppDeclareValue{p2-probe-a-pit-tot-id-oos-pct}{11.6344}
\ppDeclareValue{p2-probe-a-pit-tot-b10-oos-pct}{9.8139}
\ppDeclareValue{p2-probe-a-pit-tot-dev-oos-pct}{88.3656}
\ppDeclareValue{p2-probe-a-pit-tot-id-in-pct}{14.4375}
\ppDeclareValue{p2-probe-a-pit-tot-b10-of-id-pct}{82.0799}
\ppDeclareValue{p2-probe-a-pit-tot-sec-of-id-pct}{35.7336}
\ppDeclareValue{p2-probe-a-pit-tot-secb10-of-id-pct}{87.4968}
\ppDeclareValue{p2-probe-a-pit-pc5-cap-pct}{39.2724}
\ppDeclareValue{p2-probe-a-pit-pc5-id-oos-pct}{15.4961}
\ppDeclareValue{p2-probe-a-pit-pc5-b10-oos-pct}{15.4085}
\ppDeclareValue{p2-probe-a-pit-pc5-dev-oos-pct}{84.5039}
\ppDeclareValue{p2-probe-a-pit-pc5-id-in-pct}{19.1358}
\ppDeclareValue{p2-probe-a-pit-pc5-b10-of-id-pct}{98.5045}
\ppDeclareValue{p2-probe-a-pit-pc10-cap-pct}{51.3423}
\ppDeclareValue{p2-probe-a-pit-pc10-id-oos-pct}{15.7695}
\ppDeclareValue{p2-probe-a-pit-pc10-b10-oos-pct}{15.3920}
\ppDeclareValue{p2-probe-a-pit-pc10-dev-oos-pct}{84.2305}
\ppDeclareValue{p2-probe-a-pit-pc10-id-in-pct}{19.2715}
\ppDeclareValue{p2-probe-a-pit-pc10-b10-of-id-pct}{96.4686}
\ppDeclareValue{p2-probe-a-pit-pc25-cap-pct}{67.5114}
\ppDeclareValue{p2-probe-a-pit-pc25-id-oos-pct}{15.2325}
\ppDeclareValue{p2-probe-a-pit-pc25-b10-oos-pct}{13.9866}
\ppDeclareValue{p2-probe-a-pit-pc25-dev-oos-pct}{84.7675}
\ppDeclareValue{p2-probe-a-pit-pc25-id-in-pct}{18.5049}
\ppDeclareValue{p2-probe-a-pit-pc25-b10-of-id-pct}{90.4324}
\ppDeclareValue{p2-probe-a-pit-pc50-cap-pct}{78.0124}
\ppDeclareValue{p2-probe-a-pit-pc50-id-oos-pct}{14.2719}
\ppDeclareValue{p2-probe-a-pit-pc50-b10-oos-pct}{12.4838}
\ppDeclareValue{p2-probe-a-pit-pc50-dev-oos-pct}{85.7281}
\ppDeclareValue{p2-probe-a-pit-pc50-id-in-pct}{17.3585}
\ppDeclareValue{p2-probe-a-pit-pc50-b10-of-id-pct}{85.9158}
\ppDeclareValue{p2-probe-a-q8-anova-err}{1.85e-16}

\ppDeclareValue{p2-probe-b-q8-t1-lvl-n-win}{93}
\ppDeclareValue{p2-probe-b-q8-t1-lvl-r2-psf-pct}{7.7229}
\ppDeclareValue{p2-probe-b-q8-t1-lvl-r2-psf-p}{0.001000}
\ppDeclareValue{p2-probe-b-q8-t1-lvl-corr-psf}{0.20022}
\ppDeclareValue{p2-probe-b-q8-t1-lvl-pooled-corr-psf}{0.07811}
\ppDeclareValue{p2-probe-b-q8-t1-lvl-r2-ffsec-pct}{19.4020}
\ppDeclareValue{p2-probe-b-q8-t1-lvl-r2-joint-pct}{27.1398}
\ppDeclareValue{p2-probe-b-q8-t1-lvl-dr2-b10-pct}{7.7378}
\ppDeclareValue{p2-probe-b-q8-t1-lvl-dr2-b10-lo-pct}{5.0360}
\ppDeclareValue{p2-probe-b-q8-t1-lvl-dr2-b10-hi-pct}{10.8792}
\ppDeclareValue{p2-probe-b-q8-t1-lvl-dr2-b10-null-pct}{0.9956}
\ppDeclareValue{p2-probe-b-q8-t1-lvl-dr2-b10-p}{0.001000}
\ppDeclareValue{p2-probe-b-q8-t1-lvl-pcorr-b10}{0.23768}
\ppDeclareValue{p2-probe-b-q8-t1-lvl-pcorr-b10-p}{0.001000}
\ppDeclareValue{p2-probe-b-q8-t1-lvl-sub-b10-pct}{70.8783}
\ppDeclareValue{p2-probe-b-q8-t1-rot-n-win}{15}
\ppDeclareValue{p2-probe-b-q8-t1-rot-r2-psf-pct}{6.6505}
\ppDeclareValue{p2-probe-b-q8-t1-rot-r2-psf-p}{0.001000}
\ppDeclareValue{p2-probe-b-q8-t1-rot-corr-psf}{0.19816}
\ppDeclareValue{p2-probe-b-q8-t1-rot-pooled-corr-psf}{0.14432}
\ppDeclareValue{p2-probe-b-q8-t1-rot-r2-ffsec-pct}{20.1992}
\ppDeclareValue{p2-probe-b-q8-t1-rot-r2-joint-pct}{27.0487}
\ppDeclareValue{p2-probe-b-q8-t1-rot-dr2-b10-pct}{6.8495}
\ppDeclareValue{p2-probe-b-q8-t1-rot-dr2-b10-lo-pct}{3.4218}
\ppDeclareValue{p2-probe-b-q8-t1-rot-dr2-b10-hi-pct}{11.1920}
\ppDeclareValue{p2-probe-b-q8-t1-rot-dr2-b10-null-pct}{0.8448}
\ppDeclareValue{p2-probe-b-q8-t1-rot-dr2-b10-p}{0.001000}
\ppDeclareValue{p2-probe-b-q8-t1-rot-pcorr-b10}{0.23612}
\ppDeclareValue{p2-probe-b-q8-t1-rot-pcorr-b10-p}{0.001000}
\ppDeclareValue{p2-probe-b-q8-t1-rot-sub-b10-pct}{68.8065}
\ppDeclareValue{p2-probe-b-q8-clean-t1-rot-n-win}{15}
\ppDeclareValue{p2-probe-b-q8-clean-t1-rot-r2-psf-pct}{2.2775}
\ppDeclareValue{p2-probe-b-q8-clean-t1-rot-r2-psf-p}{0.003000}
\ppDeclareValue{p2-probe-b-q8-clean-t1-rot-corr-psf}{-0.03809}
\ppDeclareValue{p2-probe-b-q8-clean-t1-rot-pooled-corr-psf}{-0.07034}
\ppDeclareValue{p2-probe-b-q8-clean-t1-rot-r2-ffsec-pct}{7.9713}
\ppDeclareValue{p2-probe-b-q8-clean-t1-rot-r2-joint-pct}{10.4312}
\ppDeclareValue{p2-probe-b-q8-clean-t1-rot-dr2-b10-pct}{2.4599}
\ppDeclareValue{p2-probe-b-q8-clean-t1-rot-dr2-b10-lo-pct}{1.1765}
\ppDeclareValue{p2-probe-b-q8-clean-t1-rot-dr2-b10-hi-pct}{3.9302}
\ppDeclareValue{p2-probe-b-q8-clean-t1-rot-dr2-b10-null-pct}{0.8199}
\ppDeclareValue{p2-probe-b-q8-clean-t1-rot-dr2-b10-p}{0.002000}
\ppDeclareValue{p2-probe-b-q8-clean-t1-rot-pcorr-b10}{-0.04284}
\ppDeclareValue{p2-probe-b-q8-clean-t1-rot-pcorr-b10-p}{0.896000}
\ppDeclareValue{p2-probe-b-q8-clean-t1-rot-sub-b10-pct}{57.7033}
\ppDeclareValue{p2-probe-b-q8-t0-lvl-n-win}{93}
\ppDeclareValue{p2-probe-b-q8-t0-lvl-r2-psf-pct}{7.3903}
\ppDeclareValue{p2-probe-b-q8-t0-lvl-r2-psf-p}{0.001000}
\ppDeclareValue{p2-probe-b-q8-t0-lvl-corr-psf}{0.17070}
\ppDeclareValue{p2-probe-b-q8-t0-lvl-pooled-corr-psf}{0.14338}
\ppDeclareValue{p2-probe-b-q8-t0-lvl-r2-ffsec-pct}{20.3422}
\ppDeclareValue{p2-probe-b-q8-t0-lvl-r2-joint-pct}{27.6937}
\ppDeclareValue{p2-probe-b-q8-t0-lvl-dr2-b10-pct}{7.3514}
\ppDeclareValue{p2-probe-b-q8-t0-lvl-dr2-b10-lo-pct}{3.9734}
\ppDeclareValue{p2-probe-b-q8-t0-lvl-dr2-b10-hi-pct}{11.0890}
\ppDeclareValue{p2-probe-b-q8-t0-lvl-dr2-b10-null-pct}{1.1344}
\ppDeclareValue{p2-probe-b-q8-t0-lvl-dr2-b10-p}{0.001000}
\ppDeclareValue{p2-probe-b-q8-t0-lvl-pcorr-b10}{0.21823}
\ppDeclareValue{p2-probe-b-q8-t0-lvl-pcorr-b10-p}{0.001000}
\ppDeclareValue{p2-probe-b-q8-t0-lvl-sub-b10-pct}{60.6042}
\ppDeclareValue{p2-probe-b-q8-t0-rot-n-win}{15}
\ppDeclareValue{p2-probe-b-q8-t0-rot-r2-psf-pct}{6.6970}
\ppDeclareValue{p2-probe-b-q8-t0-rot-r2-psf-p}{0.001000}
\ppDeclareValue{p2-probe-b-q8-t0-rot-corr-psf}{0.20249}
\ppDeclareValue{p2-probe-b-q8-t0-rot-pooled-corr-psf}{0.16999}
\ppDeclareValue{p2-probe-b-q8-t0-rot-r2-ffsec-pct}{13.8638}
\ppDeclareValue{p2-probe-b-q8-t0-rot-r2-joint-pct}{21.8917}
\ppDeclareValue{p2-probe-b-q8-t0-rot-dr2-b10-pct}{8.0279}
\ppDeclareValue{p2-probe-b-q8-t0-rot-dr2-b10-lo-pct}{3.9577}
\ppDeclareValue{p2-probe-b-q8-t0-rot-dr2-b10-hi-pct}{12.9593}
\ppDeclareValue{p2-probe-b-q8-t0-rot-dr2-b10-null-pct}{1.1361}
\ppDeclareValue{p2-probe-b-q8-t0-rot-dr2-b10-p}{0.001000}
\ppDeclareValue{p2-probe-b-q8-t0-rot-pcorr-b10}{0.24995}
\ppDeclareValue{p2-probe-b-q8-t0-rot-pcorr-b10-p}{0.001000}
\ppDeclareValue{p2-probe-b-q8-t0-rot-sub-b10-pct}{61.6520}
\ppDeclareValue{p2-probe-b-q8-clean-t0-rot-n-win}{15}
\ppDeclareValue{p2-probe-b-q8-clean-t0-rot-r2-psf-pct}{5.4161}
\ppDeclareValue{p2-probe-b-q8-clean-t0-rot-r2-psf-p}{0.001000}
\ppDeclareValue{p2-probe-b-q8-clean-t0-rot-corr-psf}{0.12041}
\ppDeclareValue{p2-probe-b-q8-clean-t0-rot-pooled-corr-psf}{0.06581}
\ppDeclareValue{p2-probe-b-q8-clean-t0-rot-r2-ffsec-pct}{6.4759}
\ppDeclareValue{p2-probe-b-q8-clean-t0-rot-r2-joint-pct}{11.6631}
\ppDeclareValue{p2-probe-b-q8-clean-t0-rot-dr2-b10-pct}{5.1871}
\ppDeclareValue{p2-probe-b-q8-clean-t0-rot-dr2-b10-lo-pct}{1.9973}
\ppDeclareValue{p2-probe-b-q8-clean-t0-rot-dr2-b10-hi-pct}{9.7689}
\ppDeclareValue{p2-probe-b-q8-clean-t0-rot-dr2-b10-null-pct}{0.7346}
\ppDeclareValue{p2-probe-b-q8-clean-t0-rot-dr2-b10-p}{0.001000}
\ppDeclareValue{p2-probe-b-q8-clean-t0-rot-pcorr-b10}{0.12981}
\ppDeclareValue{p2-probe-b-q8-clean-t0-rot-pcorr-b10-p}{0.001000}
\ppDeclareValue{p2-probe-b-q8-clean-t0-rot-sub-b10-pct}{64.1483}
\ppDeclareValue{p2-probe-b-q8-logit-t1-lvl-n-win}{93}
\ppDeclareValue{p2-probe-b-q8-logit-t1-lvl-r2-psf-pct}{4.3105}
\ppDeclareValue{p2-probe-b-q8-logit-t1-lvl-r2-psf-p}{0.001000}
\ppDeclareValue{p2-probe-b-q8-logit-t1-lvl-corr-psf}{0.13110}
\ppDeclareValue{p2-probe-b-q8-logit-t1-lvl-pooled-corr-psf}{0.11811}
\ppDeclareValue{p2-probe-b-q8-logit-t1-lvl-r2-ffsec-pct}{20.9937}
\ppDeclareValue{p2-probe-b-q8-logit-t1-lvl-r2-joint-pct}{25.6247}
\ppDeclareValue{p2-probe-b-q8-logit-t1-lvl-dr2-b10-pct}{4.6310}
\ppDeclareValue{p2-probe-b-q8-logit-t1-lvl-dr2-b10-lo-pct}{3.0006}
\ppDeclareValue{p2-probe-b-q8-logit-t1-lvl-dr2-b10-hi-pct}{6.3205}
\ppDeclareValue{p2-probe-b-q8-logit-t1-lvl-dr2-b10-null-pct}{0.8481}
\ppDeclareValue{p2-probe-b-q8-logit-t1-lvl-dr2-b10-p}{0.001000}
\ppDeclareValue{p2-probe-b-q8-logit-t1-lvl-pcorr-b10}{0.17699}
\ppDeclareValue{p2-probe-b-q8-logit-t1-lvl-pcorr-b10-p}{0.001000}
\ppDeclareValue{p2-probe-b-q8-logit-t1-lvl-sub-b10-pct}{76.3767}
\ppDeclareValue{p2-probe-b-q8-logit-t1-rot-n-win}{15}
\ppDeclareValue{p2-probe-b-q8-logit-t1-rot-r2-psf-pct}{6.9175}
\ppDeclareValue{p2-probe-b-q8-logit-t1-rot-r2-psf-p}{0.001000}
\ppDeclareValue{p2-probe-b-q8-logit-t1-rot-corr-psf}{0.23726}
\ppDeclareValue{p2-probe-b-q8-logit-t1-rot-pooled-corr-psf}{0.23146}
\ppDeclareValue{p2-probe-b-q8-logit-t1-rot-r2-ffsec-pct}{20.8218}
\ppDeclareValue{p2-probe-b-q8-logit-t1-rot-r2-joint-pct}{28.9957}
\ppDeclareValue{p2-probe-b-q8-logit-t1-rot-dr2-b10-pct}{8.1739}
\ppDeclareValue{p2-probe-b-q8-logit-t1-rot-dr2-b10-lo-pct}{5.6189}
\ppDeclareValue{p2-probe-b-q8-logit-t1-rot-dr2-b10-hi-pct}{10.9078}
\ppDeclareValue{p2-probe-b-q8-logit-t1-rot-dr2-b10-null-pct}{0.9991}
\ppDeclareValue{p2-probe-b-q8-logit-t1-rot-dr2-b10-p}{0.001000}
\ppDeclareValue{p2-probe-b-q8-logit-t1-rot-pcorr-b10}{0.29880}
\ppDeclareValue{p2-probe-b-q8-logit-t1-rot-pcorr-b10-p}{0.001000}
\ppDeclareValue{p2-probe-b-q8-logit-t1-rot-sub-b10-pct}{71.4474}
\ppDeclareValue{p2-probe-b-q8-logit-t0-lvl-n-win}{93}
\ppDeclareValue{p2-probe-b-q8-logit-t0-lvl-r2-psf-pct}{5.3098}
\ppDeclareValue{p2-probe-b-q8-logit-t0-lvl-r2-psf-p}{0.001000}
\ppDeclareValue{p2-probe-b-q8-logit-t0-lvl-corr-psf}{0.14486}
\ppDeclareValue{p2-probe-b-q8-logit-t0-lvl-pooled-corr-psf}{0.11485}
\ppDeclareValue{p2-probe-b-q8-logit-t0-lvl-r2-ffsec-pct}{21.8592}
\ppDeclareValue{p2-probe-b-q8-logit-t0-lvl-r2-joint-pct}{27.2828}
\ppDeclareValue{p2-probe-b-q8-logit-t0-lvl-dr2-b10-pct}{5.4235}
\ppDeclareValue{p2-probe-b-q8-logit-t0-lvl-dr2-b10-lo-pct}{2.8707}
\ppDeclareValue{p2-probe-b-q8-logit-t0-lvl-dr2-b10-hi-pct}{7.9163}
\ppDeclareValue{p2-probe-b-q8-logit-t0-lvl-dr2-b10-null-pct}{0.9365}
\ppDeclareValue{p2-probe-b-q8-logit-t0-lvl-dr2-b10-p}{0.001000}
\ppDeclareValue{p2-probe-b-q8-logit-t0-lvl-pcorr-b10}{0.18975}
\ppDeclareValue{p2-probe-b-q8-logit-t0-lvl-pcorr-b10-p}{0.001000}
\ppDeclareValue{p2-probe-b-q8-logit-t0-lvl-sub-b10-pct}{69.9966}
\ppDeclareValue{p2-probe-b-q8-logit-t0-rot-n-win}{15}
\ppDeclareValue{p2-probe-b-q8-logit-t0-rot-r2-psf-pct}{4.2513}
\ppDeclareValue{p2-probe-b-q8-logit-t0-rot-r2-psf-p}{0.001000}
\ppDeclareValue{p2-probe-b-q8-logit-t0-rot-corr-psf}{0.12841}
\ppDeclareValue{p2-probe-b-q8-logit-t0-rot-pooled-corr-psf}{0.11770}
\ppDeclareValue{p2-probe-b-q8-logit-t0-rot-r2-ffsec-pct}{17.0890}
\ppDeclareValue{p2-probe-b-q8-logit-t0-rot-r2-joint-pct}{22.5349}
\ppDeclareValue{p2-probe-b-q8-logit-t0-rot-dr2-b10-pct}{5.4459}
\ppDeclareValue{p2-probe-b-q8-logit-t0-rot-dr2-b10-lo-pct}{2.1417}
\ppDeclareValue{p2-probe-b-q8-logit-t0-rot-dr2-b10-hi-pct}{9.7342}
\ppDeclareValue{p2-probe-b-q8-logit-t0-rot-dr2-b10-null-pct}{0.9434}
\ppDeclareValue{p2-probe-b-q8-logit-t0-rot-dr2-b10-p}{0.001000}
\ppDeclareValue{p2-probe-b-q8-logit-t0-rot-pcorr-b10}{0.17277}
\ppDeclareValue{p2-probe-b-q8-logit-t0-rot-pcorr-b10-p}{0.001000}
\ppDeclareValue{p2-probe-b-q8-logit-t0-rot-sub-b10-pct}{66.7694}
\ppDeclareValue{p2-probe-b-mrl256-t1-lvl-n-win}{93}
\ppDeclareValue{p2-probe-b-mrl256-t1-lvl-r2-psf-pct}{6.9439}
\ppDeclareValue{p2-probe-b-mrl256-t1-lvl-r2-psf-p}{0.001000}
\ppDeclareValue{p2-probe-b-mrl256-t1-lvl-corr-psf}{0.18583}
\ppDeclareValue{p2-probe-b-mrl256-t1-lvl-pooled-corr-psf}{0.07267}
\ppDeclareValue{p2-probe-b-mrl256-t1-lvl-r2-ffsec-pct}{16.1187}
\ppDeclareValue{p2-probe-b-mrl256-t1-lvl-r2-joint-pct}{22.9507}
\ppDeclareValue{p2-probe-b-mrl256-t1-lvl-dr2-b10-pct}{6.8321}
\ppDeclareValue{p2-probe-b-mrl256-t1-lvl-dr2-b10-lo-pct}{4.4893}
\ppDeclareValue{p2-probe-b-mrl256-t1-lvl-dr2-b10-hi-pct}{9.4372}
\ppDeclareValue{p2-probe-b-mrl256-t1-lvl-dr2-b10-null-pct}{0.9123}
\ppDeclareValue{p2-probe-b-mrl256-t1-lvl-dr2-b10-p}{0.001000}
\ppDeclareValue{p2-probe-b-mrl256-t1-lvl-pcorr-b10}{0.21404}
\ppDeclareValue{p2-probe-b-mrl256-t1-lvl-pcorr-b10-p}{0.001000}
\ppDeclareValue{p2-probe-b-mrl256-t1-lvl-sub-b10-pct}{70.7403}
\ppDeclareValue{p2-probe-b-mrl256-t1-rot-n-win}{15}
\ppDeclareValue{p2-probe-b-mrl256-t1-rot-r2-psf-pct}{7.3106}
\ppDeclareValue{p2-probe-b-mrl256-t1-rot-r2-psf-p}{0.001000}
\ppDeclareValue{p2-probe-b-mrl256-t1-rot-corr-psf}{0.20195}
\ppDeclareValue{p2-probe-b-mrl256-t1-rot-pooled-corr-psf}{0.16761}
\ppDeclareValue{p2-probe-b-mrl256-t1-rot-r2-ffsec-pct}{15.4372}
\ppDeclareValue{p2-probe-b-mrl256-t1-rot-r2-joint-pct}{23.2829}
\ppDeclareValue{p2-probe-b-mrl256-t1-rot-dr2-b10-pct}{7.8457}
\ppDeclareValue{p2-probe-b-mrl256-t1-rot-dr2-b10-lo-pct}{4.4957}
\ppDeclareValue{p2-probe-b-mrl256-t1-rot-dr2-b10-hi-pct}{11.4876}
\ppDeclareValue{p2-probe-b-mrl256-t1-rot-dr2-b10-null-pct}{0.9211}
\ppDeclareValue{p2-probe-b-mrl256-t1-rot-dr2-b10-p}{0.001000}
\ppDeclareValue{p2-probe-b-mrl256-t1-rot-pcorr-b10}{0.24088}
\ppDeclareValue{p2-probe-b-mrl256-t1-rot-pcorr-b10-p}{0.001000}
\ppDeclareValue{p2-probe-b-mrl256-t1-rot-sub-b10-pct}{67.6781}
\ppDeclareValue{p2-probe-b-mrl256-clean-t1-rot-n-win}{15}
\ppDeclareValue{p2-probe-b-mrl256-clean-t1-rot-r2-psf-pct}{4.7245}
\ppDeclareValue{p2-probe-b-mrl256-clean-t1-rot-r2-psf-p}{0.001000}
\ppDeclareValue{p2-probe-b-mrl256-clean-t1-rot-corr-psf}{-0.08360}
\ppDeclareValue{p2-probe-b-mrl256-clean-t1-rot-pooled-corr-psf}{-0.03404}
\ppDeclareValue{p2-probe-b-mrl256-clean-t1-rot-r2-ffsec-pct}{10.9946}
\ppDeclareValue{p2-probe-b-mrl256-clean-t1-rot-r2-joint-pct}{15.4364}
\ppDeclareValue{p2-probe-b-mrl256-clean-t1-rot-dr2-b10-pct}{4.4418}
\ppDeclareValue{p2-probe-b-mrl256-clean-t1-rot-dr2-b10-lo-pct}{1.9423}
\ppDeclareValue{p2-probe-b-mrl256-clean-t1-rot-dr2-b10-hi-pct}{7.5993}
\ppDeclareValue{p2-probe-b-mrl256-clean-t1-rot-dr2-b10-null-pct}{0.8080}
\ppDeclareValue{p2-probe-b-mrl256-clean-t1-rot-dr2-b10-p}{0.001000}
\ppDeclareValue{p2-probe-b-mrl256-clean-t1-rot-pcorr-b10}{-0.09267}
\ppDeclareValue{p2-probe-b-mrl256-clean-t1-rot-pcorr-b10-p}{0.996000}
\ppDeclareValue{p2-probe-b-mrl256-clean-t1-rot-sub-b10-pct}{62.9651}
\ppDeclareValue{p2-probe-b-mrl256-t0-lvl-n-win}{93}
\ppDeclareValue{p2-probe-b-mrl256-t0-lvl-r2-psf-pct}{6.7203}
\ppDeclareValue{p2-probe-b-mrl256-t0-lvl-r2-psf-p}{0.001000}
\ppDeclareValue{p2-probe-b-mrl256-t0-lvl-corr-psf}{0.14706}
\ppDeclareValue{p2-probe-b-mrl256-t0-lvl-pooled-corr-psf}{0.12911}
\ppDeclareValue{p2-probe-b-mrl256-t0-lvl-r2-ffsec-pct}{18.2969}
\ppDeclareValue{p2-probe-b-mrl256-t0-lvl-r2-joint-pct}{24.7479}
\ppDeclareValue{p2-probe-b-mrl256-t0-lvl-dr2-b10-pct}{6.4511}
\ppDeclareValue{p2-probe-b-mrl256-t0-lvl-dr2-b10-lo-pct}{3.9605}
\ppDeclareValue{p2-probe-b-mrl256-t0-lvl-dr2-b10-hi-pct}{9.3628}
\ppDeclareValue{p2-probe-b-mrl256-t0-lvl-dr2-b10-null-pct}{0.9576}
\ppDeclareValue{p2-probe-b-mrl256-t0-lvl-dr2-b10-p}{0.001000}
\ppDeclareValue{p2-probe-b-mrl256-t0-lvl-pcorr-b10}{0.18188}
\ppDeclareValue{p2-probe-b-mrl256-t0-lvl-pcorr-b10-p}{0.001000}
\ppDeclareValue{p2-probe-b-mrl256-t0-lvl-sub-b10-pct}{62.2836}
\ppDeclareValue{p2-probe-b-mrl256-t0-rot-n-win}{15}
\ppDeclareValue{p2-probe-b-mrl256-t0-rot-r2-psf-pct}{5.3617}
\ppDeclareValue{p2-probe-b-mrl256-t0-rot-r2-psf-p}{0.001000}
\ppDeclareValue{p2-probe-b-mrl256-t0-rot-corr-psf}{0.18886}
\ppDeclareValue{p2-probe-b-mrl256-t0-rot-pooled-corr-psf}{0.13189}
\ppDeclareValue{p2-probe-b-mrl256-t0-rot-r2-ffsec-pct}{13.2313}
\ppDeclareValue{p2-probe-b-mrl256-t0-rot-r2-joint-pct}{19.7305}
\ppDeclareValue{p2-probe-b-mrl256-t0-rot-dr2-b10-pct}{6.4992}
\ppDeclareValue{p2-probe-b-mrl256-t0-rot-dr2-b10-lo-pct}{3.3875}
\ppDeclareValue{p2-probe-b-mrl256-t0-rot-dr2-b10-hi-pct}{10.6087}
\ppDeclareValue{p2-probe-b-mrl256-t0-rot-dr2-b10-null-pct}{0.9203}
\ppDeclareValue{p2-probe-b-mrl256-t0-rot-dr2-b10-p}{0.001000}
\ppDeclareValue{p2-probe-b-mrl256-t0-rot-pcorr-b10}{0.23196}
\ppDeclareValue{p2-probe-b-mrl256-t0-rot-pcorr-b10-p}{0.001000}
\ppDeclareValue{p2-probe-b-mrl256-t0-rot-sub-b10-pct}{59.2995}
\ppDeclareValue{p2-probe-b-mrl256-clean-t0-rot-n-win}{15}
\ppDeclareValue{p2-probe-b-mrl256-clean-t0-rot-r2-psf-pct}{3.9278}
\ppDeclareValue{p2-probe-b-mrl256-clean-t0-rot-r2-psf-p}{0.001000}
\ppDeclareValue{p2-probe-b-mrl256-clean-t0-rot-corr-psf}{0.08462}
\ppDeclareValue{p2-probe-b-mrl256-clean-t0-rot-pooled-corr-psf}{0.05466}
\ppDeclareValue{p2-probe-b-mrl256-clean-t0-rot-r2-ffsec-pct}{6.5439}
\ppDeclareValue{p2-probe-b-mrl256-clean-t0-rot-r2-joint-pct}{10.3626}
\ppDeclareValue{p2-probe-b-mrl256-clean-t0-rot-dr2-b10-pct}{3.8188}
\ppDeclareValue{p2-probe-b-mrl256-clean-t0-rot-dr2-b10-lo-pct}{1.7456}
\ppDeclareValue{p2-probe-b-mrl256-clean-t0-rot-dr2-b10-hi-pct}{6.6748}
\ppDeclareValue{p2-probe-b-mrl256-clean-t0-rot-dr2-b10-null-pct}{0.7406}
\ppDeclareValue{p2-probe-b-mrl256-clean-t0-rot-dr2-b10-p}{0.001000}
\ppDeclareValue{p2-probe-b-mrl256-clean-t0-rot-pcorr-b10}{0.09570}
\ppDeclareValue{p2-probe-b-mrl256-clean-t0-rot-pcorr-b10-p}{0.001000}
\ppDeclareValue{p2-probe-b-mrl256-clean-t0-rot-sub-b10-pct}{60.6807}
\ppDeclareValue{p2-probe-b-bge-t1-lvl-n-win}{93}
\ppDeclareValue{p2-probe-b-bge-t1-lvl-r2-psf-pct}{6.6351}
\ppDeclareValue{p2-probe-b-bge-t1-lvl-r2-psf-p}{0.001000}
\ppDeclareValue{p2-probe-b-bge-t1-lvl-corr-psf}{0.17117}
\ppDeclareValue{p2-probe-b-bge-t1-lvl-pooled-corr-psf}{0.05776}
\ppDeclareValue{p2-probe-b-bge-t1-lvl-r2-ffsec-pct}{18.6398}
\ppDeclareValue{p2-probe-b-bge-t1-lvl-r2-joint-pct}{25.1576}
\ppDeclareValue{p2-probe-b-bge-t1-lvl-dr2-b10-pct}{6.5179}
\ppDeclareValue{p2-probe-b-bge-t1-lvl-dr2-b10-lo-pct}{3.7030}
\ppDeclareValue{p2-probe-b-bge-t1-lvl-dr2-b10-hi-pct}{9.7341}
\ppDeclareValue{p2-probe-b-bge-t1-lvl-dr2-b10-null-pct}{0.8940}
\ppDeclareValue{p2-probe-b-bge-t1-lvl-dr2-b10-p}{0.001000}
\ppDeclareValue{p2-probe-b-bge-t1-lvl-pcorr-b10}{0.20311}
\ppDeclareValue{p2-probe-b-bge-t1-lvl-pcorr-b10-p}{0.001000}
\ppDeclareValue{p2-probe-b-bge-t1-lvl-sub-b10-pct}{71.4895}
\ppDeclareValue{p2-probe-b-bge-t1-rot-n-win}{15}
\ppDeclareValue{p2-probe-b-bge-t1-rot-r2-psf-pct}{6.4050}
\ppDeclareValue{p2-probe-b-bge-t1-rot-r2-psf-p}{0.001000}
\ppDeclareValue{p2-probe-b-bge-t1-rot-corr-psf}{0.13525}
\ppDeclareValue{p2-probe-b-bge-t1-rot-pooled-corr-psf}{0.10990}
\ppDeclareValue{p2-probe-b-bge-t1-rot-r2-ffsec-pct}{18.2651}
\ppDeclareValue{p2-probe-b-bge-t1-rot-r2-joint-pct}{25.2905}
\ppDeclareValue{p2-probe-b-bge-t1-rot-dr2-b10-pct}{7.0255}
\ppDeclareValue{p2-probe-b-bge-t1-rot-dr2-b10-lo-pct}{3.5719}
\ppDeclareValue{p2-probe-b-bge-t1-rot-dr2-b10-hi-pct}{11.4028}
\ppDeclareValue{p2-probe-b-bge-t1-rot-dr2-b10-null-pct}{0.9209}
\ppDeclareValue{p2-probe-b-bge-t1-rot-dr2-b10-p}{0.001000}
\ppDeclareValue{p2-probe-b-bge-t1-rot-pcorr-b10}{0.17382}
\ppDeclareValue{p2-probe-b-bge-t1-rot-pcorr-b10-p}{0.001000}
\ppDeclareValue{p2-probe-b-bge-t1-rot-sub-b10-pct}{62.9009}
\ppDeclareValue{p2-probe-b-bge-clean-t1-rot-n-win}{15}
\ppDeclareValue{p2-probe-b-bge-clean-t1-rot-r2-psf-pct}{3.0824}
\ppDeclareValue{p2-probe-b-bge-clean-t1-rot-r2-psf-p}{0.001000}
\ppDeclareValue{p2-probe-b-bge-clean-t1-rot-corr-psf}{-0.05323}
\ppDeclareValue{p2-probe-b-bge-clean-t1-rot-pooled-corr-psf}{-0.04543}
\ppDeclareValue{p2-probe-b-bge-clean-t1-rot-r2-ffsec-pct}{13.7411}
\ppDeclareValue{p2-probe-b-bge-clean-t1-rot-r2-joint-pct}{16.5149}
\ppDeclareValue{p2-probe-b-bge-clean-t1-rot-dr2-b10-pct}{2.7738}
\ppDeclareValue{p2-probe-b-bge-clean-t1-rot-dr2-b10-lo-pct}{1.1571}
\ppDeclareValue{p2-probe-b-bge-clean-t1-rot-dr2-b10-hi-pct}{4.8058}
\ppDeclareValue{p2-probe-b-bge-clean-t1-rot-dr2-b10-null-pct}{0.7863}
\ppDeclareValue{p2-probe-b-bge-clean-t1-rot-dr2-b10-p}{0.001000}
\ppDeclareValue{p2-probe-b-bge-clean-t1-rot-pcorr-b10}{-0.07023}
\ppDeclareValue{p2-probe-b-bge-clean-t1-rot-pcorr-b10-p}{0.946000}
\ppDeclareValue{p2-probe-b-bge-clean-t1-rot-sub-b10-pct}{61.6911}
\ppDeclareValue{p2-probe-b-bge-t0-lvl-n-win}{93}
\ppDeclareValue{p2-probe-b-bge-t0-lvl-r2-psf-pct}{6.5011}
\ppDeclareValue{p2-probe-b-bge-t0-lvl-r2-psf-p}{0.001000}
\ppDeclareValue{p2-probe-b-bge-t0-lvl-corr-psf}{0.13883}
\ppDeclareValue{p2-probe-b-bge-t0-lvl-pooled-corr-psf}{0.11224}
\ppDeclareValue{p2-probe-b-bge-t0-lvl-r2-ffsec-pct}{18.7514}
\ppDeclareValue{p2-probe-b-bge-t0-lvl-r2-joint-pct}{25.1887}
\ppDeclareValue{p2-probe-b-bge-t0-lvl-dr2-b10-pct}{6.4373}
\ppDeclareValue{p2-probe-b-bge-t0-lvl-dr2-b10-lo-pct}{3.0263}
\ppDeclareValue{p2-probe-b-bge-t0-lvl-dr2-b10-hi-pct}{10.3237}
\ppDeclareValue{p2-probe-b-bge-t0-lvl-dr2-b10-null-pct}{1.0724}
\ppDeclareValue{p2-probe-b-bge-t0-lvl-dr2-b10-p}{0.001000}
\ppDeclareValue{p2-probe-b-bge-t0-lvl-pcorr-b10}{0.17668}
\ppDeclareValue{p2-probe-b-bge-t0-lvl-pcorr-b10-p}{0.001000}
\ppDeclareValue{p2-probe-b-bge-t0-lvl-sub-b10-pct}{61.1667}
\ppDeclareValue{p2-probe-b-bge-t0-rot-n-win}{15}
\ppDeclareValue{p2-probe-b-bge-t0-rot-r2-psf-pct}{7.0611}
\ppDeclareValue{p2-probe-b-bge-t0-rot-r2-psf-p}{0.001000}
\ppDeclareValue{p2-probe-b-bge-t0-rot-corr-psf}{0.20913}
\ppDeclareValue{p2-probe-b-bge-t0-rot-pooled-corr-psf}{0.19161}
\ppDeclareValue{p2-probe-b-bge-t0-rot-r2-ffsec-pct}{13.5956}
\ppDeclareValue{p2-probe-b-bge-t0-rot-r2-joint-pct}{22.4918}
\ppDeclareValue{p2-probe-b-bge-t0-rot-dr2-b10-pct}{8.8962}
\ppDeclareValue{p2-probe-b-bge-t0-rot-dr2-b10-lo-pct}{3.4134}
\ppDeclareValue{p2-probe-b-bge-t0-rot-dr2-b10-hi-pct}{16.1720}
\ppDeclareValue{p2-probe-b-bge-t0-rot-dr2-b10-null-pct}{1.2526}
\ppDeclareValue{p2-probe-b-bge-t0-rot-dr2-b10-p}{0.001000}
\ppDeclareValue{p2-probe-b-bge-t0-rot-pcorr-b10}{0.26069}
\ppDeclareValue{p2-probe-b-bge-t0-rot-pcorr-b10-p}{0.001000}
\ppDeclareValue{p2-probe-b-bge-t0-rot-sub-b10-pct}{64.0654}
\ppDeclareValue{p2-probe-b-bge-clean-t0-rot-n-win}{15}
\ppDeclareValue{p2-probe-b-bge-clean-t0-rot-r2-psf-pct}{3.5969}
\ppDeclareValue{p2-probe-b-bge-clean-t0-rot-r2-psf-p}{0.001000}
\ppDeclareValue{p2-probe-b-bge-clean-t0-rot-corr-psf}{0.09762}
\ppDeclareValue{p2-probe-b-bge-clean-t0-rot-pooled-corr-psf}{0.07998}
\ppDeclareValue{p2-probe-b-bge-clean-t0-rot-r2-ffsec-pct}{6.3044}
\ppDeclareValue{p2-probe-b-bge-clean-t0-rot-r2-joint-pct}{9.3895}
\ppDeclareValue{p2-probe-b-bge-clean-t0-rot-dr2-b10-pct}{3.0851}
\ppDeclareValue{p2-probe-b-bge-clean-t0-rot-dr2-b10-lo-pct}{1.1105}
\ppDeclareValue{p2-probe-b-bge-clean-t0-rot-dr2-b10-hi-pct}{6.0119}
\ppDeclareValue{p2-probe-b-bge-clean-t0-rot-dr2-b10-null-pct}{0.6570}
\ppDeclareValue{p2-probe-b-bge-clean-t0-rot-dr2-b10-p}{0.001000}
\ppDeclareValue{p2-probe-b-bge-clean-t0-rot-pcorr-b10}{0.10023}
\ppDeclareValue{p2-probe-b-bge-clean-t0-rot-pcorr-b10-p}{0.001000}
\ppDeclareValue{p2-probe-b-bge-clean-t0-rot-sub-b10-pct}{64.0498}
\ppDeclareValue{p2-probe-b-pit-t1-lvl-n-win}{90}
\ppDeclareValue{p2-probe-b-pit-t1-lvl-r2-psf-pct}{3.9479}
\ppDeclareValue{p2-probe-b-pit-t1-lvl-r2-psf-p}{0.001000}
\ppDeclareValue{p2-probe-b-pit-t1-lvl-corr-psf}{0.08096}
\ppDeclareValue{p2-probe-b-pit-t1-lvl-pooled-corr-psf}{0.10070}
\ppDeclareValue{p2-probe-b-pit-t1-lvl-r2-ffsec-pct}{6.1585}
\ppDeclareValue{p2-probe-b-pit-t1-lvl-r2-joint-pct}{10.0793}
\ppDeclareValue{p2-probe-b-pit-t1-lvl-dr2-b10-pct}{3.9208}
\ppDeclareValue{p2-probe-b-pit-t1-lvl-dr2-b10-lo-pct}{2.3027}
\ppDeclareValue{p2-probe-b-pit-t1-lvl-dr2-b10-hi-pct}{6.1509}
\ppDeclareValue{p2-probe-b-pit-t1-lvl-dr2-b10-null-pct}{0.9353}
\ppDeclareValue{p2-probe-b-pit-t1-lvl-dr2-b10-p}{0.001000}
\ppDeclareValue{p2-probe-b-pit-t1-lvl-pcorr-b10}{0.09356}
\ppDeclareValue{p2-probe-b-pit-t1-lvl-pcorr-b10-p}{0.003000}
\ppDeclareValue{p2-probe-b-pit-t1-lvl-sub-b10-pct}{44.4134}
\ppDeclareValue{p2-probe-b-pit-t1-rot-n-win}{14}
\ppDeclareValue{p2-probe-b-pit-t1-rot-r2-psf-pct}{4.3495}
\ppDeclareValue{p2-probe-b-pit-t1-rot-r2-psf-p}{0.001000}
\ppDeclareValue{p2-probe-b-pit-t1-rot-corr-psf}{0.13654}
\ppDeclareValue{p2-probe-b-pit-t1-rot-pooled-corr-psf}{0.18557}
\ppDeclareValue{p2-probe-b-pit-t1-rot-r2-ffsec-pct}{11.9952}
\ppDeclareValue{p2-probe-b-pit-t1-rot-r2-joint-pct}{17.0903}
\ppDeclareValue{p2-probe-b-pit-t1-rot-dr2-b10-pct}{5.0951}
\ppDeclareValue{p2-probe-b-pit-t1-rot-dr2-b10-lo-pct}{1.5592}
\ppDeclareValue{p2-probe-b-pit-t1-rot-dr2-b10-hi-pct}{9.6146}
\ppDeclareValue{p2-probe-b-pit-t1-rot-dr2-b10-null-pct}{1.0154}
\ppDeclareValue{p2-probe-b-pit-t1-rot-dr2-b10-p}{0.001000}
\ppDeclareValue{p2-probe-b-pit-t1-rot-pcorr-b10}{0.17557}
\ppDeclareValue{p2-probe-b-pit-t1-rot-pcorr-b10-p}{0.001000}
\ppDeclareValue{p2-probe-b-pit-t1-rot-sub-b10-pct}{67.4613}
\ppDeclareValue{p2-probe-b-pit-t0-lvl-n-win}{90}
\ppDeclareValue{p2-probe-b-pit-t0-lvl-r2-psf-pct}{4.9605}
\ppDeclareValue{p2-probe-b-pit-t0-lvl-r2-psf-p}{0.001000}
\ppDeclareValue{p2-probe-b-pit-t0-lvl-corr-psf}{0.06398}
\ppDeclareValue{p2-probe-b-pit-t0-lvl-pooled-corr-psf}{0.10961}
\ppDeclareValue{p2-probe-b-pit-t0-lvl-r2-ffsec-pct}{9.0736}
\ppDeclareValue{p2-probe-b-pit-t0-lvl-r2-joint-pct}{13.6350}
\ppDeclareValue{p2-probe-b-pit-t0-lvl-dr2-b10-pct}{4.5614}
\ppDeclareValue{p2-probe-b-pit-t0-lvl-dr2-b10-lo-pct}{2.4068}
\ppDeclareValue{p2-probe-b-pit-t0-lvl-dr2-b10-hi-pct}{7.5522}
\ppDeclareValue{p2-probe-b-pit-t0-lvl-dr2-b10-null-pct}{0.9505}
\ppDeclareValue{p2-probe-b-pit-t0-lvl-dr2-b10-p}{0.001000}
\ppDeclareValue{p2-probe-b-pit-t0-lvl-pcorr-b10}{0.08048}
\ppDeclareValue{p2-probe-b-pit-t0-lvl-pcorr-b10-p}{0.002000}
\ppDeclareValue{p2-probe-b-pit-t0-lvl-sub-b10-pct}{55.3188}
\ppDeclareValue{p2-probe-b-pit-t0-rot-n-win}{14}
\ppDeclareValue{p2-probe-b-pit-t0-rot-r2-psf-pct}{5.4104}
\ppDeclareValue{p2-probe-b-pit-t0-rot-r2-psf-p}{0.001000}
\ppDeclareValue{p2-probe-b-pit-t0-rot-corr-psf}{0.17220}
\ppDeclareValue{p2-probe-b-pit-t0-rot-pooled-corr-psf}{0.13206}
\ppDeclareValue{p2-probe-b-pit-t0-rot-r2-ffsec-pct}{11.4598}
\ppDeclareValue{p2-probe-b-pit-t0-rot-r2-joint-pct}{16.2087}
\ppDeclareValue{p2-probe-b-pit-t0-rot-dr2-b10-pct}{4.7489}
\ppDeclareValue{p2-probe-b-pit-t0-rot-dr2-b10-lo-pct}{3.0054}
\ppDeclareValue{p2-probe-b-pit-t0-rot-dr2-b10-hi-pct}{6.9543}
\ppDeclareValue{p2-probe-b-pit-t0-rot-dr2-b10-null-pct}{0.9115}
\ppDeclareValue{p2-probe-b-pit-t0-rot-dr2-b10-p}{0.001000}
\ppDeclareValue{p2-probe-b-pit-t0-rot-pcorr-b10}{0.18214}
\ppDeclareValue{p2-probe-b-pit-t0-rot-pcorr-b10-p}{0.001000}
\ppDeclareValue{p2-probe-b-pit-t0-rot-sub-b10-pct}{80.2905}

\ppDeclareValue{p2-probe-c-q8-t1-roll-rawx-rawr-oos-days}{1953}
\ppDeclareValue{p2-probe-c-q8-t1-roll-rawx-rawr-cos1m}{0.80220}
\ppDeclareValue{p2-probe-c-q8-t1-roll-rawx-rawr-cos6m}{0.00315}
\ppDeclareValue{p2-probe-c-q8-t1-roll-rawx-rawr-hit-raw-pct}{50.2465}
\ppDeclareValue{p2-probe-c-q8-t1-roll-rawx-rawr-hit-tgt-pct}{50.2465}
\ppDeclareValue{p2-probe-c-q8-t1-roll-rawx-rawr-ic-raw}{0.004172}
\ppDeclareValue{p2-probe-c-q8-t1-roll-rawx-rawr-ic-raw-t}{1.2338}
\ppDeclareValue{p2-probe-c-q8-t1-roll-rawx-rawr-sr-raw}{0.4063}
\ppDeclareValue{p2-probe-c-q8-t1-roll-rawx-rawr-sr-raw-se}{0.3464}
\ppDeclareValue{p2-probe-c-q8-t1-roll-rawx-rawr-sr-raw-p}{0.240888}
\ppDeclareValue{p2-probe-c-q8-t1-roll-rawx-rawr-sr-tgt}{0.4063}
\ppDeclareValue{p2-probe-c-q8-t1-roll-rawx-rawr-sr-tgt-p}{0.240888}
\ppDeclareValue{p2-probe-c-q8-t1-roll-rawx-u-oos-days}{1953}
\ppDeclareValue{p2-probe-c-q8-t1-roll-rawx-u-cos1m}{0.82559}
\ppDeclareValue{p2-probe-c-q8-t1-roll-rawx-u-cos6m}{-0.01030}
\ppDeclareValue{p2-probe-c-q8-t1-roll-rawx-u-hit-raw-pct}{50.2079}
\ppDeclareValue{p2-probe-c-q8-t1-roll-rawx-u-hit-tgt-pct}{50.0278}
\ppDeclareValue{p2-probe-c-q8-t1-roll-rawx-u-ic-raw}{0.000649}
\ppDeclareValue{p2-probe-c-q8-t1-roll-rawx-u-ic-raw-t}{0.2202}
\ppDeclareValue{p2-probe-c-q8-t1-roll-rawx-u-sr-raw}{0.2113}
\ppDeclareValue{p2-probe-c-q8-t1-roll-rawx-u-sr-raw-se}{0.3264}
\ppDeclareValue{p2-probe-c-q8-t1-roll-rawx-u-sr-raw-p}{0.517400}
\ppDeclareValue{p2-probe-c-q8-t1-roll-rawx-u-sr-tgt}{0.1915}
\ppDeclareValue{p2-probe-c-q8-t1-roll-rawx-u-sr-tgt-p}{0.584381}
\ppDeclareValue{p2-probe-c-q8-t1-roll-v-rawr-oos-days}{1953}
\ppDeclareValue{p2-probe-c-q8-t1-roll-v-rawr-cos1m}{0.80738}
\ppDeclareValue{p2-probe-c-q8-t1-roll-v-rawr-cos6m}{-0.00265}
\ppDeclareValue{p2-probe-c-q8-t1-roll-v-rawr-hit-raw-pct}{50.0738}
\ppDeclareValue{p2-probe-c-q8-t1-roll-v-rawr-hit-tgt-pct}{50.0738}
\ppDeclareValue{p2-probe-c-q8-t1-roll-v-rawr-ic-raw}{0.002589}
\ppDeclareValue{p2-probe-c-q8-t1-roll-v-rawr-ic-raw-t}{0.9304}
\ppDeclareValue{p2-probe-c-q8-t1-roll-v-rawr-sr-raw}{0.2461}
\ppDeclareValue{p2-probe-c-q8-t1-roll-v-rawr-sr-raw-se}{0.3400}
\ppDeclareValue{p2-probe-c-q8-t1-roll-v-rawr-sr-raw-p}{0.469175}
\ppDeclareValue{p2-probe-c-q8-t1-roll-v-rawr-sr-tgt}{0.2461}
\ppDeclareValue{p2-probe-c-q8-t1-roll-v-rawr-sr-tgt-p}{0.469175}
\ppDeclareValue{p2-probe-c-q8-t1-roll-v-u-oos-days}{1953}
\ppDeclareValue{p2-probe-c-q8-t1-roll-v-u-cos1m}{0.83012}
\ppDeclareValue{p2-probe-c-q8-t1-roll-v-u-cos6m}{0.00596}
\ppDeclareValue{p2-probe-c-q8-t1-roll-v-u-hit-raw-pct}{50.0914}
\ppDeclareValue{p2-probe-c-q8-t1-roll-v-u-hit-tgt-pct}{49.9329}
\ppDeclareValue{p2-probe-c-q8-t1-roll-v-u-ic-raw}{0.001203}
\ppDeclareValue{p2-probe-c-q8-t1-roll-v-u-ic-raw-t}{0.4582}
\ppDeclareValue{p2-probe-c-q8-t1-roll-v-u-sr-raw}{0.2087}
\ppDeclareValue{p2-probe-c-q8-t1-roll-v-u-sr-raw-se}{0.3303}
\ppDeclareValue{p2-probe-c-q8-t1-roll-v-u-sr-raw-p}{0.527585}
\ppDeclareValue{p2-probe-c-q8-t1-roll-v-u-sr-tgt}{0.5147}
\ppDeclareValue{p2-probe-c-q8-t1-roll-v-u-sr-tgt-p}{0.141489}
\ppDeclareValue{p2-probe-c-q8-t1-exp-rawx-rawr-oos-days}{1953}
\ppDeclareValue{p2-probe-c-q8-t1-exp-rawx-rawr-cos1m}{0.96163}
\ppDeclareValue{p2-probe-c-q8-t1-exp-rawx-rawr-cos6m}{0.89020}
\ppDeclareValue{p2-probe-c-q8-t1-exp-rawx-rawr-hit-raw-pct}{49.8652}
\ppDeclareValue{p2-probe-c-q8-t1-exp-rawx-rawr-hit-tgt-pct}{49.8652}
\ppDeclareValue{p2-probe-c-q8-t1-exp-rawx-rawr-ic-raw}{-0.002147}
\ppDeclareValue{p2-probe-c-q8-t1-exp-rawx-rawr-ic-raw-t}{-0.5933}
\ppDeclareValue{p2-probe-c-q8-t1-exp-rawx-rawr-sr-raw}{-0.3659}
\ppDeclareValue{p2-probe-c-q8-t1-exp-rawx-rawr-sr-raw-se}{0.3706}
\ppDeclareValue{p2-probe-c-q8-t1-exp-rawx-rawr-sr-raw-p}{0.323497}
\ppDeclareValue{p2-probe-c-q8-t1-exp-rawx-rawr-sr-tgt}{-0.3659}
\ppDeclareValue{p2-probe-c-q8-t1-exp-rawx-rawr-sr-tgt-p}{0.323497}
\ppDeclareValue{p2-probe-c-q8-t1-exp-rawx-u-oos-days}{1953}
\ppDeclareValue{p2-probe-c-q8-t1-exp-rawx-u-cos1m}{0.97157}
\ppDeclareValue{p2-probe-c-q8-t1-exp-rawx-u-cos6m}{0.88926}
\ppDeclareValue{p2-probe-c-q8-t1-exp-rawx-u-hit-raw-pct}{50.2668}
\ppDeclareValue{p2-probe-c-q8-t1-exp-rawx-u-hit-tgt-pct}{49.9214}
\ppDeclareValue{p2-probe-c-q8-t1-exp-rawx-u-ic-raw}{-0.000304}
\ppDeclareValue{p2-probe-c-q8-t1-exp-rawx-u-ic-raw-t}{-0.1013}
\ppDeclareValue{p2-probe-c-q8-t1-exp-rawx-u-sr-raw}{-0.2127}
\ppDeclareValue{p2-probe-c-q8-t1-exp-rawx-u-sr-raw-se}{0.3589}
\ppDeclareValue{p2-probe-c-q8-t1-exp-rawx-u-sr-raw-p}{0.553319}
\ppDeclareValue{p2-probe-c-q8-t1-exp-rawx-u-sr-tgt}{-0.5237}
\ppDeclareValue{p2-probe-c-q8-t1-exp-rawx-u-sr-tgt-p}{0.132829}
\ppDeclareValue{p2-probe-c-q8-t1-exp-v-rawr-oos-days}{1953}
\ppDeclareValue{p2-probe-c-q8-t1-exp-v-rawr-cos1m}{0.96146}
\ppDeclareValue{p2-probe-c-q8-t1-exp-v-rawr-cos6m}{0.88670}
\ppDeclareValue{p2-probe-c-q8-t1-exp-v-rawr-hit-raw-pct}{50.1923}
\ppDeclareValue{p2-probe-c-q8-t1-exp-v-rawr-hit-tgt-pct}{50.1923}
\ppDeclareValue{p2-probe-c-q8-t1-exp-v-rawr-ic-raw}{0.000010}
\ppDeclareValue{p2-probe-c-q8-t1-exp-v-rawr-ic-raw-t}{0.0036}
\ppDeclareValue{p2-probe-c-q8-t1-exp-v-rawr-sr-raw}{-0.0375}
\ppDeclareValue{p2-probe-c-q8-t1-exp-v-rawr-sr-raw-se}{0.3575}
\ppDeclareValue{p2-probe-c-q8-t1-exp-v-rawr-sr-raw-p}{0.916406}
\ppDeclareValue{p2-probe-c-q8-t1-exp-v-rawr-sr-tgt}{-0.0375}
\ppDeclareValue{p2-probe-c-q8-t1-exp-v-rawr-sr-tgt-p}{0.916406}
\ppDeclareValue{p2-probe-c-q8-t1-exp-v-u-oos-days}{1953}
\ppDeclareValue{p2-probe-c-q8-t1-exp-v-u-cos1m}{0.97103}
\ppDeclareValue{p2-probe-c-q8-t1-exp-v-u-cos6m}{0.89151}
\ppDeclareValue{p2-probe-c-q8-t1-exp-v-u-hit-raw-pct}{50.0406}
\ppDeclareValue{p2-probe-c-q8-t1-exp-v-u-hit-tgt-pct}{49.8226}
\ppDeclareValue{p2-probe-c-q8-t1-exp-v-u-ic-raw}{-0.001095}
\ppDeclareValue{p2-probe-c-q8-t1-exp-v-u-ic-raw-t}{-0.4007}
\ppDeclareValue{p2-probe-c-q8-t1-exp-v-u-sr-raw}{-0.0934}
\ppDeclareValue{p2-probe-c-q8-t1-exp-v-u-sr-raw-se}{0.3591}
\ppDeclareValue{p2-probe-c-q8-t1-exp-v-u-sr-raw-p}{0.794823}
\ppDeclareValue{p2-probe-c-q8-t1-exp-v-u-sr-tgt}{-0.0255}
\ppDeclareValue{p2-probe-c-q8-t1-exp-v-u-sr-tgt-p}{0.943290}
\ppDeclareValue{p2-probe-c-q8-t1-gap-rawx-rawr-dsr-raw}{-0.7722}
\ppDeclareValue{p2-probe-c-q8-t1-gap-rawx-rawr-dsr-raw-p}{0.048691}
\ppDeclareValue{p2-probe-c-q8-t1-gap-rawx-rawr-dsr-tgt}{-0.7722}
\ppDeclareValue{p2-probe-c-q8-t1-gap-rawx-rawr-dsr-tgt-p}{0.048691}
\ppDeclareValue{p2-probe-c-q8-t1-gap-rawx-rawr-dcos6m}{0.88705}
\ppDeclareValue{p2-probe-c-q8-t1-gap-rawx-u-dsr-raw}{-0.4240}
\ppDeclareValue{p2-probe-c-q8-t1-gap-rawx-u-dsr-raw-p}{0.325030}
\ppDeclareValue{p2-probe-c-q8-t1-gap-rawx-u-dsr-tgt}{-0.7152}
\ppDeclareValue{p2-probe-c-q8-t1-gap-rawx-u-dsr-tgt-p}{0.085723}
\ppDeclareValue{p2-probe-c-q8-t1-gap-rawx-u-dcos6m}{0.89956}
\ppDeclareValue{p2-probe-c-q8-t1-gap-v-rawr-dsr-raw}{-0.2836}
\ppDeclareValue{p2-probe-c-q8-t1-gap-v-rawr-dsr-raw-p}{0.500723}
\ppDeclareValue{p2-probe-c-q8-t1-gap-v-rawr-dsr-tgt}{-0.2836}
\ppDeclareValue{p2-probe-c-q8-t1-gap-v-rawr-dsr-tgt-p}{0.500723}
\ppDeclareValue{p2-probe-c-q8-t1-gap-v-rawr-dcos6m}{0.88935}
\ppDeclareValue{p2-probe-c-q8-t1-gap-v-u-dsr-raw}{-0.3020}
\ppDeclareValue{p2-probe-c-q8-t1-gap-v-u-dsr-raw-p}{0.478156}
\ppDeclareValue{p2-probe-c-q8-t1-gap-v-u-dsr-tgt}{-0.5402}
\ppDeclareValue{p2-probe-c-q8-t1-gap-v-u-dsr-tgt-p}{0.199345}
\ppDeclareValue{p2-probe-c-q8-t1-gap-v-u-dcos6m}{0.88556}
\ppDeclareValue{p2-probe-c-q8-t0-roll-rawx-rawr-oos-days}{1953}
\ppDeclareValue{p2-probe-c-q8-t0-roll-rawx-rawr-cos1m}{0.82702}
\ppDeclareValue{p2-probe-c-q8-t0-roll-rawx-rawr-cos6m}{0.19349}
\ppDeclareValue{p2-probe-c-q8-t0-roll-rawx-rawr-hit-raw-pct}{51.0333}
\ppDeclareValue{p2-probe-c-q8-t0-roll-rawx-rawr-hit-tgt-pct}{51.0333}
\ppDeclareValue{p2-probe-c-q8-t0-roll-rawx-rawr-ic-raw}{0.037043}
\ppDeclareValue{p2-probe-c-q8-t0-roll-rawx-rawr-ic-raw-t}{11.0076}
\ppDeclareValue{p2-probe-c-q8-t0-roll-rawx-rawr-sr-raw}{3.4488}
\ppDeclareValue{p2-probe-c-q8-t0-roll-rawx-rawr-sr-raw-se}{0.3457}
\ppDeclareValue{p2-probe-c-q8-t0-roll-rawx-rawr-sr-raw-p}{1.9164e-23}
\ppDeclareValue{p2-probe-c-q8-t0-roll-rawx-rawr-sr-tgt}{3.4488}
\ppDeclareValue{p2-probe-c-q8-t0-roll-rawx-rawr-sr-tgt-p}{1.9164e-23}
\ppDeclareValue{p2-probe-c-q8-t0-roll-rawx-u-oos-days}{1953}
\ppDeclareValue{p2-probe-c-q8-t0-roll-rawx-u-cos1m}{0.83836}
\ppDeclareValue{p2-probe-c-q8-t0-roll-rawx-u-cos6m}{0.06587}
\ppDeclareValue{p2-probe-c-q8-t0-roll-rawx-u-hit-raw-pct}{50.7636}
\ppDeclareValue{p2-probe-c-q8-t0-roll-rawx-u-hit-tgt-pct}{50.3706}
\ppDeclareValue{p2-probe-c-q8-t0-roll-rawx-u-ic-raw}{0.025904}
\ppDeclareValue{p2-probe-c-q8-t0-roll-rawx-u-ic-raw-t}{8.0608}
\ppDeclareValue{p2-probe-c-q8-t0-roll-rawx-u-sr-raw}{2.6434}
\ppDeclareValue{p2-probe-c-q8-t0-roll-rawx-u-sr-raw-se}{0.3465}
\ppDeclareValue{p2-probe-c-q8-t0-roll-rawx-u-sr-raw-p}{2.3625e-14}
\ppDeclareValue{p2-probe-c-q8-t0-roll-rawx-u-sr-tgt}{1.5711}
\ppDeclareValue{p2-probe-c-q8-t0-roll-rawx-u-sr-tgt-p}{8.5120e-06}
\ppDeclareValue{p2-probe-c-q8-t0-roll-v-rawr-oos-days}{1953}
\ppDeclareValue{p2-probe-c-q8-t0-roll-v-rawr-cos1m}{0.83912}
\ppDeclareValue{p2-probe-c-q8-t0-roll-v-rawr-cos6m}{0.21009}
\ppDeclareValue{p2-probe-c-q8-t0-roll-v-rawr-hit-raw-pct}{51.0584}
\ppDeclareValue{p2-probe-c-q8-t0-roll-v-rawr-hit-tgt-pct}{51.0584}
\ppDeclareValue{p2-probe-c-q8-t0-roll-v-rawr-ic-raw}{0.038217}
\ppDeclareValue{p2-probe-c-q8-t0-roll-v-rawr-ic-raw-t}{12.5541}
\ppDeclareValue{p2-probe-c-q8-t0-roll-v-rawr-sr-raw}{4.2799}
\ppDeclareValue{p2-probe-c-q8-t0-roll-v-rawr-sr-raw-se}{0.3558}
\ppDeclareValue{p2-probe-c-q8-t0-roll-v-rawr-sr-raw-p}{2.4910e-33}
\ppDeclareValue{p2-probe-c-q8-t0-roll-v-rawr-sr-tgt}{4.2799}
\ppDeclareValue{p2-probe-c-q8-t0-roll-v-rawr-sr-tgt-p}{2.4910e-33}
\ppDeclareValue{p2-probe-c-q8-t0-roll-v-u-oos-days}{1953}
\ppDeclareValue{p2-probe-c-q8-t0-roll-v-u-cos1m}{0.84328}
\ppDeclareValue{p2-probe-c-q8-t0-roll-v-u-cos6m}{0.09507}
\ppDeclareValue{p2-probe-c-q8-t0-roll-v-u-hit-raw-pct}{50.7684}
\ppDeclareValue{p2-probe-c-q8-t0-roll-v-u-hit-tgt-pct}{50.4851}
\ppDeclareValue{p2-probe-c-q8-t0-roll-v-u-ic-raw}{0.028117}
\ppDeclareValue{p2-probe-c-q8-t0-roll-v-u-ic-raw-t}{9.4258}
\ppDeclareValue{p2-probe-c-q8-t0-roll-v-u-sr-raw}{2.9861}
\ppDeclareValue{p2-probe-c-q8-t0-roll-v-u-sr-raw-se}{0.3415}
\ppDeclareValue{p2-probe-c-q8-t0-roll-v-u-sr-raw-p}{2.2271e-18}
\ppDeclareValue{p2-probe-c-q8-t0-roll-v-u-sr-tgt}{1.8221}
\ppDeclareValue{p2-probe-c-q8-t0-roll-v-u-sr-tgt-p}{8.0082e-07}
\ppDeclareValue{p2-probe-c-q8-t0-exp-rawx-rawr-oos-days}{1953}
\ppDeclareValue{p2-probe-c-q8-t0-exp-rawx-rawr-cos1m}{0.92084}
\ppDeclareValue{p2-probe-c-q8-t0-exp-rawx-rawr-cos6m}{0.84059}
\ppDeclareValue{p2-probe-c-q8-t0-exp-rawx-rawr-hit-raw-pct}{51.2637}
\ppDeclareValue{p2-probe-c-q8-t0-exp-rawx-rawr-hit-tgt-pct}{51.2637}
\ppDeclareValue{p2-probe-c-q8-t0-exp-rawx-rawr-ic-raw}{0.057682}
\ppDeclareValue{p2-probe-c-q8-t0-exp-rawx-rawr-ic-raw-t}{18.4039}
\ppDeclareValue{p2-probe-c-q8-t0-exp-rawx-rawr-sr-raw}{5.7997}
\ppDeclareValue{p2-probe-c-q8-t0-exp-rawx-rawr-sr-raw-se}{0.3380}
\ppDeclareValue{p2-probe-c-q8-t0-exp-rawx-rawr-sr-raw-p}{5.5415e-66}
\ppDeclareValue{p2-probe-c-q8-t0-exp-rawx-rawr-sr-tgt}{5.7997}
\ppDeclareValue{p2-probe-c-q8-t0-exp-rawx-rawr-sr-tgt-p}{5.5415e-66}
\ppDeclareValue{p2-probe-c-q8-t0-exp-rawx-u-oos-days}{1953}
\ppDeclareValue{p2-probe-c-q8-t0-exp-rawx-u-cos1m}{0.93393}
\ppDeclareValue{p2-probe-c-q8-t0-exp-rawx-u-cos6m}{0.85248}
\ppDeclareValue{p2-probe-c-q8-t0-exp-rawx-u-hit-raw-pct}{51.3761}
\ppDeclareValue{p2-probe-c-q8-t0-exp-rawx-u-hit-tgt-pct}{50.4953}
\ppDeclareValue{p2-probe-c-q8-t0-exp-rawx-u-ic-raw}{0.051438}
\ppDeclareValue{p2-probe-c-q8-t0-exp-rawx-u-ic-raw-t}{17.1123}
\ppDeclareValue{p2-probe-c-q8-t0-exp-rawx-u-sr-raw}{5.1671}
\ppDeclareValue{p2-probe-c-q8-t0-exp-rawx-u-sr-raw-se}{0.3342}
\ppDeclareValue{p2-probe-c-q8-t0-exp-rawx-u-sr-raw-p}{6.4319e-54}
\ppDeclareValue{p2-probe-c-q8-t0-exp-rawx-u-sr-tgt}{3.2949}
\ppDeclareValue{p2-probe-c-q8-t0-exp-rawx-u-sr-tgt-p}{8.2623e-20}
\ppDeclareValue{p2-probe-c-q8-t0-exp-v-rawr-oos-days}{1953}
\ppDeclareValue{p2-probe-c-q8-t0-exp-v-rawr-cos1m}{0.90763}
\ppDeclareValue{p2-probe-c-q8-t0-exp-v-rawr-cos6m}{0.83399}
\ppDeclareValue{p2-probe-c-q8-t0-exp-v-rawr-hit-raw-pct}{51.2806}
\ppDeclareValue{p2-probe-c-q8-t0-exp-v-rawr-hit-tgt-pct}{51.2806}
\ppDeclareValue{p2-probe-c-q8-t0-exp-v-rawr-ic-raw}{0.057138}
\ppDeclareValue{p2-probe-c-q8-t0-exp-v-rawr-ic-raw-t}{18.4380}
\ppDeclareValue{p2-probe-c-q8-t0-exp-v-rawr-sr-raw}{5.9022}
\ppDeclareValue{p2-probe-c-q8-t0-exp-v-rawr-sr-raw-se}{0.3468}
\ppDeclareValue{p2-probe-c-q8-t0-exp-v-rawr-sr-raw-p}{6.1890e-65}
\ppDeclareValue{p2-probe-c-q8-t0-exp-v-rawr-sr-tgt}{5.9022}
\ppDeclareValue{p2-probe-c-q8-t0-exp-v-rawr-sr-tgt-p}{6.1890e-65}
\ppDeclareValue{p2-probe-c-q8-t0-exp-v-u-oos-days}{1953}
\ppDeclareValue{p2-probe-c-q8-t0-exp-v-u-cos1m}{0.92834}
\ppDeclareValue{p2-probe-c-q8-t0-exp-v-u-cos6m}{0.83842}
\ppDeclareValue{p2-probe-c-q8-t0-exp-v-u-hit-raw-pct}{51.2589}
\ppDeclareValue{p2-probe-c-q8-t0-exp-v-u-hit-tgt-pct}{50.5949}
\ppDeclareValue{p2-probe-c-q8-t0-exp-v-u-ic-raw}{0.050020}
\ppDeclareValue{p2-probe-c-q8-t0-exp-v-u-ic-raw-t}{16.8556}
\ppDeclareValue{p2-probe-c-q8-t0-exp-v-u-sr-raw}{5.3790}
\ppDeclareValue{p2-probe-c-q8-t0-exp-v-u-sr-raw-se}{0.3528}
\ppDeclareValue{p2-probe-c-q8-t0-exp-v-u-sr-raw-p}{1.6890e-52}
\ppDeclareValue{p2-probe-c-q8-t0-exp-v-u-sr-tgt}{3.9730}
\ppDeclareValue{p2-probe-c-q8-t0-exp-v-u-sr-tgt-p}{1.0568e-28}
\ppDeclareValue{p2-probe-c-q8-t0-gap-rawx-rawr-dsr-raw}{2.3509}
\ppDeclareValue{p2-probe-c-q8-t0-gap-rawx-rawr-dsr-raw-p}{1.9418e-12}
\ppDeclareValue{p2-probe-c-q8-t0-gap-rawx-rawr-dsr-tgt}{2.3509}
\ppDeclareValue{p2-probe-c-q8-t0-gap-rawx-rawr-dsr-tgt-p}{1.9418e-12}
\ppDeclareValue{p2-probe-c-q8-t0-gap-rawx-rawr-dcos6m}{0.64710}
\ppDeclareValue{p2-probe-c-q8-t0-gap-rawx-u-dsr-raw}{2.5237}
\ppDeclareValue{p2-probe-c-q8-t0-gap-rawx-u-dsr-raw-p}{1.2083e-11}
\ppDeclareValue{p2-probe-c-q8-t0-gap-rawx-u-dsr-tgt}{1.7238}
\ppDeclareValue{p2-probe-c-q8-t0-gap-rawx-u-dsr-tgt-p}{6.6376e-06}
\ppDeclareValue{p2-probe-c-q8-t0-gap-rawx-u-dcos6m}{0.78661}
\ppDeclareValue{p2-probe-c-q8-t0-gap-v-rawr-dsr-raw}{1.6223}
\ppDeclareValue{p2-probe-c-q8-t0-gap-v-rawr-dsr-raw-p}{7.1828e-07}
\ppDeclareValue{p2-probe-c-q8-t0-gap-v-rawr-dsr-tgt}{1.6223}
\ppDeclareValue{p2-probe-c-q8-t0-gap-v-rawr-dsr-tgt-p}{7.1828e-07}
\ppDeclareValue{p2-probe-c-q8-t0-gap-v-rawr-dcos6m}{0.62390}
\ppDeclareValue{p2-probe-c-q8-t0-gap-v-u-dsr-raw}{2.3928}
\ppDeclareValue{p2-probe-c-q8-t0-gap-v-u-dsr-raw-p}{7.2924e-10}
\ppDeclareValue{p2-probe-c-q8-t0-gap-v-u-dsr-tgt}{2.1509}
\ppDeclareValue{p2-probe-c-q8-t0-gap-v-u-dsr-tgt-p}{2.6957e-08}
\ppDeclareValue{p2-probe-c-q8-t0-gap-v-u-dcos6m}{0.74334}
\ppDeclareValue{p2-probe-c-q8-logit-t1-roll-rawx-rawr-oos-days}{1953}
\ppDeclareValue{p2-probe-c-q8-logit-t1-roll-rawx-rawr-cos1m}{0.82139}
\ppDeclareValue{p2-probe-c-q8-logit-t1-roll-rawx-rawr-cos6m}{0.03405}
\ppDeclareValue{p2-probe-c-q8-logit-t1-roll-rawx-rawr-hit-raw-pct}{50.2912}
\ppDeclareValue{p2-probe-c-q8-logit-t1-roll-rawx-rawr-hit-tgt-pct}{50.2912}
\ppDeclareValue{p2-probe-c-q8-logit-t1-roll-rawx-rawr-ic-raw}{0.003254}
\ppDeclareValue{p2-probe-c-q8-logit-t1-roll-rawx-rawr-ic-raw-t}{0.8956}
\ppDeclareValue{p2-probe-c-q8-logit-t1-roll-rawx-rawr-sr-raw}{-0.2527}
\ppDeclareValue{p2-probe-c-q8-logit-t1-roll-rawx-rawr-sr-raw-se}{0.3563}
\ppDeclareValue{p2-probe-c-q8-logit-t1-roll-rawx-rawr-sr-raw-p}{0.478116}
\ppDeclareValue{p2-probe-c-q8-logit-t1-roll-rawx-rawr-sr-tgt}{-0.2527}
\ppDeclareValue{p2-probe-c-q8-logit-t1-roll-rawx-rawr-sr-tgt-p}{0.478116}
\ppDeclareValue{p2-probe-c-q8-logit-t1-roll-v-u-oos-days}{1953}
\ppDeclareValue{p2-probe-c-q8-logit-t1-roll-v-u-cos1m}{0.83097}
\ppDeclareValue{p2-probe-c-q8-logit-t1-roll-v-u-cos6m}{-0.00822}
\ppDeclareValue{p2-probe-c-q8-logit-t1-roll-v-u-hit-raw-pct}{50.1754}
\ppDeclareValue{p2-probe-c-q8-logit-t1-roll-v-u-hit-tgt-pct}{50.0657}
\ppDeclareValue{p2-probe-c-q8-logit-t1-roll-v-u-ic-raw}{0.002573}
\ppDeclareValue{p2-probe-c-q8-logit-t1-roll-v-u-ic-raw-t}{0.9632}
\ppDeclareValue{p2-probe-c-q8-logit-t1-roll-v-u-sr-raw}{0.3856}
\ppDeclareValue{p2-probe-c-q8-logit-t1-roll-v-u-sr-raw-se}{0.3443}
\ppDeclareValue{p2-probe-c-q8-logit-t1-roll-v-u-sr-raw-p}{0.262731}
\ppDeclareValue{p2-probe-c-q8-logit-t1-roll-v-u-sr-tgt}{0.5387}
\ppDeclareValue{p2-probe-c-q8-logit-t1-roll-v-u-sr-tgt-p}{0.125947}
\ppDeclareValue{p2-probe-c-q8-logit-t1-exp-rawx-rawr-oos-days}{1953}
\ppDeclareValue{p2-probe-c-q8-logit-t1-exp-rawx-rawr-cos1m}{0.98005}
\ppDeclareValue{p2-probe-c-q8-logit-t1-exp-rawx-rawr-cos6m}{0.93213}
\ppDeclareValue{p2-probe-c-q8-logit-t1-exp-rawx-rawr-hit-raw-pct}{50.2066}
\ppDeclareValue{p2-probe-c-q8-logit-t1-exp-rawx-rawr-hit-tgt-pct}{50.2066}
\ppDeclareValue{p2-probe-c-q8-logit-t1-exp-rawx-rawr-ic-raw}{-0.000534}
\ppDeclareValue{p2-probe-c-q8-logit-t1-exp-rawx-rawr-ic-raw-t}{-0.1381}
\ppDeclareValue{p2-probe-c-q8-logit-t1-exp-rawx-rawr-sr-raw}{-0.2176}
\ppDeclareValue{p2-probe-c-q8-logit-t1-exp-rawx-rawr-sr-raw-se}{0.3636}
\ppDeclareValue{p2-probe-c-q8-logit-t1-exp-rawx-rawr-sr-raw-p}{0.549473}
\ppDeclareValue{p2-probe-c-q8-logit-t1-exp-rawx-rawr-sr-tgt}{-0.2176}
\ppDeclareValue{p2-probe-c-q8-logit-t1-exp-rawx-rawr-sr-tgt-p}{0.549473}
\ppDeclareValue{p2-probe-c-q8-logit-t1-exp-v-u-oos-days}{1953}
\ppDeclareValue{p2-probe-c-q8-logit-t1-exp-v-u-cos1m}{0.95989}
\ppDeclareValue{p2-probe-c-q8-logit-t1-exp-v-u-cos6m}{0.90736}
\ppDeclareValue{p2-probe-c-q8-logit-t1-exp-v-u-hit-raw-pct}{49.9641}
\ppDeclareValue{p2-probe-c-q8-logit-t1-exp-v-u-hit-tgt-pct}{49.9045}
\ppDeclareValue{p2-probe-c-q8-logit-t1-exp-v-u-ic-raw}{-0.002790}
\ppDeclareValue{p2-probe-c-q8-logit-t1-exp-v-u-ic-raw-t}{-1.0597}
\ppDeclareValue{p2-probe-c-q8-logit-t1-exp-v-u-sr-raw}{-0.2807}
\ppDeclareValue{p2-probe-c-q8-logit-t1-exp-v-u-sr-raw-se}{0.3335}
\ppDeclareValue{p2-probe-c-q8-logit-t1-exp-v-u-sr-raw-p}{0.400021}
\ppDeclareValue{p2-probe-c-q8-logit-t1-exp-v-u-sr-tgt}{0.0080}
\ppDeclareValue{p2-probe-c-q8-logit-t1-exp-v-u-sr-tgt-p}{0.981120}
\ppDeclareValue{p2-probe-c-q8-logit-t1-gap-rawx-rawr-dsr-raw}{0.0351}
\ppDeclareValue{p2-probe-c-q8-logit-t1-gap-rawx-rawr-dsr-raw-p}{0.918792}
\ppDeclareValue{p2-probe-c-q8-logit-t1-gap-rawx-rawr-dsr-tgt}{0.0351}
\ppDeclareValue{p2-probe-c-q8-logit-t1-gap-rawx-rawr-dsr-tgt-p}{0.918792}
\ppDeclareValue{p2-probe-c-q8-logit-t1-gap-rawx-rawr-dcos6m}{0.89808}
\ppDeclareValue{p2-probe-c-q8-logit-t1-gap-v-u-dsr-raw}{-0.6663}
\ppDeclareValue{p2-probe-c-q8-logit-t1-gap-v-u-dsr-raw-p}{0.111427}
\ppDeclareValue{p2-probe-c-q8-logit-t1-gap-v-u-dsr-tgt}{-0.5308}
\ppDeclareValue{p2-probe-c-q8-logit-t1-gap-v-u-dsr-tgt-p}{0.209424}
\ppDeclareValue{p2-probe-c-q8-logit-t1-gap-v-u-dcos6m}{0.91558}
\ppDeclareValue{p2-probe-c-q8-logit-t0-roll-rawx-rawr-oos-days}{1953}
\ppDeclareValue{p2-probe-c-q8-logit-t0-roll-rawx-rawr-cos1m}{0.83430}
\ppDeclareValue{p2-probe-c-q8-logit-t0-roll-rawx-rawr-cos6m}{0.10093}
\ppDeclareValue{p2-probe-c-q8-logit-t0-roll-rawx-rawr-hit-raw-pct}{51.0204}
\ppDeclareValue{p2-probe-c-q8-logit-t0-roll-rawx-rawr-hit-tgt-pct}{51.0204}
\ppDeclareValue{p2-probe-c-q8-logit-t0-roll-rawx-rawr-ic-raw}{0.030770}
\ppDeclareValue{p2-probe-c-q8-logit-t0-roll-rawx-rawr-ic-raw-t}{8.7119}
\ppDeclareValue{p2-probe-c-q8-logit-t0-roll-rawx-rawr-sr-raw}{2.4394}
\ppDeclareValue{p2-probe-c-q8-logit-t0-roll-rawx-rawr-sr-raw-se}{0.3611}
\ppDeclareValue{p2-probe-c-q8-logit-t0-roll-rawx-rawr-sr-raw-p}{1.4240e-11}
\ppDeclareValue{p2-probe-c-q8-logit-t0-roll-rawx-rawr-sr-tgt}{2.4394}
\ppDeclareValue{p2-probe-c-q8-logit-t0-roll-rawx-rawr-sr-tgt-p}{1.4240e-11}
\ppDeclareValue{p2-probe-c-q8-logit-t0-roll-v-u-oos-days}{1953}
\ppDeclareValue{p2-probe-c-q8-logit-t0-roll-v-u-cos1m}{0.83580}
\ppDeclareValue{p2-probe-c-q8-logit-t0-roll-v-u-cos6m}{0.03869}
\ppDeclareValue{p2-probe-c-q8-logit-t0-roll-v-u-hit-raw-pct}{50.5427}
\ppDeclareValue{p2-probe-c-q8-logit-t0-roll-v-u-hit-tgt-pct}{50.2934}
\ppDeclareValue{p2-probe-c-q8-logit-t0-roll-v-u-ic-raw}{0.016982}
\ppDeclareValue{p2-probe-c-q8-logit-t0-roll-v-u-ic-raw-t}{5.7703}
\ppDeclareValue{p2-probe-c-q8-logit-t0-roll-v-u-sr-raw}{2.3776}
\ppDeclareValue{p2-probe-c-q8-logit-t0-roll-v-u-sr-raw-se}{0.3541}
\ppDeclareValue{p2-probe-c-q8-logit-t0-roll-v-u-sr-raw-p}{1.8842e-11}
\ppDeclareValue{p2-probe-c-q8-logit-t0-roll-v-u-sr-tgt}{1.7677}
\ppDeclareValue{p2-probe-c-q8-logit-t0-roll-v-u-sr-tgt-p}{3.3828e-07}
\ppDeclareValue{p2-probe-c-q8-logit-t0-exp-rawx-rawr-oos-days}{1953}
\ppDeclareValue{p2-probe-c-q8-logit-t0-exp-rawx-rawr-cos1m}{0.98638}
\ppDeclareValue{p2-probe-c-q8-logit-t0-exp-rawx-rawr-cos6m}{0.94207}
\ppDeclareValue{p2-probe-c-q8-logit-t0-exp-rawx-rawr-hit-raw-pct}{51.1539}
\ppDeclareValue{p2-probe-c-q8-logit-t0-exp-rawx-rawr-hit-tgt-pct}{51.1539}
\ppDeclareValue{p2-probe-c-q8-logit-t0-exp-rawx-rawr-ic-raw}{0.047295}
\ppDeclareValue{p2-probe-c-q8-logit-t0-exp-rawx-rawr-ic-raw-t}{14.0654}
\ppDeclareValue{p2-probe-c-q8-logit-t0-exp-rawx-rawr-sr-raw}{4.2634}
\ppDeclareValue{p2-probe-c-q8-logit-t0-exp-rawx-rawr-sr-raw-se}{0.3439}
\ppDeclareValue{p2-probe-c-q8-logit-t0-exp-rawx-rawr-sr-raw-p}{2.7217e-35}
\ppDeclareValue{p2-probe-c-q8-logit-t0-exp-rawx-rawr-sr-tgt}{4.2634}
\ppDeclareValue{p2-probe-c-q8-logit-t0-exp-rawx-rawr-sr-tgt-p}{2.7217e-35}
\ppDeclareValue{p2-probe-c-q8-logit-t0-exp-v-u-oos-days}{1953}
\ppDeclareValue{p2-probe-c-q8-logit-t0-exp-v-u-cos1m}{0.95289}
\ppDeclareValue{p2-probe-c-q8-logit-t0-exp-v-u-cos6m}{0.90821}
\ppDeclareValue{p2-probe-c-q8-logit-t0-exp-v-u-hit-raw-pct}{50.8984}
\ppDeclareValue{p2-probe-c-q8-logit-t0-exp-v-u-hit-tgt-pct}{50.4580}
\ppDeclareValue{p2-probe-c-q8-logit-t0-exp-v-u-ic-raw}{0.036962}
\ppDeclareValue{p2-probe-c-q8-logit-t0-exp-v-u-ic-raw-t}{13.2212}
\ppDeclareValue{p2-probe-c-q8-logit-t0-exp-v-u-sr-raw}{4.0751}
\ppDeclareValue{p2-probe-c-q8-logit-t0-exp-v-u-sr-raw-se}{0.3290}
\ppDeclareValue{p2-probe-c-q8-logit-t0-exp-v-u-sr-raw-p}{3.0953e-35}
\ppDeclareValue{p2-probe-c-q8-logit-t0-exp-v-u-sr-tgt}{2.9135}
\ppDeclareValue{p2-probe-c-q8-logit-t0-exp-v-u-sr-tgt-p}{1.2725e-15}
\ppDeclareValue{p2-probe-c-q8-logit-t0-gap-rawx-rawr-dsr-raw}{1.8239}
\ppDeclareValue{p2-probe-c-q8-logit-t0-gap-rawx-rawr-dsr-raw-p}{2.1948e-07}
\ppDeclareValue{p2-probe-c-q8-logit-t0-gap-rawx-rawr-dsr-tgt}{1.8239}
\ppDeclareValue{p2-probe-c-q8-logit-t0-gap-rawx-rawr-dsr-tgt-p}{2.1948e-07}
\ppDeclareValue{p2-probe-c-q8-logit-t0-gap-rawx-rawr-dcos6m}{0.84114}
\ppDeclareValue{p2-probe-c-q8-logit-t0-gap-v-u-dsr-raw}{1.6974}
\ppDeclareValue{p2-probe-c-q8-logit-t0-gap-v-u-dsr-raw-p}{1.2737e-05}
\ppDeclareValue{p2-probe-c-q8-logit-t0-gap-v-u-dsr-tgt}{1.1458}
\ppDeclareValue{p2-probe-c-q8-logit-t0-gap-v-u-dsr-tgt-p}{0.002794}
\ppDeclareValue{p2-probe-c-q8-logit-t0-gap-v-u-dcos6m}{0.86952}
\ppDeclareValue{p2-probe-c-mrl256-t1-roll-rawx-rawr-oos-days}{1953}
\ppDeclareValue{p2-probe-c-mrl256-t1-roll-rawx-rawr-cos1m}{0.80638}
\ppDeclareValue{p2-probe-c-mrl256-t1-roll-rawx-rawr-cos6m}{0.01164}
\ppDeclareValue{p2-probe-c-mrl256-t1-roll-rawx-rawr-hit-raw-pct}{50.1720}
\ppDeclareValue{p2-probe-c-mrl256-t1-roll-rawx-rawr-hit-tgt-pct}{50.1720}
\ppDeclareValue{p2-probe-c-mrl256-t1-roll-rawx-rawr-ic-raw}{0.004244}
\ppDeclareValue{p2-probe-c-mrl256-t1-roll-rawx-rawr-ic-raw-t}{1.2644}
\ppDeclareValue{p2-probe-c-mrl256-t1-roll-rawx-rawr-sr-raw}{0.5039}
\ppDeclareValue{p2-probe-c-mrl256-t1-roll-rawx-rawr-sr-raw-se}{0.3560}
\ppDeclareValue{p2-probe-c-mrl256-t1-roll-rawx-rawr-sr-raw-p}{0.156989}
\ppDeclareValue{p2-probe-c-mrl256-t1-roll-rawx-rawr-sr-tgt}{0.5039}
\ppDeclareValue{p2-probe-c-mrl256-t1-roll-rawx-rawr-sr-tgt-p}{0.156989}
\ppDeclareValue{p2-probe-c-mrl256-t1-roll-rawx-u-oos-days}{1953}
\ppDeclareValue{p2-probe-c-mrl256-t1-roll-rawx-u-cos1m}{0.82798}
\ppDeclareValue{p2-probe-c-mrl256-t1-roll-rawx-u-cos6m}{-0.00525}
\ppDeclareValue{p2-probe-c-mrl256-t1-roll-rawx-u-hit-raw-pct}{50.1368}
\ppDeclareValue{p2-probe-c-mrl256-t1-roll-rawx-u-hit-tgt-pct}{49.9878}
\ppDeclareValue{p2-probe-c-mrl256-t1-roll-rawx-u-ic-raw}{0.001851}
\ppDeclareValue{p2-probe-c-mrl256-t1-roll-rawx-u-ic-raw-t}{0.6554}
\ppDeclareValue{p2-probe-c-mrl256-t1-roll-rawx-u-sr-raw}{0.7063}
\ppDeclareValue{p2-probe-c-mrl256-t1-roll-rawx-u-sr-raw-se}{0.3551}
\ppDeclareValue{p2-probe-c-mrl256-t1-roll-rawx-u-sr-raw-p}{0.046700}
\ppDeclareValue{p2-probe-c-mrl256-t1-roll-rawx-u-sr-tgt}{0.7217}
\ppDeclareValue{p2-probe-c-mrl256-t1-roll-rawx-u-sr-tgt-p}{0.033477}
\ppDeclareValue{p2-probe-c-mrl256-t1-roll-v-rawr-oos-days}{1953}
\ppDeclareValue{p2-probe-c-mrl256-t1-roll-v-rawr-cos1m}{0.80607}
\ppDeclareValue{p2-probe-c-mrl256-t1-roll-v-rawr-cos6m}{0.00106}
\ppDeclareValue{p2-probe-c-mrl256-t1-roll-v-rawr-hit-raw-pct}{50.1930}
\ppDeclareValue{p2-probe-c-mrl256-t1-roll-v-rawr-hit-tgt-pct}{50.1930}
\ppDeclareValue{p2-probe-c-mrl256-t1-roll-v-rawr-ic-raw}{0.003042}
\ppDeclareValue{p2-probe-c-mrl256-t1-roll-v-rawr-ic-raw-t}{1.1342}
\ppDeclareValue{p2-probe-c-mrl256-t1-roll-v-rawr-sr-raw}{0.4513}
\ppDeclareValue{p2-probe-c-mrl256-t1-roll-v-rawr-sr-raw-se}{0.3440}
\ppDeclareValue{p2-probe-c-mrl256-t1-roll-v-rawr-sr-raw-p}{0.189508}
\ppDeclareValue{p2-probe-c-mrl256-t1-roll-v-rawr-sr-tgt}{0.4513}
\ppDeclareValue{p2-probe-c-mrl256-t1-roll-v-rawr-sr-tgt-p}{0.189508}
\ppDeclareValue{p2-probe-c-mrl256-t1-roll-v-u-oos-days}{1953}
\ppDeclareValue{p2-probe-c-mrl256-t1-roll-v-u-cos1m}{0.83173}
\ppDeclareValue{p2-probe-c-mrl256-t1-roll-v-u-cos6m}{0.01278}
\ppDeclareValue{p2-probe-c-mrl256-t1-roll-v-u-hit-raw-pct}{50.0610}
\ppDeclareValue{p2-probe-c-mrl256-t1-roll-v-u-hit-tgt-pct}{50.0745}
\ppDeclareValue{p2-probe-c-mrl256-t1-roll-v-u-ic-raw}{0.002249}
\ppDeclareValue{p2-probe-c-mrl256-t1-roll-v-u-ic-raw-t}{0.8880}
\ppDeclareValue{p2-probe-c-mrl256-t1-roll-v-u-sr-raw}{0.3970}
\ppDeclareValue{p2-probe-c-mrl256-t1-roll-v-u-sr-raw-se}{0.3272}
\ppDeclareValue{p2-probe-c-mrl256-t1-roll-v-u-sr-raw-p}{0.224949}
\ppDeclareValue{p2-probe-c-mrl256-t1-roll-v-u-sr-tgt}{0.3419}
\ppDeclareValue{p2-probe-c-mrl256-t1-roll-v-u-sr-tgt-p}{0.314894}
\ppDeclareValue{p2-probe-c-mrl256-t1-exp-rawx-rawr-oos-days}{1953}
\ppDeclareValue{p2-probe-c-mrl256-t1-exp-rawx-rawr-cos1m}{0.94863}
\ppDeclareValue{p2-probe-c-mrl256-t1-exp-rawx-rawr-cos6m}{0.87790}
\ppDeclareValue{p2-probe-c-mrl256-t1-exp-rawx-rawr-hit-raw-pct}{49.9336}
\ppDeclareValue{p2-probe-c-mrl256-t1-exp-rawx-rawr-hit-tgt-pct}{49.9336}
\ppDeclareValue{p2-probe-c-mrl256-t1-exp-rawx-rawr-ic-raw}{-0.002996}
\ppDeclareValue{p2-probe-c-mrl256-t1-exp-rawx-rawr-ic-raw-t}{-0.8652}
\ppDeclareValue{p2-probe-c-mrl256-t1-exp-rawx-rawr-sr-raw}{-0.4772}
\ppDeclareValue{p2-probe-c-mrl256-t1-exp-rawx-rawr-sr-raw-se}{0.3700}
\ppDeclareValue{p2-probe-c-mrl256-t1-exp-rawx-rawr-sr-raw-p}{0.197126}
\ppDeclareValue{p2-probe-c-mrl256-t1-exp-rawx-rawr-sr-tgt}{-0.4772}
\ppDeclareValue{p2-probe-c-mrl256-t1-exp-rawx-rawr-sr-tgt-p}{0.197126}
\ppDeclareValue{p2-probe-c-mrl256-t1-exp-rawx-u-oos-days}{1953}
\ppDeclareValue{p2-probe-c-mrl256-t1-exp-rawx-u-cos1m}{0.94833}
\ppDeclareValue{p2-probe-c-mrl256-t1-exp-rawx-u-cos6m}{0.87497}
\ppDeclareValue{p2-probe-c-mrl256-t1-exp-rawx-u-hit-raw-pct}{50.1300}
\ppDeclareValue{p2-probe-c-mrl256-t1-exp-rawx-u-hit-tgt-pct}{49.8740}
\ppDeclareValue{p2-probe-c-mrl256-t1-exp-rawx-u-ic-raw}{0.000181}
\ppDeclareValue{p2-probe-c-mrl256-t1-exp-rawx-u-ic-raw-t}{0.0624}
\ppDeclareValue{p2-probe-c-mrl256-t1-exp-rawx-u-sr-raw}{0.0403}
\ppDeclareValue{p2-probe-c-mrl256-t1-exp-rawx-u-sr-raw-se}{0.3471}
\ppDeclareValue{p2-probe-c-mrl256-t1-exp-rawx-u-sr-raw-p}{0.907638}
\ppDeclareValue{p2-probe-c-mrl256-t1-exp-rawx-u-sr-tgt}{-0.0339}
\ppDeclareValue{p2-probe-c-mrl256-t1-exp-rawx-u-sr-tgt-p}{0.921653}
\ppDeclareValue{p2-probe-c-mrl256-t1-exp-v-rawr-oos-days}{1953}
\ppDeclareValue{p2-probe-c-mrl256-t1-exp-v-rawr-cos1m}{0.94972}
\ppDeclareValue{p2-probe-c-mrl256-t1-exp-v-rawr-cos6m}{0.87152}
\ppDeclareValue{p2-probe-c-mrl256-t1-exp-v-rawr-hit-raw-pct}{50.2113}
\ppDeclareValue{p2-probe-c-mrl256-t1-exp-v-rawr-hit-tgt-pct}{50.2113}
\ppDeclareValue{p2-probe-c-mrl256-t1-exp-v-rawr-ic-raw}{-0.001821}
\ppDeclareValue{p2-probe-c-mrl256-t1-exp-v-rawr-ic-raw-t}{-0.6895}
\ppDeclareValue{p2-probe-c-mrl256-t1-exp-v-rawr-sr-raw}{-0.2034}
\ppDeclareValue{p2-probe-c-mrl256-t1-exp-v-rawr-sr-raw-se}{0.3289}
\ppDeclareValue{p2-probe-c-mrl256-t1-exp-v-rawr-sr-raw-p}{0.536290}
\ppDeclareValue{p2-probe-c-mrl256-t1-exp-v-rawr-sr-tgt}{-0.2034}
\ppDeclareValue{p2-probe-c-mrl256-t1-exp-v-rawr-sr-tgt-p}{0.536290}
\ppDeclareValue{p2-probe-c-mrl256-t1-exp-v-u-oos-days}{1953}
\ppDeclareValue{p2-probe-c-mrl256-t1-exp-v-u-cos1m}{0.95595}
\ppDeclareValue{p2-probe-c-mrl256-t1-exp-v-u-cos6m}{0.88154}
\ppDeclareValue{p2-probe-c-mrl256-t1-exp-v-u-hit-raw-pct}{50.1090}
\ppDeclareValue{p2-probe-c-mrl256-t1-exp-v-u-hit-tgt-pct}{50.0183}
\ppDeclareValue{p2-probe-c-mrl256-t1-exp-v-u-ic-raw}{-0.000224}
\ppDeclareValue{p2-probe-c-mrl256-t1-exp-v-u-ic-raw-t}{-0.0841}
\ppDeclareValue{p2-probe-c-mrl256-t1-exp-v-u-sr-raw}{-0.0477}
\ppDeclareValue{p2-probe-c-mrl256-t1-exp-v-u-sr-raw-se}{0.3344}
\ppDeclareValue{p2-probe-c-mrl256-t1-exp-v-u-sr-raw-p}{0.886542}
\ppDeclareValue{p2-probe-c-mrl256-t1-exp-v-u-sr-tgt}{0.2568}
\ppDeclareValue{p2-probe-c-mrl256-t1-exp-v-u-sr-tgt-p}{0.468507}
\ppDeclareValue{p2-probe-c-mrl256-t1-gap-rawx-rawr-dsr-raw}{-0.9810}
\ppDeclareValue{p2-probe-c-mrl256-t1-gap-rawx-rawr-dsr-raw-p}{0.012565}
\ppDeclareValue{p2-probe-c-mrl256-t1-gap-rawx-rawr-dsr-tgt}{-0.9810}
\ppDeclareValue{p2-probe-c-mrl256-t1-gap-rawx-rawr-dsr-tgt-p}{0.012565}
\ppDeclareValue{p2-probe-c-mrl256-t1-gap-rawx-rawr-dcos6m}{0.86626}
\ppDeclareValue{p2-probe-c-mrl256-t1-gap-rawx-u-dsr-raw}{-0.6660}
\ppDeclareValue{p2-probe-c-mrl256-t1-gap-rawx-u-dsr-raw-p}{0.141732}
\ppDeclareValue{p2-probe-c-mrl256-t1-gap-rawx-u-dsr-tgt}{-0.7556}
\ppDeclareValue{p2-probe-c-mrl256-t1-gap-rawx-u-dsr-tgt-p}{0.061422}
\ppDeclareValue{p2-probe-c-mrl256-t1-gap-rawx-u-dcos6m}{0.88022}
\ppDeclareValue{p2-probe-c-mrl256-t1-gap-v-rawr-dsr-raw}{-0.6547}
\ppDeclareValue{p2-probe-c-mrl256-t1-gap-v-rawr-dsr-raw-p}{0.131368}
\ppDeclareValue{p2-probe-c-mrl256-t1-gap-v-rawr-dsr-tgt}{-0.6547}
\ppDeclareValue{p2-probe-c-mrl256-t1-gap-v-rawr-dsr-tgt-p}{0.131368}
\ppDeclareValue{p2-probe-c-mrl256-t1-gap-v-rawr-dcos6m}{0.87046}
\ppDeclareValue{p2-probe-c-mrl256-t1-gap-v-u-dsr-raw}{-0.4447}
\ppDeclareValue{p2-probe-c-mrl256-t1-gap-v-u-dsr-raw-p}{0.291708}
\ppDeclareValue{p2-probe-c-mrl256-t1-gap-v-u-dsr-tgt}{-0.0851}
\ppDeclareValue{p2-probe-c-mrl256-t1-gap-v-u-dsr-tgt-p}{0.836494}
\ppDeclareValue{p2-probe-c-mrl256-t1-gap-v-u-dcos6m}{0.86877}
\ppDeclareValue{p2-probe-c-mrl256-t0-roll-rawx-rawr-oos-days}{1953}
\ppDeclareValue{p2-probe-c-mrl256-t0-roll-rawx-rawr-cos1m}{0.83477}
\ppDeclareValue{p2-probe-c-mrl256-t0-roll-rawx-rawr-cos6m}{0.22341}
\ppDeclareValue{p2-probe-c-mrl256-t0-roll-rawx-rawr-hit-raw-pct}{50.5624}
\ppDeclareValue{p2-probe-c-mrl256-t0-roll-rawx-rawr-hit-tgt-pct}{50.5624}
\ppDeclareValue{p2-probe-c-mrl256-t0-roll-rawx-rawr-ic-raw}{0.025943}
\ppDeclareValue{p2-probe-c-mrl256-t0-roll-rawx-rawr-ic-raw-t}{8.0946}
\ppDeclareValue{p2-probe-c-mrl256-t0-roll-rawx-rawr-sr-raw}{2.6916}
\ppDeclareValue{p2-probe-c-mrl256-t0-roll-rawx-rawr-sr-raw-se}{0.3613}
\ppDeclareValue{p2-probe-c-mrl256-t0-roll-rawx-rawr-sr-raw-p}{9.3969e-14}
\ppDeclareValue{p2-probe-c-mrl256-t0-roll-rawx-rawr-sr-tgt}{2.6916}
\ppDeclareValue{p2-probe-c-mrl256-t0-roll-rawx-rawr-sr-tgt-p}{9.3969e-14}
\ppDeclareValue{p2-probe-c-mrl256-t0-roll-rawx-u-oos-days}{1953}
\ppDeclareValue{p2-probe-c-mrl256-t0-roll-rawx-u-cos1m}{0.83514}
\ppDeclareValue{p2-probe-c-mrl256-t0-roll-rawx-u-cos6m}{0.07407}
\ppDeclareValue{p2-probe-c-mrl256-t0-roll-rawx-u-hit-raw-pct}{50.5732}
\ppDeclareValue{p2-probe-c-mrl256-t0-roll-rawx-u-hit-tgt-pct}{50.3401}
\ppDeclareValue{p2-probe-c-mrl256-t0-roll-rawx-u-ic-raw}{0.017813}
\ppDeclareValue{p2-probe-c-mrl256-t0-roll-rawx-u-ic-raw-t}{5.8093}
\ppDeclareValue{p2-probe-c-mrl256-t0-roll-rawx-u-sr-raw}{2.0978}
\ppDeclareValue{p2-probe-c-mrl256-t0-roll-rawx-u-sr-raw-se}{0.3478}
\ppDeclareValue{p2-probe-c-mrl256-t0-roll-rawx-u-sr-raw-p}{1.6156e-09}
\ppDeclareValue{p2-probe-c-mrl256-t0-roll-rawx-u-sr-tgt}{1.1842}
\ppDeclareValue{p2-probe-c-mrl256-t0-roll-rawx-u-sr-tgt-p}{0.000668}
\ppDeclareValue{p2-probe-c-mrl256-t0-roll-v-rawr-oos-days}{1953}
\ppDeclareValue{p2-probe-c-mrl256-t0-roll-v-rawr-cos1m}{0.84227}
\ppDeclareValue{p2-probe-c-mrl256-t0-roll-v-rawr-cos6m}{0.25357}
\ppDeclareValue{p2-probe-c-mrl256-t0-roll-v-rawr-hit-raw-pct}{50.7406}
\ppDeclareValue{p2-probe-c-mrl256-t0-roll-v-rawr-hit-tgt-pct}{50.7406}
\ppDeclareValue{p2-probe-c-mrl256-t0-roll-v-rawr-ic-raw}{0.028211}
\ppDeclareValue{p2-probe-c-mrl256-t0-roll-v-rawr-ic-raw-t}{9.8084}
\ppDeclareValue{p2-probe-c-mrl256-t0-roll-v-rawr-sr-raw}{3.3125}
\ppDeclareValue{p2-probe-c-mrl256-t0-roll-v-rawr-sr-raw-se}{0.3545}
\ppDeclareValue{p2-probe-c-mrl256-t0-roll-v-rawr-sr-raw-p}{9.1999e-21}
\ppDeclareValue{p2-probe-c-mrl256-t0-roll-v-rawr-sr-tgt}{3.3125}
\ppDeclareValue{p2-probe-c-mrl256-t0-roll-v-rawr-sr-tgt-p}{9.1999e-21}
\ppDeclareValue{p2-probe-c-mrl256-t0-roll-v-u-oos-days}{1953}
\ppDeclareValue{p2-probe-c-mrl256-t0-roll-v-u-cos1m}{0.83950}
\ppDeclareValue{p2-probe-c-mrl256-t0-roll-v-u-cos6m}{0.11030}
\ppDeclareValue{p2-probe-c-mrl256-t0-roll-v-u-hit-raw-pct}{50.6281}
\ppDeclareValue{p2-probe-c-mrl256-t0-roll-v-u-hit-tgt-pct}{50.3164}
\ppDeclareValue{p2-probe-c-mrl256-t0-roll-v-u-ic-raw}{0.020063}
\ppDeclareValue{p2-probe-c-mrl256-t0-roll-v-u-ic-raw-t}{7.1751}
\ppDeclareValue{p2-probe-c-mrl256-t0-roll-v-u-sr-raw}{2.6020}
\ppDeclareValue{p2-probe-c-mrl256-t0-roll-v-u-sr-raw-se}{0.3306}
\ppDeclareValue{p2-probe-c-mrl256-t0-roll-v-u-sr-raw-p}{3.5516e-15}
\ppDeclareValue{p2-probe-c-mrl256-t0-roll-v-u-sr-tgt}{1.5357}
\ppDeclareValue{p2-probe-c-mrl256-t0-roll-v-u-sr-tgt-p}{1.4564e-05}
\ppDeclareValue{p2-probe-c-mrl256-t0-exp-rawx-rawr-oos-days}{1953}
\ppDeclareValue{p2-probe-c-mrl256-t0-exp-rawx-rawr-cos1m}{0.91678}
\ppDeclareValue{p2-probe-c-mrl256-t0-exp-rawx-rawr-cos6m}{0.86516}
\ppDeclareValue{p2-probe-c-mrl256-t0-exp-rawx-rawr-hit-raw-pct}{51.0394}
\ppDeclareValue{p2-probe-c-mrl256-t0-exp-rawx-rawr-hit-tgt-pct}{51.0394}
\ppDeclareValue{p2-probe-c-mrl256-t0-exp-rawx-rawr-ic-raw}{0.043034}
\ppDeclareValue{p2-probe-c-mrl256-t0-exp-rawx-rawr-ic-raw-t}{14.0959}
\ppDeclareValue{p2-probe-c-mrl256-t0-exp-rawx-rawr-sr-raw}{4.7637}
\ppDeclareValue{p2-probe-c-mrl256-t0-exp-rawx-rawr-sr-raw-se}{0.3431}
\ppDeclareValue{p2-probe-c-mrl256-t0-exp-rawx-rawr-sr-raw-p}{8.0434e-44}
\ppDeclareValue{p2-probe-c-mrl256-t0-exp-rawx-rawr-sr-tgt}{4.7637}
\ppDeclareValue{p2-probe-c-mrl256-t0-exp-rawx-rawr-sr-tgt-p}{8.0434e-44}
\ppDeclareValue{p2-probe-c-mrl256-t0-exp-rawx-u-oos-days}{1953}
\ppDeclareValue{p2-probe-c-mrl256-t0-exp-rawx-u-cos1m}{0.94507}
\ppDeclareValue{p2-probe-c-mrl256-t0-exp-rawx-u-cos6m}{0.85321}
\ppDeclareValue{p2-probe-c-mrl256-t0-exp-rawx-u-hit-raw-pct}{51.0848}
\ppDeclareValue{p2-probe-c-mrl256-t0-exp-rawx-u-hit-tgt-pct}{50.4628}
\ppDeclareValue{p2-probe-c-mrl256-t0-exp-rawx-u-ic-raw}{0.038978}
\ppDeclareValue{p2-probe-c-mrl256-t0-exp-rawx-u-ic-raw-t}{13.0459}
\ppDeclareValue{p2-probe-c-mrl256-t0-exp-rawx-u-sr-raw}{4.3828}
\ppDeclareValue{p2-probe-c-mrl256-t0-exp-rawx-u-sr-raw-se}{0.3399}
\ppDeclareValue{p2-probe-c-mrl256-t0-exp-rawx-u-sr-raw-p}{4.7442e-38}
\ppDeclareValue{p2-probe-c-mrl256-t0-exp-rawx-u-sr-tgt}{2.5163}
\ppDeclareValue{p2-probe-c-mrl256-t0-exp-rawx-u-sr-tgt-p}{4.1187e-12}
\ppDeclareValue{p2-probe-c-mrl256-t0-exp-v-rawr-oos-days}{1953}
\ppDeclareValue{p2-probe-c-mrl256-t0-exp-v-rawr-cos1m}{0.92509}
\ppDeclareValue{p2-probe-c-mrl256-t0-exp-v-rawr-cos6m}{0.87181}
\ppDeclareValue{p2-probe-c-mrl256-t0-exp-v-rawr-hit-raw-pct}{51.1905}
\ppDeclareValue{p2-probe-c-mrl256-t0-exp-v-rawr-hit-tgt-pct}{51.1905}
\ppDeclareValue{p2-probe-c-mrl256-t0-exp-v-rawr-ic-raw}{0.044114}
\ppDeclareValue{p2-probe-c-mrl256-t0-exp-v-rawr-ic-raw-t}{14.8642}
\ppDeclareValue{p2-probe-c-mrl256-t0-exp-v-rawr-sr-raw}{5.2449}
\ppDeclareValue{p2-probe-c-mrl256-t0-exp-v-rawr-sr-raw-se}{0.3375}
\ppDeclareValue{p2-probe-c-mrl256-t0-exp-v-rawr-sr-raw-p}{1.8103e-54}
\ppDeclareValue{p2-probe-c-mrl256-t0-exp-v-rawr-sr-tgt}{5.2449}
\ppDeclareValue{p2-probe-c-mrl256-t0-exp-v-rawr-sr-tgt-p}{1.8103e-54}
\ppDeclareValue{p2-probe-c-mrl256-t0-exp-v-u-oos-days}{1953}
\ppDeclareValue{p2-probe-c-mrl256-t0-exp-v-u-cos1m}{0.94391}
\ppDeclareValue{p2-probe-c-mrl256-t0-exp-v-u-cos6m}{0.85174}
\ppDeclareValue{p2-probe-c-mrl256-t0-exp-v-u-hit-raw-pct}{51.0895}
\ppDeclareValue{p2-probe-c-mrl256-t0-exp-v-u-hit-tgt-pct}{50.6315}
\ppDeclareValue{p2-probe-c-mrl256-t0-exp-v-u-ic-raw}{0.038537}
\ppDeclareValue{p2-probe-c-mrl256-t0-exp-v-u-ic-raw-t}{13.4274}
\ppDeclareValue{p2-probe-c-mrl256-t0-exp-v-u-sr-raw}{4.7444}
\ppDeclareValue{p2-probe-c-mrl256-t0-exp-v-u-sr-raw-se}{0.3456}
\ppDeclareValue{p2-probe-c-mrl256-t0-exp-v-u-sr-raw-p}{6.9717e-43}
\ppDeclareValue{p2-probe-c-mrl256-t0-exp-v-u-sr-tgt}{2.8643}
\ppDeclareValue{p2-probe-c-mrl256-t0-exp-v-u-sr-tgt-p}{1.7655e-15}
\ppDeclareValue{p2-probe-c-mrl256-t0-gap-rawx-rawr-dsr-raw}{2.0721}
\ppDeclareValue{p2-probe-c-mrl256-t0-gap-rawx-rawr-dsr-raw-p}{3.6207e-09}
\ppDeclareValue{p2-probe-c-mrl256-t0-gap-rawx-rawr-dsr-tgt}{2.0721}
\ppDeclareValue{p2-probe-c-mrl256-t0-gap-rawx-rawr-dsr-tgt-p}{3.6207e-09}
\ppDeclareValue{p2-probe-c-mrl256-t0-gap-rawx-rawr-dcos6m}{0.64176}
\ppDeclareValue{p2-probe-c-mrl256-t0-gap-rawx-u-dsr-raw}{2.2849}
\ppDeclareValue{p2-probe-c-mrl256-t0-gap-rawx-u-dsr-raw-p}{9.6363e-10}
\ppDeclareValue{p2-probe-c-mrl256-t0-gap-rawx-u-dsr-tgt}{1.3322}
\ppDeclareValue{p2-probe-c-mrl256-t0-gap-rawx-u-dsr-tgt-p}{0.000553}
\ppDeclareValue{p2-probe-c-mrl256-t0-gap-rawx-u-dcos6m}{0.77913}
\ppDeclareValue{p2-probe-c-mrl256-t0-gap-v-rawr-dsr-raw}{1.9324}
\ppDeclareValue{p2-probe-c-mrl256-t0-gap-v-rawr-dsr-raw-p}{9.8320e-10}
\ppDeclareValue{p2-probe-c-mrl256-t0-gap-v-rawr-dsr-tgt}{1.9324}
\ppDeclareValue{p2-probe-c-mrl256-t0-gap-v-rawr-dsr-tgt-p}{9.8320e-10}
\ppDeclareValue{p2-probe-c-mrl256-t0-gap-v-rawr-dcos6m}{0.61824}
\ppDeclareValue{p2-probe-c-mrl256-t0-gap-v-u-dsr-raw}{2.1423}
\ppDeclareValue{p2-probe-c-mrl256-t0-gap-v-u-dsr-raw-p}{1.2210e-09}
\ppDeclareValue{p2-probe-c-mrl256-t0-gap-v-u-dsr-tgt}{1.3286}
\ppDeclareValue{p2-probe-c-mrl256-t0-gap-v-u-dsr-tgt-p}{0.000463}
\ppDeclareValue{p2-probe-c-mrl256-t0-gap-v-u-dcos6m}{0.74143}
\ppDeclareValue{p2-probe-c-bge-t1-roll-rawx-rawr-oos-days}{1953}
\ppDeclareValue{p2-probe-c-bge-t1-roll-rawx-rawr-cos1m}{0.80564}
\ppDeclareValue{p2-probe-c-bge-t1-roll-rawx-rawr-cos6m}{-0.01142}
\ppDeclareValue{p2-probe-c-bge-t1-roll-rawx-rawr-hit-raw-pct}{50.0386}
\ppDeclareValue{p2-probe-c-bge-t1-roll-rawx-rawr-hit-tgt-pct}{50.0386}
\ppDeclareValue{p2-probe-c-bge-t1-roll-rawx-rawr-ic-raw}{-0.001217}
\ppDeclareValue{p2-probe-c-bge-t1-roll-rawx-rawr-ic-raw-t}{-0.3740}
\ppDeclareValue{p2-probe-c-bge-t1-roll-rawx-rawr-sr-raw}{-0.2162}
\ppDeclareValue{p2-probe-c-bge-t1-roll-rawx-rawr-sr-raw-se}{0.3549}
\ppDeclareValue{p2-probe-c-bge-t1-roll-rawx-rawr-sr-raw-p}{0.542452}
\ppDeclareValue{p2-probe-c-bge-t1-roll-rawx-rawr-sr-tgt}{-0.2162}
\ppDeclareValue{p2-probe-c-bge-t1-roll-rawx-rawr-sr-tgt-p}{0.542452}
\ppDeclareValue{p2-probe-c-bge-t1-roll-rawx-u-oos-days}{1953}
\ppDeclareValue{p2-probe-c-bge-t1-roll-rawx-u-cos1m}{0.82315}
\ppDeclareValue{p2-probe-c-bge-t1-roll-rawx-u-cos6m}{-0.01291}
\ppDeclareValue{p2-probe-c-bge-t1-roll-rawx-u-hit-raw-pct}{49.9824}
\ppDeclareValue{p2-probe-c-bge-t1-roll-rawx-u-hit-tgt-pct}{50.0569}
\ppDeclareValue{p2-probe-c-bge-t1-roll-rawx-u-ic-raw}{-0.003535}
\ppDeclareValue{p2-probe-c-bge-t1-roll-rawx-u-ic-raw-t}{-1.1914}
\ppDeclareValue{p2-probe-c-bge-t1-roll-rawx-u-sr-raw}{-0.2916}
\ppDeclareValue{p2-probe-c-bge-t1-roll-rawx-u-sr-raw-se}{0.3493}
\ppDeclareValue{p2-probe-c-bge-t1-roll-rawx-u-sr-raw-p}{0.403920}
\ppDeclareValue{p2-probe-c-bge-t1-roll-rawx-u-sr-tgt}{-0.3287}
\ppDeclareValue{p2-probe-c-bge-t1-roll-rawx-u-sr-tgt-p}{0.340698}
\ppDeclareValue{p2-probe-c-bge-t1-roll-v-rawr-oos-days}{1953}
\ppDeclareValue{p2-probe-c-bge-t1-roll-v-rawr-cos1m}{0.79969}
\ppDeclareValue{p2-probe-c-bge-t1-roll-v-rawr-cos6m}{-0.03442}
\ppDeclareValue{p2-probe-c-bge-t1-roll-v-rawr-hit-raw-pct}{49.8652}
\ppDeclareValue{p2-probe-c-bge-t1-roll-v-rawr-hit-tgt-pct}{49.8652}
\ppDeclareValue{p2-probe-c-bge-t1-roll-v-rawr-ic-raw}{-0.005545}
\ppDeclareValue{p2-probe-c-bge-t1-roll-v-rawr-ic-raw-t}{-1.9749}
\ppDeclareValue{p2-probe-c-bge-t1-roll-v-rawr-sr-raw}{-0.4527}
\ppDeclareValue{p2-probe-c-bge-t1-roll-v-rawr-sr-raw-se}{0.3590}
\ppDeclareValue{p2-probe-c-bge-t1-roll-v-rawr-sr-raw-p}{0.207315}
\ppDeclareValue{p2-probe-c-bge-t1-roll-v-rawr-sr-tgt}{-0.4527}
\ppDeclareValue{p2-probe-c-bge-t1-roll-v-rawr-sr-tgt-p}{0.207315}
\ppDeclareValue{p2-probe-c-bge-t1-roll-v-u-oos-days}{1953}
\ppDeclareValue{p2-probe-c-bge-t1-roll-v-u-cos1m}{0.82881}
\ppDeclareValue{p2-probe-c-bge-t1-roll-v-u-cos6m}{-0.00323}
\ppDeclareValue{p2-probe-c-bge-t1-roll-v-u-hit-raw-pct}{50.0921}
\ppDeclareValue{p2-probe-c-bge-t1-roll-v-u-hit-tgt-pct}{50.1124}
\ppDeclareValue{p2-probe-c-bge-t1-roll-v-u-ic-raw}{-0.002764}
\ppDeclareValue{p2-probe-c-bge-t1-roll-v-u-ic-raw-t}{-0.9855}
\ppDeclareValue{p2-probe-c-bge-t1-roll-v-u-sr-raw}{-0.2815}
\ppDeclareValue{p2-probe-c-bge-t1-roll-v-u-sr-raw-se}{0.3609}
\ppDeclareValue{p2-probe-c-bge-t1-roll-v-u-sr-raw-p}{0.435372}
\ppDeclareValue{p2-probe-c-bge-t1-roll-v-u-sr-tgt}{0.1064}
\ppDeclareValue{p2-probe-c-bge-t1-roll-v-u-sr-tgt-p}{0.766117}
\ppDeclareValue{p2-probe-c-bge-t1-exp-rawx-rawr-oos-days}{1953}
\ppDeclareValue{p2-probe-c-bge-t1-exp-rawx-rawr-cos1m}{0.95817}
\ppDeclareValue{p2-probe-c-bge-t1-exp-rawx-rawr-cos6m}{0.88815}
\ppDeclareValue{p2-probe-c-bge-t1-exp-rawx-rawr-hit-raw-pct}{49.7508}
\ppDeclareValue{p2-probe-c-bge-t1-exp-rawx-rawr-hit-tgt-pct}{49.7508}
\ppDeclareValue{p2-probe-c-bge-t1-exp-rawx-rawr-ic-raw}{-0.002510}
\ppDeclareValue{p2-probe-c-bge-t1-exp-rawx-rawr-ic-raw-t}{-0.7221}
\ppDeclareValue{p2-probe-c-bge-t1-exp-rawx-rawr-sr-raw}{-0.4026}
\ppDeclareValue{p2-probe-c-bge-t1-exp-rawx-rawr-sr-raw-se}{0.3703}
\ppDeclareValue{p2-probe-c-bge-t1-exp-rawx-rawr-sr-raw-p}{0.277009}
\ppDeclareValue{p2-probe-c-bge-t1-exp-rawx-rawr-sr-tgt}{-0.4026}
\ppDeclareValue{p2-probe-c-bge-t1-exp-rawx-rawr-sr-tgt-p}{0.277009}
\ppDeclareValue{p2-probe-c-bge-t1-exp-rawx-u-oos-days}{1953}
\ppDeclareValue{p2-probe-c-bge-t1-exp-rawx-u-cos1m}{0.96287}
\ppDeclareValue{p2-probe-c-bge-t1-exp-rawx-u-cos6m}{0.88788}
\ppDeclareValue{p2-probe-c-bge-t1-exp-rawx-u-hit-raw-pct}{50.0576}
\ppDeclareValue{p2-probe-c-bge-t1-exp-rawx-u-hit-tgt-pct}{49.7758}
\ppDeclareValue{p2-probe-c-bge-t1-exp-rawx-u-ic-raw}{0.000023}
\ppDeclareValue{p2-probe-c-bge-t1-exp-rawx-u-ic-raw-t}{0.0080}
\ppDeclareValue{p2-probe-c-bge-t1-exp-rawx-u-sr-raw}{0.0427}
\ppDeclareValue{p2-probe-c-bge-t1-exp-rawx-u-sr-raw-se}{0.3647}
\ppDeclareValue{p2-probe-c-bge-t1-exp-rawx-u-sr-raw-p}{0.906804}
\ppDeclareValue{p2-probe-c-bge-t1-exp-rawx-u-sr-tgt}{-0.2065}
\ppDeclareValue{p2-probe-c-bge-t1-exp-rawx-u-sr-tgt-p}{0.553609}
\ppDeclareValue{p2-probe-c-bge-t1-exp-v-rawr-oos-days}{1953}
\ppDeclareValue{p2-probe-c-bge-t1-exp-v-rawr-cos1m}{0.96029}
\ppDeclareValue{p2-probe-c-bge-t1-exp-v-rawr-cos6m}{0.88077}
\ppDeclareValue{p2-probe-c-bge-t1-exp-v-rawr-hit-raw-pct}{50.1239}
\ppDeclareValue{p2-probe-c-bge-t1-exp-v-rawr-hit-tgt-pct}{50.1239}
\ppDeclareValue{p2-probe-c-bge-t1-exp-v-rawr-ic-raw}{-0.000837}
\ppDeclareValue{p2-probe-c-bge-t1-exp-v-rawr-ic-raw-t}{-0.2958}
\ppDeclareValue{p2-probe-c-bge-t1-exp-v-rawr-sr-raw}{-0.3707}
\ppDeclareValue{p2-probe-c-bge-t1-exp-v-rawr-sr-raw-se}{0.3710}
\ppDeclareValue{p2-probe-c-bge-t1-exp-v-rawr-sr-raw-p}{0.317709}
\ppDeclareValue{p2-probe-c-bge-t1-exp-v-rawr-sr-tgt}{-0.3707}
\ppDeclareValue{p2-probe-c-bge-t1-exp-v-rawr-sr-tgt-p}{0.317709}
\ppDeclareValue{p2-probe-c-bge-t1-exp-v-u-oos-days}{1953}
\ppDeclareValue{p2-probe-c-bge-t1-exp-v-u-cos1m}{0.96189}
\ppDeclareValue{p2-probe-c-bge-t1-exp-v-u-cos6m}{0.89024}
\ppDeclareValue{p2-probe-c-bge-t1-exp-v-u-hit-raw-pct}{50.0217}
\ppDeclareValue{p2-probe-c-bge-t1-exp-v-u-hit-tgt-pct}{49.9160}
\ppDeclareValue{p2-probe-c-bge-t1-exp-v-u-ic-raw}{-0.002485}
\ppDeclareValue{p2-probe-c-bge-t1-exp-v-u-ic-raw-t}{-0.9412}
\ppDeclareValue{p2-probe-c-bge-t1-exp-v-u-sr-raw}{-0.1035}
\ppDeclareValue{p2-probe-c-bge-t1-exp-v-u-sr-raw-se}{0.3586}
\ppDeclareValue{p2-probe-c-bge-t1-exp-v-u-sr-raw-p}{0.772944}
\ppDeclareValue{p2-probe-c-bge-t1-exp-v-u-sr-tgt}{-0.3312}
\ppDeclareValue{p2-probe-c-bge-t1-exp-v-u-sr-tgt-p}{0.386087}
\ppDeclareValue{p2-probe-c-bge-t1-gap-rawx-rawr-dsr-raw}{-0.1864}
\ppDeclareValue{p2-probe-c-bge-t1-gap-rawx-rawr-dsr-raw-p}{0.658032}
\ppDeclareValue{p2-probe-c-bge-t1-gap-rawx-rawr-dsr-tgt}{-0.1864}
\ppDeclareValue{p2-probe-c-bge-t1-gap-rawx-rawr-dsr-tgt-p}{0.658032}
\ppDeclareValue{p2-probe-c-bge-t1-gap-rawx-rawr-dcos6m}{0.89957}
\ppDeclareValue{p2-probe-c-bge-t1-gap-rawx-u-dsr-raw}{0.3343}
\ppDeclareValue{p2-probe-c-bge-t1-gap-rawx-u-dsr-raw-p}{0.407217}
\ppDeclareValue{p2-probe-c-bge-t1-gap-rawx-u-dsr-tgt}{0.1222}
\ppDeclareValue{p2-probe-c-bge-t1-gap-rawx-u-dsr-tgt-p}{0.759683}
\ppDeclareValue{p2-probe-c-bge-t1-gap-rawx-u-dcos6m}{0.90079}
\ppDeclareValue{p2-probe-c-bge-t1-gap-v-rawr-dsr-raw}{0.0820}
\ppDeclareValue{p2-probe-c-bge-t1-gap-v-rawr-dsr-raw-p}{0.851408}
\ppDeclareValue{p2-probe-c-bge-t1-gap-v-rawr-dsr-tgt}{0.0820}
\ppDeclareValue{p2-probe-c-bge-t1-gap-v-rawr-dsr-tgt-p}{0.851408}
\ppDeclareValue{p2-probe-c-bge-t1-gap-v-rawr-dcos6m}{0.91519}
\ppDeclareValue{p2-probe-c-bge-t1-gap-v-u-dsr-raw}{0.1780}
\ppDeclareValue{p2-probe-c-bge-t1-gap-v-u-dsr-raw-p}{0.686643}
\ppDeclareValue{p2-probe-c-bge-t1-gap-v-u-dsr-tgt}{-0.4376}
\ppDeclareValue{p2-probe-c-bge-t1-gap-v-u-dsr-tgt-p}{0.338185}
\ppDeclareValue{p2-probe-c-bge-t1-gap-v-u-dcos6m}{0.89347}
\ppDeclareValue{p2-probe-c-bge-t0-roll-rawx-rawr-oos-days}{1953}
\ppDeclareValue{p2-probe-c-bge-t0-roll-rawx-rawr-cos1m}{0.84005}
\ppDeclareValue{p2-probe-c-bge-t0-roll-rawx-rawr-cos6m}{0.24667}
\ppDeclareValue{p2-probe-c-bge-t0-roll-rawx-rawr-hit-raw-pct}{51.0556}
\ppDeclareValue{p2-probe-c-bge-t0-roll-rawx-rawr-hit-tgt-pct}{51.0556}
\ppDeclareValue{p2-probe-c-bge-t0-roll-rawx-rawr-ic-raw}{0.036778}
\ppDeclareValue{p2-probe-c-bge-t0-roll-rawx-rawr-ic-raw-t}{12.2084}
\ppDeclareValue{p2-probe-c-bge-t0-roll-rawx-rawr-sr-raw}{3.6608}
\ppDeclareValue{p2-probe-c-bge-t0-roll-rawx-rawr-sr-raw-se}{0.3327}
\ppDeclareValue{p2-probe-c-bge-t0-roll-rawx-rawr-sr-raw-p}{3.6507e-28}
\ppDeclareValue{p2-probe-c-bge-t0-roll-rawx-rawr-sr-tgt}{3.6608}
\ppDeclareValue{p2-probe-c-bge-t0-roll-rawx-rawr-sr-tgt-p}{3.6507e-28}
\ppDeclareValue{p2-probe-c-bge-t0-roll-rawx-u-oos-days}{1953}
\ppDeclareValue{p2-probe-c-bge-t0-roll-rawx-u-cos1m}{0.83647}
\ppDeclareValue{p2-probe-c-bge-t0-roll-rawx-u-cos6m}{0.06639}
\ppDeclareValue{p2-probe-c-bge-t0-roll-rawx-u-hit-raw-pct}{50.7609}
\ppDeclareValue{p2-probe-c-bge-t0-roll-rawx-u-hit-tgt-pct}{50.0725}
\ppDeclareValue{p2-probe-c-bge-t0-roll-rawx-u-ic-raw}{0.022197}
\ppDeclareValue{p2-probe-c-bge-t0-roll-rawx-u-ic-raw-t}{7.5074}
\ppDeclareValue{p2-probe-c-bge-t0-roll-rawx-u-sr-raw}{2.6934}
\ppDeclareValue{p2-probe-c-bge-t0-roll-rawx-u-sr-raw-se}{0.3531}
\ppDeclareValue{p2-probe-c-bge-t0-roll-rawx-u-sr-raw-p}{2.3930e-14}
\ppDeclareValue{p2-probe-c-bge-t0-roll-rawx-u-sr-tgt}{1.2516}
\ppDeclareValue{p2-probe-c-bge-t0-roll-rawx-u-sr-tgt-p}{0.000628}
\ppDeclareValue{p2-probe-c-bge-t0-roll-v-rawr-oos-days}{1953}
\ppDeclareValue{p2-probe-c-bge-t0-roll-v-rawr-cos1m}{0.84894}
\ppDeclareValue{p2-probe-c-bge-t0-roll-v-rawr-cos6m}{0.26544}
\ppDeclareValue{p2-probe-c-bge-t0-roll-v-rawr-hit-raw-pct}{51.1200}
\ppDeclareValue{p2-probe-c-bge-t0-roll-v-rawr-hit-tgt-pct}{51.1200}
\ppDeclareValue{p2-probe-c-bge-t0-roll-v-rawr-ic-raw}{0.037646}
\ppDeclareValue{p2-probe-c-bge-t0-roll-v-rawr-ic-raw-t}{13.8028}
\ppDeclareValue{p2-probe-c-bge-t0-roll-v-rawr-sr-raw}{4.5028}
\ppDeclareValue{p2-probe-c-bge-t0-roll-v-rawr-sr-raw-se}{0.3456}
\ppDeclareValue{p2-probe-c-bge-t0-roll-v-rawr-sr-raw-p}{8.1597e-39}
\ppDeclareValue{p2-probe-c-bge-t0-roll-v-rawr-sr-tgt}{4.5028}
\ppDeclareValue{p2-probe-c-bge-t0-roll-v-rawr-sr-tgt-p}{8.1597e-39}
\ppDeclareValue{p2-probe-c-bge-t0-roll-v-u-oos-days}{1953}
\ppDeclareValue{p2-probe-c-bge-t0-roll-v-u-cos1m}{0.83922}
\ppDeclareValue{p2-probe-c-bge-t0-roll-v-u-cos6m}{0.10550}
\ppDeclareValue{p2-probe-c-bge-t0-roll-v-u-hit-raw-pct}{50.8036}
\ppDeclareValue{p2-probe-c-bge-t0-roll-v-u-hit-tgt-pct}{50.1138}
\ppDeclareValue{p2-probe-c-bge-t0-roll-v-u-ic-raw}{0.025671}
\ppDeclareValue{p2-probe-c-bge-t0-roll-v-u-ic-raw-t}{9.2136}
\ppDeclareValue{p2-probe-c-bge-t0-roll-v-u-sr-raw}{3.1424}
\ppDeclareValue{p2-probe-c-bge-t0-roll-v-u-sr-raw-se}{0.3648}
\ppDeclareValue{p2-probe-c-bge-t0-roll-v-u-sr-raw-p}{7.0163e-18}
\ppDeclareValue{p2-probe-c-bge-t0-roll-v-u-sr-tgt}{1.7724}
\ppDeclareValue{p2-probe-c-bge-t0-roll-v-u-sr-tgt-p}{2.9203e-06}
\ppDeclareValue{p2-probe-c-bge-t0-exp-rawx-rawr-oos-days}{1953}
\ppDeclareValue{p2-probe-c-bge-t0-exp-rawx-rawr-cos1m}{0.93188}
\ppDeclareValue{p2-probe-c-bge-t0-exp-rawx-rawr-cos6m}{0.86716}
\ppDeclareValue{p2-probe-c-bge-t0-exp-rawx-rawr-hit-raw-pct}{51.3077}
\ppDeclareValue{p2-probe-c-bge-t0-exp-rawx-rawr-hit-tgt-pct}{51.3077}
\ppDeclareValue{p2-probe-c-bge-t0-exp-rawx-rawr-ic-raw}{0.055969}
\ppDeclareValue{p2-probe-c-bge-t0-exp-rawx-rawr-ic-raw-t}{17.9000}
\ppDeclareValue{p2-probe-c-bge-t0-exp-rawx-rawr-sr-raw}{5.6478}
\ppDeclareValue{p2-probe-c-bge-t0-exp-rawx-rawr-sr-raw-se}{0.3334}
\ppDeclareValue{p2-probe-c-bge-t0-exp-rawx-rawr-sr-raw-p}{2.2567e-64}
\ppDeclareValue{p2-probe-c-bge-t0-exp-rawx-rawr-sr-tgt}{5.6478}
\ppDeclareValue{p2-probe-c-bge-t0-exp-rawx-rawr-sr-tgt-p}{2.2567e-64}
\ppDeclareValue{p2-probe-c-bge-t0-exp-rawx-u-oos-days}{1953}
\ppDeclareValue{p2-probe-c-bge-t0-exp-rawx-u-cos1m}{0.92772}
\ppDeclareValue{p2-probe-c-bge-t0-exp-rawx-u-cos6m}{0.83973}
\ppDeclareValue{p2-probe-c-bge-t0-exp-rawx-u-hit-raw-pct}{51.2955}
\ppDeclareValue{p2-probe-c-bge-t0-exp-rawx-u-hit-tgt-pct}{50.2588}
\ppDeclareValue{p2-probe-c-bge-t0-exp-rawx-u-ic-raw}{0.046060}
\ppDeclareValue{p2-probe-c-bge-t0-exp-rawx-u-ic-raw-t}{15.7987}
\ppDeclareValue{p2-probe-c-bge-t0-exp-rawx-u-sr-raw}{4.9874}
\ppDeclareValue{p2-probe-c-bge-t0-exp-rawx-u-sr-raw-se}{0.3268}
\ppDeclareValue{p2-probe-c-bge-t0-exp-rawx-u-sr-raw-p}{1.3513e-52}
\ppDeclareValue{p2-probe-c-bge-t0-exp-rawx-u-sr-tgt}{3.0497}
\ppDeclareValue{p2-probe-c-bge-t0-exp-rawx-u-sr-tgt-p}{1.7586e-16}
\ppDeclareValue{p2-probe-c-bge-t0-exp-v-rawr-oos-days}{1953}
\ppDeclareValue{p2-probe-c-bge-t0-exp-v-rawr-cos1m}{0.92917}
\ppDeclareValue{p2-probe-c-bge-t0-exp-v-rawr-cos6m}{0.87266}
\ppDeclareValue{p2-probe-c-bge-t0-exp-v-rawr-hit-raw-pct}{51.2989}
\ppDeclareValue{p2-probe-c-bge-t0-exp-v-rawr-hit-tgt-pct}{51.2989}
\ppDeclareValue{p2-probe-c-bge-t0-exp-v-rawr-ic-raw}{0.054722}
\ppDeclareValue{p2-probe-c-bge-t0-exp-v-rawr-ic-raw-t}{17.7494}
\ppDeclareValue{p2-probe-c-bge-t0-exp-v-rawr-sr-raw}{5.9886}
\ppDeclareValue{p2-probe-c-bge-t0-exp-v-rawr-sr-raw-se}{0.3445}
\ppDeclareValue{p2-probe-c-bge-t0-exp-v-rawr-sr-raw-p}{1.1277e-67}
\ppDeclareValue{p2-probe-c-bge-t0-exp-v-rawr-sr-tgt}{5.9886}
\ppDeclareValue{p2-probe-c-bge-t0-exp-v-rawr-sr-tgt-p}{1.1277e-67}
\ppDeclareValue{p2-probe-c-bge-t0-exp-v-u-oos-days}{1953}
\ppDeclareValue{p2-probe-c-bge-t0-exp-v-u-cos1m}{0.92329}
\ppDeclareValue{p2-probe-c-bge-t0-exp-v-u-cos6m}{0.83451}
\ppDeclareValue{p2-probe-c-bge-t0-exp-v-u-hit-raw-pct}{51.2596}
\ppDeclareValue{p2-probe-c-bge-t0-exp-v-u-hit-tgt-pct}{50.4845}
\ppDeclareValue{p2-probe-c-bge-t0-exp-v-u-ic-raw}{0.045002}
\ppDeclareValue{p2-probe-c-bge-t0-exp-v-u-ic-raw-t}{15.3474}
\ppDeclareValue{p2-probe-c-bge-t0-exp-v-u-sr-raw}{5.2363}
\ppDeclareValue{p2-probe-c-bge-t0-exp-v-u-sr-raw-se}{0.3308}
\ppDeclareValue{p2-probe-c-bge-t0-exp-v-u-sr-raw-p}{1.9717e-56}
\ppDeclareValue{p2-probe-c-bge-t0-exp-v-u-sr-tgt}{3.3796}
\ppDeclareValue{p2-probe-c-bge-t0-exp-v-u-sr-tgt-p}{5.0482e-19}
\ppDeclareValue{p2-probe-c-bge-t0-gap-rawx-rawr-dsr-raw}{1.9870}
\ppDeclareValue{p2-probe-c-bge-t0-gap-rawx-rawr-dsr-raw-p}{7.1787e-10}
\ppDeclareValue{p2-probe-c-bge-t0-gap-rawx-rawr-dsr-tgt}{1.9870}
\ppDeclareValue{p2-probe-c-bge-t0-gap-rawx-rawr-dsr-tgt-p}{7.1787e-10}
\ppDeclareValue{p2-probe-c-bge-t0-gap-rawx-rawr-dcos6m}{0.62049}
\ppDeclareValue{p2-probe-c-bge-t0-gap-rawx-u-dsr-raw}{2.2940}
\ppDeclareValue{p2-probe-c-bge-t0-gap-rawx-u-dsr-raw-p}{8.2673e-10}
\ppDeclareValue{p2-probe-c-bge-t0-gap-rawx-u-dsr-tgt}{1.7981}
\ppDeclareValue{p2-probe-c-bge-t0-gap-rawx-u-dsr-tgt-p}{2.2691e-06}
\ppDeclareValue{p2-probe-c-bge-t0-gap-rawx-u-dcos6m}{0.77334}
\ppDeclareValue{p2-probe-c-bge-t0-gap-v-rawr-dsr-raw}{1.4858}
\ppDeclareValue{p2-probe-c-bge-t0-gap-v-rawr-dsr-raw-p}{2.6864e-06}
\ppDeclareValue{p2-probe-c-bge-t0-gap-v-rawr-dsr-tgt}{1.4858}
\ppDeclareValue{p2-probe-c-bge-t0-gap-v-rawr-dsr-tgt-p}{2.6864e-06}
\ppDeclareValue{p2-probe-c-bge-t0-gap-v-rawr-dcos6m}{0.60723}
\ppDeclareValue{p2-probe-c-bge-t0-gap-v-u-dsr-raw}{2.0938}
\ppDeclareValue{p2-probe-c-bge-t0-gap-v-u-dsr-raw-p}{9.1191e-09}
\ppDeclareValue{p2-probe-c-bge-t0-gap-v-u-dsr-tgt}{1.6072}
\ppDeclareValue{p2-probe-c-bge-t0-gap-v-u-dsr-tgt-p}{3.8311e-05}
\ppDeclareValue{p2-probe-c-bge-t0-gap-v-u-dcos6m}{0.72901}
\ppDeclareValue{p2-probe-c-pit-t1-roll-rawx-rawr-oos-days}{1878}
\ppDeclareValue{p2-probe-c-pit-t1-roll-rawx-rawr-cos1m}{0.78489}
\ppDeclareValue{p2-probe-c-pit-t1-roll-rawx-rawr-cos6m}{0.02455}
\ppDeclareValue{p2-probe-c-pit-t1-roll-rawx-rawr-hit-raw-pct}{50.1377}
\ppDeclareValue{p2-probe-c-pit-t1-roll-rawx-rawr-hit-tgt-pct}{50.1377}
\ppDeclareValue{p2-probe-c-pit-t1-roll-rawx-rawr-ic-raw}{0.004842}
\ppDeclareValue{p2-probe-c-pit-t1-roll-rawx-rawr-ic-raw-t}{1.6342}
\ppDeclareValue{p2-probe-c-pit-t1-roll-rawx-rawr-sr-raw}{0.0052}
\ppDeclareValue{p2-probe-c-pit-t1-roll-rawx-rawr-sr-raw-se}{0.3605}
\ppDeclareValue{p2-probe-c-pit-t1-roll-rawx-rawr-sr-raw-p}{0.988503}
\ppDeclareValue{p2-probe-c-pit-t1-roll-rawx-rawr-sr-tgt}{0.0052}
\ppDeclareValue{p2-probe-c-pit-t1-roll-rawx-rawr-sr-tgt-p}{0.988503}
\ppDeclareValue{p2-probe-c-pit-t1-roll-rawx-u-oos-days}{1878}
\ppDeclareValue{p2-probe-c-pit-t1-roll-rawx-u-cos1m}{0.81273}
\ppDeclareValue{p2-probe-c-pit-t1-roll-rawx-u-cos6m}{0.03544}
\ppDeclareValue{p2-probe-c-pit-t1-roll-rawx-u-hit-raw-pct}{50.1850}
\ppDeclareValue{p2-probe-c-pit-t1-roll-rawx-u-hit-tgt-pct}{50.1525}
\ppDeclareValue{p2-probe-c-pit-t1-roll-rawx-u-ic-raw}{0.003851}
\ppDeclareValue{p2-probe-c-pit-t1-roll-rawx-u-ic-raw-t}{1.3681}
\ppDeclareValue{p2-probe-c-pit-t1-roll-rawx-u-sr-raw}{0.2302}
\ppDeclareValue{p2-probe-c-pit-t1-roll-rawx-u-sr-raw-se}{0.3392}
\ppDeclareValue{p2-probe-c-pit-t1-roll-rawx-u-sr-raw-p}{0.497455}
\ppDeclareValue{p2-probe-c-pit-t1-roll-rawx-u-sr-tgt}{0.3626}
\ppDeclareValue{p2-probe-c-pit-t1-roll-rawx-u-sr-tgt-p}{0.319980}
\ppDeclareValue{p2-probe-c-pit-t1-roll-v-rawr-oos-days}{1878}
\ppDeclareValue{p2-probe-c-pit-t1-roll-v-rawr-cos1m}{0.77998}
\ppDeclareValue{p2-probe-c-pit-t1-roll-v-rawr-cos6m}{0.01215}
\ppDeclareValue{p2-probe-c-pit-t1-roll-v-rawr-hit-raw-pct}{50.1017}
\ppDeclareValue{p2-probe-c-pit-t1-roll-v-rawr-hit-tgt-pct}{50.1017}
\ppDeclareValue{p2-probe-c-pit-t1-roll-v-rawr-ic-raw}{0.002125}
\ppDeclareValue{p2-probe-c-pit-t1-roll-v-rawr-ic-raw-t}{0.7238}
\ppDeclareValue{p2-probe-c-pit-t1-roll-v-rawr-sr-raw}{-0.3105}
\ppDeclareValue{p2-probe-c-pit-t1-roll-v-rawr-sr-raw-se}{0.3631}
\ppDeclareValue{p2-probe-c-pit-t1-roll-v-rawr-sr-raw-p}{0.392380}
\ppDeclareValue{p2-probe-c-pit-t1-roll-v-rawr-sr-tgt}{-0.3105}
\ppDeclareValue{p2-probe-c-pit-t1-roll-v-rawr-sr-tgt-p}{0.392380}
\ppDeclareValue{p2-probe-c-pit-t1-roll-v-u-oos-days}{1878}
\ppDeclareValue{p2-probe-c-pit-t1-roll-v-u-cos1m}{0.81927}
\ppDeclareValue{p2-probe-c-pit-t1-roll-v-u-cos6m}{0.04904}
\ppDeclareValue{p2-probe-c-pit-t1-roll-v-u-hit-raw-pct}{50.1963}
\ppDeclareValue{p2-probe-c-pit-t1-roll-v-u-hit-tgt-pct}{50.1130}
\ppDeclareValue{p2-probe-c-pit-t1-roll-v-u-ic-raw}{0.003564}
\ppDeclareValue{p2-probe-c-pit-t1-roll-v-u-ic-raw-t}{1.2718}
\ppDeclareValue{p2-probe-c-pit-t1-roll-v-u-sr-raw}{0.1954}
\ppDeclareValue{p2-probe-c-pit-t1-roll-v-u-sr-raw-se}{0.3482}
\ppDeclareValue{p2-probe-c-pit-t1-roll-v-u-sr-raw-p}{0.574708}
\ppDeclareValue{p2-probe-c-pit-t1-roll-v-u-sr-tgt}{0.1267}
\ppDeclareValue{p2-probe-c-pit-t1-roll-v-u-sr-tgt-p}{0.722888}
\ppDeclareValue{p2-probe-c-pit-t1-exp-rawx-rawr-oos-days}{1878}
\ppDeclareValue{p2-probe-c-pit-t1-exp-rawx-rawr-cos1m}{0.89452}
\ppDeclareValue{p2-probe-c-pit-t1-exp-rawx-rawr-cos6m}{0.71561}
\ppDeclareValue{p2-probe-c-pit-t1-exp-rawx-rawr-hit-raw-pct}{50.0219}
\ppDeclareValue{p2-probe-c-pit-t1-exp-rawx-rawr-hit-tgt-pct}{50.0219}
\ppDeclareValue{p2-probe-c-pit-t1-exp-rawx-rawr-ic-raw}{0.003427}
\ppDeclareValue{p2-probe-c-pit-t1-exp-rawx-rawr-ic-raw-t}{1.0894}
\ppDeclareValue{p2-probe-c-pit-t1-exp-rawx-rawr-sr-raw}{0.0768}
\ppDeclareValue{p2-probe-c-pit-t1-exp-rawx-rawr-sr-raw-se}{0.3617}
\ppDeclareValue{p2-probe-c-pit-t1-exp-rawx-rawr-sr-raw-p}{0.831893}
\ppDeclareValue{p2-probe-c-pit-t1-exp-rawx-rawr-sr-tgt}{0.0768}
\ppDeclareValue{p2-probe-c-pit-t1-exp-rawx-rawr-sr-tgt-p}{0.831893}
\ppDeclareValue{p2-probe-c-pit-t1-exp-rawx-u-oos-days}{1878}
\ppDeclareValue{p2-probe-c-pit-t1-exp-rawx-u-cos1m}{0.91875}
\ppDeclareValue{p2-probe-c-pit-t1-exp-rawx-u-cos6m}{0.70660}
\ppDeclareValue{p2-probe-c-pit-t1-exp-rawx-u-hit-raw-pct}{50.1737}
\ppDeclareValue{p2-probe-c-pit-t1-exp-rawx-u-hit-tgt-pct}{50.1144}
\ppDeclareValue{p2-probe-c-pit-t1-exp-rawx-u-ic-raw}{0.003565}
\ppDeclareValue{p2-probe-c-pit-t1-exp-rawx-u-ic-raw-t}{1.2222}
\ppDeclareValue{p2-probe-c-pit-t1-exp-rawx-u-sr-raw}{0.4859}
\ppDeclareValue{p2-probe-c-pit-t1-exp-rawx-u-sr-raw-se}{0.3557}
\ppDeclareValue{p2-probe-c-pit-t1-exp-rawx-u-sr-raw-p}{0.171983}
\ppDeclareValue{p2-probe-c-pit-t1-exp-rawx-u-sr-tgt}{0.5669}
\ppDeclareValue{p2-probe-c-pit-t1-exp-rawx-u-sr-tgt-p}{0.110201}
\ppDeclareValue{p2-probe-c-pit-t1-exp-v-rawr-oos-days}{1878}
\ppDeclareValue{p2-probe-c-pit-t1-exp-v-rawr-cos1m}{0.91511}
\ppDeclareValue{p2-probe-c-pit-t1-exp-v-rawr-cos6m}{0.71967}
\ppDeclareValue{p2-probe-c-pit-t1-exp-v-rawr-hit-raw-pct}{50.1236}
\ppDeclareValue{p2-probe-c-pit-t1-exp-v-rawr-hit-tgt-pct}{50.1236}
\ppDeclareValue{p2-probe-c-pit-t1-exp-v-rawr-ic-raw}{0.000477}
\ppDeclareValue{p2-probe-c-pit-t1-exp-v-rawr-ic-raw-t}{0.1685}
\ppDeclareValue{p2-probe-c-pit-t1-exp-v-rawr-sr-raw}{-0.3017}
\ppDeclareValue{p2-probe-c-pit-t1-exp-v-rawr-sr-raw-se}{0.3531}
\ppDeclareValue{p2-probe-c-pit-t1-exp-v-rawr-sr-raw-p}{0.392867}
\ppDeclareValue{p2-probe-c-pit-t1-exp-v-rawr-sr-tgt}{-0.3017}
\ppDeclareValue{p2-probe-c-pit-t1-exp-v-rawr-sr-tgt-p}{0.392867}
\ppDeclareValue{p2-probe-c-pit-t1-exp-v-u-oos-days}{1878}
\ppDeclareValue{p2-probe-c-pit-t1-exp-v-u-cos1m}{0.91659}
\ppDeclareValue{p2-probe-c-pit-t1-exp-v-u-cos6m}{0.70446}
\ppDeclareValue{p2-probe-c-pit-t1-exp-v-u-hit-raw-pct}{50.2274}
\ppDeclareValue{p2-probe-c-pit-t1-exp-v-u-hit-tgt-pct}{50.2994}
\ppDeclareValue{p2-probe-c-pit-t1-exp-v-u-ic-raw}{0.003896}
\ppDeclareValue{p2-probe-c-pit-t1-exp-v-u-ic-raw-t}{1.3586}
\ppDeclareValue{p2-probe-c-pit-t1-exp-v-u-sr-raw}{0.3560}
\ppDeclareValue{p2-probe-c-pit-t1-exp-v-u-sr-raw-se}{0.3431}
\ppDeclareValue{p2-probe-c-pit-t1-exp-v-u-sr-raw-p}{0.299448}
\ppDeclareValue{p2-probe-c-pit-t1-exp-v-u-sr-tgt}{0.2648}
\ppDeclareValue{p2-probe-c-pit-t1-exp-v-u-sr-tgt-p}{0.429582}
\ppDeclareValue{p2-probe-c-pit-t1-gap-rawx-rawr-dsr-raw}{0.0716}
\ppDeclareValue{p2-probe-c-pit-t1-gap-rawx-rawr-dsr-raw-p}{0.782821}
\ppDeclareValue{p2-probe-c-pit-t1-gap-rawx-rawr-dsr-tgt}{0.0716}
\ppDeclareValue{p2-probe-c-pit-t1-gap-rawx-rawr-dsr-tgt-p}{0.782821}
\ppDeclareValue{p2-probe-c-pit-t1-gap-rawx-rawr-dcos6m}{0.69106}
\ppDeclareValue{p2-probe-c-pit-t1-gap-rawx-u-dsr-raw}{0.2557}
\ppDeclareValue{p2-probe-c-pit-t1-gap-rawx-u-dsr-raw-p}{0.370284}
\ppDeclareValue{p2-probe-c-pit-t1-gap-rawx-u-dsr-tgt}{0.2043}
\ppDeclareValue{p2-probe-c-pit-t1-gap-rawx-u-dsr-tgt-p}{0.490076}
\ppDeclareValue{p2-probe-c-pit-t1-gap-rawx-u-dcos6m}{0.67116}
\ppDeclareValue{p2-probe-c-pit-t1-gap-v-rawr-dsr-raw}{0.0088}
\ppDeclareValue{p2-probe-c-pit-t1-gap-v-rawr-dsr-raw-p}{0.973915}
\ppDeclareValue{p2-probe-c-pit-t1-gap-v-rawr-dsr-tgt}{0.0088}
\ppDeclareValue{p2-probe-c-pit-t1-gap-v-rawr-dsr-tgt-p}{0.973915}
\ppDeclareValue{p2-probe-c-pit-t1-gap-v-rawr-dcos6m}{0.70752}
\ppDeclareValue{p2-probe-c-pit-t1-gap-v-u-dsr-raw}{0.1606}
\ppDeclareValue{p2-probe-c-pit-t1-gap-v-u-dsr-raw-p}{0.556994}
\ppDeclareValue{p2-probe-c-pit-t1-gap-v-u-dsr-tgt}{0.1381}
\ppDeclareValue{p2-probe-c-pit-t1-gap-v-u-dsr-tgt-p}{0.632256}
\ppDeclareValue{p2-probe-c-pit-t1-gap-v-u-dcos6m}{0.65542}
\ppDeclareValue{p2-probe-c-pit-t0-roll-rawx-rawr-oos-days}{1878}
\ppDeclareValue{p2-probe-c-pit-t0-roll-rawx-rawr-cos1m}{0.78020}
\ppDeclareValue{p2-probe-c-pit-t0-roll-rawx-rawr-cos6m}{0.07883}
\ppDeclareValue{p2-probe-c-pit-t0-roll-rawx-rawr-hit-raw-pct}{50.3429}
\ppDeclareValue{p2-probe-c-pit-t0-roll-rawx-rawr-hit-tgt-pct}{50.3429}
\ppDeclareValue{p2-probe-c-pit-t0-roll-rawx-rawr-ic-raw}{0.006480}
\ppDeclareValue{p2-probe-c-pit-t0-roll-rawx-rawr-ic-raw-t}{2.0925}
\ppDeclareValue{p2-probe-c-pit-t0-roll-rawx-rawr-sr-raw}{0.7345}
\ppDeclareValue{p2-probe-c-pit-t0-roll-rawx-rawr-sr-raw-se}{0.3679}
\ppDeclareValue{p2-probe-c-pit-t0-roll-rawx-rawr-sr-raw-p}{0.045849}
\ppDeclareValue{p2-probe-c-pit-t0-roll-rawx-rawr-sr-tgt}{0.7345}
\ppDeclareValue{p2-probe-c-pit-t0-roll-rawx-rawr-sr-tgt-p}{0.045849}
\ppDeclareValue{p2-probe-c-pit-t0-roll-rawx-u-oos-days}{1878}
\ppDeclareValue{p2-probe-c-pit-t0-roll-rawx-u-cos1m}{0.81244}
\ppDeclareValue{p2-probe-c-pit-t0-roll-rawx-u-cos6m}{0.00041}
\ppDeclareValue{p2-probe-c-pit-t0-roll-rawx-u-hit-raw-pct}{50.2856}
\ppDeclareValue{p2-probe-c-pit-t0-roll-rawx-u-hit-tgt-pct}{50.0205}
\ppDeclareValue{p2-probe-c-pit-t0-roll-rawx-u-ic-raw}{0.005199}
\ppDeclareValue{p2-probe-c-pit-t0-roll-rawx-u-ic-raw-t}{1.6212}
\ppDeclareValue{p2-probe-c-pit-t0-roll-rawx-u-sr-raw}{0.5231}
\ppDeclareValue{p2-probe-c-pit-t0-roll-rawx-u-sr-raw-se}{0.3822}
\ppDeclareValue{p2-probe-c-pit-t0-roll-rawx-u-sr-raw-p}{0.171188}
\ppDeclareValue{p2-probe-c-pit-t0-roll-rawx-u-sr-tgt}{0.1891}
\ppDeclareValue{p2-probe-c-pit-t0-roll-rawx-u-sr-tgt-p}{0.609340}
\ppDeclareValue{p2-probe-c-pit-t0-roll-v-rawr-oos-days}{1878}
\ppDeclareValue{p2-probe-c-pit-t0-roll-v-rawr-cos1m}{0.78867}
\ppDeclareValue{p2-probe-c-pit-t0-roll-v-rawr-cos6m}{0.04797}
\ppDeclareValue{p2-probe-c-pit-t0-roll-v-rawr-hit-raw-pct}{50.2178}
\ppDeclareValue{p2-probe-c-pit-t0-roll-v-rawr-hit-tgt-pct}{50.2178}
\ppDeclareValue{p2-probe-c-pit-t0-roll-v-rawr-ic-raw}{0.001799}
\ppDeclareValue{p2-probe-c-pit-t0-roll-v-rawr-ic-raw-t}{0.6085}
\ppDeclareValue{p2-probe-c-pit-t0-roll-v-rawr-sr-raw}{0.0186}
\ppDeclareValue{p2-probe-c-pit-t0-roll-v-rawr-sr-raw-se}{0.3857}
\ppDeclareValue{p2-probe-c-pit-t0-roll-v-rawr-sr-raw-p}{0.961458}
\ppDeclareValue{p2-probe-c-pit-t0-roll-v-rawr-sr-tgt}{0.0186}
\ppDeclareValue{p2-probe-c-pit-t0-roll-v-rawr-sr-tgt-p}{0.961458}
\ppDeclareValue{p2-probe-c-pit-t0-roll-v-u-oos-days}{1878}
\ppDeclareValue{p2-probe-c-pit-t0-roll-v-u-cos1m}{0.79900}
\ppDeclareValue{p2-probe-c-pit-t0-roll-v-u-cos6m}{0.00197}
\ppDeclareValue{p2-probe-c-pit-t0-roll-v-u-hit-raw-pct}{50.2319}
\ppDeclareValue{p2-probe-c-pit-t0-roll-v-u-hit-tgt-pct}{50.0205}
\ppDeclareValue{p2-probe-c-pit-t0-roll-v-u-ic-raw}{0.003298}
\ppDeclareValue{p2-probe-c-pit-t0-roll-v-u-ic-raw-t}{1.0843}
\ppDeclareValue{p2-probe-c-pit-t0-roll-v-u-sr-raw}{0.3721}
\ppDeclareValue{p2-probe-c-pit-t0-roll-v-u-sr-raw-se}{0.3699}
\ppDeclareValue{p2-probe-c-pit-t0-roll-v-u-sr-raw-p}{0.314504}
\ppDeclareValue{p2-probe-c-pit-t0-roll-v-u-sr-tgt}{-0.1382}
\ppDeclareValue{p2-probe-c-pit-t0-roll-v-u-sr-tgt-p}{0.697418}
\ppDeclareValue{p2-probe-c-pit-t0-exp-rawx-rawr-oos-days}{1878}
\ppDeclareValue{p2-probe-c-pit-t0-exp-rawx-rawr-cos1m}{0.90911}
\ppDeclareValue{p2-probe-c-pit-t0-exp-rawx-rawr-cos6m}{0.74375}
\ppDeclareValue{p2-probe-c-pit-t0-exp-rawx-rawr-hit-raw-pct}{50.5246}
\ppDeclareValue{p2-probe-c-pit-t0-exp-rawx-rawr-hit-tgt-pct}{50.5246}
\ppDeclareValue{p2-probe-c-pit-t0-exp-rawx-rawr-ic-raw}{0.014090}
\ppDeclareValue{p2-probe-c-pit-t0-exp-rawx-rawr-ic-raw-t}{4.6034}
\ppDeclareValue{p2-probe-c-pit-t0-exp-rawx-rawr-sr-raw}{1.6181}
\ppDeclareValue{p2-probe-c-pit-t0-exp-rawx-rawr-sr-raw-se}{0.3806}
\ppDeclareValue{p2-probe-c-pit-t0-exp-rawx-rawr-sr-raw-p}{2.1279e-05}
\ppDeclareValue{p2-probe-c-pit-t0-exp-rawx-rawr-sr-tgt}{1.6181}
\ppDeclareValue{p2-probe-c-pit-t0-exp-rawx-rawr-sr-tgt-p}{2.1279e-05}
\ppDeclareValue{p2-probe-c-pit-t0-exp-rawx-u-oos-days}{1878}
\ppDeclareValue{p2-probe-c-pit-t0-exp-rawx-u-cos1m}{0.90685}
\ppDeclareValue{p2-probe-c-pit-t0-exp-rawx-u-cos6m}{0.70568}
\ppDeclareValue{p2-probe-c-pit-t0-exp-rawx-u-hit-raw-pct}{50.4207}
\ppDeclareValue{p2-probe-c-pit-t0-exp-rawx-u-hit-tgt-pct}{49.9293}
\ppDeclareValue{p2-probe-c-pit-t0-exp-rawx-u-ic-raw}{0.010379}
\ppDeclareValue{p2-probe-c-pit-t0-exp-rawx-u-ic-raw-t}{3.3329}
\ppDeclareValue{p2-probe-c-pit-t0-exp-rawx-u-sr-raw}{1.3576}
\ppDeclareValue{p2-probe-c-pit-t0-exp-rawx-u-sr-raw-se}{0.3832}
\ppDeclareValue{p2-probe-c-pit-t0-exp-rawx-u-sr-raw-p}{0.000396}
\ppDeclareValue{p2-probe-c-pit-t0-exp-rawx-u-sr-tgt}{0.3629}
\ppDeclareValue{p2-probe-c-pit-t0-exp-rawx-u-sr-tgt-p}{0.318558}
\ppDeclareValue{p2-probe-c-pit-t0-exp-v-rawr-oos-days}{1878}
\ppDeclareValue{p2-probe-c-pit-t0-exp-v-rawr-cos1m}{0.91461}
\ppDeclareValue{p2-probe-c-pit-t0-exp-v-rawr-cos6m}{0.73767}
\ppDeclareValue{p2-probe-c-pit-t0-exp-v-rawr-hit-raw-pct}{50.5670}
\ppDeclareValue{p2-probe-c-pit-t0-exp-v-rawr-hit-tgt-pct}{50.5670}
\ppDeclareValue{p2-probe-c-pit-t0-exp-v-rawr-ic-raw}{0.012374}
\ppDeclareValue{p2-probe-c-pit-t0-exp-v-rawr-ic-raw-t}{4.2535}
\ppDeclareValue{p2-probe-c-pit-t0-exp-v-rawr-sr-raw}{1.2573}
\ppDeclareValue{p2-probe-c-pit-t0-exp-v-rawr-sr-raw-se}{0.3686}
\ppDeclareValue{p2-probe-c-pit-t0-exp-v-rawr-sr-raw-p}{0.000648}
\ppDeclareValue{p2-probe-c-pit-t0-exp-v-rawr-sr-tgt}{1.2573}
\ppDeclareValue{p2-probe-c-pit-t0-exp-v-rawr-sr-tgt-p}{0.000648}
\ppDeclareValue{p2-probe-c-pit-t0-exp-v-u-oos-days}{1878}
\ppDeclareValue{p2-probe-c-pit-t0-exp-v-u-cos1m}{0.91213}
\ppDeclareValue{p2-probe-c-pit-t0-exp-v-u-cos6m}{0.70715}
\ppDeclareValue{p2-probe-c-pit-t0-exp-v-u-hit-raw-pct}{50.4702}
\ppDeclareValue{p2-probe-c-pit-t0-exp-v-u-hit-tgt-pct}{49.9943}
\ppDeclareValue{p2-probe-c-pit-t0-exp-v-u-ic-raw}{0.007583}
\ppDeclareValue{p2-probe-c-pit-t0-exp-v-u-ic-raw-t}{2.5585}
\ppDeclareValue{p2-probe-c-pit-t0-exp-v-u-sr-raw}{0.9089}
\ppDeclareValue{p2-probe-c-pit-t0-exp-v-u-sr-raw-se}{0.3692}
\ppDeclareValue{p2-probe-c-pit-t0-exp-v-u-sr-raw-p}{0.013822}
\ppDeclareValue{p2-probe-c-pit-t0-exp-v-u-sr-tgt}{0.2706}
\ppDeclareValue{p2-probe-c-pit-t0-exp-v-u-sr-tgt-p}{0.447265}
\ppDeclareValue{p2-probe-c-pit-t0-gap-rawx-rawr-dsr-raw}{0.8836}
\ppDeclareValue{p2-probe-c-pit-t0-gap-rawx-rawr-dsr-raw-p}{0.002041}
\ppDeclareValue{p2-probe-c-pit-t0-gap-rawx-rawr-dsr-tgt}{0.8836}
\ppDeclareValue{p2-probe-c-pit-t0-gap-rawx-rawr-dsr-tgt-p}{0.002041}
\ppDeclareValue{p2-probe-c-pit-t0-gap-rawx-rawr-dcos6m}{0.66492}
\ppDeclareValue{p2-probe-c-pit-t0-gap-rawx-u-dsr-raw}{0.8346}
\ppDeclareValue{p2-probe-c-pit-t0-gap-rawx-u-dsr-raw-p}{0.004502}
\ppDeclareValue{p2-probe-c-pit-t0-gap-rawx-u-dsr-tgt}{0.1739}
\ppDeclareValue{p2-probe-c-pit-t0-gap-rawx-u-dsr-tgt-p}{0.580318}
\ppDeclareValue{p2-probe-c-pit-t0-gap-rawx-u-dcos6m}{0.70527}
\ppDeclareValue{p2-probe-c-pit-t0-gap-v-rawr-dsr-raw}{1.2387}
\ppDeclareValue{p2-probe-c-pit-t0-gap-v-rawr-dsr-raw-p}{7.0243e-05}
\ppDeclareValue{p2-probe-c-pit-t0-gap-v-rawr-dsr-tgt}{1.2387}
\ppDeclareValue{p2-probe-c-pit-t0-gap-v-rawr-dsr-tgt-p}{7.0243e-05}
\ppDeclareValue{p2-probe-c-pit-t0-gap-v-rawr-dcos6m}{0.68971}
\ppDeclareValue{p2-probe-c-pit-t0-gap-v-u-dsr-raw}{0.5368}
\ppDeclareValue{p2-probe-c-pit-t0-gap-v-u-dsr-raw-p}{0.085696}
\ppDeclareValue{p2-probe-c-pit-t0-gap-v-u-dsr-tgt}{0.4089}
\ppDeclareValue{p2-probe-c-pit-t0-gap-v-u-dsr-tgt-p}{0.214540}
\ppDeclareValue{p2-probe-c-pit-t0-gap-v-u-dcos6m}{0.70518}

\ppDeclareValue{p2-probe-d-q8-t1-raw-ff-r2-pct}{14.8804}
\ppDeclareValue{p2-probe-d-q8-t1-raw-ff-alpha-ann-pct}{4.5000}
\ppDeclareValue{p2-probe-d-q8-t1-raw-ff-alpha-t}{1.2415}
\ppDeclareValue{p2-probe-d-q8-t1-raw-ff-alpha-p}{0.214416}
\ppDeclareValue{p2-probe-d-q8-t1-raw-ff-b10-r2-pct}{17.5476}
\ppDeclareValue{p2-probe-d-q8-t1-raw-ff-b10-alpha-ann-pct}{3.9108}
\ppDeclareValue{p2-probe-d-q8-t1-raw-ff-b10-alpha-t}{1.0994}
\ppDeclareValue{p2-probe-d-q8-t1-raw-ff-b10-alpha-p}{0.271574}
\ppDeclareValue{p2-probe-d-q8-t1-raw-ff-b10-dr2-pct}{2.6673}
\ppDeclareValue{p2-probe-d-q8-t1-raw-ff-dpsf-r2-pct}{18.5206}
\ppDeclareValue{p2-probe-d-q8-t1-raw-ff-dpsf-alpha-ann-pct}{5.5490}
\ppDeclareValue{p2-probe-d-q8-t1-raw-ff-dpsf-alpha-t}{1.5665}
\ppDeclareValue{p2-probe-d-q8-t1-raw-ff-dpsf-alpha-p}{0.117234}
\ppDeclareValue{p2-probe-d-q8-t1-raw-ff-dpsf-dr2-pct}{3.6403}
\ppDeclareValue{p2-probe-d-q8-t1-raw-ff-dpsf-dpsf-beta}{0.4820}
\ppDeclareValue{p2-probe-d-q8-t1-raw-ff-dpsf-dpsf-t}{6.2437}
\ppDeclareValue{p2-probe-d-q8-t1-raw-ff-dpsf-dpsf-p}{4.2737e-10}
\ppDeclareValue{p2-probe-d-q8-t1-raw-ff-dsec-dpsf-r2-pct}{27.0802}
\ppDeclareValue{p2-probe-d-q8-t1-raw-ff-dsec-dpsf-alpha-ann-pct}{3.4952}
\ppDeclareValue{p2-probe-d-q8-t1-raw-ff-dsec-dpsf-alpha-t}{1.0573}
\ppDeclareValue{p2-probe-d-q8-t1-raw-ff-dsec-dpsf-alpha-p}{0.290376}
\ppDeclareValue{p2-probe-d-q8-t1-raw-ff-dsec-dpsf-dr2-pct}{12.1998}
\ppDeclareValue{p2-probe-d-q8-t1-raw-ff-dsec-dpsf-dpsf-beta}{0.3670}
\ppDeclareValue{p2-probe-d-q8-t1-raw-ff-dsec-dpsf-dpsf-t}{5.5058}
\ppDeclareValue{p2-probe-d-q8-t1-raw-ff-dsec-dpsf-dpsf-p}{3.6742e-08}
\ppDeclareValue{p2-probe-d-q8-t1-raw-full-r2-pct}{20.9212}
\ppDeclareValue{p2-probe-d-q8-t1-raw-full-alpha-ann-pct}{5.1541}
\ppDeclareValue{p2-probe-d-q8-t1-raw-full-alpha-t}{1.4877}
\ppDeclareValue{p2-probe-d-q8-t1-raw-full-alpha-p}{0.136820}
\ppDeclareValue{p2-probe-d-q8-t1-raw-full-dr2-pct}{6.0408}
\ppDeclareValue{p2-probe-d-q8-t1-raw-full-dpsf-beta}{0.4771}
\ppDeclareValue{p2-probe-d-q8-t1-raw-full-dpsf-t}{6.5703}
\ppDeclareValue{p2-probe-d-q8-t1-raw-full-dpsf-p}{5.0207e-11}
\ppDeclareValue{p2-probe-d-q8-t1-clean-ff-r2-pct}{0.8807}
\ppDeclareValue{p2-probe-d-q8-t1-clean-ff-alpha-ann-pct}{2.4687}
\ppDeclareValue{p2-probe-d-q8-t1-clean-ff-alpha-t}{0.8218}
\ppDeclareValue{p2-probe-d-q8-t1-clean-ff-alpha-p}{0.411219}
\ppDeclareValue{p2-probe-d-q8-t1-clean-ff-b10-r2-pct}{1.6918}
\ppDeclareValue{p2-probe-d-q8-t1-clean-ff-b10-alpha-ann-pct}{2.2337}
\ppDeclareValue{p2-probe-d-q8-t1-clean-ff-b10-alpha-t}{0.7433}
\ppDeclareValue{p2-probe-d-q8-t1-clean-ff-b10-alpha-p}{0.457322}
\ppDeclareValue{p2-probe-d-q8-t1-clean-ff-b10-dr2-pct}{0.8111}
\ppDeclareValue{p2-probe-d-q8-t1-clean-ff-dpsf-r2-pct}{0.9098}
\ppDeclareValue{p2-probe-d-q8-t1-clean-ff-dpsf-alpha-ann-pct}{2.5460}
\ppDeclareValue{p2-probe-d-q8-t1-clean-ff-dpsf-alpha-t}{0.8500}
\ppDeclareValue{p2-probe-d-q8-t1-clean-ff-dpsf-alpha-p}{0.395339}
\ppDeclareValue{p2-probe-d-q8-t1-clean-ff-dpsf-dr2-pct}{0.0291}
\ppDeclareValue{p2-probe-d-q8-t1-clean-ff-dpsf-dpsf-beta}{0.0355}
\ppDeclareValue{p2-probe-d-q8-t1-clean-ff-dpsf-dpsf-t}{0.5724}
\ppDeclareValue{p2-probe-d-q8-t1-clean-ff-dpsf-dpsf-p}{0.567081}
\ppDeclareValue{p2-probe-d-q8-t1-clean-ff-dsec-dpsf-r2-pct}{1.0292}
\ppDeclareValue{p2-probe-d-q8-t1-clean-ff-dsec-dpsf-alpha-ann-pct}{2.7460}
\ppDeclareValue{p2-probe-d-q8-t1-clean-ff-dsec-dpsf-alpha-t}{0.9119}
\ppDeclareValue{p2-probe-d-q8-t1-clean-ff-dsec-dpsf-alpha-p}{0.361839}
\ppDeclareValue{p2-probe-d-q8-t1-clean-ff-dsec-dpsf-dr2-pct}{0.1485}
\ppDeclareValue{p2-probe-d-q8-t1-clean-ff-dsec-dpsf-dpsf-beta}{0.0467}
\ppDeclareValue{p2-probe-d-q8-t1-clean-ff-dsec-dpsf-dpsf-t}{0.7676}
\ppDeclareValue{p2-probe-d-q8-t1-clean-ff-dsec-dpsf-dpsf-p}{0.442716}
\ppDeclareValue{p2-probe-d-q8-t1-clean-full-r2-pct}{1.7208}
\ppDeclareValue{p2-probe-d-q8-t1-clean-full-alpha-ann-pct}{2.3288}
\ppDeclareValue{p2-probe-d-q8-t1-clean-full-alpha-t}{0.7764}
\ppDeclareValue{p2-probe-d-q8-t1-clean-full-alpha-p}{0.437533}
\ppDeclareValue{p2-probe-d-q8-t1-clean-full-dr2-pct}{0.8401}
\ppDeclareValue{p2-probe-d-q8-t1-clean-full-dpsf-beta}{0.0365}
\ppDeclareValue{p2-probe-d-q8-t1-clean-full-dpsf-t}{0.5973}
\ppDeclareValue{p2-probe-d-q8-t1-clean-full-dpsf-p}{0.550295}
\ppDeclareValue{p2-probe-d-q8-t0-raw-ff-r2-pct}{7.1253}
\ppDeclareValue{p2-probe-d-q8-t0-raw-ff-alpha-ann-pct}{35.8207}
\ppDeclareValue{p2-probe-d-q8-t0-raw-ff-alpha-t}{9.2671}
\ppDeclareValue{p2-probe-d-q8-t0-raw-ff-alpha-p}{1.9126e-20}
\ppDeclareValue{p2-probe-d-q8-t0-raw-ff-b10-r2-pct}{9.6671}
\ppDeclareValue{p2-probe-d-q8-t0-raw-ff-b10-alpha-ann-pct}{34.7765}
\ppDeclareValue{p2-probe-d-q8-t0-raw-ff-b10-alpha-t}{9.4283}
\ppDeclareValue{p2-probe-d-q8-t0-raw-ff-b10-alpha-p}{4.1698e-21}
\ppDeclareValue{p2-probe-d-q8-t0-raw-ff-b10-dr2-pct}{2.5418}
\ppDeclareValue{p2-probe-d-q8-t0-raw-ff-dpsf-r2-pct}{9.5649}
\ppDeclareValue{p2-probe-d-q8-t0-raw-ff-dpsf-alpha-ann-pct}{36.6908}
\ppDeclareValue{p2-probe-d-q8-t0-raw-ff-dpsf-alpha-t}{9.5973}
\ppDeclareValue{p2-probe-d-q8-t0-raw-ff-dpsf-alpha-p}{8.2050e-22}
\ppDeclareValue{p2-probe-d-q8-t0-raw-ff-dpsf-dr2-pct}{2.4396}
\ppDeclareValue{p2-probe-d-q8-t0-raw-ff-dpsf-dpsf-beta}{0.3757}
\ppDeclareValue{p2-probe-d-q8-t0-raw-ff-dpsf-dpsf-t}{4.2520}
\ppDeclareValue{p2-probe-d-q8-t0-raw-ff-dpsf-dpsf-p}{2.1184e-05}
\ppDeclareValue{p2-probe-d-q8-t0-raw-ff-dsec-dpsf-r2-pct}{12.5531}
\ppDeclareValue{p2-probe-d-q8-t0-raw-ff-dsec-dpsf-alpha-ann-pct}{35.4819}
\ppDeclareValue{p2-probe-d-q8-t0-raw-ff-dsec-dpsf-alpha-t}{9.3728}
\ppDeclareValue{p2-probe-d-q8-t0-raw-ff-dsec-dpsf-alpha-p}{7.0651e-21}
\ppDeclareValue{p2-probe-d-q8-t0-raw-ff-dsec-dpsf-dr2-pct}{5.4277}
\ppDeclareValue{p2-probe-d-q8-t0-raw-ff-dsec-dpsf-dpsf-beta}{0.3130}
\ppDeclareValue{p2-probe-d-q8-t0-raw-ff-dsec-dpsf-dpsf-t}{4.0283}
\ppDeclareValue{p2-probe-d-q8-t0-raw-ff-dsec-dpsf-dpsf-p}{5.6188e-05}
\ppDeclareValue{p2-probe-d-q8-t0-raw-full-r2-pct}{11.6958}
\ppDeclareValue{p2-probe-d-q8-t0-raw-full-alpha-ann-pct}{35.7514}
\ppDeclareValue{p2-probe-d-q8-t0-raw-full-alpha-t}{9.8068}
\ppDeclareValue{p2-probe-d-q8-t0-raw-full-alpha-p}{1.0529e-22}
\ppDeclareValue{p2-probe-d-q8-t0-raw-full-dr2-pct}{4.5704}
\ppDeclareValue{p2-probe-d-q8-t0-raw-full-dpsf-beta}{0.3519}
\ppDeclareValue{p2-probe-d-q8-t0-raw-full-dpsf-t}{4.4680}
\ppDeclareValue{p2-probe-d-q8-t0-raw-full-dpsf-p}{7.8953e-06}
\ppDeclareValue{p2-probe-d-q8-t0-clean-ff-r2-pct}{0.9037}
\ppDeclareValue{p2-probe-d-q8-t0-clean-ff-alpha-ann-pct}{30.0348}
\ppDeclareValue{p2-probe-d-q8-t0-clean-ff-alpha-t}{7.9498}
\ppDeclareValue{p2-probe-d-q8-t0-clean-ff-alpha-p}{1.8675e-15}
\ppDeclareValue{p2-probe-d-q8-t0-clean-ff-b10-r2-pct}{2.4580}
\ppDeclareValue{p2-probe-d-q8-t0-clean-ff-b10-alpha-ann-pct}{29.6026}
\ppDeclareValue{p2-probe-d-q8-t0-clean-ff-b10-alpha-t}{8.0270}
\ppDeclareValue{p2-probe-d-q8-t0-clean-ff-b10-alpha-p}{9.9865e-16}
\ppDeclareValue{p2-probe-d-q8-t0-clean-ff-b10-dr2-pct}{1.5542}
\ppDeclareValue{p2-probe-d-q8-t0-clean-ff-dpsf-r2-pct}{1.0023}
\ppDeclareValue{p2-probe-d-q8-t0-clean-ff-dpsf-alpha-ann-pct}{30.2007}
\ppDeclareValue{p2-probe-d-q8-t0-clean-ff-dpsf-alpha-t}{7.9556}
\ppDeclareValue{p2-probe-d-q8-t0-clean-ff-dpsf-alpha-p}{1.7832e-15}
\ppDeclareValue{p2-probe-d-q8-t0-clean-ff-dpsf-dr2-pct}{0.0986}
\ppDeclareValue{p2-probe-d-q8-t0-clean-ff-dpsf-dpsf-beta}{0.0717}
\ppDeclareValue{p2-probe-d-q8-t0-clean-ff-dpsf-dpsf-t}{0.8137}
\ppDeclareValue{p2-probe-d-q8-t0-clean-ff-dpsf-dpsf-p}{0.415805}
\ppDeclareValue{p2-probe-d-q8-t0-clean-ff-dsec-dpsf-r2-pct}{1.3695}
\ppDeclareValue{p2-probe-d-q8-t0-clean-ff-dsec-dpsf-alpha-ann-pct}{29.7987}
\ppDeclareValue{p2-probe-d-q8-t0-clean-ff-dsec-dpsf-alpha-t}{7.7988}
\ppDeclareValue{p2-probe-d-q8-t0-clean-ff-dsec-dpsf-alpha-p}{6.2523e-15}
\ppDeclareValue{p2-probe-d-q8-t0-clean-ff-dsec-dpsf-dr2-pct}{0.4658}
\ppDeclareValue{p2-probe-d-q8-t0-clean-ff-dsec-dpsf-dpsf-beta}{0.0508}
\ppDeclareValue{p2-probe-d-q8-t0-clean-ff-dsec-dpsf-dpsf-t}{0.6175}
\ppDeclareValue{p2-probe-d-q8-t0-clean-ff-dsec-dpsf-dpsf-p}{0.536902}
\ppDeclareValue{p2-probe-d-q8-t0-clean-full-r2-pct}{2.5353}
\ppDeclareValue{p2-probe-d-q8-t0-clean-full-alpha-ann-pct}{29.7832}
\ppDeclareValue{p2-probe-d-q8-t0-clean-full-alpha-t}{8.0325}
\ppDeclareValue{p2-probe-d-q8-t0-clean-full-alpha-p}{9.5507e-16}
\ppDeclareValue{p2-probe-d-q8-t0-clean-full-dr2-pct}{1.6316}
\ppDeclareValue{p2-probe-d-q8-t0-clean-full-dpsf-beta}{0.0652}
\ppDeclareValue{p2-probe-d-q8-t0-clean-full-dpsf-t}{0.7729}
\ppDeclareValue{p2-probe-d-q8-t0-clean-full-dpsf-p}{0.439607}
\ppDeclareValue{p2-probe-d-q8-logit-t1-raw-ff-r2-pct}{18.0433}
\ppDeclareValue{p2-probe-d-q8-logit-t1-raw-ff-alpha-ann-pct}{-3.3860}
\ppDeclareValue{p2-probe-d-q8-logit-t1-raw-ff-alpha-t}{-0.9106}
\ppDeclareValue{p2-probe-d-q8-logit-t1-raw-ff-alpha-p}{0.362497}
\ppDeclareValue{p2-probe-d-q8-logit-t1-raw-ff-b10-r2-pct}{23.9420}
\ppDeclareValue{p2-probe-d-q8-logit-t1-raw-ff-b10-alpha-ann-pct}{-4.1873}
\ppDeclareValue{p2-probe-d-q8-logit-t1-raw-ff-b10-alpha-t}{-1.1722}
\ppDeclareValue{p2-probe-d-q8-logit-t1-raw-ff-b10-alpha-p}{0.241123}
\ppDeclareValue{p2-probe-d-q8-logit-t1-raw-ff-b10-dr2-pct}{5.8986}
\ppDeclareValue{p2-probe-d-q8-logit-t1-raw-ff-dpsf-r2-pct}{19.5528}
\ppDeclareValue{p2-probe-d-q8-logit-t1-raw-ff-dpsf-alpha-ann-pct}{-2.6882}
\ppDeclareValue{p2-probe-d-q8-logit-t1-raw-ff-dpsf-alpha-t}{-0.7285}
\ppDeclareValue{p2-probe-d-q8-logit-t1-raw-ff-dpsf-alpha-p}{0.466318}
\ppDeclareValue{p2-probe-d-q8-logit-t1-raw-ff-dpsf-dr2-pct}{1.5095}
\ppDeclareValue{p2-probe-d-q8-logit-t1-raw-ff-dpsf-dpsf-beta}{0.3207}
\ppDeclareValue{p2-probe-d-q8-logit-t1-raw-ff-dpsf-dpsf-t}{4.1973}
\ppDeclareValue{p2-probe-d-q8-logit-t1-raw-ff-dpsf-dpsf-p}{2.7016e-05}
\ppDeclareValue{p2-probe-d-q8-logit-t1-raw-ff-dsec-dpsf-r2-pct}{27.7183}
\ppDeclareValue{p2-probe-d-q8-logit-t1-raw-ff-dsec-dpsf-alpha-ann-pct}{-4.7606}
\ppDeclareValue{p2-probe-d-q8-logit-t1-raw-ff-dsec-dpsf-alpha-t}{-1.3770}
\ppDeclareValue{p2-probe-d-q8-logit-t1-raw-ff-dsec-dpsf-alpha-p}{0.168507}
\ppDeclareValue{p2-probe-d-q8-logit-t1-raw-ff-dsec-dpsf-dr2-pct}{9.6750}
\ppDeclareValue{p2-probe-d-q8-logit-t1-raw-ff-dsec-dpsf-dpsf-beta}{0.2046}
\ppDeclareValue{p2-probe-d-q8-logit-t1-raw-ff-dsec-dpsf-dpsf-t}{3.1679}
\ppDeclareValue{p2-probe-d-q8-logit-t1-raw-ff-dsec-dpsf-dpsf-p}{0.001535}
\ppDeclareValue{p2-probe-d-q8-logit-t1-raw-full-r2-pct}{24.9929}
\ppDeclareValue{p2-probe-d-q8-logit-t1-raw-full-alpha-ann-pct}{-3.4703}
\ppDeclareValue{p2-probe-d-q8-logit-t1-raw-full-alpha-t}{-0.9805}
\ppDeclareValue{p2-probe-d-q8-logit-t1-raw-full-alpha-p}{0.326854}
\ppDeclareValue{p2-probe-d-q8-logit-t1-raw-full-dr2-pct}{6.9496}
\ppDeclareValue{p2-probe-d-q8-logit-t1-raw-full-dpsf-beta}{0.2751}
\ppDeclareValue{p2-probe-d-q8-logit-t1-raw-full-dpsf-t}{3.9629}
\ppDeclareValue{p2-probe-d-q8-logit-t1-raw-full-dpsf-p}{7.4033e-05}
\ppDeclareValue{p2-probe-d-q8-logit-t0-raw-ff-r2-pct}{18.9401}
\ppDeclareValue{p2-probe-d-q8-logit-t0-raw-ff-alpha-ann-pct}{27.6843}
\ppDeclareValue{p2-probe-d-q8-logit-t0-raw-ff-alpha-t}{6.6906}
\ppDeclareValue{p2-probe-d-q8-logit-t0-raw-ff-alpha-p}{2.2230e-11}
\ppDeclareValue{p2-probe-d-q8-logit-t0-raw-ff-b10-r2-pct}{20.9168}
\ppDeclareValue{p2-probe-d-q8-logit-t0-raw-ff-b10-alpha-ann-pct}{27.1500}
\ppDeclareValue{p2-probe-d-q8-logit-t0-raw-ff-b10-alpha-t}{6.8845}
\ppDeclareValue{p2-probe-d-q8-logit-t0-raw-ff-b10-alpha-p}{5.7971e-12}
\ppDeclareValue{p2-probe-d-q8-logit-t0-raw-ff-b10-dr2-pct}{1.9767}
\ppDeclareValue{p2-probe-d-q8-logit-t0-raw-ff-dpsf-r2-pct}{20.3530}
\ppDeclareValue{p2-probe-d-q8-logit-t0-raw-ff-dpsf-alpha-ann-pct}{28.4239}
\ppDeclareValue{p2-probe-d-q8-logit-t0-raw-ff-dpsf-alpha-t}{6.8569}
\ppDeclareValue{p2-probe-d-q8-logit-t0-raw-ff-dpsf-alpha-p}{7.0393e-12}
\ppDeclareValue{p2-probe-d-q8-logit-t0-raw-ff-dpsf-dr2-pct}{1.4129}
\ppDeclareValue{p2-probe-d-q8-logit-t0-raw-ff-dpsf-dpsf-beta}{0.3194}
\ppDeclareValue{p2-probe-d-q8-logit-t0-raw-ff-dpsf-dpsf-t}{3.3964}
\ppDeclareValue{p2-probe-d-q8-logit-t0-raw-ff-dpsf-dpsf-p}{0.000683}
\ppDeclareValue{p2-probe-d-q8-logit-t0-raw-ff-dsec-dpsf-r2-pct}{24.8687}
\ppDeclareValue{p2-probe-d-q8-logit-t0-raw-ff-dsec-dpsf-alpha-ann-pct}{26.7639}
\ppDeclareValue{p2-probe-d-q8-logit-t0-raw-ff-dsec-dpsf-alpha-t}{6.6557}
\ppDeclareValue{p2-probe-d-q8-logit-t0-raw-ff-dsec-dpsf-alpha-p}{2.8204e-11}
\ppDeclareValue{p2-probe-d-q8-logit-t0-raw-ff-dsec-dpsf-dr2-pct}{5.9286}
\ppDeclareValue{p2-probe-d-q8-logit-t0-raw-ff-dsec-dpsf-dpsf-beta}{0.2332}
\ppDeclareValue{p2-probe-d-q8-logit-t0-raw-ff-dsec-dpsf-dpsf-t}{2.9627}
\ppDeclareValue{p2-probe-d-q8-logit-t0-raw-ff-dsec-dpsf-dpsf-p}{0.003049}
\ppDeclareValue{p2-probe-d-q8-logit-t0-raw-full-r2-pct}{22.1854}
\ppDeclareValue{p2-probe-d-q8-logit-t0-raw-full-alpha-ann-pct}{28.0110}
\ppDeclareValue{p2-probe-d-q8-logit-t0-raw-full-alpha-t}{7.0992}
\ppDeclareValue{p2-probe-d-q8-logit-t0-raw-full-alpha-p}{1.2550e-12}
\ppDeclareValue{p2-probe-d-q8-logit-t0-raw-full-dr2-pct}{3.2452}
\ppDeclareValue{p2-probe-d-q8-logit-t0-raw-full-dpsf-beta}{0.3109}
\ppDeclareValue{p2-probe-d-q8-logit-t0-raw-full-dpsf-t}{3.6149}
\ppDeclareValue{p2-probe-d-q8-logit-t0-raw-full-dpsf-p}{0.000300}
\ppDeclareValue{p2-probe-d-mrl256-t1-raw-ff-r2-pct}{14.5179}
\ppDeclareValue{p2-probe-d-mrl256-t1-raw-ff-alpha-ann-pct}{5.4726}
\ppDeclareValue{p2-probe-d-mrl256-t1-raw-ff-alpha-t}{1.4525}
\ppDeclareValue{p2-probe-d-mrl256-t1-raw-ff-alpha-p}{0.146373}
\ppDeclareValue{p2-probe-d-mrl256-t1-raw-ff-b10-r2-pct}{19.0114}
\ppDeclareValue{p2-probe-d-mrl256-t1-raw-ff-b10-alpha-ann-pct}{4.5952}
\ppDeclareValue{p2-probe-d-mrl256-t1-raw-ff-b10-alpha-t}{1.2698}
\ppDeclareValue{p2-probe-d-mrl256-t1-raw-ff-b10-alpha-p}{0.204155}
\ppDeclareValue{p2-probe-d-mrl256-t1-raw-ff-b10-dr2-pct}{4.4935}
\ppDeclareValue{p2-probe-d-mrl256-t1-raw-ff-dpsf-r2-pct}{18.5857}
\ppDeclareValue{p2-probe-d-mrl256-t1-raw-ff-dpsf-alpha-ann-pct}{6.5903}
\ppDeclareValue{p2-probe-d-mrl256-t1-raw-ff-dpsf-alpha-t}{1.7771}
\ppDeclareValue{p2-probe-d-mrl256-t1-raw-ff-dpsf-alpha-p}{0.075548}
\ppDeclareValue{p2-probe-d-mrl256-t1-raw-ff-dpsf-dr2-pct}{4.0678}
\ppDeclareValue{p2-probe-d-mrl256-t1-raw-ff-dpsf-dpsf-beta}{0.5136}
\ppDeclareValue{p2-probe-d-mrl256-t1-raw-ff-dpsf-dpsf-t}{6.1333}
\ppDeclareValue{p2-probe-d-mrl256-t1-raw-ff-dpsf-dpsf-p}{8.6098e-10}
\ppDeclareValue{p2-probe-d-mrl256-t1-raw-ff-dsec-dpsf-r2-pct}{27.2485}
\ppDeclareValue{p2-probe-d-mrl256-t1-raw-ff-dsec-dpsf-alpha-ann-pct}{4.5076}
\ppDeclareValue{p2-probe-d-mrl256-t1-raw-ff-dsec-dpsf-alpha-t}{1.3180}
\ppDeclareValue{p2-probe-d-mrl256-t1-raw-ff-dsec-dpsf-alpha-p}{0.187499}
\ppDeclareValue{p2-probe-d-mrl256-t1-raw-ff-dsec-dpsf-dr2-pct}{12.7307}
\ppDeclareValue{p2-probe-d-mrl256-t1-raw-ff-dsec-dpsf-dpsf-beta}{0.3969}
\ppDeclareValue{p2-probe-d-mrl256-t1-raw-ff-dsec-dpsf-dpsf-t}{5.4806}
\ppDeclareValue{p2-probe-d-mrl256-t1-raw-ff-dsec-dpsf-dpsf-p}{4.2399e-08}
\ppDeclareValue{p2-probe-d-mrl256-t1-raw-full-r2-pct}{22.5791}
\ppDeclareValue{p2-probe-d-mrl256-t1-raw-full-alpha-ann-pct}{5.8840}
\ppDeclareValue{p2-probe-d-mrl256-t1-raw-full-alpha-t}{1.6549}
\ppDeclareValue{p2-probe-d-mrl256-t1-raw-full-alpha-p}{0.097938}
\ppDeclareValue{p2-probe-d-mrl256-t1-raw-full-dr2-pct}{8.0612}
\ppDeclareValue{p2-probe-d-mrl256-t1-raw-full-dpsf-beta}{0.4946}
\ppDeclareValue{p2-probe-d-mrl256-t1-raw-full-dpsf-t}{7.1410}
\ppDeclareValue{p2-probe-d-mrl256-t1-raw-full-dpsf-p}{9.2644e-13}
\ppDeclareValue{p2-probe-d-mrl256-t1-clean-ff-r2-pct}{1.8463}
\ppDeclareValue{p2-probe-d-mrl256-t1-clean-ff-alpha-ann-pct}{4.0203}
\ppDeclareValue{p2-probe-d-mrl256-t1-clean-ff-alpha-t}{1.3531}
\ppDeclareValue{p2-probe-d-mrl256-t1-clean-ff-alpha-p}{0.176021}
\ppDeclareValue{p2-probe-d-mrl256-t1-clean-ff-b10-r2-pct}{3.0680}
\ppDeclareValue{p2-probe-d-mrl256-t1-clean-ff-b10-alpha-ann-pct}{4.0944}
\ppDeclareValue{p2-probe-d-mrl256-t1-clean-ff-b10-alpha-t}{1.3715}
\ppDeclareValue{p2-probe-d-mrl256-t1-clean-ff-b10-alpha-p}{0.170218}
\ppDeclareValue{p2-probe-d-mrl256-t1-clean-ff-b10-dr2-pct}{1.2217}
\ppDeclareValue{p2-probe-d-mrl256-t1-clean-ff-dpsf-r2-pct}{2.0423}
\ppDeclareValue{p2-probe-d-mrl256-t1-clean-ff-dpsf-alpha-ann-pct}{4.2159}
\ppDeclareValue{p2-probe-d-mrl256-t1-clean-ff-dpsf-alpha-t}{1.4074}
\ppDeclareValue{p2-probe-d-mrl256-t1-clean-ff-dpsf-alpha-p}{0.159294}
\ppDeclareValue{p2-probe-d-mrl256-t1-clean-ff-dpsf-dr2-pct}{0.1959}
\ppDeclareValue{p2-probe-d-mrl256-t1-clean-ff-dpsf-dpsf-beta}{0.0899}
\ppDeclareValue{p2-probe-d-mrl256-t1-clean-ff-dpsf-dpsf-t}{1.2063}
\ppDeclareValue{p2-probe-d-mrl256-t1-clean-ff-dpsf-dpsf-p}{0.227698}
\ppDeclareValue{p2-probe-d-mrl256-t1-clean-ff-dsec-dpsf-r2-pct}{2.0424}
\ppDeclareValue{p2-probe-d-mrl256-t1-clean-ff-dsec-dpsf-alpha-ann-pct}{4.2094}
\ppDeclareValue{p2-probe-d-mrl256-t1-clean-ff-dsec-dpsf-alpha-t}{1.3908}
\ppDeclareValue{p2-probe-d-mrl256-t1-clean-ff-dsec-dpsf-alpha-p}{0.164300}
\ppDeclareValue{p2-probe-d-mrl256-t1-clean-ff-dsec-dpsf-dr2-pct}{0.1961}
\ppDeclareValue{p2-probe-d-mrl256-t1-clean-ff-dsec-dpsf-dpsf-beta}{0.0896}
\ppDeclareValue{p2-probe-d-mrl256-t1-clean-ff-dsec-dpsf-dpsf-t}{1.2048}
\ppDeclareValue{p2-probe-d-mrl256-t1-clean-ff-dsec-dpsf-dpsf-p}{0.228272}
\ppDeclareValue{p2-probe-d-mrl256-t1-clean-full-r2-pct}{3.2820}
\ppDeclareValue{p2-probe-d-mrl256-t1-clean-full-alpha-ann-pct}{4.3463}
\ppDeclareValue{p2-probe-d-mrl256-t1-clean-full-alpha-t}{1.4376}
\ppDeclareValue{p2-probe-d-mrl256-t1-clean-full-alpha-p}{0.150534}
\ppDeclareValue{p2-probe-d-mrl256-t1-clean-full-dr2-pct}{1.4357}
\ppDeclareValue{p2-probe-d-mrl256-t1-clean-full-dpsf-beta}{0.0966}
\ppDeclareValue{p2-probe-d-mrl256-t1-clean-full-dpsf-t}{1.2470}
\ppDeclareValue{p2-probe-d-mrl256-t1-clean-full-dpsf-p}{0.212380}
\ppDeclareValue{p2-probe-d-mrl256-t0-raw-ff-r2-pct}{6.9290}
\ppDeclareValue{p2-probe-d-mrl256-t0-raw-ff-alpha-ann-pct}{27.8549}
\ppDeclareValue{p2-probe-d-mrl256-t0-raw-ff-alpha-t}{7.0669}
\ppDeclareValue{p2-probe-d-mrl256-t0-raw-ff-alpha-p}{1.5838e-12}
\ppDeclareValue{p2-probe-d-mrl256-t0-raw-ff-b10-r2-pct}{9.2568}
\ppDeclareValue{p2-probe-d-mrl256-t0-raw-ff-b10-alpha-ann-pct}{27.0312}
\ppDeclareValue{p2-probe-d-mrl256-t0-raw-ff-b10-alpha-t}{7.1580}
\ppDeclareValue{p2-probe-d-mrl256-t0-raw-ff-b10-alpha-p}{8.1857e-13}
\ppDeclareValue{p2-probe-d-mrl256-t0-raw-ff-b10-dr2-pct}{2.3277}
\ppDeclareValue{p2-probe-d-mrl256-t0-raw-ff-dpsf-r2-pct}{9.3971}
\ppDeclareValue{p2-probe-d-mrl256-t0-raw-ff-dpsf-alpha-ann-pct}{28.7162}
\ppDeclareValue{p2-probe-d-mrl256-t0-raw-ff-dpsf-alpha-t}{7.3528}
\ppDeclareValue{p2-probe-d-mrl256-t0-raw-ff-dpsf-alpha-p}{1.9409e-13}
\ppDeclareValue{p2-probe-d-mrl256-t0-raw-ff-dpsf-dr2-pct}{2.4681}
\ppDeclareValue{p2-probe-d-mrl256-t0-raw-ff-dpsf-dpsf-beta}{0.3719}
\ppDeclareValue{p2-probe-d-mrl256-t0-raw-ff-dpsf-dpsf-t}{4.3671}
\ppDeclareValue{p2-probe-d-mrl256-t0-raw-ff-dpsf-dpsf-p}{1.2589e-05}
\ppDeclareValue{p2-probe-d-mrl256-t0-raw-ff-dsec-dpsf-r2-pct}{13.0634}
\ppDeclareValue{p2-probe-d-mrl256-t0-raw-ff-dsec-dpsf-alpha-ann-pct}{27.3984}
\ppDeclareValue{p2-probe-d-mrl256-t0-raw-ff-dsec-dpsf-alpha-t}{7.2200}
\ppDeclareValue{p2-probe-d-mrl256-t0-raw-ff-dsec-dpsf-alpha-p}{5.1970e-13}
\ppDeclareValue{p2-probe-d-mrl256-t0-raw-ff-dsec-dpsf-dr2-pct}{6.1343}
\ppDeclareValue{p2-probe-d-mrl256-t0-raw-ff-dsec-dpsf-dpsf-beta}{0.3035}
\ppDeclareValue{p2-probe-d-mrl256-t0-raw-ff-dsec-dpsf-dpsf-t}{3.9444}
\ppDeclareValue{p2-probe-d-mrl256-t0-raw-ff-dsec-dpsf-dpsf-p}{8.0016e-05}
\ppDeclareValue{p2-probe-d-mrl256-t0-raw-full-r2-pct}{11.3681}
\ppDeclareValue{p2-probe-d-mrl256-t0-raw-full-alpha-ann-pct}{28.0099}
\ppDeclareValue{p2-probe-d-mrl256-t0-raw-full-alpha-t}{7.4939}
\ppDeclareValue{p2-probe-d-mrl256-t0-raw-full-alpha-p}{6.6840e-14}
\ppDeclareValue{p2-probe-d-mrl256-t0-raw-full-dr2-pct}{4.4391}
\ppDeclareValue{p2-probe-d-mrl256-t0-raw-full-dpsf-beta}{0.3533}
\ppDeclareValue{p2-probe-d-mrl256-t0-raw-full-dpsf-t}{4.5948}
\ppDeclareValue{p2-probe-d-mrl256-t0-raw-full-dpsf-p}{4.3322e-06}
\ppDeclareValue{p2-probe-d-mrl256-t0-clean-ff-r2-pct}{0.2514}
\ppDeclareValue{p2-probe-d-mrl256-t0-clean-ff-alpha-ann-pct}{25.0934}
\ppDeclareValue{p2-probe-d-mrl256-t0-clean-ff-alpha-t}{7.2220}
\ppDeclareValue{p2-probe-d-mrl256-t0-clean-ff-alpha-p}{5.1232e-13}
\ppDeclareValue{p2-probe-d-mrl256-t0-clean-ff-b10-r2-pct}{1.0842}
\ppDeclareValue{p2-probe-d-mrl256-t0-clean-ff-b10-alpha-ann-pct}{24.9343}
\ppDeclareValue{p2-probe-d-mrl256-t0-clean-ff-b10-alpha-t}{7.3689}
\ppDeclareValue{p2-probe-d-mrl256-t0-clean-ff-b10-alpha-p}{1.7204e-13}
\ppDeclareValue{p2-probe-d-mrl256-t0-clean-ff-b10-dr2-pct}{0.8327}
\ppDeclareValue{p2-probe-d-mrl256-t0-clean-ff-dpsf-r2-pct}{0.2764}
\ppDeclareValue{p2-probe-d-mrl256-t0-clean-ff-dpsf-alpha-ann-pct}{25.1737}
\ppDeclareValue{p2-probe-d-mrl256-t0-clean-ff-dpsf-alpha-t}{7.2063}
\ppDeclareValue{p2-probe-d-mrl256-t0-clean-ff-dpsf-alpha-p}{5.7477e-13}
\ppDeclareValue{p2-probe-d-mrl256-t0-clean-ff-dpsf-dr2-pct}{0.0249}
\ppDeclareValue{p2-probe-d-mrl256-t0-clean-ff-dpsf-dpsf-beta}{0.0347}
\ppDeclareValue{p2-probe-d-mrl256-t0-clean-ff-dpsf-dpsf-t}{0.4225}
\ppDeclareValue{p2-probe-d-mrl256-t0-clean-ff-dpsf-dpsf-p}{0.672677}
\ppDeclareValue{p2-probe-d-mrl256-t0-clean-ff-dsec-dpsf-r2-pct}{0.6362}
\ppDeclareValue{p2-probe-d-mrl256-t0-clean-ff-dsec-dpsf-alpha-ann-pct}{24.7905}
\ppDeclareValue{p2-probe-d-mrl256-t0-clean-ff-dsec-dpsf-alpha-t}{7.0690}
\ppDeclareValue{p2-probe-d-mrl256-t0-clean-ff-dsec-dpsf-alpha-p}{1.5606e-12}
\ppDeclareValue{p2-probe-d-mrl256-t0-clean-ff-dsec-dpsf-dr2-pct}{0.3847}
\ppDeclareValue{p2-probe-d-mrl256-t0-clean-ff-dsec-dpsf-dpsf-beta}{0.0148}
\ppDeclareValue{p2-probe-d-mrl256-t0-clean-ff-dsec-dpsf-dpsf-t}{0.1972}
\ppDeclareValue{p2-probe-d-mrl256-t0-clean-ff-dsec-dpsf-dpsf-p}{0.843684}
\ppDeclareValue{p2-probe-d-mrl256-t0-clean-full-r2-pct}{1.1146}
\ppDeclareValue{p2-probe-d-mrl256-t0-clean-full-alpha-ann-pct}{25.0434}
\ppDeclareValue{p2-probe-d-mrl256-t0-clean-full-alpha-t}{7.3686}
\ppDeclareValue{p2-probe-d-mrl256-t0-clean-full-alpha-p}{1.7240e-13}
\ppDeclareValue{p2-probe-d-mrl256-t0-clean-full-dr2-pct}{0.8631}
\ppDeclareValue{p2-probe-d-mrl256-t0-clean-full-dpsf-beta}{0.0394}
\ppDeclareValue{p2-probe-d-mrl256-t0-clean-full-dpsf-t}{0.5183}
\ppDeclareValue{p2-probe-d-mrl256-t0-clean-full-dpsf-p}{0.604264}
\ppDeclareValue{p2-probe-d-bge-t1-raw-ff-r2-pct}{12.8801}
\ppDeclareValue{p2-probe-d-bge-t1-raw-ff-alpha-ann-pct}{-2.1419}
\ppDeclareValue{p2-probe-d-bge-t1-raw-ff-alpha-t}{-0.6020}
\ppDeclareValue{p2-probe-d-bge-t1-raw-ff-alpha-p}{0.547192}
\ppDeclareValue{p2-probe-d-bge-t1-raw-ff-b10-r2-pct}{15.1861}
\ppDeclareValue{p2-probe-d-bge-t1-raw-ff-b10-alpha-ann-pct}{-2.5667}
\ppDeclareValue{p2-probe-d-bge-t1-raw-ff-b10-alpha-t}{-0.7222}
\ppDeclareValue{p2-probe-d-bge-t1-raw-ff-b10-alpha-p}{0.470195}
\ppDeclareValue{p2-probe-d-bge-t1-raw-ff-b10-dr2-pct}{2.3060}
\ppDeclareValue{p2-probe-d-bge-t1-raw-ff-dpsf-r2-pct}{15.0718}
\ppDeclareValue{p2-probe-d-bge-t1-raw-ff-dpsf-alpha-ann-pct}{-1.3672}
\ppDeclareValue{p2-probe-d-bge-t1-raw-ff-dpsf-alpha-t}{-0.3897}
\ppDeclareValue{p2-probe-d-bge-t1-raw-ff-dpsf-alpha-p}{0.696724}
\ppDeclareValue{p2-probe-d-bge-t1-raw-ff-dpsf-dr2-pct}{2.1917}
\ppDeclareValue{p2-probe-d-bge-t1-raw-ff-dpsf-dpsf-beta}{0.3559}
\ppDeclareValue{p2-probe-d-bge-t1-raw-ff-dpsf-dpsf-t}{4.8285}
\ppDeclareValue{p2-probe-d-bge-t1-raw-ff-dpsf-dpsf-p}{1.3759e-06}
\ppDeclareValue{p2-probe-d-bge-t1-raw-ff-dsec-dpsf-r2-pct}{23.1539}
\ppDeclareValue{p2-probe-d-bge-t1-raw-ff-dsec-dpsf-alpha-ann-pct}{-3.2666}
\ppDeclareValue{p2-probe-d-bge-t1-raw-ff-dsec-dpsf-alpha-t}{-0.9891}
\ppDeclareValue{p2-probe-d-bge-t1-raw-ff-dsec-dpsf-alpha-p}{0.322625}
\ppDeclareValue{p2-probe-d-bge-t1-raw-ff-dsec-dpsf-dr2-pct}{10.2737}
\ppDeclareValue{p2-probe-d-bge-t1-raw-ff-dsec-dpsf-dpsf-beta}{0.2496}
\ppDeclareValue{p2-probe-d-bge-t1-raw-ff-dsec-dpsf-dpsf-t}{3.7653}
\ppDeclareValue{p2-probe-d-bge-t1-raw-ff-dsec-dpsf-dpsf-p}{0.000166}
\ppDeclareValue{p2-probe-d-bge-t1-raw-full-r2-pct}{17.2463}
\ppDeclareValue{p2-probe-d-bge-t1-raw-full-alpha-ann-pct}{-1.6420}
\ppDeclareValue{p2-probe-d-bge-t1-raw-full-alpha-t}{-0.4678}
\ppDeclareValue{p2-probe-d-bge-t1-raw-full-alpha-p}{0.639916}
\ppDeclareValue{p2-probe-d-bge-t1-raw-full-dr2-pct}{4.3661}
\ppDeclareValue{p2-probe-d-bge-t1-raw-full-dpsf-beta}{0.3549}
\ppDeclareValue{p2-probe-d-bge-t1-raw-full-dpsf-t}{5.0764}
\ppDeclareValue{p2-probe-d-bge-t1-raw-full-dpsf-p}{3.8473e-07}
\ppDeclareValue{p2-probe-d-bge-t1-clean-ff-r2-pct}{0.3945}
\ppDeclareValue{p2-probe-d-bge-t1-clean-ff-alpha-ann-pct}{-2.0729}
\ppDeclareValue{p2-probe-d-bge-t1-clean-ff-alpha-t}{-0.6710}
\ppDeclareValue{p2-probe-d-bge-t1-clean-ff-alpha-p}{0.502242}
\ppDeclareValue{p2-probe-d-bge-t1-clean-ff-b10-r2-pct}{1.4096}
\ppDeclareValue{p2-probe-d-bge-t1-clean-ff-b10-alpha-ann-pct}{-1.7364}
\ppDeclareValue{p2-probe-d-bge-t1-clean-ff-b10-alpha-t}{-0.5650}
\ppDeclareValue{p2-probe-d-bge-t1-clean-ff-b10-alpha-p}{0.572074}
\ppDeclareValue{p2-probe-d-bge-t1-clean-ff-b10-dr2-pct}{1.0151}
\ppDeclareValue{p2-probe-d-bge-t1-clean-ff-dpsf-r2-pct}{0.3985}
\ppDeclareValue{p2-probe-d-bge-t1-clean-ff-dpsf-alpha-ann-pct}{-2.0458}
\ppDeclareValue{p2-probe-d-bge-t1-clean-ff-dpsf-alpha-t}{-0.6604}
\ppDeclareValue{p2-probe-d-bge-t1-clean-ff-dpsf-alpha-p}{0.508996}
\ppDeclareValue{p2-probe-d-bge-t1-clean-ff-dpsf-dr2-pct}{0.0040}
\ppDeclareValue{p2-probe-d-bge-t1-clean-ff-dpsf-dpsf-beta}{0.0125}
\ppDeclareValue{p2-probe-d-bge-t1-clean-ff-dpsf-dpsf-t}{0.2279}
\ppDeclareValue{p2-probe-d-bge-t1-clean-ff-dpsf-dpsf-p}{0.819736}
\ppDeclareValue{p2-probe-d-bge-t1-clean-ff-dsec-dpsf-r2-pct}{0.7646}
\ppDeclareValue{p2-probe-d-bge-t1-clean-ff-dsec-dpsf-alpha-ann-pct}{-1.7130}
\ppDeclareValue{p2-probe-d-bge-t1-clean-ff-dsec-dpsf-alpha-t}{-0.5535}
\ppDeclareValue{p2-probe-d-bge-t1-clean-ff-dsec-dpsf-alpha-p}{0.579920}
\ppDeclareValue{p2-probe-d-bge-t1-clean-ff-dsec-dpsf-dr2-pct}{0.3701}
\ppDeclareValue{p2-probe-d-bge-t1-clean-ff-dsec-dpsf-dpsf-beta}{0.0311}
\ppDeclareValue{p2-probe-d-bge-t1-clean-ff-dsec-dpsf-dpsf-t}{0.5882}
\ppDeclareValue{p2-probe-d-bge-t1-clean-ff-dsec-dpsf-dpsf-p}{0.556399}
\ppDeclareValue{p2-probe-d-bge-t1-clean-full-r2-pct}{1.4271}
\ppDeclareValue{p2-probe-d-bge-t1-clean-full-alpha-ann-pct}{-1.6662}
\ppDeclareValue{p2-probe-d-bge-t1-clean-full-alpha-t}{-0.5400}
\ppDeclareValue{p2-probe-d-bge-t1-clean-full-alpha-p}{0.589212}
\ppDeclareValue{p2-probe-d-bge-t1-clean-full-dr2-pct}{1.0326}
\ppDeclareValue{p2-probe-d-bge-t1-clean-full-dpsf-beta}{0.0269}
\ppDeclareValue{p2-probe-d-bge-t1-clean-full-dpsf-t}{0.5030}
\ppDeclareValue{p2-probe-d-bge-t1-clean-full-dpsf-p}{0.614942}
\ppDeclareValue{p2-probe-d-bge-t0-raw-ff-r2-pct}{8.3392}
\ppDeclareValue{p2-probe-d-bge-t0-raw-ff-alpha-ann-pct}{38.0756}
\ppDeclareValue{p2-probe-d-bge-t0-raw-ff-alpha-t}{10.3236}
\ppDeclareValue{p2-probe-d-bge-t0-raw-ff-alpha-p}{5.5120e-25}
\ppDeclareValue{p2-probe-d-bge-t0-raw-ff-b10-r2-pct}{11.2181}
\ppDeclareValue{p2-probe-d-bge-t0-raw-ff-b10-alpha-ann-pct}{37.1499}
\ppDeclareValue{p2-probe-d-bge-t0-raw-ff-b10-alpha-t}{10.3333}
\ppDeclareValue{p2-probe-d-bge-t0-raw-ff-b10-alpha-p}{4.9825e-25}
\ppDeclareValue{p2-probe-d-bge-t0-raw-ff-b10-dr2-pct}{2.8789}
\ppDeclareValue{p2-probe-d-bge-t0-raw-ff-dpsf-r2-pct}{10.0403}
\ppDeclareValue{p2-probe-d-bge-t0-raw-ff-dpsf-alpha-ann-pct}{38.8009}
\ppDeclareValue{p2-probe-d-bge-t0-raw-ff-dpsf-alpha-t}{10.5637}
\ppDeclareValue{p2-probe-d-bge-t0-raw-ff-dpsf-alpha-p}{4.3888e-26}
\ppDeclareValue{p2-probe-d-bge-t0-raw-ff-dpsf-dr2-pct}{1.7011}
\ppDeclareValue{p2-probe-d-bge-t0-raw-ff-dpsf-dpsf-beta}{0.3132}
\ppDeclareValue{p2-probe-d-bge-t0-raw-ff-dpsf-dpsf-t}{3.6573}
\ppDeclareValue{p2-probe-d-bge-t0-raw-ff-dpsf-dpsf-p}{0.000255}
\ppDeclareValue{p2-probe-d-bge-t0-raw-ff-dsec-dpsf-r2-pct}{14.6063}
\ppDeclareValue{p2-probe-d-bge-t0-raw-ff-dsec-dpsf-alpha-ann-pct}{37.3092}
\ppDeclareValue{p2-probe-d-bge-t0-raw-ff-dsec-dpsf-alpha-t}{10.2808}
\ppDeclareValue{p2-probe-d-bge-t0-raw-ff-dsec-dpsf-alpha-p}{8.5977e-25}
\ppDeclareValue{p2-probe-d-bge-t0-raw-ff-dsec-dpsf-dr2-pct}{6.2671}
\ppDeclareValue{p2-probe-d-bge-t0-raw-ff-dsec-dpsf-dpsf-beta}{0.2358}
\ppDeclareValue{p2-probe-d-bge-t0-raw-ff-dsec-dpsf-dpsf-t}{3.2930}
\ppDeclareValue{p2-probe-d-bge-t0-raw-ff-dsec-dpsf-dpsf-p}{0.000991}
\ppDeclareValue{p2-probe-d-bge-t0-raw-full-r2-pct}{12.5641}
\ppDeclareValue{p2-probe-d-bge-t0-raw-full-alpha-ann-pct}{37.9426}
\ppDeclareValue{p2-probe-d-bge-t0-raw-full-alpha-t}{10.5767}
\ppDeclareValue{p2-probe-d-bge-t0-raw-full-alpha-p}{3.8201e-26}
\ppDeclareValue{p2-probe-d-bge-t0-raw-full-dr2-pct}{4.2249}
\ppDeclareValue{p2-probe-d-bge-t0-raw-full-dpsf-beta}{0.2862}
\ppDeclareValue{p2-probe-d-bge-t0-raw-full-dpsf-t}{3.7329}
\ppDeclareValue{p2-probe-d-bge-t0-raw-full-dpsf-p}{0.000189}
\ppDeclareValue{p2-probe-d-bge-t0-clean-ff-r2-pct}{0.8377}
\ppDeclareValue{p2-probe-d-bge-t0-clean-ff-alpha-ann-pct}{28.4242}
\ppDeclareValue{p2-probe-d-bge-t0-clean-ff-alpha-t}{8.4556}
\ppDeclareValue{p2-probe-d-bge-t0-clean-ff-alpha-p}{2.7757e-17}
\ppDeclareValue{p2-probe-d-bge-t0-clean-ff-b10-r2-pct}{1.9285}
\ppDeclareValue{p2-probe-d-bge-t0-clean-ff-b10-alpha-ann-pct}{28.4776}
\ppDeclareValue{p2-probe-d-bge-t0-clean-ff-b10-alpha-t}{8.4685}
\ppDeclareValue{p2-probe-d-bge-t0-clean-ff-b10-alpha-p}{2.4849e-17}
\ppDeclareValue{p2-probe-d-bge-t0-clean-ff-b10-dr2-pct}{1.0908}
\ppDeclareValue{p2-probe-d-bge-t0-clean-ff-dpsf-r2-pct}{1.2072}
\ppDeclareValue{p2-probe-d-bge-t0-clean-ff-dpsf-alpha-ann-pct}{28.1343}
\ppDeclareValue{p2-probe-d-bge-t0-clean-ff-dpsf-alpha-t}{8.3817}
\ppDeclareValue{p2-probe-d-bge-t0-clean-ff-dpsf-alpha-p}{5.2151e-17}
\ppDeclareValue{p2-probe-d-bge-t0-clean-ff-dpsf-dr2-pct}{0.3695}
\ppDeclareValue{p2-probe-d-bge-t0-clean-ff-dpsf-dpsf-beta}{-0.1252}
\ppDeclareValue{p2-probe-d-bge-t0-clean-ff-dpsf-dpsf-t}{-1.8360}
\ppDeclareValue{p2-probe-d-bge-t0-clean-ff-dpsf-dpsf-p}{0.066354}
\ppDeclareValue{p2-probe-d-bge-t0-clean-ff-dsec-dpsf-r2-pct}{1.3278}
\ppDeclareValue{p2-probe-d-bge-t0-clean-ff-dsec-dpsf-alpha-ann-pct}{27.9265}
\ppDeclareValue{p2-probe-d-bge-t0-clean-ff-dsec-dpsf-alpha-t}{8.2504}
\ppDeclareValue{p2-probe-d-bge-t0-clean-ff-dsec-dpsf-alpha-p}{1.5786e-16}
\ppDeclareValue{p2-probe-d-bge-t0-clean-ff-dsec-dpsf-dr2-pct}{0.4900}
\ppDeclareValue{p2-probe-d-bge-t0-clean-ff-dsec-dpsf-dpsf-beta}{-0.1359}
\ppDeclareValue{p2-probe-d-bge-t0-clean-ff-dsec-dpsf-dpsf-t}{-1.9959}
\ppDeclareValue{p2-probe-d-bge-t0-clean-ff-dsec-dpsf-dpsf-p}{0.045940}
\ppDeclareValue{p2-probe-d-bge-t0-clean-full-r2-pct}{2.2393}
\ppDeclareValue{p2-probe-d-bge-t0-clean-full-alpha-ann-pct}{28.1510}
\ppDeclareValue{p2-probe-d-bge-t0-clean-full-alpha-t}{8.3906}
\ppDeclareValue{p2-probe-d-bge-t0-clean-full-alpha-p}{4.8370e-17}
\ppDeclareValue{p2-probe-d-bge-t0-clean-full-dr2-pct}{1.4016}
\ppDeclareValue{p2-probe-d-bge-t0-clean-full-dpsf-beta}{-0.1179}
\ppDeclareValue{p2-probe-d-bge-t0-clean-full-dpsf-t}{-1.8671}
\ppDeclareValue{p2-probe-d-bge-t0-clean-full-dpsf-p}{0.061885}
\ppDeclareValue{p2-probe-d-pit-t1-raw-ff-r2-pct}{5.9123}
\ppDeclareValue{p2-probe-d-pit-t1-raw-ff-alpha-ann-pct}{-0.0326}
\ppDeclareValue{p2-probe-d-pit-t1-raw-ff-alpha-t}{-0.0097}
\ppDeclareValue{p2-probe-d-pit-t1-raw-ff-alpha-p}{0.992240}
\ppDeclareValue{p2-probe-d-pit-t1-raw-ff-b10-r2-pct}{8.8673}
\ppDeclareValue{p2-probe-d-pit-t1-raw-ff-b10-alpha-ann-pct}{-0.2053}
\ppDeclareValue{p2-probe-d-pit-t1-raw-ff-b10-alpha-t}{-0.0617}
\ppDeclareValue{p2-probe-d-pit-t1-raw-ff-b10-alpha-p}{0.950825}
\ppDeclareValue{p2-probe-d-pit-t1-raw-ff-b10-dr2-pct}{2.9551}
\ppDeclareValue{p2-probe-d-pit-t1-raw-ff-dpsf-r2-pct}{7.4249}
\ppDeclareValue{p2-probe-d-pit-t1-raw-ff-dpsf-alpha-ann-pct}{-0.1212}
\ppDeclareValue{p2-probe-d-pit-t1-raw-ff-dpsf-alpha-t}{-0.0363}
\ppDeclareValue{p2-probe-d-pit-t1-raw-ff-dpsf-alpha-p}{0.971049}
\ppDeclareValue{p2-probe-d-pit-t1-raw-ff-dpsf-dr2-pct}{1.5126}
\ppDeclareValue{p2-probe-d-pit-t1-raw-ff-dpsf-dpsf-beta}{0.2377}
\ppDeclareValue{p2-probe-d-pit-t1-raw-ff-dpsf-dpsf-t}{3.9586}
\ppDeclareValue{p2-probe-d-pit-t1-raw-ff-dpsf-dpsf-p}{7.5395e-05}
\ppDeclareValue{p2-probe-d-pit-t1-raw-ff-dsec-dpsf-r2-pct}{11.8517}
\ppDeclareValue{p2-probe-d-pit-t1-raw-ff-dsec-dpsf-alpha-ann-pct}{-0.8472}
\ppDeclareValue{p2-probe-d-pit-t1-raw-ff-dsec-dpsf-alpha-t}{-0.2623}
\ppDeclareValue{p2-probe-d-pit-t1-raw-ff-dsec-dpsf-alpha-p}{0.793079}
\ppDeclareValue{p2-probe-d-pit-t1-raw-ff-dsec-dpsf-dr2-pct}{5.9395}
\ppDeclareValue{p2-probe-d-pit-t1-raw-ff-dsec-dpsf-dpsf-beta}{0.1470}
\ppDeclareValue{p2-probe-d-pit-t1-raw-ff-dsec-dpsf-dpsf-t}{2.6446}
\ppDeclareValue{p2-probe-d-pit-t1-raw-ff-dsec-dpsf-dpsf-p}{0.008178}
\ppDeclareValue{p2-probe-d-pit-t1-raw-full-r2-pct}{9.5872}
\ppDeclareValue{p2-probe-d-pit-t1-raw-full-alpha-ann-pct}{0.1048}
\ppDeclareValue{p2-probe-d-pit-t1-raw-full-alpha-t}{0.0316}
\ppDeclareValue{p2-probe-d-pit-t1-raw-full-alpha-p}{0.974756}
\ppDeclareValue{p2-probe-d-pit-t1-raw-full-dr2-pct}{3.6749}
\ppDeclareValue{p2-probe-d-pit-t1-raw-full-dpsf-beta}{0.1943}
\ppDeclareValue{p2-probe-d-pit-t1-raw-full-dpsf-t}{3.2799}
\ppDeclareValue{p2-probe-d-pit-t1-raw-full-dpsf-p}{0.001038}
\ppDeclareValue{p2-probe-d-pit-t0-raw-ff-r2-pct}{7.9781}
\ppDeclareValue{p2-probe-d-pit-t0-raw-ff-alpha-ann-pct}{6.3250}
\ppDeclareValue{p2-probe-d-pit-t0-raw-ff-alpha-t}{1.8307}
\ppDeclareValue{p2-probe-d-pit-t0-raw-ff-alpha-p}{0.067142}
\ppDeclareValue{p2-probe-d-pit-t0-raw-ff-b10-r2-pct}{10.2935}
\ppDeclareValue{p2-probe-d-pit-t0-raw-ff-b10-alpha-ann-pct}{6.0931}
\ppDeclareValue{p2-probe-d-pit-t0-raw-ff-b10-alpha-t}{1.7805}
\ppDeclareValue{p2-probe-d-pit-t0-raw-ff-b10-alpha-p}{0.074993}
\ppDeclareValue{p2-probe-d-pit-t0-raw-ff-b10-dr2-pct}{2.3154}
\ppDeclareValue{p2-probe-d-pit-t0-raw-ff-dpsf-r2-pct}{9.9266}
\ppDeclareValue{p2-probe-d-pit-t0-raw-ff-dpsf-alpha-ann-pct}{6.1792}
\ppDeclareValue{p2-probe-d-pit-t0-raw-ff-dpsf-alpha-t}{1.8043}
\ppDeclareValue{p2-probe-d-pit-t0-raw-ff-dpsf-alpha-p}{0.071177}
\ppDeclareValue{p2-probe-d-pit-t0-raw-ff-dpsf-dr2-pct}{1.9485}
\ppDeclareValue{p2-probe-d-pit-t0-raw-ff-dpsf-dpsf-beta}{0.2825}
\ppDeclareValue{p2-probe-d-pit-t0-raw-ff-dpsf-dpsf-t}{4.0314}
\ppDeclareValue{p2-probe-d-pit-t0-raw-ff-dpsf-dpsf-p}{5.5455e-05}
\ppDeclareValue{p2-probe-d-pit-t0-raw-ff-dsec-dpsf-r2-pct}{13.9144}
\ppDeclareValue{p2-probe-d-pit-t0-raw-ff-dsec-dpsf-alpha-ann-pct}{5.4930}
\ppDeclareValue{p2-probe-d-pit-t0-raw-ff-dsec-dpsf-alpha-t}{1.6409}
\ppDeclareValue{p2-probe-d-pit-t0-raw-ff-dsec-dpsf-alpha-p}{0.100822}
\ppDeclareValue{p2-probe-d-pit-t0-raw-ff-dsec-dpsf-dr2-pct}{5.9363}
\ppDeclareValue{p2-probe-d-pit-t0-raw-ff-dsec-dpsf-dpsf-beta}{0.1935}
\ppDeclareValue{p2-probe-d-pit-t0-raw-ff-dsec-dpsf-dpsf-t}{3.0983}
\ppDeclareValue{p2-probe-d-pit-t0-raw-ff-dsec-dpsf-dpsf-p}{0.001946}
\ppDeclareValue{p2-probe-d-pit-t0-raw-full-r2-pct}{11.6154}
\ppDeclareValue{p2-probe-d-pit-t0-raw-full-alpha-ann-pct}{6.4855}
\ppDeclareValue{p2-probe-d-pit-t0-raw-full-alpha-t}{1.9113}
\ppDeclareValue{p2-probe-d-pit-t0-raw-full-alpha-p}{0.055969}
\ppDeclareValue{p2-probe-d-pit-t0-raw-full-dr2-pct}{3.6373}
\ppDeclareValue{p2-probe-d-pit-t0-raw-full-dpsf-beta}{0.2750}
\ppDeclareValue{p2-probe-d-pit-t0-raw-full-dpsf-t}{3.8792}
\ppDeclareValue{p2-probe-d-pit-t0-raw-full-dpsf-p}{0.000105}

\ppDeclareValue{p2-probe-mech-t1-n-pairs}{15}
\ppDeclareValue{p2-probe-mech-t1-n-same-yr}{7}
\ppDeclareValue{p2-probe-mech-t1-n-cross-yr}{8}
\ppDeclareValue{p2-probe-mech-t1-raw-pc}{0.236}
\ppDeclareValue{p2-probe-mech-t1-raw-dr2-pct}{6.85}
\ppDeclareValue{p2-probe-mech-t1-dem-pc}{-0.009}
\ppDeclareValue{p2-probe-mech-t1-dem-p}{0.796000}
\ppDeclareValue{p2-probe-mech-t1-dem-dr2-pct}{2.09}
\ppDeclareValue{p2-probe-mech-t1-ffsec-pc}{0.396}
\ppDeclareValue{p2-probe-mech-t1-top-pc}{0.135}
\ppDeclareValue{p2-probe-mech-t1-psf-pc}{-0.010}
\ppDeclareValue{p2-probe-mech-t1-clean-pc}{-0.043}
\ppDeclareValue{p2-probe-mech-t1-clean-dr2-pct}{2.46}
\ppDeclareValue{p2-probe-mech-t1-fixstart-raw-pc}{0.235}
\ppDeclareValue{p2-probe-mech-t1-fixstart-dem-pc}{-0.021}
\ppDeclareValue{p2-probe-mech-t1-fixstart-clean-pc}{-0.032}
\ppDeclareValue{p2-probe-mech-t1-fixend-raw-pc}{0.232}
\ppDeclareValue{p2-probe-mech-t1-fixend-clean-pc}{-0.031}
\ppDeclareValue{p2-probe-mech-t1-sameyr-raw-pc}{0.284}
\ppDeclareValue{p2-probe-mech-t1-dem-drop-pc}{0.245}
\ppDeclareValue{p2-probe-mech-t1-dem-drop-ci-lo}{0.136}
\ppDeclareValue{p2-probe-mech-t1-dem-drop-ci-hi}{0.370}
\ppDeclareValue{p2-probe-mech-t1-dem-drop-p}{0.002000}
\ppDeclareValue{p2-probe-mech-t1-dj-raw-pc}{0.083}
\ppDeclareValue{p2-probe-mech-t1-dj-raw-p}{0.002000}
\ppDeclareValue{p2-probe-mech-t1-dj-dem-pc}{0.063}
\ppDeclareValue{p2-probe-mech-t1-dj-clean-pc}{0.028}
\ppDeclareValue{p2-probe-mech-t1-dj-drop-pc}{0.055}
\ppDeclareValue{p2-probe-mech-t1-dj-drop-p}{0.138000}

\ppDeclareValue{p2-probe-mech-t1-ms-n-splits}{6}
\ppDeclareValue{p2-probe-mech-t1-ms-dj-raw-pc}{0.062}
\ppDeclareValue{p2-probe-mech-t1-ms-dj-raw-p}{0.076000}
\ppDeclareValue{p2-probe-mech-t1-ms-dj-dem-pc}{0.021}
\ppDeclareValue{p2-probe-mech-t1-ms-dj-psf-pc}{-0.013}
\ppDeclareValue{p2-probe-mech-t1-ms-dj-clean-pc}{-0.003}
\ppDeclareValue{p2-probe-mech-t1-ms-dj-clean-p}{0.822000}
\ppDeclareValue{p2-probe-mech-t1-ms-dj-drop-pc}{0.066}
\ppDeclareValue{p2-probe-mech-t1-ms-dj-drop-p}{0.048000}
\ppDeclareValue{p2-probe-mech-t1-ms-dj-psf-drop-pc}{0.075}
\ppDeclareValue{p2-probe-mech-t1-ms-dj-psf-drop-p}{0.028000}
\ppDeclareValue{p2-probe-mech-t1-ms-dj-fs-raw-pc}{0.065}
\ppDeclareValue{p2-probe-mech-t1-ms-dj-fs-raw-p}{0.042000}
\ppDeclareValue{p2-probe-mech-t1-ms-dj-fs-clean-pc}{0.001}
\ppDeclareValue{p2-probe-mech-t1-ms-dj-fs-drop-pc}{0.063}
\ppDeclareValue{p2-probe-mech-t1-ms-dj-fs-drop-p}{0.014000}
\ppDeclareValue{p2-probe-mech-t1-ms-ov50-raw-pc}{0.248}
\ppDeclareValue{p2-probe-mech-t1-ms-ov50-dem-pc}{-0.015}
\ppDeclareValue{p2-probe-mech-t1-ms-ov50-clean-pc}{-0.025}
\ppDeclareValue{p2-probe-mech-t1-ms-ov50-drop-pc}{0.274}
\ppDeclareValue{p2-probe-mech-t1-ms-ov50-drop-p}{0.002000}
\ppDeclareValue{p2-probe-mech-t1-gap-size-pc}{-0.012}
\ppDeclareValue{p2-probe-mech-t1-gap-size-p}{0.724000}
\ppDeclareValue{p2-probe-mech-t1-gap-ovlp-pc}{0.186}
\ppDeclareValue{p2-probe-mech-t1-gap-ovlp-p}{0.002000}
\ppDeclareValue{p2-probe-mech-t1-gap-tot-pc}{0.174}
\ppDeclareValue{p2-probe-mech-t1-ctrl-facsec-raw-pc}{0.076}
\ppDeclareValue{p2-probe-mech-t1-ctrl-facsec-drop-pc}{0.047}
\ppDeclareValue{p2-probe-mech-t1-ctrl-facsec-drop-p}{0.174000}
\ppDeclareValue{p2-probe-mech-t1-ctrl-zeroeval-raw-pc}{0.079}
\ppDeclareValue{p2-probe-mech-t1-ctrl-zeroeval-drop-pc}{0.045}
\ppDeclareValue{p2-probe-mech-t1-fixa01-full-raw-pc}{0.314}
\ppDeclareValue{p2-probe-mech-t1-fixa01-dj-raw-pc}{0.119}
\ppDeclareValue{p2-probe-mech-t1-fixa01-dj-drop-pc}{0.076}
\ppDeclareValue{p2-probe-mech-t1-fixa01-dj-drop-p}{0.044000}
\ppDeclareValue{p2-probe-mech-t1-fixa1-full-raw-pc}{0.309}
\ppDeclareValue{p2-probe-mech-t1-fixa1-dj-raw-pc}{0.120}
\ppDeclareValue{p2-probe-mech-t1-fixa1-dj-drop-p}{0.038000}
\ppDeclareValue{p2-probe-mech-t1-bal-full-raw-pc}{0.318}
\ppDeclareValue{p2-probe-mech-t1-bal-dj-raw-pc}{0.116}
\ppDeclareValue{p2-probe-mech-t1-nonews-pct}{24.57}
\ppDeclareValue{p2-probe-mech-t1-cv-jumps-raw}{10}
\ppDeclareValue{p2-probe-mech-t0-n-pairs}{15}
\ppDeclareValue{p2-probe-mech-t0-n-same-yr}{7}
\ppDeclareValue{p2-probe-mech-t0-n-cross-yr}{8}
\ppDeclareValue{p2-probe-mech-t0-raw-pc}{0.250}
\ppDeclareValue{p2-probe-mech-t0-raw-dr2-pct}{8.03}
\ppDeclareValue{p2-probe-mech-t0-dem-pc}{0.051}
\ppDeclareValue{p2-probe-mech-t0-dem-p}{0.488000}
\ppDeclareValue{p2-probe-mech-t0-dem-dr2-pct}{4.56}
\ppDeclareValue{p2-probe-mech-t0-ffsec-pc}{0.430}
\ppDeclareValue{p2-probe-mech-t0-top-pc}{0.226}
\ppDeclareValue{p2-probe-mech-t0-psf-pc}{0.104}
\ppDeclareValue{p2-probe-mech-t0-clean-pc}{0.130}
\ppDeclareValue{p2-probe-mech-t0-clean-dr2-pct}{5.19}
\ppDeclareValue{p2-probe-mech-t0-fixstart-raw-pc}{0.233}
\ppDeclareValue{p2-probe-mech-t0-fixstart-dem-pc}{0.041}
\ppDeclareValue{p2-probe-mech-t0-fixstart-clean-pc}{0.111}
\ppDeclareValue{p2-probe-mech-t0-fixend-raw-pc}{0.276}
\ppDeclareValue{p2-probe-mech-t0-fixend-clean-pc}{0.125}
\ppDeclareValue{p2-probe-mech-t0-sameyr-raw-pc}{0.218}
\ppDeclareValue{p2-probe-mech-t0-dem-drop-pc}{0.199}
\ppDeclareValue{p2-probe-mech-t0-dem-drop-ci-lo}{0.120}
\ppDeclareValue{p2-probe-mech-t0-dem-drop-ci-hi}{0.287}
\ppDeclareValue{p2-probe-mech-t0-dem-drop-p}{0.002000}
\ppDeclareValue{p2-probe-mech-t0-dj-raw-pc}{0.070}
\ppDeclareValue{p2-probe-mech-t0-dj-raw-p}{0.008000}
\ppDeclareValue{p2-probe-mech-t0-dj-dem-pc}{0.035}
\ppDeclareValue{p2-probe-mech-t0-dj-clean-pc}{0.029}
\ppDeclareValue{p2-probe-mech-t0-dj-drop-pc}{0.041}
\ppDeclareValue{p2-probe-mech-t0-dj-drop-p}{0.424000}

\ppDeclareValue{p2-probe-sbb-mc-iid-perc}{0.116}
\ppDeclareValue{p2-probe-sbb-mc-iid-stud}{0.063}
\ppDeclareValue{p2-probe-sbb-mc-ma1-perc}{0.000}
\ppDeclareValue{p2-probe-sbb-mc-ma1-stud}{0.000}
\ppDeclareValue{p2-probe-sbb-mc-ar1-perc}{0.198}
\ppDeclareValue{p2-probe-sbb-mc-ar1-stud}{0.110}
\ppDeclareValue{p2-probe-sbb-stud-raw-p}{0.000800}
\ppDeclareValue{p2-probe-sbb-t14-raw-p}{0.000229}
\ppDeclareValue{p2-probe-sbb-stud-fs-p}{0.000200}
\ppDeclareValue{p2-probe-sbb-stud-dem-drop-p}{0.013400}
\ppDeclareValue{p2-probe-sbb-stud-clean-drop-p}{0.008600}
\ppDeclareValue{p2-probe-sbb-stud-dj6-raw-p}{0.136000}
\ppDeclareValue{p2-probe-sbb-t14-dj6-raw-p}{0.110981}
\ppDeclareValue{p2-probe-sbb-stud-dj6-drop-clean-p}{0.150000}
\ppDeclareValue{p2-probe-sbb-t14-dj6-drop-clean-p}{0.100188}
\ppDeclareValue{p2-probe-sbb-stud-dj6-drop-clean-ci-lo}{-0.012}
\ppDeclareValue{p2-probe-sbb-stud-dj6-drop-clean-ci-hi}{0.180}
\ppDeclareValue{p2-probe-sbb-stud-dj6-drop-psf-p}{0.100200}
\ppDeclareValue{p2-probe-sbb-t14-dj6-drop-psf-p}{0.065253}
\ppDeclareValue{p2-probe-sbb-stud-dj6-drop-psf-ci-lo}{-0.009}
\ppDeclareValue{p2-probe-sbb-stud-dj6-drop-psf-ci-hi}{0.175}
\ppDeclareValue{p2-probe-sbb-stud-dj6-fs-raw-p}{0.068800}
}{}
\IfFileExists{generated/diagnostics_apt_numbers.tex}{%
\ppDeclareValue{p2-apt-op-grs-f}{0.31}
\ppDeclareValue{p2-apt-op-gmm-p}{0.975}
\ppDeclareValue{p2-apt-op-boot-p}{0.974}
\ppDeclareValue{p2-apt-op-krs-p}{0.974}
\ppDeclareValue{p2-apt-op-hj-ann}{0.19}
\ppDeclareValue{p2-apt-op-oos-boot-p}{0.068}
\ppDeclareValue{p2-apt-top-grs-f}{0.99}
\ppDeclareValue{p2-apt-top-gmm-p}{0.450}
\ppDeclareValue{p2-apt-top-boot-p}{0.445}
\ppDeclareValue{p2-apt-top-hj-ann}{0.73}
\ppDeclareValue{p2-apt-top-oos-boot-p}{0.779}
\ppDeclareValue{p2-apt-inc-grs-f}{0.62}
\ppDeclareValue{p2-apt-inc-gmm-p}{0.778}
\ppDeclareValue{p2-apt-inc-boot-p}{0.810}
\ppDeclareValue{p2-apt-inc-oos-sr}{0.13}
\ppDeclareValue{p2-apt-fm-op-c-shanken}{1.002}
\ppDeclareValue{p2-apt-fm-op-resid-c-shanken}{1.000}
\ppDeclareValue{p2-apt-fm-op-cs-r2}{17.5}
\ppDeclareValue{p2-apt-fm-op-resid-cs-r2}{16.5}
\ppDeclareValue{p2-apt-fm-op-lam0}{+13.3}
\ppDeclareValue{p2-apt-fm-op-lam0-t}{+2.06}
\ppDeclareValue{p2-apt-fm-op-wald}{5.63}
\ppDeclareValue{p2-apt-fm-op-resid-wald}{0.87}
\ppDeclareValue{p2-apt-fm-op-joint-p}{0.845}
\ppDeclareValue{p2-apt-fm-op-resid-joint-p}{1.000}
\ppDeclareValue{p2-apt-cr-raw-ratio}{36.65}
\ppDeclareValue{p2-apt-cr-ff6-ratio}{7.68}
\ppDeclareValue{p2-apt-cr-sec-ratio}{7.11}
\ppDeclareValue{p2-apt-cr-t10-ratio}{5.54}
\ppDeclareValue{p2-apt-cr-b10-ratio}{5.66}
\ppDeclareValue{p2-apt-cr-ff6-ic1}{3}
\ppDeclareValue{p2-apt-cr-sec-ic1}{1}
\ppDeclareValue{p2-apt-cr-b10-ic1}{0}
\ppDeclareValue{p2-apt-cr-b10-onatski}{1}
\ppDeclareValue{p2-apt-cr-sec-cd}{-27.7}
\ppDeclareValue{p2-apt-cr-b10-cd}{-29.4}
\ppDeclareValue{p2-apt-cr-t10-cd}{-29.3}
\ppDeclareValue{p2-apt-cr-sec-abscorr}{0.052}
\ppDeclareValue{p2-apt-cr-b10-abscorr}{0.051}
\ppDeclareValue{p2-apt-ppw-block}{77.9}
\ppDeclareValue{p2-apt-mode-kurt-med}{3.1}
\ppDeclareValue{p2-apt-macro-stationary-count}{14}
\ppDeclareValue{p2-apt-macro-total-count}{15}
\ppDeclareValue{p2-apt-macro-fb-op-q05}{0}
\ppDeclareValue{p2-apt-macro-fb-op-q10}{0}
\ppDeclareValue{p2-apt-macro-fb-inc-q05}{0}
\ppDeclareValue{p2-apt-macro-fb-inc-q10}{0}
\ppDeclareValue{p2-apt-macro-inc-p05}{3}
\ppDeclareValue{p2-apt-macro-inc-p10}{5}
\ppDeclareValue{p2-apt-macro-inc-min-q}{0.180}
\ppDeclareValue{p2-apt-macro-gpr-inc-p}{0.594}
\ppDeclareValue{p2-apt-macro-gpr-jnt-r2}{14.5}
\ppDeclareValue{p2-apt-macro-gprt-inc-p}{0.812}
\ppDeclareValue{p2-apt-macro-gprt-jnt-r2}{11.2}
\ppDeclareValue{p2-apt-macro-gpra-inc-p}{0.079}
\ppDeclareValue{p2-apt-macro-gpra-jnt-r2}{26.9}
\ppDeclareValue{p2-apt-macro-usepuindxm-inc-p}{0.333}
\ppDeclareValue{p2-apt-macro-usepuindxm-jnt-r2}{25.4}
\ppDeclareValue{p2-apt-macro-gepucurrent-inc-p}{0.684}
\ppDeclareValue{p2-apt-macro-gepucurrent-jnt-r2}{16.6}
\ppDeclareValue{p2-apt-macro-eputrade-inc-p}{0.478}
\ppDeclareValue{p2-apt-macro-eputrade-jnt-r2}{26.7}
\ppDeclareValue{p2-apt-macro-cpu-inc-p}{0.152}
\ppDeclareValue{p2-apt-macro-cpu-jnt-r2}{26.7}
\ppDeclareValue{p2-apt-macro-vixcls-inc-p}{0.479}
\ppDeclareValue{p2-apt-macro-vixcls-jnt-r2}{31.5}
\ppDeclareValue{p2-apt-macro-baa10ym-inc-p}{0.096}
\ppDeclareValue{p2-apt-macro-baa10ym-jnt-r2}{44.9}
\ppDeclareValue{p2-apt-macro-dcoilwtico-inc-p}{0.025}
\ppDeclareValue{p2-apt-macro-dcoilwtico-jnt-r2}{35.0}
\ppDeclareValue{p2-apt-macro-dgs10-inc-p}{0.039}
\ppDeclareValue{p2-apt-macro-dgs10-jnt-r2}{32.3}
\ppDeclareValue{p2-apt-macro-rsafs-inc-p}{0.034}
\ppDeclareValue{p2-apt-macro-rsafs-jnt-r2}{29.1}
\ppDeclareValue{p2-apt-macro-ipg334s-inc-p}{0.193}
\ppDeclareValue{p2-apt-macro-ipg334s-jnt-r2}{24.0}
\ppDeclareValue{p2-apt-macro-busloans-inc-p}{0.129}
\ppDeclareValue{p2-apt-macro-busloans-jnt-r2}{31.7}
\ppDeclareValue{p2-apt-macro-wuiusa-inc-p}{0.500}
\ppDeclareValue{p2-apt-macro-wuiusa-jnt-r2}{52.4}
\ppDeclareValue{p2-apt-wui-fb-p}{0.500}
\ppDeclareValue{p2-apt-cent-k10-part}{19.66}
\ppDeclareValue{p2-apt-cent-k10-cov}{5.16}
\ppDeclareValue{p2-apt-op-minus-cent-cov}{+2.01}
\ppDeclareValue{p2-apt-op-minus-cent-ci-lo}{+1.60}
\ppDeclareValue{p2-apt-op-minus-cent-ci-hi}{+2.46}
\ppDeclareValue{p2-apt-op-given-cent-part}{19.07}
\ppDeclareValue{p2-apt-op-given-cent-cov}{3.01}
\ppDeclareValue{p2-apt-op-given-cent-null}{-2.65}
\ppDeclareValue{p2-apt-op-given-cent-excess}{+5.66}
\ppDeclareValue{p2-apt-op-given-cent-p}{0.001}
\ppDeclareValue{p2-apt-cent-given-op-cov}{0.51}
\ppDeclareValue{p2-apt-cent-given-op-excess}{+3.64}
\ppDeclareValue{p2-apt-cent-given-op-p}{0.001}
\ppDeclareValue{p2-noprice-excl-pct}{31.5}
\ppDeclareValue{p2-noprice-excl-n}{134854}
\ppDeclareValue{p2-noprice-surv-n}{293146}
\ppDeclareValue{p2-noprice-m}{100}
\ppDeclareValue{p2-noprice-ho-ref-pct}{40.21}
\ppDeclareValue{p2-noprice-ho-fix-psf-pct}{46.03}
\ppDeclareValue{p2-noprice-ho-fix-psf-gain-pp}{5.83}
\ppDeclareValue{p2-noprice-ho-fix-psf-p}{0.001}
\ppDeclareValue{p2-noprice-ho-roll-psf-pct}{45.85}
\ppDeclareValue{p2-noprice-ho-roll-psf-gain-pp}{5.64}
\ppDeclareValue{p2-noprice-ho-roll-psf-p}{0.001}
\ppDeclareValue{p2-noprice-ho-fix-psf-retention-pct}{103.3}
\ppDeclareValue{p2-noprice-ho-roll-top-pct}{44.61}
\ppDeclareValue{p2-noprice-ho-roll-me-pct}{45.05}
\ppDeclareValue{p2-noprice-ho-fix-psf-minus-roll-top-pp}{1.43}
\ppDeclareValue{p2-noprice-ho-fix-psf-minus-roll-top-p}{0.001}
\ppDeclareValue{p2-noprice-ho-roll-psf-minus-roll-top-pp}{1.24}
\ppDeclareValue{p2-noprice-ho-roll-psf-minus-roll-top-p}{0.001}
\ppDeclareValue{p2-noprice-probe-raw-pc}{+0.227}
\ppDeclareValue{p2-noprice-probe-raw-pboot}{0.002}
\ppDeclareValue{p2-noprice-probe-raw-pstud}{0.001}
\ppDeclareValue{p2-noprice-probe-dem-pc}{+0.015}
\ppDeclareValue{p2-noprice-probe-dem-pboot}{0.734}
\ppDeclareValue{p2-noprice-probe-dem-pstud}{0.766}
\ppDeclareValue{p2-noprice-probe-psf-pc}{-0.024}
\ppDeclareValue{p2-noprice-probe-psf-pboot}{0.578}
\ppDeclareValue{p2-noprice-probe-psf-pstud}{0.596}
\ppDeclareValue{p2-noprice-probe-clean-pc}{-0.024}
\ppDeclareValue{p2-noprice-probe-clean-pboot}{0.512}
\ppDeclareValue{p2-noprice-probe-clean-pstud}{0.527}
\ppDeclareValue{p2-noprice-probe-dem-drop-pc}{+0.213}
\ppDeclareValue{p2-noprice-probe-dem-drop-pboot}{0.002}
\ppDeclareValue{p2-noprice-probe-dem-drop-pstud}{0.002}
\ppDeclareValue{p2-noprice-probe-clean-drop-pc}{+0.251}
\ppDeclareValue{p2-noprice-probe-clean-drop-pboot}{0.002}
\ppDeclareValue{p2-noprice-probe-clean-drop-pstud}{0.007}
\ppDeclareValue{p2-noprice-probe-fs-raw-pc}{+0.232}
\ppDeclareValue{p2-noprice-probe-fs-raw-pstud}{0.0002}
\ppDeclareValue{p2-noprice-probe-fs-clean-pc}{-0.007}
\ppDeclareValue{p2-noprice-probe-ov50-raw-pc}{+0.217}
\ppDeclareValue{p2-noprice-probe-dj6-raw-pc}{+0.064}
\ppDeclareValue{p2-noprice-probe-dj6-raw-pboot}{0.004}
\ppDeclareValue{p2-noprice-probe-dj6-raw-pstud}{0.035}
\ppDeclareValue{p2-noprice-probe-dj6-dem-pc}{+0.029}
\ppDeclareValue{p2-noprice-probe-dj6-psf-pc}{+0.005}
\ppDeclareValue{p2-noprice-probe-dj6-clean-pc}{+0.013}
\ppDeclareValue{p2-noprice-probe-dj6-clean-drop-pc}{+0.051}
\ppDeclareValue{p2-noprice-probe-dj6-clean-drop-pboot}{0.074}
\ppDeclareValue{p2-noprice-probe-dj6-clean-drop-pstud}{0.115}
\ppDeclareValue{p2-noprice-probe-dj6-psf-drop-pc}{+0.059}
\ppDeclareValue{p2-noprice-probe-dj6-psf-drop-pboot}{0.038}
\ppDeclareValue{p2-noprice-probe-dj6-psf-drop-pstud}{0.093}
\ppDeclareValue{p2-noprice-probe-dj6-fs-raw-pc}{+0.067}
\ppDeclareValue{p2-noprice-probe-dj6-fs-raw-pstud}{0.020}
}{}
\IfFileExists{generated/heldout_loadings_numbers.tex}{%
\ppDeclareValue{p2-ho-n-firms}{100}
\ppDeclareValue{p2-ho-n-dates}{2079}
\ppDeclareValue{p2-ho-n-days-1925}{1760}
\ppDeclareValue{p2-ho-n-days-1926}{1828}
\ppDeclareValue{p2-ho-n-folds}{5}
\ppDeclareValue{p2-ho-firm-n-boot}{19999}

\ppDeclareValue{p2-ho-1925-ref-pct}{40.21}
\ppDeclareValue{p2-ho-1925-fix-top-pct}{44.89}
\ppDeclareValue{p2-ho-1925-roll-top-pct}{44.84}
\ppDeclareValue{p2-ho-1925-fix-me-pct}{45.13}
\ppDeclareValue{p2-ho-1925-roll-me-pct}{45.27}
\ppDeclareValue{p2-ho-1925-fix-psf-pct}{45.86}
\ppDeclareValue{p2-ho-1925-roll-psf-pct}{45.99}
\ppDeclareValue{p2-ho-1925-fix-psf-gain-pp}{5.65}
\ppDeclareValue{p2-ho-1925-roll-psf-gain-pp}{5.79}
\ppDeclareValue{p2-ho-1925-fix-psf-minus-roll-top-pp}{1.02}
\ppDeclareValue{p2-ho-1925-fix-psf-minus-roll-me-pp}{0.59}
\ppDeclareValue{p2-ho-1925-fix-psf-retention-pct}{97.7}
\ppDeclareValue{p2-ho-1926-fix-psf-retention-pct}{97.1}
\ppDeclareValue{p2-ho-1925-roll-minus-fix-psf-pp}{0.134}
\ppDeclareValue{p2-ho-1925-roll-minus-fix-psf-p}{0.087}
\ppDeclareValue{p2-ho-1925-roll-minus-fix-top-pp}{-0.047}
\ppDeclareValue{p2-ho-1925-roll-minus-fix-me-pp}{0.135}

\ppDeclareValue{p2-ho-full-ref-pct}{40.47}
\ppDeclareValue{p2-ho-full-top-pct}{44.99}
\ppDeclareValue{p2-ho-full-me-pct}{45.40}
\ppDeclareValue{p2-ho-full-psf-pct}{46.07}
\ppDeclareValue{p2-ho-full-joint-pct}{48.09}
\ppDeclareValue{p2-ho-full-psf-gain-pp}{5.60}
\ppDeclareValue{p2-ho-full-psf-minus-top-pp}{1.08}
\ppDeclareValue{p2-ho-full-psf-minus-top-ex26-pp}{1.07}
\ppDeclareValue{p2-ho-full-psf-minus-me-pp}{0.68}
\ppDeclareValue{p2-ho-full-joint-minus-top-pp}{3.10}
\ppDeclareValue{p2-ho-k5-psf-gain-pp}{3.81}
\ppDeclareValue{p2-ho-k5-psf-minus-top-pp}{1.57}

\ppDeclareValue{p2-ho-did-k10-psf-vs-me-pp}{-0.001}
\ppDeclareValue{p2-ho-did-k10-psf-vs-me-p}{0.991}
\ppDeclareValue{p2-ho-did-k10-psf-vs-top-pp}{0.181}
\ppDeclareValue{p2-ho-did-k10-psf-vs-top-p}{0.084}
\ppDeclareValue{p2-ho-did-k5-upd-psf-pp}{0.614}
\ppDeclareValue{p2-ho-did-k5-upd-psf-p}{0.001}
\ppDeclareValue{p2-ho-did-k5-psf-vs-me-pp}{0.599}
\ppDeclareValue{p2-ho-did-k5-psf-vs-me-p}{0.001}
\ppDeclareValue{p2-ho-did-k5-psf-vs-top-pp}{0.523}
\ppDeclareValue{p2-ho-did-k5-psf-vs-top-p}{0.001}
\ppDeclareValue{p2-ho-k5-1925-fix-psf-pct}{43.62}
\ppDeclareValue{p2-ho-k5-1925-roll-psf-pct}{44.23}

\ppDeclareValue{p2-ho-firm-pooled-fdr05}{95}
\ppDeclareValue{p2-ho-firm-ann-mean-ex26}{53.4}
\ppDeclareValue{p2-ho-firm-ann-mean-all}{47.7}
\ppDeclareValue{p2-ho-firm-2026-fdr05}{2}
\ppDeclareValue{p2-ho-beta-mean-r}{0.444}
\ppDeclareValue{p2-ho-beta-pos-count}{90}
\ppDeclareValue{p2-ho-beta-tot-count}{90}
\ppDeclareValue{p2-ho-beta-canon-r}{0.421}

\ppDeclareValue{p2-ho-port-n-holdings}{3}
\ppDeclareValue{p2-ho-port-beta-r}{0.50}
\ppDeclareValue{p2-ho-port-var-ff-pct}{78.9}
\ppDeclareValue{p2-ho-port-var-psf-pct}{1.9}
\ppDeclareValue{p2-ho-port-var-resid-pct}{19.2}
\ppDeclareValue{p2-ho-port-alpha-ref-pct}{13.27}
\ppDeclareValue{p2-ho-port-alpha-sem-pct}{12.92}
\ppDeclareValue{p2-ho-port-delta-alpha-pct}{-0.34}

\ppDeclareValue{p2-rank-eigengap-band-yrs}{8}
\ppDeclareValue{p2-rank-angle-k10-deg}{17.60}
\ppDeclareValue{p2-rank-angle-k11-deg}{17.51}
\ppDeclareValue{p2-rank-pa-global-kstar}{21}
\ppDeclareValue{p2-rank-pa-sector-kstar}{23}
\ppDeclareValue{p2-rank-haar-k10-pp}{3.29}
\ppDeclareValue{p2-rank-tail-k10-pp}{2.62}
\ppDeclareValue{p2-rank-blk-11-15-gross-pp}{1.65}
\ppDeclareValue{p2-rank-blk-11-15-net-pp}{0.75}
\ppDeclareValue{p2-ho-placebo-b}{999}

\ppDeclareValue{p2-ho-1925-fix-haar-pct}{43.60}
\ppDeclareValue{p2-ho-1925-roll-haar-pct}{43.59}
\ppDeclareValue{p2-ho-1925-fix-haar-gain-pp}{3.40}
\ppDeclareValue{p2-ho-1925-psf-minus-haar-pp}{2.26}
\ppDeclareValue{p2-ho-1925-haar-p}{0.001}

\ppDeclareValue{p2-ho-pool-1925-ref-pct}{42.04}
\ppDeclareValue{p2-ho-pool-1925-fix-psf-pct}{47.79}
\ppDeclareValue{p2-ho-pool-1925-roll-psf-pct}{47.06}
\ppDeclareValue{p2-ho-pool-1925-fix-psf-gain-pp}{5.75}
\ppDeclareValue{p2-ho-pool-1925-roll-psf-gain-pp}{5.02}
\ppDeclareValue{p2-ho-pool-1925-roll-minus-fix-pp}{-0.73}
\ppDeclareValue{p2-ho-pool-1925-roll-minus-fix-p}{0.001}
\ppDeclareValue{p2-ho-pool-1925-fix-psf-retention-pct}{114.6}
\ppDeclareValue{p2-ho-pool-1925-fix-top-pct}{46.73}
\ppDeclareValue{p2-ho-pool-1925-roll-top-pct}{45.28}
\ppDeclareValue{p2-ho-pool-1925-fix-me-pct}{47.07}
\ppDeclareValue{p2-ho-pool-1925-roll-me-pct}{46.73}

\ppDeclareValue{p2-bench-n-sectors}{9}
\ppDeclareValue{p2-bench-1925-ref-pct}{40.21}
\ppDeclareValue{p2-bench-1925-sec-ew-pct}{48.41}
\ppDeclareValue{p2-bench-1925-sec-ew-gain-pp}{8.21}
\ppDeclareValue{p2-bench-1925-b-iw-pct}{45.99}
\ppDeclareValue{p2-bench-1925-b-rho05-pct}{46.01}
\ppDeclareValue{p2-bench-1925-b-sym-pct}{45.87}
\ppDeclareValue{p2-bench-1925-b-unw-support-pct}{45.26}
\ppDeclareValue{p2-bench-1925-sec-plus-b-iw-pct}{51.66}
\ppDeclareValue{p2-bench-1925-b-iw-over-sec-pp}{3.25}
\ppDeclareValue{p2-bench-1925-rho05-minus-iw-pp}{0.022}
\ppDeclareValue{p2-bench-1925-iw-minus-sym-pp}{0.12}
\ppDeclareValue{p2-bench-1925-iw-minus-unw-pp}{0.73}
\ppDeclareValue{p2-bench-grass-iw-rho05-min}{0.9993}
\ppDeclareValue{p2-bench-grass-iw-rho05-max}{0.9997}
\ppDeclareValue{p2-bench-sigma-k1-min}{0.617}
\ppDeclareValue{p2-bench-sigma-k1-max}{0.670}
\ppDeclareValue{p2-bench-cond-b-min}{4.14}
\ppDeclareValue{p2-bench-cond-b-med}{5.69}
\ppDeclareValue{p2-bench-cond-b-max}{7.86}
\ppDeclareValue{p2-bench-donor-min-rank}{10}
\ppDeclareValue{p2-bench-donor-n-year-folds}{45}
\ppDeclareValue{p2-bench-1925-sec-haar-b}{999}
\ppDeclareValue{p2-bench-1925-sec-haar-pct}{50.33}
\ppDeclareValue{p2-bench-1925-sec-haar-sd-pp}{0.071}
\ppDeclareValue{p2-bench-1925-sec-haar-gain-pp}{1.92}
\ppDeclareValue{p2-bench-1925-b-iw-over-sec-haar-pp}{1.33}
\ppDeclareValue{p2-bench-1925-sec-haar-p}{0.001}
}{}

\newcommand{\ppMSBoundary}{}

\title{\papertitle}
\author{\paperauthors\\\paperaffiliations}
\date{\paperdate}

\begin{document}

\maketitle

\begin{abstract}
  A single headline announcing higher oil prices can be good news for producers
and bad news for airlines, so firms can share an economic topic while carrying
opposing risk exposures.
Without using historical returns, we recover factor-mimicking portfolio weights
by applying optimal transport to prior-year language-model representations and
extracting ten Spectral Peer Factors from the resulting barycentric peer graph.
Across \ppvalue{p2-roll-n-firms} U.S.-listed equities from 2018 to 2026, these
portfolios carry no significant unconditional alpha relative to standard factors
while spanning recognizable economic axes, including Financials versus
Technology (tracking HML) and Energy (tracking crude oil).
Factors fixed from 2017 news alone lift held-out adjusted $R^2$ by
$+\ppvalue{p2-ho-1925-fix-psf-gain-pp}$ percentage points over standard factors
through 2025 ($+\ppvalue{p2-ho-1925-psf-minus-haar-pp}$ percentage points above
a random-portfolio floor), beating annually updated topics and mean-embedding
PCA.
These persistent business representations also confound rolling return-trained
sentiment probes: score shifts track recent factor winners primarily through
firm identity and own-firm momentum (\ppvalue{p2-probe-mech-t1-ms-ov50-raw-pc}
on overlapping halves), while pure cross-firm drift across disjoint firms is
much smaller (\ppvalue{p2-probe-mech-t1-ms-dj-raw-pc}) and sensitive to
price-recap filtering; subtracting prior-year firm identity eliminates
full-panel drift and attenuates cross-firm alignment toward zero.

\end{abstract}

\section{Introduction}\label{sec:introduction}

Suppose that an airline announces that it has leased a gate at an airport, and
that a researcher asks a model whether this is good news.
The model has been trained on the past six months, by reading articles about
many companies and learning how each stock moved the next day.
Fuel was cheap in those months and airline shares rose, so the model scores the
lease as good news.
Six months later oil prices have jumped and airline shares have fallen.
A model trained on the new window reads the same announcement, word for word,
and scores it as bad news.
The announcement says nothing about fuel.

An article says two things: what happened, and to whom.
The lease is routine, but the words around it identify an airline, and the model
has learned that airlines have lately had good months or bad ones.
What it has picked up is a risk that airlines share.
A rise in the price of oil takes sides.
It favors the firms that sell oil and hurts those that burn it, so the headline
that reports it means little to shareholders until they know where their company
stands.
This paper asks which risks firms share, and whether the news alone can tell us
who shares them.

Returns are the usual place to look, and they give a partial answer.
They show which side has won over the past few months.
They say less about who is on it, because over so short a period a lucky firm
looks the same as one on the winning side.
News has the opposite strength.
What a firm makes, what it buys, and whom it serves appear in its coverage year
after year, whichever way prices move.
News shows which firms stand together, and leaves it to returns to show who has
won.

We start from each firm's peers.
\citet{gawronsky_spatial_2027} describe a firm by the portfolio of other firms
whose news best covers its own.
If a risk is common, a firm should stand on it close to where its peers do.
We therefore search for the risks on which firms agree most closely with their
peers, and call the first ten Spectral Peer Factors (SPFs).
Each is a portfolio that holds the firms on one side and sells short those on
the other.
Its weights are fixed at the end of one year, before any of the returns that it
is asked to explain, and no return is used to choose them.

We test the factors on the daily returns of \ppvalue{p2-roll-n-firms} companies
listed in the United States, from 2018 to 2026.
They explain the returns of firms that played no part in forming them, beyond
what standard factors explain, and in every year they do so better than topics
drawn from the same articles.
Portfolios formed at random also explain some comovement.
Measured above that random floor over 2019--2025, factors formed once from 2017
news alone still lift held-out adjusted $R^2$ by
$+\ppvalue{p2-ho-1925-psf-minus-haar-pp}$ percentage points
($+\ppvalue{p2-ho-1925-fix-psf-gain-pp}$ percentage points over standard
factors), outperforming annually updated lexical topics by
$+\ppvalue{p2-ho-1925-fix-psf-minus-roll-top-pp}$ percentage points and
annually updated mean-embedding PCA by
$+\ppvalue{p2-ho-1925-fix-psf-minus-roll-me-pp}$ percentage points, while annual
re-estimation adds only $+\ppnum[2]{p2-ho-1925-roll-minus-fix-psf-pp}$
percentage points.
The underlying risk structure changes slowly, and we find no evidence that
investors are paid an unconditional premium for bearing it.

The factors also show what a model of sentiment learns from returns
(\Cref{fig:p2-probe-opening-drift}).
As the model moves from one six-month window to the next, its scores rise for
the firms whose factors have just gained, even when the news about those firms
is held fixed.
Much of this link comes from the recent returns of the firms themselves, which
enter both the scores and the factors.
When we train the model on half of the firms and measure factor returns on the
other half, the partial correlation falls sharply from
\ppnum[2]{p2-probe-mech-t1-ms-ov50-raw-pc} on matched overlapping halves
(\ppnum[2]{p2-probe-mech-t1-raw-pc} on the full panel) to
\ppnum[2]{p2-probe-mech-t1-ms-dj-raw-pc} across six disjoint splits.
The dominant, highly robust mechanism is therefore that return-trained probes
learn firm identity and own-firm momentum, whereas pure cross-firm factor
chasing is much smaller and statistically sensitive to small-sample inference
and price-recap filtering.
Subtracting each firm's prior-year usual language eliminates full-panel drift
and pulls the smaller cross-firm estimate toward zero, though uncertainty
across six-month windows remains wide.

Shared risks belong in the benchmark against which news is judged, and not in
the score.
In an event study, the benchmark determines how much of a price movement we
attribute to an announcement.
In a model of sentiment trained on returns, it can determine which announcements
we learn to call good news.

\section{Related Literature}\label{sec:literature}

An event study uses the price to judge the news
\citep{fama_fisher_jensen_roll_1969}.
Text makes it possible to judge the news first.
\citet{tetlock_giving_2007} measures the pessimism of a daily newspaper column
and finds that prices fall after a gloomy column and later recover.
\citet{loughran_mcdonald_2011} show that the list of negative words has to suit
its subject, since ``liability'' is bad news in ordinary speech and an everyday
entry in a company's accounts.
A fixed list gives the gate lease the same score whether airline shares have
been rising or falling.
Its weakness is that somebody has to decide in advance which words are good and
which are bad.

Later work lets returns decide.
\citet{ke_predicting_returns_2019} keep the words that have preceded gains and
losses and learn a weight for each, and \citet{chen_expected_2026} replace words
with the contextual embeddings of a language model.
\citet{lopezlira_chatgpt_2026} mostly ask a language model for its opinion of a
headline, but they also train a classifier on rolling windows of six months.
Such models learn from a great many headlines, and the number can mislead.
Adding firms adds headlines without adding months, and every firm in a window
has lived through the same shocks.

The study of momentum shows what such a window teaches.
\citet{moskowitz_grinblatt_1999} document that industry momentum accounts for
much of individual stock momentum, and \citet{grundy_martin_2001} find that a
momentum portfolio inherits whichever factor exposures have just paid off.
After a rise in the price of oil it holds producers and sells airlines short,
whether or not its designer had oil in mind.
A model trained on recent returns can do with words what momentum does with
stocks, and come to prefer the language of the firms that have won.

Knowing the company can distort the reading as well.
\citet{glasserman_lin_2023} let a language model score headlines with and
without the name of the company.
In the years on which the model had been trained, trading on the anonymous
headlines earned more, especially for large companies.
The authors conclude that what the model already knows about a company gets in
the way of reading the news.
Our source of distortion is different, since it comes from the returns of the
training window, and hiding the name does not remove it.
A story about gates and jet fuel describes an airline even when no company is
named.

A second literature looks past individual firms and reads the news for common
risks.
\citet{baker_measuring_2016} and \citet{caldara_measuring_2022} count articles
about policy uncertainty and geopolitical tension.
\citet{bybee_narrative_2023} let the themes emerge from the \emph{Wall Street
Journal} and bring them into the factor model of
\citet{kelly_characteristics_2019}, where a stock is described by how it moves
with the attention that each theme receives.
\citet{cong_textual_factors_2024} combine neural embeddings with clustering and
low-rank projection to construct scalable textual factors directly from
unstructured corpora.
A producer and an airline can then take opposite sides of one story about oil.
In return-supervised factor models, however, the sides are read from returns,
and a stock has to respond for some time before the model can place it.

What remains open is whether the text can place a firm by itself.
Text-based product descriptions map multi-industry conglomerates across
conventional industry boundaries \citep{hoberg_phillips_2018}, and news that
reads alike goes with stocks that move alike \citep{box2018qualitative}, which
suggests that it can.
That evidence concerns two firms at a time, whereas a common risk runs through
many at once \citep{ross_arbitrage_1976,chamberlain_rothschild_1983}.
Manifold-learning methods pass from local neighborhoods to global coordinates:
\citet{roweis_saul_2000} reconstruct each point from its neighbors, and
\citet{belkin_niyogi_2003} extract smooth low-dimensional coordinates as a
Laplacian eigenmap of the neighborhood graph.
For us the neighborhood graph is the barycentric peer matrix of
\citet{gawronsky_spatial_2027}, and its leading Laplacian eigenmap coordinates
supply factor-mimicking portfolio weights along the risks that peers share.
Because no return enters those weights, they can be set directly against a
model that has learned from returns.

\section{Theoretical Framework}\label{sec:methodology}

We follow the airline of the introduction and an oil producer.
Proofs are in \Cref{app:proofs}.

\subsection{A shock takes sides}\label{sec:shock-takes-sides}

When oil becomes more expensive, a producer earns more and an airline spends
more on fuel.
As in \citet{gawronsky_continuous_2026}, the demeaned excess return of firm $i$
in period $t$ is
\begin{equation}\label{eq:probe-bilinear-apt}
  \tilde r_{it} = \langle B_i, F_t \rangle + e_{it},
\end{equation}
where $F_t$ collects the common shocks of the period, $B_i$ is the firm's
exposure to them, and $e_{it}$ is a shock of its own.
Suppose that oil is the only common shock, and that the producer has an exposure
of $+1$ and the airline one of $-1$.
A rise of $F$ then lifts one stock by $F$ and lowers the other by the same
amount.
An investor who holds the two in equal parts is protected against oil.
One who holds the producer and sells the airline short gains $2F$ when oil rises
and loses as much when it falls.
A common risk divides firms into sides in this way, and a firm's exposure says
where it stands.

Where a firm stands changes slowly, because it follows from the business that
the firm is in, and a business is costly to change
\citep{hayashi_marginal_q_1982}.
Which side gains can change from one day to the next.
The news about a firm describes the first.
Its recent returns mix the first with the second, and add luck of its own.
The rest of this section follows from that difference.

\subsection{One headline, two meanings}\label{sec:one-headline}

A headline now reports the change in the price of oil, and a model has to score
it.
One number cannot suit both the producer and the airline.
Suppose, then, that the model also reads who the firm is.
Let $h$ stand for the headline, and let $m_i$ stand for the usual language of
firm $i$, which is the average of what is written about it.
A linear rule gives the two together the score $a_i + \langle w, m_i + h
\rangle$, where $w$ holds the weight of each feature of the text and $a_i$ is a
constant for the firm.

\begin{proposition}[No single score]\label{cor:bilinear-sentiment-impossibility}
  Let a common shock $F$ move firms $i$ and $j$ in opposite directions
  ($\langle B_i - B_j, F \rangle \neq 0$).
  A rule that reads only the headline gives both firms the same score.
  Under a linear rule that also reads who they are, their scores differ by
  \begin{equation}\label{eq:linear-score-spread}
    (a_i - a_j) + \langle w,\, m_i - m_j \rangle
  \end{equation}
  whatever the headline says, while their systematic returns differ by
  $\langle B_i - B_j, F \rangle$, which changes sign with the shock.
\end{proposition}

Such a rule can favor the producer or favor the airline, but it has to do so at
all times.
What a common shock means for a firm is a product of where the firm stands and
which way the shock went, and a sum cannot imitate a product.
When the rule is trained on returns, the best that it can do is to favor the
side that has been winning.
A language model that is asked about a named company may combine the two in its
own way \citep{lopezlira_chatgpt_2026}, and our argument does not extend to it.

\subsection{What a window of returns teaches}\label{sec:probe-theory}

Let $x_{it}$ be the average embedding of the news about firm $i$ on day $t$,
measured around the average of all firms.
It has two parts,
\begin{equation}\label{eq:probe-embedding-decomp}
  x_{it} = m_i + v_{it}.
\end{equation}
The first, $m_i = L^{-1}\sum_{t=1}^L x_{it}$, says who the firm is over the
window, and the second, $v_{it} = x_{it} - m_i$, says what happened that day.
A model of sentiment chooses the weights that best predict the return of the
next day, over the $N$ firms and the $L$ days of a window,
\begin{equation}\label{eq:probe-ridge-objective}
  w
  = \operatorname*{arg\,min}_{w}\,
  \frac{1}{NL}\sum_{i=1}^N\sum_{t=1}^L
  \bigl(\tilde r_{i,t+1} - \langle w, x_{it} \rangle\bigr)^2
  + \lambda\lVert w \rVert_2^2,
\end{equation}
where $\lambda > 0$ keeps the weights small.
Its designer hopes that it will learn from $v_{it}$, but nothing in
\eqref{eq:probe-ridge-objective} stops it from learning from $m_i$.

Consider first a window of two days with no news apart from who the firms are.
The producer is described by $+1$ and the airline by $-1$, and both respond to
oil as in \Cref{sec:shock-takes-sides}.
The solution is $w = \bar F / (1 + \lambda)$, where $\bar F$ is the average of
the two shocks.
\Cref{tab:two-firm-example} works through three such windows.

\begin{table}[htbp]
  \centering\scriptsize
  \caption[Scores learned from three windows of two days]{Scores learned from
    three windows of two days under \eqref{eq:probe-ridge-objective} with
    $x_1 = +1$, $x_2 = -1$, and $\tilde r_{i,t+1} = x_i F_{t+1}$. The shocks
  have the same variance in every window.}
  \label{tab:two-firm-example}
  \begin{tabular}{@{}lcccc@{}}
    \toprule
    Window & Shocks to the price of oil & Average shock & Score of the producer
    & Score of the airline \\
    \midrule
    A & $+3,\ -1$ & $+1$ & $1/(1 + \lambda)$ & $-1/(1 + \lambda)$ \\
    B & $+1,\ -3$ & $-1$ & $-1/(1 + \lambda)$ & $1/(1 + \lambda)$ \\
    C & $+2,\ -2$ & $0$ & $0$ & $0$ \\
    \bottomrule
  \end{tabular}
\end{table}

Between windows A and B both scores change sign, although no word has changed.
In window C oil moved just as much and ended where it began, and both scores are
zero.
The model learns from the average of the shocks, which says who won, and takes
no notice of how much they varied.

With many firms and real news, the model learns from both parts at once.
Let $\bar r_j = L^{-1}\sum_{t=1}^L \tilde r_{j,t+1}$ be the average return of
firm $j$ over the window,\footnote{Returns are demeaned in
  \eqref{eq:probe-bilinear-apt}. If the model is trained on returns that are
  not, each $\bar r_j$ also contains the firm's long-run average return. This is
the same in every window, and cancels in \eqref{eq:rolling-probe-rotation}.}
and let $k(x, y) = \langle x, H^{-1} y \rangle$ measure how alike two texts look
to the model, where $H = (NL)^{-1}\sum_{i,t} x_{it} x_{it}^\top + \lambda I$.

\begin{proposition}[What a window teaches]\label{prop:rolling-probe-rotation}
  For any $\lambda > 0$, the score that the unique minimizer $w$ of
  \eqref{eq:probe-ridge-objective} gives to any text $x$ satisfies the exact
  finite-sample identity
  \begin{equation}\label{eq:rolling-probe-solution}
    \langle w, x \rangle
    = \underbrace{\frac{1}{N}\sum_{j=1}^N k(x, m_j)\,\bar r_j}_{\text{who has
    been winning}}
    + \underbrace{\langle x, H^{-1} c \rangle}_{\text{the day's news}},
  \end{equation}
  where $c = (NL)^{-1}\sum_{j=1}^N\sum_{t=1}^L v_{jt}\tilde r_{j,t+1}$.
  Because $m_j$ is centered around the average firm ($\sum_{j=1}^N m_j = 0$),
  the weights satisfy $\sum_{j=1}^N k(x, m_j) = 0$.
\end{proposition}

The second term is the lesson that was intended.
The first adds up the recent returns of all firms, counting each according to
how closely the text resembles that firm's usual language.
The gate lease is written in the language of airlines, so it is credited with
what airlines have just earned.
Because language is measured around the average firm, the weights in this sum
add to zero, and a text scores well when it resembles recent winners more than
recent losers.
The first term is therefore a momentum signal, carried by language.
Even when recent winners and losers cancel ($\bar r_j = 0$), cross-firm
variation in $m_j$ still inflates $H$ and attenuates the score along the
signal direction $c$ relative to a model trained on demeaned news alone
($c^\top H^{-1} c \le c^\top (\Sigma_{\mathrm{val}}+\lambda I)^{-1} c$;
\Cref{app:proofs}), whereas for an arbitrary test text $x$ the inner product
$\langle x, H^{-1} c \rangle$ can move in either direction.

A firm can have a good six months for two reasons.
By \eqref{eq:probe-bilinear-apt},
\begin{equation}\label{eq:window-mean-return}
  \bar r_j = \langle B_j, \bar F \rangle + \bar e_j.
\end{equation}
The shocks may have favored the side on which it stands, and then the other
firms on that side did well too.
Or it may have had luck of its own.
Compare two windows that teach the same lesson about news and hold the
training firms' mean profiles $m_j$ and loadings $B_j$ fixed along with $H$,
$c$, and the test text $x$ (requiring day-specific news $v_{jt}$ to be
orthogonal to next-day factor shocks $F_{t+1}$).
The score of an unchanged text $x$ then moves by
\begin{equation}\label{eq:rolling-probe-rotation}
  \Delta\langle w, x \rangle
  = \frac{1}{N}\sum_{j=1}^N k(x, m_j)
  \bigl(\langle B_j, \Delta\bar F \rangle + \Delta\bar e_j\bigr).
\end{equation}
If training profiles $m_j$ also shift across windows while $H$ and $c$ stay
fixed, differencing \eqref{eq:rolling-probe-solution} retains an additional
weight-change term $N^{-1}\sum_{j=1}^N \Delta k(x, m_j)\,\bar r_j^{(1)}$
alongside the current-window weights $k^{(2)}(x, m_j^{(2)})$ multiplying
$\Delta\bar r_j$.
This is the change in the score of the gate lease, and nothing in it concerns
the lease.
Both parts shrink as the window grows, so a model trained on many years drifts
less than one trained on six months.
A score that follows winners may even make money, if the winners go on winning.
It is still wrong about the lease.

\subsection{Separating the news from the firm}\label{sec:separating-news-firm}

Equation~\eqref{eq:rolling-probe-solution} shows two places at which the drift
can be stopped.
The first is the text.
We can subtract from the news of each day the firm's usual language and train
the model on $v_{it}$ alone: subtracting the in-window mean removes the first
term of \eqref{eq:rolling-probe-solution} identically, while our causal
empirical test subtracts each firm's prior-year mean to avoid look-ahead,
removing persistent identity up to slow coverage drift.
The second is the return.
We can subtract $\langle B_i, F_{t+1} \rangle$ from each return and train the
model on what is left.
By \eqref{eq:window-mean-return}, this removes the part that the firm shares
with others and leaves its luck in place.

The first remedy is enough when the news of one day says nothing about the
common shocks of the next.
When the model is trained on the returns of the same day, that news also
describes the shock that moved the stock, and taking out the firm's usual
language no longer separates the two.

The second remedy requires us to know where each firm stands, and so does any
test that tells the two parts of \eqref{eq:window-mean-return} apart.
The returns of the window cannot supply this.
An airline that happened to do well on the days when oil rose would look like a
producer, and its luck would be recorded as exposure.
The exposures have to come from a source that does not share the luck of the
window.

\subsection{Risks that peers share}\label{sec:text-coordinates}

The news is such a source.
\citet{gawronsky_spatial_2027} use prior-year articles to give every firm a
portfolio of peers, and collect the weights of these portfolios in a
row-stochastic matrix $W = W_1^\flat$ (\Cref{sec:data}).
In their peer-adjustment equilibrium, each firm balances its standalone target
risk profile against the cost of diverging from its peers, settling near the
weighted average of its peer portfolio.
A risk that many firms share therefore shows up as low disagreement across
peers.

We turn this equilibrium condition around and use the peer graph $W$ to find
the shared risks.
Let $b \in \R^N$ be a list that gives every firm a position on one risk, and
measure peer disagreement by $\lVert (I - W)b \rVert_2^2 = b^\top (I - W)^\top
(I - W) b$, which adds up the squared gaps between each firm and the average of
its peers.
Choosing the $K$ lists with the least disagreement extracts a Laplacian
eigenmap of the directed peer graph \citep{belkin_niyogi_2003} under the
locally linear embedding criterion of \citet{roweis_saul_2000} and
\citet{saul_roweis_2003}:
\begin{equation}\label{eq:operator-modes}
  \widehat B
  \in \operatorname*{arg\,min}_{B^\top B = I_K,\; B^\top\mathbf{1} = 0}\,
  \lVert (I - W)B \rVert_F^2,
\end{equation}
where each column of $B$ is one coordinate list and the criterion sums their
squared peer disagreements.
The two constraints exclude degenerate answers: unit length and orthogonality
prevent scaling to zero or counting the same risk twice, while centering
($B^\top\mathbf{1} = 0$) removes the constant vector so every coordinate
separates firms into opposing sides.
We call the resulting $K$ coordinate portfolios Spectral Peer Factors (SPFs)
and set $K = 10$ as our primary rank (with $K = 5$ and full-spectrum checks in
\Cref{app:heldout-annual,app:rank-selection}).

Suppose that two producers are each other's only peers, and so are two airlines.
The list $(1, 1, -1, -1)/2$ sets producers against airlines.
Every firm agrees with its peer, and the disagreement is zero.
The list $(1, -1, 1, -1)/2$ sets one producer and one airline against the other
two.
Every firm now disagrees with its peer, and the disagreement is four.
The criterion picks the first list, which is the division that the price of oil
creates, without having seen a single return.

What the news cannot say is which side gains when oil rises.
Because any orthogonal rotation of the $K$ lists leaves total peer disagreement
unchanged, the coordinates do not come with canonical names and all within-year
tests are rotation invariant; when tracking factors across years, we simply
rotate each year's basis to align as closely as possible with the prior year's
basis using prior-year text alone (sequential orthogonal Procrustes alignment,
\Cref{app:proofs}).
With many groups of firms, one list may set producers against banks and another
airlines against carmakers.
Producers and airlines are still told apart, as long as they stand apart on one
of the lists.
Crucially, prior-year text supplies the predetermined factor-mimicking
portfolio weights rather than return-estimated betas: conceptually, daily
factor realizations are read from cross-sectional returns as
\begin{equation}\label{eq:conceptual-factor-returns}
  \widehat F_t = \widehat B^\top r_t,
\end{equation}
where $r_t$ collects the returns of all firms, so each factor is a long--short
portfolio holding firms in proportion to their peer-graph coordinates.
In our empirical tests (\Cref{sec:inference}), we orthogonalize $\widehat B$
against sector indicators and construct cross-sectional projection weights
$X(X^\top X)^{-1}$ on donor folds, so prior-year text supplies the
factor-mimicking portfolio weights, donor-fold returns supply the daily factor
realizations, and each held-out firm's own returns supply the OLS-fitted
loadings in \eqref{eq:heldout-ts-reg}.

The link between a return-free Laplacian eigenmap of the peer graph and latent
return exposures rests on how firms position themselves relative to peers:
\Cref{prop:psf-perturbation} provides the direct structural bridge from the
peer-adjustment equilibrium of \citet{gawronsky_spatial_2027} to our spectral
factor basis.

\begin{proposition}[Equilibrium peer coordination and subspace
  recovery]\label{prop:psf-perturbation}
  Let $Q \in \R^{N \times (N-1)}$ be an orthonormal basis for
  $\mathbf{1}^\perp$, let $1 \le K < N - 1$, let $P = \widehat B\widehat B^\top$
  project onto the $K$ columns of $\widehat B$ solving
  \eqref{eq:operator-modes},
  and let $\sigma = \sigma_{K+1}((I - W)Q) > 0$ be the disagreement of the list
  that would come next.
  For any centered exposure matrix $B \in \R^{N \times r}$
  ($B^\top\mathbf{1} = 0$),
  \begin{equation}\label{eq:psf-perturbation-bound}
    \lVert (I - P)B \rVert_F \le \frac{\lVert (I - W)B \rVert_F}{\sigma}.
  \end{equation}
  In the peer-adjustment equilibrium
  $B^{\mathrm{raw}} = (1 - \rho)\Xi^{\mathrm{raw}} + \rho W B^{\mathrm{raw}}$
  of \citet{gawronsky_spatial_2027}, centering gives
  $\lVert (I - W)B \rVert_F = (1 - \rho)\lVert \Xi - W B \rVert_F$, where $\Xi$,
  measured from the same cross-sectional average, holds the exposures firms
  would have chosen on their own.
\end{proposition}

Equation~\eqref{eq:psf-perturbation-bound} links the accuracy of the
return-free spectral basis directly to economic peer coordination.
Under the equilibrium of \citet{gawronsky_spatial_2027}, substituting
$\lVert (I - W)B \rVert_F = (1 - \rho)\lVert \Xi - W B \rVert_F$ shows that
the uncaptured exposure component $\lVert (I - P)B \rVert_F$ shrinks linearly
with $1 - \rho$ relative to the spectral gap $\sigma$: whenever peer alignment
is strong ($\rho$ near one), equilibrium exposures concentrate inside the
leading Laplacian eigenmap subspace.
Conversely, what the Spectral Peer Factors can miss are idiosyncratic or
uncoordinated risks on which firms diverge sharply from their peers.

\subsection{What returns can show}\label{sec:evaluating-variation-drift}

If peers agree on the risks that matter, the factors should work for firms that
were not used to form them.
In \Cref{sec:inference}, we leave out one fifth of the firms at a time, form
sector-neutral factors from the others, and ask how much they add to standard
factors in explaining the firms left out.
Almost any ten portfolios would add something, because stocks share movements
that standard factors do not measure.
We therefore compare the factors with portfolios formed at random, with topics
drawn from the same news, and with the average article of each firm.
And if businesses change slowly, factors formed from the news of a single year
should keep most of their value in later ones (\Cref{hyp:heldout}).

The scores of a sentiment model should follow the returns of these factors, and
should stop when either remedy is applied.
When scores and factors are built from the same firms, luck links them as well
as shared risk, because the same returns enter both.
We therefore also train the model on one half of the firms and form the factors
from the other.
Luck in one half says nothing about the other, so a link that survives comes
from shared risk.
It should be weaker, since each half carries luck that the other does not
(\Cref{hyp:probe}).

Nothing in the argument says that investors are paid for these risks.
One who holds both the producer and the airline has little exposure to oil, and
no reason to ask for a premium.
We expect the factors to explain how stocks move together and leave open what
they earn (\Cref{hyp:sdf}).
Finally, if the positions come from what the news says, they should capture
cross-firm covariance rather than own-firm variance, should not depend on the
size of the language model, and should survive when the model has read nothing
written after the news (\Cref{hyp:mechanism}).

\section{Data and Empirical Design}\label{sec:empirical-design}

\subsection{Data and news representations}\label{sec:data}

The equity universe comprises $\ppvalue{p2-roll-n-firms}$ large-cap
U.S.-listed equities (including 28 foreign Form~20-F ADRs) observed across
nine annual formation windows (2017--2025) and a balanced daily excess-return
panel of $\num[group-separator={,}]{\ppvalue{p2-roll-n-dates}}$ trading days
(\ppvalue{p2-roll-date-start} through \ppvalue{p2-roll-date-end},
  \num[group-separator={,}]{\fpeval{\ppvalue{p2-roll-n-firms}*\ppvalue{p2-roll-n-dates}}}
  firm-days, including
  \fpeval{\ppvalue{p2-ho-n-days-1926}-\ppvalue{p2-ho-n-days-1925}} exploratory
sessions in partial 2026).
A static retrospective snapshot of Yahoo Finance universe metadata partitions
the panel into $\ppvalue{p2-common-risk-n-sectors}$ broad sectors and
$\ppvalue{p2-common-risk-n-industries}$ finer operating industries (including
nine single-firm industries).
This liquid large-cap panel provides a demanding covariance benchmark in
which FF5+MOM and sector controls already absorb substantial comovement while
dense coverage supplies well-populated annual article distributions.

Financial news comes from the open CCFinance corpus
\citep{gawronsky_ccfinance_2026}, which reconstructs full articles from
immutable Common Crawl WARC captures to guard against silent live-site edits
($\num{88.4}\%$ of $26{,}897$ revisited URLs), with audited issuer linking
($\num{96.81}\%$ precision, $\num{81.81}\%$ F1,
$\kappa=\num{0.881}\text{--}\num{0.935}$).
Each firm enters formation year $Y\in\{2017,\dots,2025\}$ with
$M=\ppvalue{p2-ho-max-articles}$ calendar-year $Y$ articles sampled
deterministically prior to any year-$(Y+1)$ return (frozen 2022 totals
  $\num[group-separator={,}]{\ppvalue{p2-ho-ref-total-articles}}$ articles;
  median raw count $\ppvalue{p2-ho-ref-med-raw}$, range
  $\ppvalue{p2-ho-ref-min-raw}$--$\ppvalue{p2-ho-ref-max-raw}$; sampling and
upstream pool details appear in \Cref{app:proofs}).
Drawing $M=\ppvalue{p2-ho-max-articles}$ articles per single-year pool samples
roughly 30\% of the annual archive (more than double the 12\% ten-year sampling
fraction in \citealp{gawronsky_continuous_2026}) and feeds a row-normalized
barycentric peer operator whose spectral modes avoid the sparse-cloud
attenuation seen in standalone ten-year pairwise transport
\citep{gawronsky_spatial_2027}.

Each sampled article is encoded as a unit-normalized $4{,}096$-dimensional
Qwen3-Embedding-8B vector $x_{i,m} \in S^{d-1}$ \citep{qwen3_embedding_2025},
with spherical geodesic distance
$d_g(x,y) = 2\arcsin(\lVert x - y \rVert_2 / 2) = \arccos\langle x, y \rangle$.
Following \citet{gawronsky_continuous_2026,gawronsky_spatial_2027}, for each
ordered pair $i \neq j$ we match the $M$ calendar-year $Y$ articles bijectively
under deterministic tie-breaking,
\begin{equation}\label{eq:peer-ot-plan}
  \pi_{ij}^*(Y)
  \in \operatorname*{arg\,min}_{\pi \in \mathcal{A}_M}
  \frac{1}{M}\sum_{m=1}^{M} d_g\!\left(x_{i,m}, x_{j,\pi(m)}\right),
  \qquad
  y_{j\to i,m}(Y) := x_{j,\pi_{ij}^*(Y)(m)},
\end{equation}
and choose leave-one-out simplex weights
$w_i(Y) \in \Delta_{-i} = \{w \in \mathbb{R}_{\ge 0}^N : w_i =
0,\ \sum_{j \neq i} w_j = 1\}$
minimizing average Euclidean reconstruction distance:
\begin{equation}\label{eq:peer-simplex-weights}
  w_i(Y)
  \in \operatorname*{arg\,min}_{w \in \Delta_{-i}}
  \frac{1}{M}\sum_{m=1}^{M}
  \Bigl\lVert x_{i,m} - \sum_{j \neq i} w_j\, y_{j\to i,m}(Y) \Bigr\rVert_2.
\end{equation}
Stacking $w_i(Y)^\top$ produces the directed barycentric peer matrix
$W_1^\flat(Y)$, whose leading Laplacian eigenmap modes
\eqref{eq:operator-modes} define $B_{10}(Y)$ and $B_5(Y)$.
On the exact same annual article samples, an unregularized 32-topic batch LDA
model yields the lexical benchmarks $T_K(Y)$ and $T_{31}(Y)$, while
unit-normalized firm mean embeddings yield $C_K(Y)$ (solver tolerances,
  vocabulary size, and replication-seed details are collected in
\Cref{app:proofs}).

To avoid timing ambiguity, we keep publication dates, archive capture dates,
encoder pretraining cutoffs, formation cutoffs, and evaluation horizons
strictly distinct.
Calendar-date article publication alone governs annual formation cuts
$t_0(Y)$ ($t_0(2017)$ fixed, $t_0(2022)$ ladder), distinct from later Common
Crawl capture dates and from encoder pretraining cutoffs: contrastive encoders
such as Qwen3-Embedding-8B carry retrospective pretraining cutoffs, whereas
each ChronoBERT-$Y$ checkpoint ($Y\in\{2017,\dots,2024\}$) is pretrained only
through December~31 of year $Y$ and controlled causal/masked language models
stop before 2023.
Because Qwen3-Embedding-8B and all ChronoBERT vintages were publicly released
in 2025 \citep{qwen3_embedding_2025,he_chronobert_2025}, ChronoBERT audits
pretraining-text chronology rather than real-time availability during
2018--2024.
Estimation windows likewise stay separated by task---evaluation-year returns in
\eqref{eq:heldout-ts-reg}, trailing 252-day windows for FF5+MOM
residualization, trailing 126-day windows for rolling probes, and
prior-year-end weights for tradeable portfolios---across four evaluation
horizons: complete post-anchor years 2019--2025
(\num[group-separator={,}]{\ppvalue{p2-ho-n-days-1925}} sessions) for
persistence and sector benchmarks, the full 2018--2026 panel (including partial
2026), 2023--2026 (\ppvalue{p2-common-risk-dates} sessions) for the frozen-2022
ladder, and 2018--2025 (\num[group-separator={,}]{\ppvalue{p2-pit-n-dates}}
sessions) for the eight-year ChronoBERT audit.

\subsection{Empirical specification and
inference}\label{sec:inference}\label{sec:diagnostics}

To measure common variation without a firm's own return entering its
explanatory factor, we partition the $N$ firms into
$G=\ppvalue{p2-ho-n-folds}$ sector-balanced folds
$\mathcal{G}_1,\dots,\mathcal{G}_G$.
For fold $g$ and evaluation year $Y$ (sessions $\mathcal{T}_Y$), let
$\mathcal{I}_{-g}$ be donor firms outside fold $g$, let
$M_{S,-g}=I-S_{-g}(S_{-g}^\top S_{-g})^{-1}S_{-g}^\top$ annihilate sectors
and the constant among donors, and let $X_{Z,-g}=M_{S,-g}Z_{-g}(Y-1)$ be
sector-residualized prior-year coordinates for $Z\in\{B_K,T_K,C_K\}$ (using
$Z_{-g}(2017)$ in the fixed-2017 specification).
Whenever every sector is populated in $\mathcal{I}_{-g}$ and $X_{Z,-g}$ retains
full column rank $K$ (verified across all donor folds and years in
  \Cref{sec:explainability-results}, else solved via Moore--Penrose
pseudoinverse), the zero-cost, sector-neutral donor portfolio weights formed at
$t_0(Y-1)$ and held-out daily factor returns for $i\in\mathcal{G}_g$ are
\begin{align}
  H_{Z,-g}(Y-1)
  &= X_{Z,-g}\!\left(X_{Z,-g}^\top X_{Z,-g}\right)^{-1},
  \label{eq:heldout-weights} \\
  f_{Z,t}^{(-g)}
  &= H_{Z,-g}(Y-1)^\top r^e_{-g,t},
  \label{eq:heldout-factors}
\end{align}
satisfying $S_{-g}^\top H_{Z,-g}=0$, $\mathbf{1}^\top H_{Z,-g}=0$, and
$H_{Z,-g}^\top X_{Z,-g}=I_K$ with zero returns from fold $g$ or year
$Y$ in the weights.
For each held-out firm $i\in\mathcal{G}_g$, we estimate
\begin{equation}\label{eq:heldout-ts-reg}
  r^e_{i,t} = \alpha_{i,Y} + \beta_{i,Y}^\top g_t + \gamma_{i,Y}^\top
  f_{Z,t}^{(-g)} + \varepsilon_{i,t},
  \qquad t\in\mathcal{T}_Y,
\end{equation}
with daily FF5+MOM returns $g_t$
\citep{fama_french_five_factor_2015,carhart_persistence_1997}, aggregating
adjusted $R^2$ weighted by annual trading days $T_Y$.
The three inputs play distinct roles: prior-year text supplies frozen
factor-mimicking portfolio weights $H_{Z,-g}$, donor-fold evaluation-year
returns $r^e_{-g,t}$ supply contemporaneous factor realizations
$f_{Z,t}^{(-g)}$, and each held-out firm's own evaluation-year returns
$r^e_{i,t}$ supply OLS-fitted loadings
$(\widehat\alpha_{i,Y},\widehat\beta_{i,Y},\widehat\gamma_{i,Y})$.
Accordingly, ``held-out'' denotes a contemporaneous explanatory comparison free
of mechanical return self-inclusion rather than an out-of-time return forecast.
Within-year adjusted $R^2$ is invariant to orthogonal rotations
$\Omega_Y\in\mathcal{O}(K)$, and because $H_{Z,-g}^\top X_{Z,-g}=I_K$,
native-unit loadings $\widehat\gamma_{i,Y}$ share units with $X_{Z,i}(Y-1)$.

For multi-year pricing and attribution tests, we construct full-universe
portfolios from the sector-neutralized annual bases
$\widetilde Z_{\perp,Y-1}=M_S\widetilde Z(Y-1)$, where each year's basis is
rotated orthogonally onto the prior year's basis using prior-year text alone so
that factor labels remain consistent over time without using returns
(sequential Procrustes alignment; \Cref{app:proofs}).
Assuming full column rank $K$ (else using the Moore--Penrose pseudoinverse),
the predetermined zero-cost, sector-neutral factor-mimicking weights and daily
returns held across year $Y$ are
\begin{equation}\label{eq:tradeable-weights}
  W^{\mathrm{port}}_{Y-1}
  = \widetilde Z_{\perp,Y-1}\!\left(\widetilde Z_{\perp,Y-1}^\top \widetilde
  Z_{\perp,Y-1}\right)^{-1},
  \qquad
  f^{\mathrm{port}}_t = \left(W^{\mathrm{port}}_{Y_t-1}\right)^\top r^e_t.
\end{equation}
For turnover, volatility, and tradeable spanning tests, each annual column of
\eqref{eq:tradeable-weights} is scaled to \$1 long and \$1 short ($L^1$ gross
normalization), while multi-year macro regressions, pooled firm-level tests,
and held-out attribution use unnormalized native-unit factors so multi-year
inference stays globally $\mathcal{O}(K)$-invariant
(\Cref{prop:procrustes-invariance}).

Our framework and predetermined text representations yield four falsifiable
hypotheses.

\begin{hypothesis}[Held-out common variation and structural
  persistence]\label{hyp:heldout}
  Predetermined prior-year SPF portfolios explain more held-out contemporaneous
  return variation beyond FF5+MOM than matched random portfolios, lexical
  topics, or mean-embedding PCA, and a single basis fixed from 2017 news
  maintains a persistent level advantage over competing annually updated text
  bases through 2025.
\end{hypothesis}

Our primary Fixed-2017 versus Annual Rolling comparison evaluates complete
post-anchor years 2019--2025, holding annual target weights constant under the
fixed-2017 specification.
On the same five-fold partition, we benchmark annually updated $B_{10}(Y-1)$
against donor-fold equal-weighted portfolios across all
\ppvalue{p2-bench-n-sectors} sectors (alone and jointly with $B_{10}$) and
against graph ablations that damp, symmetrize, or drop weights from
$W_1^\flat$.
Because standard date bootstraps bias nested adjusted $R^2$ differences upward
when duplicate dates shrink effective degrees of freedom unequally, we evaluate
contrasts in \eqref{eq:heldout-ts-reg} using analytical cross-firm
influence-function stationary block-bootstrap CIs ($L=21$ trading days) paired
with restricted-null wild-bootstrap $p$-values for nested models and
Benjamini--Hochberg 5\% firm-level wild-bootstrap tests (resampling tuning
details appear in \Cref{app:proofs}).

\begin{hypothesis}[Rolling-probe score rotation and firm-identity
  confounding]\label{hyp:probe}
  Six-month shifts in rolling return-trained sentiment scores co-move with
  trailing SPF return shifts beyond FF5+MOM and sectors even on unchanged firm
  text profiles; subtracting prior-year firm mean embeddings or SPF returns
  removes this drift, while disjoint 50/50 firm splits separate pure cross-firm
  factor chasing from own-firm return overlap.
\end{hypothesis}

Following \citet{chen_expected_2026} and
\citet[Section~7.4]{lopezlira_chatgpt_2026}, we retrain next-day ridge probes
every 21 trading days on rolling 126-day windows with chronological internal
validation for regularization strength (logistic classifiers, same-day
reactions, and expanding-window comparisons appear in \Cref{app:probe-full}).
Across \ppvalue{p2-probe-mech-t1-n-pairs} successive six-month changes, we
compute the signed partial correlation between score shifts and trailing
annually updated SPF return shifts beyond FF5+MOM and sectors, holding firm
profiles fixed at start- and end-of-pair anchors so only probe weights move and
testing paired attenuation differences directly rather than comparing
significance thresholds.

To distinguish cross-firm factor chasing from own-firm return overlap and
half-sample size, we evaluate our primary 50/50 disjoint-return split alongside
the average across \ppvalue{p2-probe-mech-t1-ms-n-splits} sector-stratified
partitions paired with matched-size 50-firm overlapping probes, averaging
across split directions and partitions within each date before bootstrapping
across dates.
Because \ppvalue{p2-probe-mech-t1-n-pairs} six-month pairs is a small time
series, we pair two-sided stationary block-bootstrap tests ($p_{\mathrm{boot}}$)
and one-sided within-sector permutation nulls ($p_{\mathrm{perm}}$) with
small-sample studentized stationary block-bootstrap inference
($p_{\mathrm{stud}}$); implementation checks on sector controls, fixed ridge
penalties, and no-news coverage weighting appear in \Cref{app:probe-full}.

\begin{hypothesis}[Cross-firm covariance recovery versus unconditional
  pricing]\label{hyp:sdf}
  Predetermined zero-cost, sector-neutral SPF portfolios capture off-diagonal
  cross-firm return covariance and compress residual factor concentration
  beyond standard factors and sectors, while testing whether these shared risk
  axes earn unconditional pricing premia.
\end{hypothesis}

As a complementary check on cross-firm comovement, we run daily cross-sectional
regressions on prior-window FF5+MOM-residualized daily excess returns
$y_{it}=r^e_{it}-\widehat\alpha_{i,t-1}^{\,\mathrm{FF}}-(\widehat\beta_{i,t-1}^{\,\mathrm{FF}})^\top
g_t$ with annual firm and date fixed effects and a control block $R_Y$
satisfying $\mathbf{1}_N\in\operatorname{col}(R_Y)$ (absorbing date fixed
effects alongside sectors, 35 operating industries, or baseline text).
Let $P_{R_Y}=R_Y R_Y^+$ and $M_{R_Y}=I_N-P_{R_Y}$, let
$Q_{\mathrm{add},Y}\in\mathbb{R}^{N\times k_Y}$ be an orthonormal basis for
$\operatorname{col}(M_{R_Y}Z_Y)$ with
$P_{\mathrm{add},Y}=Q_{\mathrm{add},Y}Q_{\mathrm{add},Y}^\top$, and write
$\widehat\Sigma_Y=T_Y^{-1}\widetilde Y_{\mathcal{T}_Y}^\top \widetilde
Y_{\mathcal{T}_Y}=D(\widehat\Sigma_Y)+O(\widehat\Sigma_Y)$ and
$\widehat\Sigma_{R,Y}=M_{R_Y}\widehat\Sigma_Y M_{R_Y}$ for the year-$Y$
firm-demeaned and control-residualized covariance matrices over $T_Y$ trading
sessions.
Splitting $\widehat\Sigma_Y$ into diagonal variances $D(\widehat\Sigma_Y)$ and
off-diagonal cross-firm covariances $O(\widehat\Sigma_Y)$ yields the exact
partial $R^2$ decomposition:
\begin{equation}\label{eq:cov-decomposition}
  R^2_{Z\mid R,\mathrm{FE}}
  =
  \underbrace{
    \frac{\sum_Y T_Y \operatorname{tr}\!\left(P_{\mathrm{add},Y}
    D(\widehat\Sigma_Y)\right)}
    {\sum_Y T_Y \operatorname{tr}(\widehat\Sigma_{R,Y})}
  }_{\mathrm{Diag}_{Z\mid R}\text{ (individual variances)}}
  +
  \underbrace{
    \frac{\sum_Y T_Y \operatorname{tr}\!\left(P_{\mathrm{add},Y}
    O(\widehat\Sigma_Y)\right)}
    {\sum_Y T_Y \operatorname{tr}(\widehat\Sigma_{R,Y})}
  }_{\mathrm{Cov}_{Z\mid R}\text{ (cross-firm covariance)}}.
\end{equation}

\begin{proposition}[Variance--covariance decomposition and negative
  control-projection null]\label{prop:cov-decomp}
  Suppose $\mathbf{1}_N\in\operatorname{col}(R_Y)$ with rank $p_Y<N$,
  $\operatorname{tr}(\widehat\Sigma_{R,Y})>0$ in each evaluation year $Y$, and
  $\operatorname{col}(Q_{\mathrm{add},Y})\subseteq\operatorname{col}(M_{R_Y})$
  with rank $1\le k_Y\le N-p_Y$.
  Then: (i) identity \eqref{eq:cov-decomposition} holds exactly, and both
  $\mathrm{Diag}_{Z\mid R}$ and $\mathrm{Cov}_{Z\mid R}$ depend on $Z_Y$ solely
  through $\operatorname{col}(M_{R_Y}Z_Y)$; and (ii) if $P_{\mathrm{add},Y}$ is
  Haar-uniform over rank-$k_Y$ orthogonal projectors inside
  $\operatorname{col}(M_{R_Y})$, then
  $\mathbb{E}_{\mathrm{Haar}}[R^2_{Z\mid R,Y}]=k_Y/(N-p_Y)$ and
  \[
    \mathbb{E}_{\mathrm{Haar}}[\mathrm{Cov}_{Z\mid R,Y}]
    = -\frac{k_Y}{N-p_Y}\,
    \frac{\operatorname{tr}(P_{R_Y}O(\widehat\Sigma_Y))}
    {\operatorname{tr}(\widehat\Sigma_{R,Y})},
  \]
  which is strictly negative whenever
  $\operatorname{tr}(P_{R_Y}O(\widehat\Sigma_Y))>0$.
  Moreover, enlarging controls from $R_1$ to $R_2$ with
  $\mathbf{1}_N\in\operatorname{col}(R_1)\subset\operatorname{col}(R_2)$ and
  $\operatorname{tr}(P_{R_1}O(\widehat\Sigma_Y))\ge 0$,
  $\operatorname{tr}((P_{R_2}-P_{R_1})O(\widehat\Sigma_Y))\ge 0$ at fixed added
  rank $k$ weakly lowers the expected covariance share (proof in
  \Cref{app:proofs}).
\end{proposition}

We calibrate \eqref{eq:cov-decomposition} against
$\ppvalue{p2-common-risk-null-draws}$ re-orthogonalized within-group
permutations and $\ppvalue{p2-common-risk-boot-draws}$ paired stationary block
bootstraps \citep{politis_stationary_1994} with expected block length
$\ppvalue{p2-common-risk-block-days}$ days.
Tradeable SDF spanning combines exact \citet{gibbons_test_1989} $F$-tests and
\citet{barillas_which_2017} $\Delta\mathrm{SR}^2$ with
\citet{mackinlay_richardson_1991} GMM-HAC, block-wild bootstrap GRS,
Shanken-corrected \citet{fama_macbeth_1973} regressions, expanding
\citet{ledoit_wolf_2004} tangency portfolios tested via
\citet{ledoit_robust_2008}, and
\citet{chamberlain_rothschild_1983}/\citet{bai_ng_2002} residual factor audits.

\begin{hypothesis}[Optimal-transport peer geometry and pretraining
  chronology]\label{hyp:mechanism}
  Cross-firm covariance recovery reflects optimal-transport peer geometry on
  contrastive spherical embeddings rather than encoder parameter scale,
  pretraining-date look-ahead, or explicit price-recap articles.
\end{hypothesis}

Before inspecting returns, letting $M_{X,T}$ project onto
$\operatorname{col}([\mathbf{1}, S, T_{10}])^\perp$, we test whether
topic-conditional operator distance $d_{\mathrm{op}\mid
S,T}(i,j)=\lVert(M_{X,T}B_{10})_i-(M_{X,T}B_{10})_j\rVert_2$ separates 35
operating industries among same-sector pairs on frozen 2022 news via
within-sector permutation AUROC.
Rank selection across $K=1,\dots,30$ is audited in \Cref{app:rank-selection}.
To test \Cref{hyp:mechanism}, we compare 17 encoder, Matryoshka compression
\citep{kusupati_matryoshka_2022}, transport-geometry, and pretraining
specifications on frozen 2022 news (including BGE-large-v1.5,
  \citealp{xiao_cpack_2023}; ChronoBERT-2022, \citealp{he_chronobert_2025};
  geodesic energy distance $\mathcal{E}_g$; lexical TF--IDF $W_{1,g}$; and
pre-2023 language models), paired with an eight-year vintage-matched
ChronoBERT audit and a price-recap exclusion check
(\Cref{tab:p2-core-diagnostics-summary} in \Cref{app:p2-core-diag}; full
exhibits in \Cref{app:pit,app:frozen2022,app:validity}).

\section{Empirical Results}\label{sec:results}

\subsection{Semantic exposures and persistent return
comovement}\label{sec:explainability-results}

\begin{figure}[htbp]
  \centering
  \import{images/}{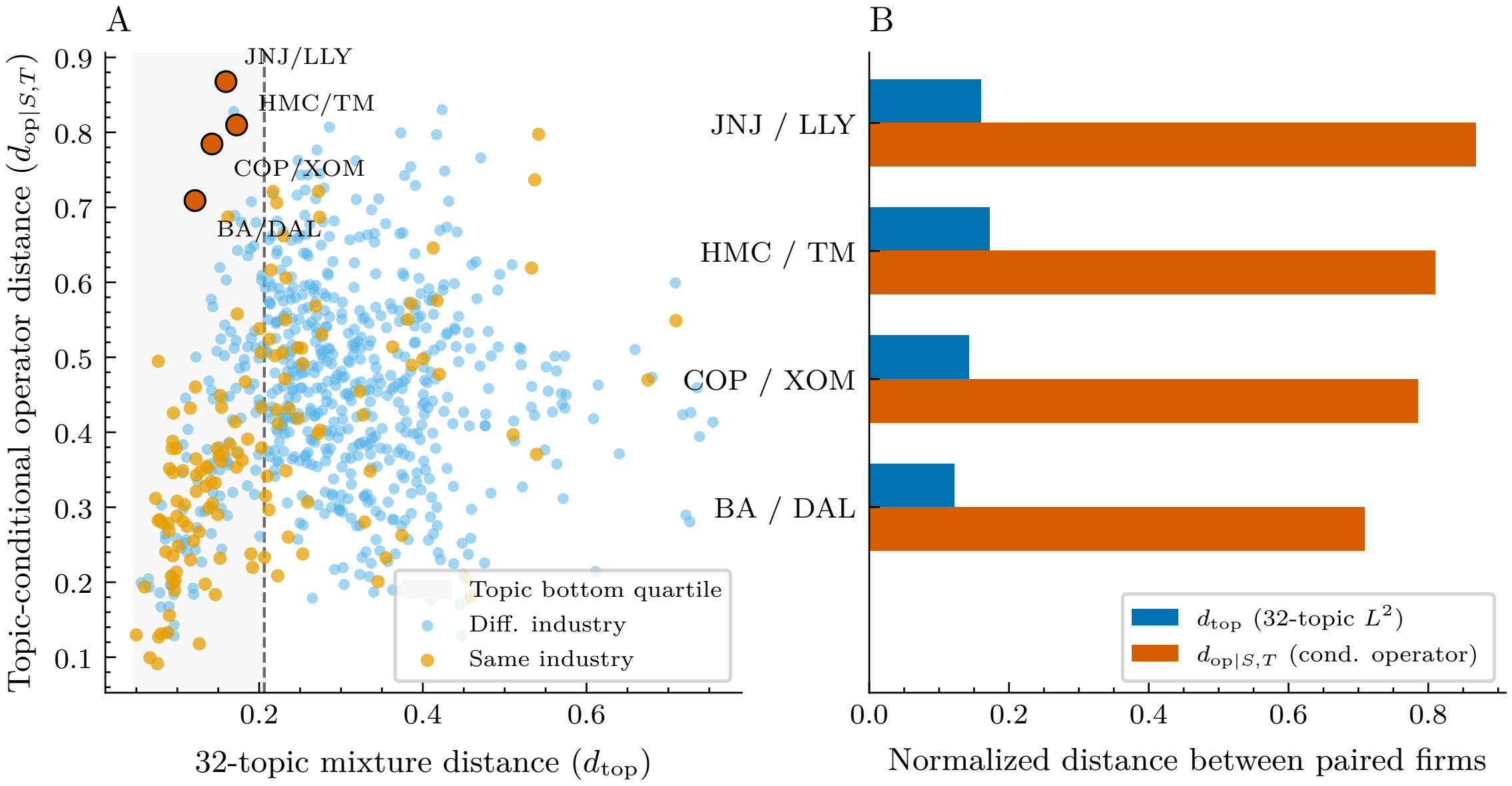}
  \caption[Return-blind within-sector pair separation (frozen
  2022)]{Return-blind separation of $\ppvalue{p2-pairs-within-count}$
    within-sector pairs (frozen 2022, $K=10$). Panel~A plots topic-conditional
    operator distance $d_{\mathrm{op}\mid S,T}$ against 32-topic distance
    $d_{\mathrm{top}}$ by 35-level industry match; Panel~B compares
    $d_{\mathrm{top}}$ and $d_{\mathrm{op}\mid S,T}$ for four
  topic-similar pairs.}
  \label{fig:p2-pair-separation}
\end{figure}

Ten factor portfolios extracted solely from prior-year news separate operating
industries without return supervision, outperform lexical topic factors in
held-out return explanation every year, and retain a persistent level advantage
over competing annually updated text bases even when frozen in 2017.
Before inspecting returns, \Cref{fig:p2-pair-separation} evaluates the
unsupervised peer representation on frozen 2022 news
($\num[group-separator={,}]{\ppvalue{p2-ho-ref-total-articles}}$ articles
across $\ppvalue{p2-roll-n-firms}$ firms).
Across all $\ppvalue{p2-pairs-within-count}$ same-sector pairs,
topic-conditional operator distance $d_{\mathrm{op}\mid S,T}$ separates firms
in different 35-level operating industries without return supervision: mean
distance is $\ppvalue{p2-pairs-ind-diff-dist}$ across different industries
versus $\ppvalue{p2-pairs-ind-same-dist}$ within the same industry
($\text{AUROC}=\ppvalue{p2-pairs-ind-auroc}$
  vs.\ $\ppvalue{p2-pairs-ind-auroc-null}$ permutation null,
$p=\ppvalue{p2-pairs-ind-auroc-p}$).
Restricting to the $\ppvalue{p2-pairs-q25-count}$ most topic-similar pairs
yields nearly identical discrimination
($\text{AUROC}=\ppvalue{p2-pairs-q25-auroc}$,
$p=\ppvalue{p2-pairs-q25-auroc-p}$).

The four highlighted pairs illustrate how optimal-transport peer weights
separate distinct economic peer neighborhoods within shared news topics.
In Energy, \texttt{COP} and \texttt{XOM} sit in the bottom quartile of topic
distance under topic~T6, yet peer weights separate upstream exploration from
integrated supermajors \texttt{CVX} and \texttt{SHEL}.
In Industrials, \texttt{BA} and \texttt{DAL} share aviation topic~T29,
whereas peer weights link Boeing to defense prime \texttt{LMT} and place
Delta alongside passenger airlines \texttt{AAL} and \texttt{UAL}; within
identical industries, \texttt{JNJ} versus \texttt{LLY} and \texttt{HMC}
versus \texttt{TM} similarly separate distinct peer neighborhoods.
Ordering the ten lowest-cost modes by $\lambda_k^{\mathrm{op}}$
(\Cref{tab:p2-mode-spectrum} in \Cref{app:frozen2022}) reveals a two-tier
hierarchy: modes 1--5
align with coarse sectors and Fama--French styles, while modes 6--10 isolate
cross-sector exposures including Indian ADRs, automakers versus airlines,
global mining and Chinese e-commerce, and payment networks.

To test \Cref{hyp:heldout}, \Cref{tab:heldout-fixed-vs-rolling} applies our
five-fold held-out design \eqref{eq:heldout-ts-reg}---a contemporaneous,
non-forecast comparison (\Cref{sec:inference})---across complete post-anchor
years 2019--2025 (\num[group-separator={,}]{\ppvalue{p2-ho-n-days-1925}}
sessions), comparing a frozen 2017 basis (unchanged annual target weights)
against annually updated bases across $T_{10}$, $C_{10}$, and $B_{10}$.

\IfFileExists{generated/heldout_fixed_vs_rolling.tex}{
  % AUTO-GENERATED by render-paper2-heldout-loadings; edit the producer, not this file.
\begin{table}[htbp]
\centering\footnotesize
\setlength{\tabcolsep}{4pt}
\caption[Five-fold held-out adjusted $R^2$: fixed 2017 vs.\ annual text bases (2019--2025, $K=10$)]{Five-fold held-out adjusted $R^2$: fixed 2017 vs.\ annually updated text bases across complete post-anchor years (2019--2025, $K=10$). Prior-year text supplies exposures, donor-fold returns supply factor returns, and held-out returns supply fitted loadings (same-day explanatory comparison, not a forecast). Retained is the unrounded ratio of Fixed $\Delta$ to Annual $\Delta$ over FF5+MOM. The Haar-random null averages $B=999$ random centered orthonormal bases ($K=10$).}
\label{tab:heldout-fixed-vs-rolling}
\resizebox{\linewidth}{!}{%
\begin{tabular}{lrrrrr}
\toprule
Specification & Fixed 2017 (\%) & Annual (\%) & Fixed $\Delta$ (pp) & Ann.--Fix (pp) & Retained \\
\midrule
\multicolumn{6}{l}{\emph{Panel A: Held-out adjusted $R^2$ (complete post-anchor years 2019--2025, 1,760 days, $K=10$)}} \\
FF5 + MOM (reference) & 40.21 & 40.21 & -- & -- & -- \\
FF5 + MOM + Haar-random ($K=10$ null) & 43.60 & 43.59 & $+$3.40 & $-$0.01 & -- \\
FF5 + MOM + Topics ($T_{10}$) & 44.89 & 44.84 & $+$4.68 & $-$0.05 & 101.0\% \\
FF5 + MOM + Mean-Embedding PCA & 45.13 & 45.27 & $+$4.93 & $+$0.14 & 97.3\% \\
\textbf{FF5 + MOM + SPFs ($B_{10}$)} & \textbf{45.86} & \textbf{45.99} & \textbf{$+$5.65} & $+$0.13 & \textbf{97.7\%} \\
\addlinespace
\multicolumn{6}{l}{\emph{Panel B: Paired held-out contrasts (2019--2025, daily-envelope IF $L=21$ block bootstrap)}} \\
\emph{Contrast} & \emph{Est. (pp)} & \emph{95\% CI (pp)} & \emph{Years $>0$} & \emph{$p$-value} & \emph{Wild $p$} \\
Fixed 2017 SPFs minus Reference & $+$5.65 & [5.02, 6.22] & 7/7 & 0.001 & 0.001 \\
Annual Rolling SPFs minus Reference & $+$5.79 & [5.13, 6.36] & 7/7 & 0.001 & 0.001 \\
Fixed 2017 SPFs minus Fixed Topics & $+$0.97 & [0.77, 1.17] & 7/7 & 0.001 & -- \\
Fixed 2017 SPFs minus Annual Topics & $+$1.02 & [0.78, 1.25] & 7/7 & 0.001 & -- \\
Fixed 2017 SPFs minus Annual Mean-Emb. PCA & $+$0.59 & [0.38, 0.78] & 7/7 & 0.001 & -- \\
Annual Rolling SPFs minus Fixed 2017 SPFs & $+$0.13 & [$-$0.02, 0.29] & 5/7 & 0.087 & -- \\
\bottomrule
\end{tabular}%
}
\end{table}

}{}

The decisive result in \Cref{tab:heldout-fixed-vs-rolling} is the persistent
level advantage of fixed 2017 Spectral Peer Factors.
Relative to FF5+MOM (\ppvalue{p2-ho-1925-ref-pct}\%), ten portfolios fixed once
from 2017 news raise held-out adjusted $R^2$ to
\ppvalue{p2-ho-1925-fix-psf-pct}\%, a gain of
$+\ppvalue{p2-ho-1925-fix-psf-gain-pp}$ percentage points
($p=\ppvalue{p2-ho-1925-haar-p}$).
Because ten random portfolios alone lift fit to
\ppvalue{p2-ho-1925-fix-haar-pct}\%, the proper benchmark is the excess above
that Haar-random floor: fixed 2017 SPFs add
$+\ppvalue{p2-ho-1925-psf-minus-haar-pp}$ percentage points above random,
compared with
$+\num[round-mode=places,round-precision=2]{\fpeval{\ppvalue{p2-ho-1925-fix-top-pct}-\ppvalue{p2-ho-1925-fix-haar-pct}}}$
percentage points for fixed topics and
$+\num[round-mode=places,round-precision=2]{\fpeval{\ppvalue{p2-ho-1925-fix-me-pct}-\ppvalue{p2-ho-1925-fix-haar-pct}}}$
percentage points for fixed mean-embedding PCA.
Without re-estimation after 2017, frozen SPFs still outperform annually updated
topics (\ppvalue{p2-ho-1925-roll-top-pct}\%) by
$+\ppvalue{p2-ho-1925-fix-psf-minus-roll-top-pp}$ percentage points and
annually updated mean-embedding PCA (\ppvalue{p2-ho-1925-roll-me-pct}\%) by
$+\ppvalue{p2-ho-1925-fix-psf-minus-roll-me-pp}$ percentage points (95\% CI
$[0.38, 0.78]$, Panel~B).

By contrast, raw retention percentages across \Cref{tab:heldout-fixed-vs-rolling}
do not discriminate between text representations.
Fixed 2017 SPFs retain \ppvalue{p2-ho-1925-fix-psf-retention-pct}\% of the
annually updated SPF gain (annual updating adds only
  $+\ppnum[2]{p2-ho-1925-roll-minus-fix-psf-pp}$ percentage points,
  $p=\ppvalue{p2-ho-1925-roll-minus-fix-psf-p}$, while generating
\ppvalue{p2-sdf-op-turnover-pct}\% annual one-way turnover), yet fixed topics
retain
\num[round-mode=places,round-precision=0]{\fpeval{(\ppvalue{p2-ho-1925-fix-top-pct}-\ppvalue{p2-ho-1925-ref-pct})/(\ppvalue{p2-ho-1925-roll-top-pct}-\ppvalue{p2-ho-1925-ref-pct})*100}}\%
and random portfolios retain
\num[round-mode=places,round-precision=0]{\fpeval{(\ppvalue{p2-ho-1925-fix-haar-pct}-\ppvalue{p2-ho-1925-ref-pct})/(\ppvalue{p2-ho-1925-roll-haar-pct}-\ppvalue{p2-ho-1925-ref-pct})*100}}\%.
High raw retention therefore shows how little annual re-estimation adds across
all ten-factor text bases rather than separating methods; what separates SPFs
is their sustained level advantage above random and competing text bases.
Holding each firm's factor loadings $\gamma_i$ constant across all
\num[group-separator={,}]{\ppvalue{p2-ho-n-days-1925}} sessions without annual
OLS refitting reinforces this stability, with fixed 2017 SPFs reaching
\ppvalue{p2-ho-pool-1925-fix-psf-pct}\% versus
\ppvalue{p2-ho-pool-1925-roll-psf-pct}\% for annually updated SPFs
($p=\ppvalue{p2-ho-pool-1925-roll-minus-fix-p}$); at $K=5$, annual SPF updating
does yield a significant positive gain (\Cref{app:heldout-annual}).

Separate benchmarks on the same five-fold partition confirm that these level
gains come from directed, weighted within-sector peer transport.
Donor-fold equal-weighted portfolios across all \ppvalue{p2-bench-n-sectors}
sectors reach \ppvalue{p2-bench-1925-sec-ew-pct}\% held-out adjusted $R^2$, and
adding sector-neutral $B_{10}(Y-1)$ lifts fit to
\ppvalue{p2-bench-1925-sec-plus-b-iw-pct}\%---a net excess of
$+\ppvalue{p2-bench-1925-b-iw-over-sec-haar-pp}$ percentage points above matched
random sector-neutral portfolios ($p=\ppvalue{p2-bench-1925-sec-haar-p}$).
Graph ablations confirm that directed continuous weights matter: damping to
$(I-\num{0.5}W_1^\flat)Q$ matches this fit
(\ppvalue{p2-bench-1925-b-rho05-pct}\%), whereas symmetrizing $W_1^\flat$ or
discarding weights to binary support reduces fit by
\ppvalue{p2-bench-1925-iw-minus-sym-pp} and
\ppvalue{p2-bench-1925-iw-minus-unw-pp} percentage points.
Across all \ppvalue{p2-bench-donor-n-year-folds} donor year-folds,
sector-residualized $B_{10}$ maintains full column rank
\ppvalue{p2-bench-donor-min-rank} with bounded conditioning
(\Cref{app:heldout-annual}).

Across the full 2018--2026 panel (\Cref{app:heldout-annual}), annually updated
SPFs reach \ppvalue{p2-ho-full-psf-pct}\% held-out adjusted $R^2$ versus
\ppvalue{p2-ho-full-top-pct}\% for topics and \ppvalue{p2-ho-full-me-pct}\% for
mean embeddings, outperforming topics in all nine years
($+\ppvalue{p2-ho-full-psf-minus-top-pp}$ percentage points overall).
Calibrated firm-level wild-bootstrap tests identify significant joint SPF
loadings for \ppvalue{p2-ho-firm-pooled-fdr05} of \ppvalue{p2-roll-n-firms}
firms pooled, and fitted held-out loadings $\widehat\gamma_{i,Y}$ correlate
positively with prior-year text coordinates $X_{B,i}(Y-1)$ in all
\ppvalue{p2-ho-beta-pos-count}/\ppvalue{p2-ho-beta-tot-count} mode-years (mean
$r=\ppvalue{p2-ho-beta-mean-r}$).
Rank diagnostics (\Cref{app:rank-selection}) verify that SPFs beat topics, mean
embeddings, and placebos across $K=1,\dots,30$, with eigengaps and
year-to-year subspace stability clustering near $K=10$.

The daily cross-sectional decomposition \eqref{eq:cov-decomposition} confirms
that these gains represent cross-firm covariance rather than own-firm variance
(\Cref{tab:p2-rolling-common-risk} in \Cref{app:cov-sdf-port}).
Beyond trailing FF5+MOM betas, fixed effects, and nine sectors, $B_{10}$
captures \ppvalue{p2-roll-k10-op-cov}\% of off-diagonal covariance versus
\ppvalue{p2-roll-k10-top-cov}\% for $T_{10}$ (paired margin
$+\ppvalue{p2-roll-k10-diff-cov}$ percentage points).
Conditioning jointly on sectors and $T_{10}$ leaves a raw cross-firm covariance
share of \ppvalue{p2-roll-k10-inc-cov}\%, corresponding to
$+\ppvalue{p2-roll-k10-inc-excess}$ percentage points above the negative
control-projection null of \Cref{prop:cov-decomp}
($p_{\mathrm{cov}}=\ppvalue{p2-roll-k10-inc-p}$), with positive excess
covariance persisting within 35 operating industries and against all 31 LDA
topics.

Consistent with \Cref{hyp:sdf}, these covariance factors compress residual
factor structure in the 2018--2026 FF5+MOM return matrix
(\Cref{tab:p2-apt-pricing} in \Cref{app:cov-sdf-port}).
Adding $B_{10}$ beyond nine sectors lowers \citet{chamberlain_rothschild_1983}
eigenvalue concentration from \ppvalue{p2-apt-cr-sec-ratio} to
\ppvalue{p2-apt-cr-b10-ratio}, reduces \citet{bai_ng_2002} $IC_{p1}$ from
\ppvalue{p2-apt-cr-sec-ic1} to \ppvalue{p2-apt-cr-b10-ic1}, and cuts the
\citet{onatski_2010} edge-distribution factor count from four to
\ppvalue{p2-apt-cr-b10-onatski} (versus two for $T_{10}$).

\subsection{Second-moment risk versus unconditional
pricing}\label{sec:pricing-results}

Despite strong covariance recovery, annually updated full-universe tradeable
portfolios \eqref{eq:tradeable-weights} over 2018--2026 fail to reject joint
zero unconditional alpha relative to FF5+MOM across every test
(\Cref{tab:p2-sdf-spanning,tab:p2-apt-pricing} in \Cref{app:cov-sdf-port}):
exact \citet{gibbons_test_1989}
($F=\ppvalue{p2-apt-op-grs-f}$, $p_{\mathrm{GRS}}=\ppvalue{p2-sdf-op-grs-p}$),
\citet{mackinlay_richardson_1991} GMM-HAC
($p=\ppvalue{p2-apt-op-gmm-p}$), block-wild bootstrap GRS
($p=\ppvalue{p2-apt-op-boot-p}$), and Shanken-corrected
\citet{fama_macbeth_1973} ($p_{\mathrm{Sh}}=\ppvalue{p2-apt-fm-op-joint-p}$).
Out-of-sample expanding \citet{ledoit_wolf_2004} tangency portfolios likewise
deteriorate relative to FF5+MOM, with annualized Sharpe falling from
\ppvalue{p2-sdf-ff-sr-oos} to \ppvalue{p2-sdf-op-sr-oos}
($p_{\mathrm{OOS}}=\ppvalue{p2-sdf-op-oos-p}$), and yield virtually identical
results under native-unit scaling.

On an equal-weighted portfolio of the \ppvalue{p2-ho-port-n-holdings} held-out
Technology stocks in fold $\mathcal{G}_1$ (\Cref{fig:p2-portfolio-attribution}
in \Cref{app:cov-sdf-port}), donor-fold SPFs account for
$\ppvalue{p2-ho-port-var-psf-pct}\%$ of incremental daily variance
(beta-exposure correlation $r=\ppvalue{p2-ho-port-beta-r}$) while shifting
annualized alpha only by $\Delta\alpha=\ppvalue{p2-ho-port-delta-alpha-pct}\%$.
Complementary monthly regressions on macroeconomic and policy-uncertainty
indices yield no false-discovery-controlled incremental gains beyond topics
(\Cref{tab:p2-macro-emergence} in \Cref{app:macro}), placing high-power
identification in daily equity comovement rather than unconditional premia or
low-frequency aggregates.

\begin{figure}[htbp]
  \centering
  \import{images/}{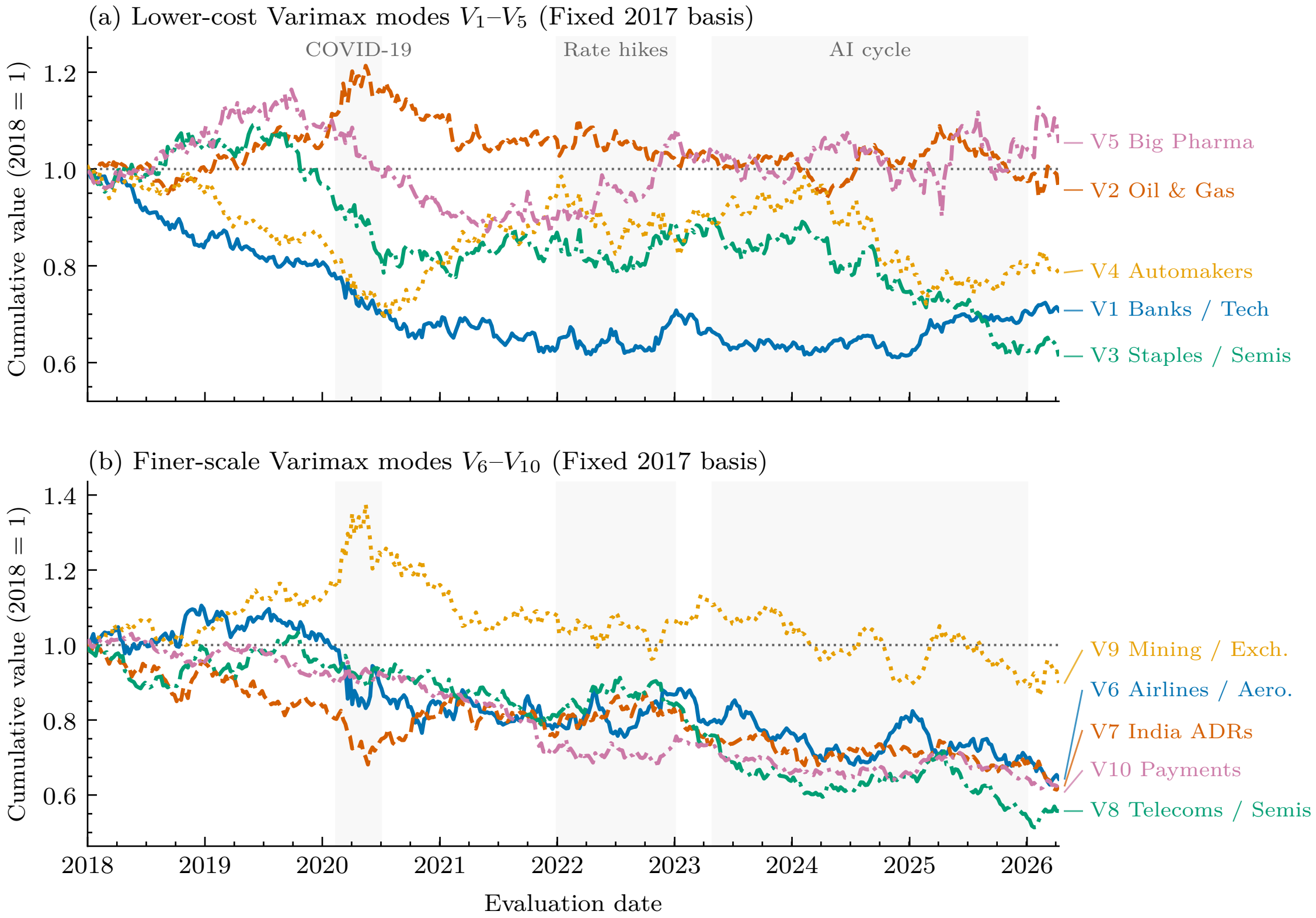}
  \caption[Cumulative portfolio values of the ten Varimax-rotated Spectral Peer
  Factors (2018--2026)]{Cumulative values (indexed to 1 at the start
    of 2018) of the ten unit-leverage, sector-neutral factor-mimicking
    portfolios formed from the fixed 2017 Varimax basis
    ($L_{2017} = B_{2017} R$) over 2018--2026 (2,079 trading sessions).
    Panel~(a) plots the five lower-cost modes ($V_1$--$V_5$); Panel~(b) plots
    the five finer-scale modes ($V_6$--$V_{10}$). Shaded bands mark the
    2020 pandemic shock, the 2022 monetary tightening cycle, and the
    2023--2025 artificial-intelligence cycle; horizontal dotted lines mark the
  initial value of unity.}
  \label{fig:p2-varimax-cumulative}
\end{figure}

To make the ten-dimensional subspace transparent without altering any
subspace-level inference, \Cref{fig:p2-varimax-cumulative} applies an
orthogonal Kaiser Varimax rotation $L_{2017} = B_{2017} R$ ($R \in O(10)$) to
the fixed 2017 basis, ordered by Rayleigh reconstruction cost
$\bar{\lambda}_j = r_j^\top \Lambda_{2017} r_j$ (cluster loadings and
  benchmark correlations in \Cref{tab:p2-varimax-interpretation} of
\Cref{app:annual-varimax}).
Because $R$ is orthogonal, held-out adjusted $R^2$, joint spanning statistics,
and subspace projections are mathematically invariant, yet mean effective firm
participation per mode ($N_{\mathrm{eff}} = 1/\sum_i L_{ij}^4$) sharpens from
\ppvalue{p2-vmx-eff-raw} unrotated to \ppvalue{p2-vmx-eff-rot} rotated,
separating the ten recognizable economic clusters labeled in
\Cref{fig:p2-varimax-cumulative} ($V_1$--$V_{10}$).
Sector neutralization removes net sector beta from single-sector clusters such
as $V_2$ and $V_5$ while retaining within-sector and cross-sector contrasts.
Formed without sector dummies, dollar-neutral unit-leverage portfolios track
familiar economic exposures directly: $V_1$ (Financials vs.\ Technology)
correlates at $r = \ppvalue{p2-vmx-v1-hml-dn-r}$
(\ppvalue{p2-vmx-v1-hml-dn-r2-pct}\% of daily variance) with Fama--French HML,
$V_2$ (Oil \& Gas) correlates at $r = \ppvalue{p2-vmx-v2-wti-dn-r}$
(\ppvalue{p2-vmx-v2-wti-dn-r2-pct}\%) with WTI crude changes (excluding the
April 2020 negative-oil settlement), and $V_3$ (Staples vs.\ Semiconductors)
tracks the equity market at $r = \ppvalue{p2-vmx-v3-mkt-dn-r}$ and daily VIX
log-changes at $r = \ppvalue{p2-vmx-v3-vix-dn-r}$.

\Cref{fig:p2-varimax-cumulative} displays the cumulative portfolio values of
these ten fixed-2017 sector-neutral Varimax modes from January 2018 through
April 2026.
Two features align directly with our formal pricing and sentiment-rotation
results.
First, consistent with the zero-alpha spanning tests above, terminal wealth
across all ten long--short portfolios spans \ppvalue{p2-vmx-term-min} to
\ppvalue{p2-vmx-term-max} ($V_5$ finishing highest at
\ppvalue{p2-vmx-v5-term} and $V_8$ lowest at \ppvalue{p2-vmx-v8-term}),
exhibiting no persistent upward drift that would indicate a priced risk
premium.
Second, despite near-zero unconditional mean returns, individual clusters
experience pronounced multi-quarter regime swings: $V_1$ (Banks vs.\ Tech) and
$V_5$ (Big Pharma) rally sharply during the 2022 rate-hiking cycle before
reversing as growth equities recover, while $V_3$ (Staples vs.\ Semis) and
$V_8$ (Telecoms vs.\ Semis) trend steadily lower across the 2023--2025
semiconductor expansion.
Those sharp intermediate-horizon swings in persistent business-model exposures
supply the exact return variation that confounds rolling news-return
regressions below.

\subsection{Factor-driven rotation in sentiment scores}\label{sec:probe-results}

\begin{figure}[htbp]
  \centering
  \import{images/}{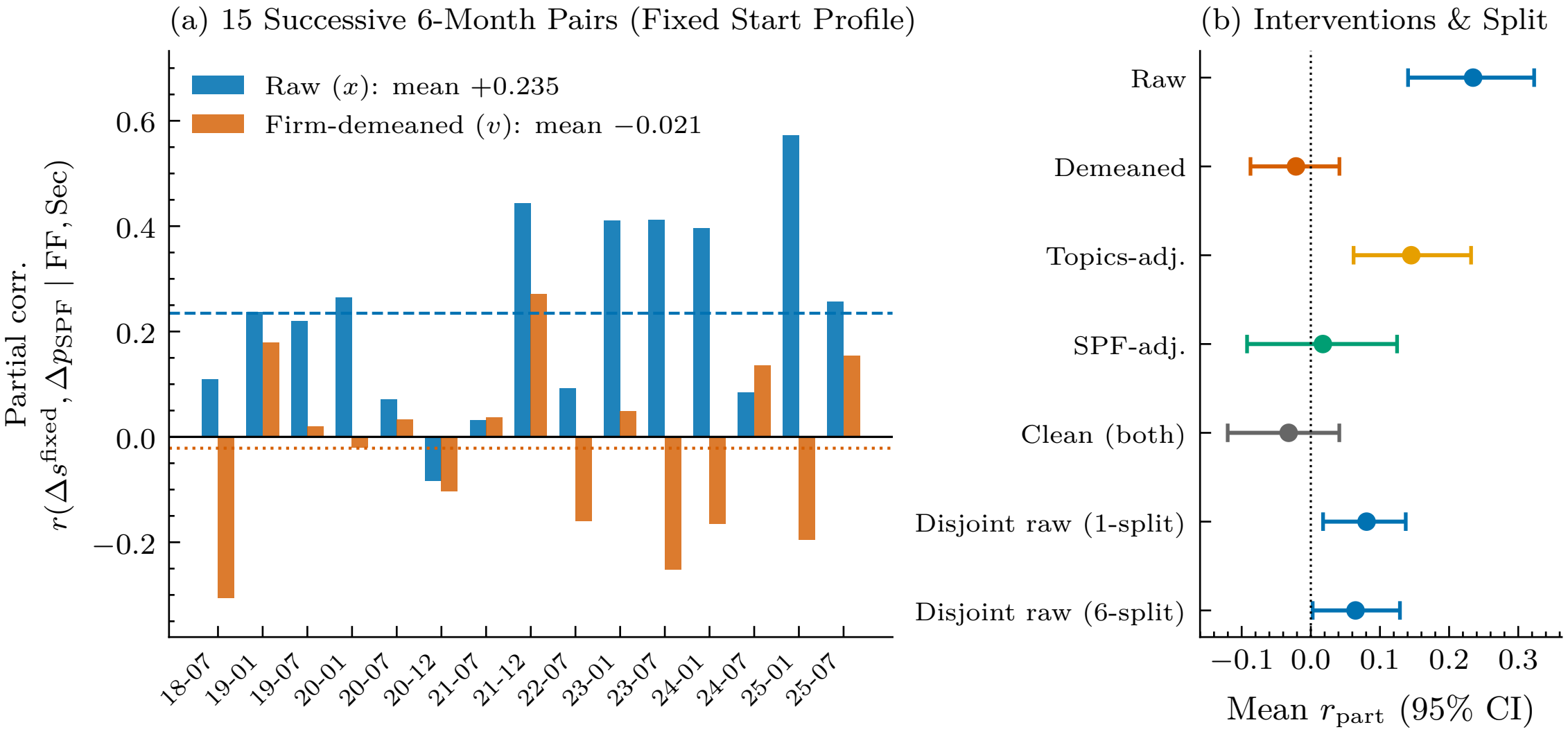}
  \caption[Six-month rolling-probe score rotations with fixed firm news
  profiles]{Six-month rolling-probe rotations under fixed start-of-pair firm
    profiles and SPF projectors (Qwen3-8B, next-day $t{+}1$ ridge,
    \ppvalue{p2-probe-mech-t1-n-pairs} pairs, 2018--2026). Left: per-pair
    partial correlations with trailing SPF shifts (beyond FF5+MOM and sectors)
    for raw versus firm-demeaned embeddings. Right: mean correlations and 95\%
    block-bootstrap CIs across controls, the primary 50/50 disjoint split, and
  the six-split disjoint average.}
  \label{fig:p2-probe-opening-drift}
\end{figure}

Even without a detectable unconditional risk premium, realized factor returns
swing across six-month windows while recurring business descriptions persist
in daily news.
Prior-year firm identity explains
$\ppnum[1]{p2-probe-a-q8-pc10-id-oos-pct}\%$ of variance in the top ten
principal components of daily Qwen3-8B embeddings, and frozen $B_{10}$ spans
$\ppnum[1]{p2-probe-a-q8-pc10-b10-of-id-pct}\%$ of that identity subspace
before observing returns (\Cref{tab:p2-probe-decomposition} in
\Cref{app:probe-full}).
\Cref{fig:p2-probe-opening-drift} applies successive six-month next-day ridge
probes to fixed start-of-pair firm profiles $\bar{x}_{i,\tau_1}$ across all
\ppvalue{p2-probe-mech-t1-n-pairs} pairs (2018--2026), so cross-firm score
shifts reflect only probe-weight rotation.
Raw fixed-profile rotations track realized SPF return shifts beyond FF5+MOM
and sectors, averaging $\ppvalue{p2-probe-mech-t1-fixstart-raw-pc}$, whereas
subtracting prior-year firm means before training reduces the average to
$\ppvalue{p2-probe-mech-t1-fixstart-dem-pc}$.

\Cref{tab:probe-signed-rotation} tests \Cref{prop:rolling-probe-rotation} and
\Cref{hyp:probe} on news-date next-day ($t{+}1$) ridge probes, reporting
two-sided block-bootstrap $p$-values ($p_{\mathrm{boot}}$) alongside
one-sided upper-tail within-sector permutation $p$-values ($p_{\mathrm{perm}}$).

\IfFileExists{generated/probe_signed_rotation_table.tex}{
  % AUTO-GENERATED by render-paper2-probe-decomposition; edit the producer, not this file.
\begin{table}[htbp]
\centering\footnotesize
\setlength{\tabcolsep}{4pt}
\caption[Signed six-month rolling-probe rotation alignment with SPF return shifts]{Signed six-month rolling-probe rotation alignment with SPF return shifts (Qwen3-8B, next-day $t{+}1$ ridge). Panels compare feature demeaning, target residualization, fixed firm-profile anchors, the primary 50/50 disjoint split, and the six-split sensitivity (including the primary split) against matched-50 overlapping probes. $p_{\mathrm{boot}}$ is two-sided stationary block-bootstrap ($L=2$); $p_{\mathrm{perm}}$ is one-sided within-sector permutation.}
\label{tab:probe-signed-rotation}
\resizebox{\linewidth}{!}{%
\begin{tabular}{@{}lrrrrr@{}}
\toprule
Specification & Mean $r_{\mathrm{part}}$ & 95\% CI & $p_{\mathrm{boot}}$ & $p_{\mathrm{perm}}$ & $\Delta R^2$ (\%) \\
\midrule
\multicolumn{6}{@{}l}{\emph{Panel A: Full-universe 15 successive six-month pairs (next-day $t{+}1$ Ridge, Qwen3-8B)}} \\
Raw embeddings, raw excess returns & +0.236 & [+0.132, +0.341] & 0.002 & 0.001 & 6.85 \\
Firm-demeaned embeddings, raw returns & $-$0.009 & [$-$0.069, +0.050] & 0.796 & 0.504 & 2.09 \\
Raw embeddings, FF5+MOM+Sectors removed & +0.396 & [+0.329, +0.455] & 0.002 & 0.001 & 15.85 \\
Raw embeddings, FF5+MOM+Sec+Topics removed & +0.135 & [+0.050, +0.227] & 0.004 & 0.005 & 4.69 \\
Raw embeddings, FF5+MOM+Sec+SPFs removed & $-$0.010 & [$-$0.114, +0.092] & 0.862 & 0.992 & 3.70 \\
Firm-demeaned text + SPF-adjusted target & $-$0.043 & [$-$0.125, +0.028] & 0.242 & 0.896 & 2.46 \\
\addlinespace
\multicolumn{6}{@{}l}{\emph{Panel B: Fixed firm-profile checks \& primary (original) 50/50 disjoint-return split}} \\
Fixed start-of-pair profile (raw) & +0.235 & [+0.141, +0.323] & 0.002 & -- & 6.77 \\
Fixed start-of-pair profile (firm-demeaned) & $-$0.021 & [$-$0.087, +0.041] & 0.548 & -- & 2.55 \\
Fixed start-of-pair profile (Topics-adj.) & +0.145 & [+0.062, +0.232] & 0.004 & -- & 4.91 \\
Fixed start-of-pair profile (SPF-adj.) & +0.017 & [$-$0.092, +0.125] & 0.776 & -- & 4.21 \\
Fixed start-of-pair profile (demeaned + SPF-adj.) & $-$0.032 & [$-$0.120, +0.041] & 0.446 & -- & 2.58 \\
Fixed end-of-pair profile (raw) & +0.232 & [+0.130, +0.341] & 0.002 & -- & 7.22 \\
Disjoint 50/50 split: raw & +0.083 & [+0.019, +0.138] & 0.008 & 0.002 & 4.04 \\
Disjoint 50/50 split: firm-demeaned & +0.063 & [$-$0.006, +0.136] & 0.078 & 0.007 & 4.23 \\
Disjoint 50/50 split: demeaned + SPF-adj. & +0.028 & [$-$0.044, +0.102] & 0.506 & 0.142 & 3.17 \\
\addlinespace
\multicolumn{6}{@{}l}{\emph{Panel C: Matched-size (50-firm) overlapping vs.\ disjoint (6-split, incl.\ primary)}} \\
Matched-50 overlapping (6-split avg.): raw & +0.248 & [+0.187, +0.314] & 0.002 & -- & -- \\
Matched-50 overlapping (6-split avg.): demeaned + SPF-adj. & $-$0.025 & [$-$0.063, +0.017] & 0.212 & -- & -- \\
Disjoint 50/50 (6-split avg.): raw & +0.062 & [$-$0.004, +0.143] & 0.076 & -- & -- \\
Disjoint 50/50 (6-split avg.): firm-demeaned & +0.021 & [$-$0.016, +0.062] & 0.278 & -- & -- \\
Disjoint 50/50 (6-split avg.): SPF-adj. & $-$0.013 & [$-$0.051, +0.035] & 0.548 & -- & -- \\
Disjoint 50/50 (6-split avg.): demeaned + SPF-adj. & $-$0.003 & [$-$0.034, +0.029] & 0.822 & -- & -- \\
\bottomrule
\end{tabular}%
}
\end{table}

}{}

On the full 100-firm universe (\Cref{tab:probe-signed-rotation}, Panel~A),
raw next-day ridge score shifts co-move strongly with trailing SPF return
shifts at mean partial correlation $+\ppvalue{p2-probe-mech-t1-raw-pc}$
($p_{\mathrm{stud}}=\ppnum[4]{p2-probe-sbb-stud-raw-p}$).
Subtracting prior-year firm mean embeddings alone eliminates this full-panel
drift ($\ppvalue{p2-probe-mech-t1-dem-pc}$, paired drop
  $\ppvalue{p2-probe-mech-t1-dem-drop-pc}$,
$p_{\mathrm{stud}}=\ppnum[3]{p2-probe-sbb-stud-dem-drop-p}$), and removing SPF
returns from training targets likewise removes it
($\ppvalue{p2-probe-mech-t1-psf-pc}$), whereas removing lexical topics
attenuates alignment only partway ($+\ppvalue{p2-probe-mech-t1-top-pc}$; full
contrasts and unsigned $\Delta R^2$ appear in Panel~A).
Holding firm profiles fixed at either endpoint of each six-month pair
reproduces the same rotation ($+\ppvalue{p2-probe-mech-t1-fixstart-raw-pc}$,
$p_{\mathrm{stud}}=\ppnum[4]{p2-probe-sbb-stud-fs-p}$; Panel~B), confirming
that learned probe weights rotate on unchanged firm descriptions rather than
reflecting shifting news topics.

Comparing matched-size 50-firm overlapping probes against disjoint 50/50 firm
splits (\Cref{tab:probe-signed-rotation}, Panel~C) separates own-firm return
overlap from pure cross-firm factor chasing.
Averaged across the \ppvalue{p2-probe-mech-t1-ms-n-splits} sector-stratified
partitions, raw alignment reaches $+\ppvalue{p2-probe-mech-t1-ms-ov50-raw-pc}$
when training and factor firms overlap---matching the full-panel estimate---but
drops sharply to $+\ppvalue{p2-probe-mech-t1-ms-dj-raw-pc}$ when training and
factor firms are disjoint (overlap-minus-disjoint gap
  $+\ppvalue{p2-probe-mech-t1-gap-ovlp-pc}$,
$p=\ppnum[3]{p2-probe-mech-t1-gap-ovlp-p}$).
The dominant, highly robust empirical mechanism is therefore that
return-trained sentiment probes learn firm identity and own-firm momentum.

Pure cross-firm factor chasing across disjoint firms is much smaller and
statistically sensitive to sample size and price-recap filtering.
Because $T=\ppvalue{p2-probe-mech-t1-n-pairs}$ six-month pairs is small, the
six-split disjoint average ($+\ppvalue{p2-probe-mech-t1-ms-dj-raw-pc}$) is
marginal under percentile bootstrap
($p_{\mathrm{boot}}=\ppnum[3]{p2-probe-mech-t1-ms-dj-raw-p}$) and statistically
insignificant under small-sample studentized block-bootstrap inference
($p_{\mathrm{stud}}=\ppnum[3]{p2-probe-sbb-stud-dj6-raw-p}$).
On the primary split it reaches $+\ppvalue{p2-probe-mech-t1-dj-raw-pc}$, and
excluding explicit price-recap articles raises the six-split average to
$\ppvalue{p2-noprice-probe-dj6-raw-pc}$
($p_{\mathrm{stud}}=\ppvalue{p2-noprice-probe-dj6-raw-pstud}$;
\Cref{tab:p2-core-diagnostics-summary}, Panel~D).
Firm demeaning and SPF target adjustment push the six-split disjoint point
estimate toward zero ($\ppvalue{p2-probe-mech-t1-ms-dj-clean-pc}$ jointly), but
small-sample studentized intervals remain wide
($p_{\mathrm{stud}}=\ppnum[3]{p2-probe-sbb-stud-dj6-drop-clean-p}$ for the
  paired decline; full sensitivity checks on fixed ridge penalties, factor-half
  sector controls, and no-news coverage weighting appear in
\Cref{app:probe-full}).
Because these tests evaluate linear and logistic rolling probes on a
\ppvalue{p2-roll-n-firms}-firm large-cap panel, assessing cross-firm factor
chasing on a full equity cross-section and inside published commercial or
prompt-based sentiment models is a natural next step.

\Cref{app:probe-full} (\Cref{tab:p2-probe-decomposition}) replicates these
rotations across three-class multinomial logistic probes
\citep[Section~7.4]{lopezlira_chatgpt_2026}, Matryoshka $256$-d prefixes,
BGE-large-v1.5, and eight-year vintage-isolated ChronoBERT checkpoints.
Across these liquid large-cap equities, news-date next-day long--short Sharpe
ratios are indistinguishable from zero (consistent with
\citealp{lopezlira_chatgpt_2026}), yet raw rolling probe returns load heavily
on dynamic trailing-SPF portfolios
($t=\ppnum[2]{p2-probe-d-q8-t1-raw-ff-dpsf-dpsf-t}$), falling to insignificance
under joint adjustment ($t=\ppnum[2]{p2-probe-d-q8-t1-clean-ff-dpsf-dpsf-t}$).
On contemporaneous calendar-day returns, raw chasing
($+\ppvalue{p2-probe-mech-t0-raw-pc}$) attenuates only partway under joint
adjustment ($+\ppvalue{p2-probe-mech-t0-clean-pc}$), reflecting the direct
arrival of common shocks in same-day news.

\subsection{Encoder choice and pretraining
look-ahead}\label{sec:measurement-results}

The cross-firm covariance advantage of Spectral Peer Factors stems from
optimal-transport peer geometry rather than encoder scale, pretraining-date
look-ahead, or price-recap articles (\Cref{hyp:mechanism};
  \Cref{tab:p2-core-diagnostics-summary} in \Cref{app:p2-core-diag}, with full
17-rung and PCoA grids in \Cref{app:frozen2022}).
On frozen 2022 news evaluated over 2023--2026
(\ppvalue{p2-common-risk-dates} sessions), Qwen3-8B $W_{1,g}$ SPFs capture a
raw incremental cross-firm covariance share of
\ppvalue{p2-op-given-top-cov-pct}\% beyond sectors and $T_{10}$, corresponding
to $+\ppvalue{p2-op-given-top-cov-excess-pct}$ percentage points above the
permutation floor ($p=\ppvalue{p2-lad-qwen8b-4096-p}$).
Replacing Wasserstein transport $W_{1,g}$ with closed-form geodesic energy
distance $\mathcal{E}_g$ on the exact same Qwen3-8B embeddings cuts raw
incremental covariance by more than half, from
\ppvalue{p2-lad-qwen8b-4096-cov}\% to
\ppvalue{p2-lad-qwen8b-4096-energy-cov}\% (\Cref{tab:p2-core-diagnostics-summary},
Panel~A), while lexical TF--IDF $W_{1,g}$ retains
\ppvalue{p2-lad-tfidf-4096-cov}\%.
By contrast, encoder scale and width matter far less: across all ten
contrastively fine-tuned $W_{1,g}$ specifications (down to compact Qwen3-0.6B,
  EmbeddingGemma-300M, BGE, and 32-dimensional Matryoshka compression at
\ppvalue{p2-lad-qwen8b-32-cov}\% raw incremental covariance), the directed peer
operator outperforms matched $W_{1,g}$ PCoA in every case.

Vintage-matched ChronoBERT checkpoints (\Cref{sec:data}) across eight rolling
years (\num[group-separator={,}]{\ppvalue{p2-pit-n-dates}} sessions,
2018--2025) rule out post-sample pretraining-text look-ahead.
Even without contrastive fine-tuning, the vintage-matched $W_{1,g}$ operator
captures \ppvalue{p2-pit-k10-op-cov}\% sector-conditional covariance and
\ppvalue{p2-pit-k10-inc-cov}\% raw incremental covariance beyond sectors and
$T_{10}$ ($p=\ppvalue{p2-pit-k10-inc-p}$; \Cref{tab:p2-core-diagnostics-summary},
Panel~B, and \Cref{tab:p2-pit-rolling}), fails to reject the unconditional
FF5+MOM spanning null, and reproduces rolling-probe loading on trailing factor
returns ($t=\ppnum[2]{p2-probe-d-pit-t1-raw-ff-dpsf-dpsf-t}$).

Excluding the \ppvalue{p2-noprice-excl-pct}\% of articles containing explicit
stock-price, return, valuation-ratio, or trading-recap language preserves both
headline mechanisms (\Cref{tab:p2-core-diagnostics-summary}, Panel~D).
Over 2019--2025, fixed-2017 SPFs built exclusively from non-recap articles
reach \ppvalue{p2-noprice-ho-fix-psf-pct}\% held-out adjusted $R^2$
($+\ppvalue{p2-noprice-ho-fix-psf-gain-pp}$ percentage points over FF5+MOM and
  $+\ppvalue{p2-noprice-ho-fix-psf-minus-roll-top-pp}$ percentage points above
rolling topics, $p=\ppvalue{p2-noprice-ho-fix-psf-p}$).
On the same filtered corpus, full-universe next-day probe rotations remain
strong (\ppvalue{p2-noprice-probe-raw-pc},
$p_{\mathrm{stud}}=\ppvalue{p2-noprice-probe-raw-pstud}$) and disappear under
firm demeaning, while six-split 50/50 disjoint alignment averages
\ppvalue{p2-noprice-probe-dj6-raw-pc}
($p_{\mathrm{stud}}=\ppvalue{p2-noprice-probe-dj6-raw-pstud}$) and attenuates
to \ppvalue{p2-noprice-probe-dj6-clean-pc} jointly.
Together, these results show that unsupervised optimal-transport peer geometry
recovers persistent economic factor subspaces independently of encoder scale,
pretraining chronology, or price-recap language.

\section{Conclusion}\label{sec:conclusion}

A model trained to recognize good news from recent stock returns can also learn
which firms have had a good six months.
Because a firm's recurring business coverage reveals persistent risk exposures,
a rolling regression rewards words that identify a business whenever firms
sharing that exposure have recently gained.
That rotation tracks changes in average realized factor returns over the
training window rather than factor variance: a volatile factor whose swings
cancel adds no drift, whereas even an unpriced factor tilts scores whenever its
window mean is nonzero.

The same language recovers factor-mimicking portfolio weights for those common
risks without using historical returns.
Across \ppvalue{p2-roll-n-firms} U.S.-listed equities from 2018 to 2026, ten
Spectral Peer Factors extracted as a Laplacian eigenmap of a prior-year
Wasserstein barycentric peer graph explain contemporaneous held-out return
variation beyond standard factors, sectors, mean embeddings, and matched
lexical topics in every evaluation year, while failing to reject joint zero
unconditional alpha ($p_{\mathrm{GRS}}=\ppvalue{p2-sdf-op-grs-p}$).
Fixing the entire basis once from 2017 news alone still lifts held-out adjusted
$R^2$ by $+\ppvalue{p2-ho-1925-fix-psf-gain-pp}$ percentage points over
standard factors through 2025 ($+\ppvalue{p2-ho-1925-psf-minus-haar-pp}$
percentage points above a matched random-portfolio floor), beating annually
updated topics and mean-embedding PCA while annual updating adds only
$+\ppnum[2]{p2-ho-1925-roll-minus-fix-psf-pp}$ percentage points.

Those persistent business representations also account for the rotation of
supervised sentiment scores.
Across \ppvalue{p2-probe-mech-t1-n-pairs} six-month changes, next-day ridge
score shifts move with trailing factor return shifts at mean partial
correlation \ppnum[3]{p2-probe-mech-t1-raw-pc} on the full panel and
\ppnum[3]{p2-probe-mech-t1-ms-ov50-raw-pc} on overlapping 50-firm groups, but
drop sharply to \ppnum[3]{p2-probe-mech-t1-ms-dj-raw-pc} across six disjoint
splits (studentized $p=\ppnum[3]{p2-probe-sbb-stud-dj6-raw-p}$, rising to
  \ppvalue{p2-noprice-probe-dj6-raw-pc} with studentized
$p=\ppvalue{p2-noprice-probe-dj6-raw-pstud}$ once price recaps are excluded).
The dominant, highly robust mechanism is thus that return-trained probes learn
firm identity and own-firm momentum, whereas pure cross-firm factor chasing is
much smaller and sensitive to sample and recap filtering.
Removing prior-year firm identity eliminates full-panel drift and attenuates
the disjoint estimate toward zero (\ppnum[3]{p2-probe-mech-t1-ms-dj-clean-pc}
jointly with SPF return adjustment); testing these channels on a full equity
cross-section, published sentiment models, and same-day news reactions remains
a natural next step.

For a researcher scoring the airline's routine terminal-gate lease across
successive windows, the lesson from that six-split comparison is immediate.
When the score flips on unchanged text after fuel prices reverse, the model is
pricing recent returns on shared exposures rather than reading the lease.
Persistent exposures belong in the risk benchmark against which news is judged,
not inside the sentiment score.

\ifdefined\ppEssayPrefix\else
\section*{Data availability and declarations}

\ifdefined\ppanonymous
Firm news records come from a pinned public financial-news corpus release,
daily adjusted prices from Yahoo Finance via \texttt{yfinance}, primary
embeddings from Qwen3-Embedding-8B \citep{qwen3_embedding_2025}, and
pretraining-cutoff checks from ChronoBERT \citep{he_chronobert_2025}.
Supplementary diagnostic Appendices~E--M are provided in the accompanying
Online Appendix.
Persistent DOIs and repository links for the corpus, replication code, and
machine-checked Lean~4 proofs identify the authors and are withheld from this
anonymized manuscript.
\else
Firm news records come from the pinned CCFinance release on Hugging
Face\footnote{\url{https://huggingface.co/datasets/marcusinthesky/CCFinance}}
\citep{gawronsky_ccfinance_2026,ccfinance_release_2026}, built with the
CCFinance reconstruction software \citep{gawronsky_ccfinance_software_2026}.
Daily adjusted prices come from Yahoo Finance via \texttt{yfinance}, primary
embeddings from Qwen3-Embedding-8B \citep{qwen3_embedding_2025}, and
pretraining-cutoff checks from ChronoBERT \citep{he_chronobert_2025}.
The versioned Online Appendix (Appendices~E--M), replication codebase, and
machine-checked Lean~4 proofs are archived at
\url{https://doi.org/10.5281/zenodo.22689255}
\citep{gawronsky_pricing_perspective_2026} and mirrored on
GitHub,\footnote{\url{https://github.com/marcusinthesky/PricingPerspective}}
alongside the \texttt{statadic} estimation library
\citep{gawronsky_statadic_2026}.
\fi
The authors received no funding and declare no conflict of interest.
\fi

\bibliographystyle{plainnat}
\bibliography{refs}

\appendix
\section{Proofs and supplementary methodological details}\label{app:proofs}

To track continuous multi-year factor realizations across annually updated
bases without look-ahead, we align each formation year to prior text.
Initializing at $Y_0=2017$ with $\widetilde Z(Y_0)=Z(Y_0)$ for
$Z\in\{B_K,T_K,C_K\}$, each $Y>Y_0$ solves the sequential orthogonal
Procrustes problem
\begin{equation}\label{eq:procrustes}
  \widehat\Omega(Y)
  = \underset{\Omega\in\mathcal{O}(K)}{\operatorname{argmin}}
  \lVert Z(Y)\Omega - \widetilde Z(Y-1)\rVert_F^2
  = U(Y) V(Y)^\top ,
  \qquad
  \widetilde Z(Y) = Z(Y)\widehat\Omega(Y) ,
\end{equation}
where $Z(Y)^\top \widetilde Z(Y-1)=U(Y)\Sigma(Y)V(Y)^\top$ is the SVD of the
cross-year inner product.
Predetermined full-universe portfolios follow \eqref{eq:tradeable-weights} in
\Cref{sec:inference} (annual \$1 long / \$1 short normalization for tradeable
  pricing and turnover; native units for multi-year pooled, macro, and
attribution tests).
Sequential alignment maintains longitudinal factor labels only; the
fixed-2017 basis needs no rotation, and all within-year statistics are
invariant to $\widehat\Omega(Y)$.

\begin{proposition}[Causality and rotation invariance of sequential
  Procrustes alignment]\label{prop:procrustes-invariance}
  Let $\{Z(Y)\}_{Y=Y_0}^{Y_1}$ be full-column-rank text-only exposure
  matrices built from articles dated at or before $t_0(Y)$, with
  $\{\widetilde Z(Y)\}$ generated by \eqref{eq:procrustes}, and assume every
  sector is populated and $M_{S,-g}Z_{-g}(Y)$ and $M_S Z(Y)$ retain full
  column rank $K$ (if rank-deficient, replace matrix inverses by
  Moore--Penrose pseudoinverses, for which $(X\Omega)^+=\Omega^\top X^+$).
  Then: (i) every $\widehat\Omega(Y)$ and $\widetilde Z(Y)$ is measurable
  with respect to news dated at or before $t_0(Y)$; (ii) replacing $Z(Y)$ by
  $Z(Y)\Omega_Y$ for any $\Omega_Y\in\mathcal{O}(K)$ leaves every held-out
  adjusted $R^2$ in \eqref{eq:heldout-ts-reg}, every annual projector
  $P_{\mathrm{add},Y}$, partial $R^2$, diagonal and covariance share, and
  permutation or block-bootstrap statistic invariant; and (iii) on
  unnormalized native-unit multi-year factors \eqref{eq:heldout-factors} and
  \eqref{eq:tradeable-weights}, a global rotation $\Omega_0\in\mathcal{O}(K)$
  leaves pooled firm-level wild $F$-tests, held-out portfolio attribution,
  multi-year macro $R^2$, Wald statistics, \citet{gibbons_test_1989} $F$, and
  \citet{barillas_which_2017} $\Delta\mathrm{SR}^2$ invariant, whereas annual
  \$1 long / \$1 short scaling preserves within-year span invariance rather
  than cross-year global $\mathcal{O}(K)$ invariance.
\end{proposition}

The proof of \Cref{prop:procrustes-invariance} is provided in
\Cref{app:procrustes-proof}.

For replication of \Cref{sec:empirical-design}, annual draws of
$M=\ppvalue{p2-ho-max-articles}$ articles per firm use firm-and-year salted
deterministic sampling from an upstream CCFinance pool capped at 428 articles
per August--August study firm-year (so calendar-year pools can exceed 428).
The Laplacian eigenmap \eqref{eq:operator-modes} is solved to $10^{-8}$
convergence, and the matched lexical benchmark fits an unregularized 32-topic
batch LDA model over a $20{,}000$-term unigram vocabulary for 25 passes with
random seed \num{20261116}.
Held-out contrast intervals use analytical cross-firm influence-function
stationary block bootstraps ($L=21$ trading days primary; $L\in\{10,42\}$
sensitivity), and individual firm-level tests calibrate ordinary partial
$F$-statistics via a restricted-null five-day block-Rademacher wild bootstrap
($B=\num[group-separator={,}]{\ppvalue{p2-ho-firm-n-boot}}$ draws,
HC2-rescaled restricted residuals) under Benjamini--Hochberg control at 5\%
(partial-2026 counts are exploratory).

The exact single-year expected cross-firm covariance share under a
Haar-uniform rank-$k_Y$ orthogonal projector inside
$\operatorname{col}(M_{R_Y})$ is
\begin{equation}\label{eq:haar-cov-null}
  \mathbb{E}_{\mathrm{Haar}}\!\left[\mathrm{Cov}_{Z\mid R,Y}\right]
  =
  -\frac{k_Y}{N-p_Y}\,
  \frac{\operatorname{tr}\!\left(P_{R_Y} O(\widehat\Sigma_Y)\right)}
  {\operatorname{tr}(\widehat\Sigma_{R,Y})},
\end{equation}
which is strictly negative whenever
$\operatorname{tr}(P_{R_Y}O(\widehat\Sigma_Y))>0$.

\begin{proof}[Proof of \Cref{prop:cov-decomp}]
  (i) Because $\mathbf{1}_N\in\operatorname{col}(R_Y)$ absorbs date fixed
  effects and $\widetilde Y_{\mathcal{T}_Y}$ is firm-demeaned, the restricted
  sum of squares is $\operatorname{SSE}_{R,\mathrm{FE}}=\sum_Y
  T_Y\operatorname{tr}(\widehat\Sigma_{R,Y})>0$.
  Since $M_{R_Y}Q_{\mathrm{add},Y}=Q_{\mathrm{add},Y}$, the year-$Y$
  residualized panel $Y_{R,Y}:=\widetilde Y_{\mathcal{T}_Y}M_{R_Y}$ satisfies
  $Y_{R,Y}Q_{\mathrm{add},Y}=\widetilde Y_{\mathcal{T}_Y}Q_{\mathrm{add},Y}$,
  giving explained sum of squares
  \begin{align}
    \lVert \widehat Y^{\,\mathrm{add}}_Y \rVert_F^2
    &= \operatorname{tr}\!\left(Q_{\mathrm{add},Y}^\top
      \widetilde Y_{\mathcal{T}_Y}^\top \widetilde Y_{\mathcal{T}_Y}
    Q_{\mathrm{add},Y}\right)
    = T_Y\operatorname{tr}\!\left(P_{\mathrm{add},Y}\widehat\Sigma_Y\right)
    \nonumber \\
    &= T_Y\operatorname{tr}\!\left(P_{\mathrm{add},Y}D(\widehat\Sigma_Y)\right)
    + T_Y\operatorname{tr}\!\left(P_{\mathrm{add},Y}O(\widehat\Sigma_Y)\right).
    \label{eq:app-cov-decomp-ess}
  \end{align}
  Summing over $Y$ and dividing by $\operatorname{SSE}_{R,\mathrm{FE}}$
  yields \eqref{eq:cov-decomposition}; both terms depend on $Z_Y$ only
  through $P_{\mathrm{add},Y}$.

  (ii) Let $U_Y\in\mathbb{R}^{N\times(N-p_Y)}$ be an orthonormal basis for
  $\operatorname{col}(M_{R_Y})$ ($1\le k_Y\le N-p_Y$).
  Writing $P_{\mathrm{add},Y}=U_Y\widetilde P U_Y^\top$ with $\widetilde P$
  Haar-uniform of rank $k_Y$ on $\mathbb{R}^{N-p_Y}$, orthogonal invariance
  gives $\mathbb{E}[\widetilde P]=\frac{k_Y}{N-p_Y}I_{N-p_Y}$, so
  \begin{equation}\label{eq:app-haar-projector-mean}
    \mathbb{E}_{\mathrm{Haar}}[P_{\mathrm{add},Y}]
    = \frac{k_Y}{N-p_Y}\,U_Y U_Y^\top
    = \frac{k_Y}{N-p_Y}\,M_{R_Y}.
  \end{equation}
  By linearity of the trace and $M_{R_Y}\widehat\Sigma_Y
  M_{R_Y}=\widehat\Sigma_{R,Y}$,
  \begin{equation}\label{eq:app-haar-trace-mean}
    \mathbb{E}_{\mathrm{Haar}}\!\left[\operatorname{tr}\!\left(P_{\mathrm{add},Y}
    \widehat\Sigma_Y\right)\right]
    = \frac{k_Y}{N-p_Y}\operatorname{tr}\!\left(M_{R_Y}\widehat\Sigma_Y\right)
    = \frac{k_Y}{N-p_Y}\operatorname{tr}(\widehat\Sigma_{R,Y}),
  \end{equation}
  giving $\mathbb{E}_{\mathrm{Haar}}[R^2_{Z\mid R,Y}]=k_Y/(N-p_Y)$.
  Using $M_{R_Y}=I_N-P_{R_Y}$ and $\operatorname{tr}(O(\widehat\Sigma_Y))=0$,
  \begin{equation}\label{eq:app-haar-offdiag-mean}
    \mathbb{E}_{\mathrm{Haar}}\!\left[\operatorname{tr}\!\left(P_{\mathrm{add},Y}
    O(\widehat\Sigma_Y)\right)\right]
    =
    \frac{k_Y}{N-p_Y}\operatorname{tr}\!\left((I_N-P_{R_Y})O(\widehat\Sigma_Y)\right)
    =
    -\frac{k_Y}{N-p_Y}\operatorname{tr}\!\left(P_{R_Y}O(\widehat\Sigma_Y)\right),
  \end{equation}
  and dividing by $\operatorname{tr}(\widehat\Sigma_{R,Y})>0$ gives
  \eqref{eq:haar-cov-null}.

  Now let
  $\mathbf{1}_N\in\operatorname{col}(R_1)\subset\operatorname{col}(R_2)$ with
  $p_1<p_2<N$ and
  $\operatorname{tr}(\widehat\Sigma_{R_1,Y})\ge\operatorname{tr}(\widehat\Sigma_{R_2,Y})>0$
  (since $P_{R_2}-P_{R_1}$ is a nonzero orthogonal projector onto
  $\operatorname{col}(M_{R_1}R_2)$ and $\widehat\Sigma_Y\succeq 0$).
  Then $d_j:=(N-p_j)\operatorname{tr}(\widehat\Sigma_{R_j,Y})$
  satisfies $d_1>d_2>0$.
  Writing $a_j:=\operatorname{tr}(P_{R_j}O(\widehat\Sigma_Y))$ and $\Delta
  a:=\operatorname{tr}((P_{R_2}-P_{R_1})O(\widehat\Sigma_Y))$, we have
  $a_2=a_1+\Delta a$; here $\Delta a\ge 0$ is equivalent to
  $\mathrm{Cov}_{R_2\mid R_1,Y}\ge 0$ because
  $\operatorname{tr}(\widehat\Sigma_{R_1,Y})>0$ and $P_{R_2}-P_{R_1}$ is the
  orthogonal projector onto $\operatorname{col}(M_{R_1}R_2)$ (whereas the
    sign of $\Delta a$ is not automatic because $O(\widehat\Sigma_Y)$ is
  indefinite with zero trace).
  At any fixed $1\le k_1=k_2=k\le N-p_2$,
  \[
    \frac{k\,a_2}{d_2} - \frac{k\,a_1}{d_1}
    = k\,\frac{a_1(d_1-d_2) + d_1\Delta a}{d_1 d_2}.
  \]
  Thus weak monotonicity holds if and only if $a_1(d_1-d_2)+d_1\Delta a\ge
  0$, i.e., $\Delta a\ge -a_1(d_1-d_2)/d_1$ (allowing moderately negative
  $\Delta a$ when $a_1>0$).
  In particular, $a_1\ge 0$ and $\Delta a\ge 0$ are sufficient (not pointwise
  necessary) for $\mathbb{E}_{\mathrm{Haar}}[\mathrm{Cov}_{Z\mid
  R_2,Y}]\le\mathbb{E}_{\mathrm{Haar}}[\mathrm{Cov}_{Z\mid R_1,Y}]\le 0$.
  Under $a_1\ge 0$ and $\Delta a\ge 0$, equality holds if and only if
  $a_1=\Delta a=0$ (e.g., diagonal $\widehat\Sigma_Y$), and strict inequality
  holds if and only if $a_2>0$.
  When $k_2\neq k_1$, $k_j$ differs across $j\in\{1,2\}$ and one compares
  $-k_2 a_2/d_2$ directly against $-k_1 a_1/d_1$.
\end{proof}

\begin{proof}[Proof of \Cref{cor:bilinear-sentiment-impossibility}]
  Any rule $g(h)$ depending only on the headline $h$ assigns both firms the same
  score, so $g(h) - g(h) = 0$.
  Under a linear rule $s_i(h) = a_i + \langle w, m_i + h \rangle$, the headline
  term $\langle w, h \rangle$ cancels between firms $i$ and $j$, leaving the
  state-invariant spread $(a_i - a_j) + \langle w, m_i - m_j \rangle$.
  Meanwhile their systematic return spread $\langle B_i - B_j, F \rangle$
  reverses sign when $F$ is replaced by $-F$, so no fixed linear spread can
  match its sign across opposing shocks.
\end{proof}

\begin{proof}[Proof of \Cref{prop:rolling-probe-rotation}]
  Because $\lambda > 0$,
  $H := (NL)^{-1}\sum_{i=1}^N\sum_{t=1}^L x_{it} x_{it}^\top +
  \lambda I \succ 0$
  is symmetric positive definite, so \eqref{eq:probe-ridge-objective} is
  strictly convex with unique first-order solution
  \[
    H w = \frac{1}{NL}\sum_{j=1}^N\sum_{t=1}^L x_{jt}\,\tilde r_{j,t+1}.
  \]
  Substituting $x_{jt} = m_j + v_{jt}$ together with the window averages
  $\bar r_j = L^{-1}\sum_{t=1}^L \tilde r_{j,t+1}$ and
  $c = (NL)^{-1}\sum_{j=1}^N\sum_{t=1}^L v_{jt}\,\tilde r_{j,t+1}$ gives
  \[
    H w = \frac{1}{N}\sum_{j=1}^N m_j \bar r_j + c.
  \]
  Left-multiplying by $H^{-1}$ and taking the inner product with any $x$ yields
  \eqref{eq:rolling-probe-solution}:
  \[
    \langle w, x \rangle
    = \frac{1}{N}\sum_{j=1}^N \langle x, H^{-1} m_j \rangle\,\bar r_j
    + \langle x, H^{-1} c \rangle
    = \frac{1}{N}\sum_{j=1}^N k(x, m_j)\,\bar r_j + \langle x, H^{-1} c \rangle.
  \]
  Because $m_j$ is centered across firms ($\sum_{j=1}^N m_j = 0$),
  linearity gives
  $\sum_{j=1}^N k(x, m_j) = \langle x, H^{-1}\sum_{j=1}^N m_j \rangle = 0$.
  Differencing \eqref{eq:rolling-probe-solution} across two windows sharing $H$,
  $c$, test text $x$, loadings $B_j$, and training-firm mean profiles $m_j$
  cancels $\langle x, H^{-1} c \rangle$ and keeps the weights $k(x, m_j)$
  unchanged; substituting \eqref{eq:window-mean-return} then yields
  \eqref{eq:rolling-probe-rotation}.
  When $m_j$ moves between windows (keeping $H$, $c$, and $x$ fixed),
  $k^{(2)}(x, m_j^{(2)})\,\bar{r}_j^{(2)} - k^{(1)}(x,
  m_j^{(1)})\,\bar{r}_j^{(1)}
  = k^{(2)}(x, m_j^{(2)})\,\Delta\bar{r}_j + \bigl(k^{(2)}(x, m_j^{(2)}) -
  k^{(1)}(x, m_j^{(1)})\bigr)\,\bar{r}_j^{(1)}$, so the profile-shift term
  enters explicitly even if $\Delta\bar{r}_j = 0$.

  Finally, because $m_j = L^{-1}\sum_{t=1}^L x_{jt}$ implies
  $\sum_{t=1}^L v_{jt} = 0$, the cross-terms between $m_j$ and $v_{jt}$ vanish
  in $H$:
  $H = \Sigma_{\mathrm{id}} + \Sigma_{\mathrm{val}} + \lambda I$, where
  $\Sigma_{\mathrm{id}} := N^{-1}\sum_j m_j m_j^\top \succeq 0$ and
  $\Sigma_{\mathrm{val}} := (NL)^{-1}\sum_{j,t} v_{jt} v_{jt}^\top \succeq 0$.
  Writing $M_1 := \Sigma_{\mathrm{val}} + \lambda I \succ 0$ and
  $M_2 := H = M_1 + \Sigma_{\mathrm{id}}$, the resolvent identity gives
  $M_1^{-1} - M_2^{-1} = M_1^{-1}\Sigma_{\mathrm{id}}^{1/2}
  (I + \Sigma_{\mathrm{id}}^{1/2}M_1^{-1}\Sigma_{\mathrm{id}}^{1/2})^{-1}
  \Sigma_{\mathrm{id}}^{1/2}M_1^{-1} \succeq 0$.
  When $\bar r_j = 0$, $w = H^{-1}c$ therefore satisfies
  $c^\top w = c^\top M_2^{-1} c \le c^\top M_1^{-1} c = c^\top
  w_{\mathrm{oracle}}^{\mathrm{val}}$,
  strictly whenever $\Sigma_{\mathrm{id}} M_1^{-1} c \neq 0$, establishing
  attenuation along $c$ (for an arbitrary vector $x \neq c$,
  $x^\top(M_1^{-1} - M_2^{-1})c$ has indeterminate sign), whereas training
  on demeaned news $v_{jt}$ sets $\Sigma_{\mathrm{id}} = 0$ and recovers
  $w_{\mathrm{oracle}}^{\mathrm{val}}$.
\end{proof}

\begin{proof}[Proof of \Cref{prop:psf-perturbation}]
  Let $(I - W)Q = U\Sigma V^\top$ be a singular value decomposition with
  singular values $0 \le \sigma_1 \le \dots \le \sigma_{N-1}$, ordered from
  smallest to largest.
  Any $B \in \mathbb{R}^{N \times r}$ with $B^\top\mathbf{1} = 0$ lies in
  $\operatorname{col}(Q)$, so $B = Q\alpha$ with $\alpha = Q^\top B$.
  The $K$ columns of $\widehat B = Q V_K$ span the leading $K$ right singular
  vectors of $(I - W)Q$, so $(I - P)B = Q(I - V_K V_K^\top)\alpha = Q V_{>K}
  V_{>K}^\top \alpha$.
  Because every remaining singular value satisfies $\sigma_j \ge \sigma_{K+1} =
  \sigma > 0$,
  \[
    \lVert (I - W)B \rVert_F^2
    = \sum_{j=1}^{N-1} \sigma_j^2 \lVert v_j^\top \alpha \rVert_2^2
    \ge \sigma^2 \sum_{j=K+1}^{N-1} \lVert v_j^\top \alpha \rVert_2^2
    = \sigma^2 \lVert (I - P)B \rVert_F^2,
  \]
  and taking square roots yields \eqref{eq:psf-perturbation-bound}.
  Under the peer-adjustment equilibrium $B^{\mathrm{raw}} =
  (1 - \rho)\Xi^{\mathrm{raw}} + \rho W B^{\mathrm{raw}}$ of
  \citet{gawronsky_spatial_2027}, subtracting $W B^{\mathrm{raw}}$ gives
  $(I - W)B^{\mathrm{raw}} = (1 - \rho)(\Xi^{\mathrm{raw}} - W
  B^{\mathrm{raw}})$.
  Because $W\mathbf{1} = \mathbf{1}$, shifting both matrices by the same
  column-average matrix $\bar B = N^{-1}\mathbf{1}\mathbf{1}^\top
  B^{\mathrm{raw}}$ leaves $(I - W)(B^{\mathrm{raw}} - \bar B) =
  (I - W)B^{\mathrm{raw}}$ and
  $(\Xi^{\mathrm{raw}} - \bar B) - W(B^{\mathrm{raw}} - \bar B) =
  \Xi^{\mathrm{raw}} - W B^{\mathrm{raw}}$ unchanged, giving
  $\lVert (I - W)B \rVert_F = (1 - \rho)\lVert \Xi - W B \rVert_F$.
\end{proof}

\section{Annual held-out loadings, updating contrasts, and firm-level
tests}\label{app:heldout-annual}

Across all nine evaluation years from 2018 through exploratory partial 2026
(full annual cells in \Cref{tab:heldout-appendix-annual} of
\Cref{app:annual-varimax}), annually updated SPFs beat matched topics in every
year (9/9), delivering annual held-out adjusted $R^2$ gains over FF5+MOM
between $+3.80$ percentage points (2018) and $+7.90$ percentage points (2025,
reaching $+7.52$ in 2022) and a day-weighted full-sample average of
\ppvalue{p2-ho-full-psf-pct}\% versus \ppvalue{p2-ho-full-ref-pct}\%
(FF5+MOM), \ppvalue{p2-ho-full-top-pct}\% (topics), and
\ppvalue{p2-ho-full-me-pct}\% (mean embeddings).
Under the calibrated restricted-null wild bootstrap on native-unit factors
($B=\num[group-separator={,}]{\ppvalue{p2-ho-firm-n-boot}}$),
39--77 of \ppvalue{p2-roll-n-firms} firms carry significant joint SPF loadings
at $q<0.05$ in each complete year (averaging
  \ppvalue{p2-ho-firm-ann-mean-ex26}, \ppvalue{p2-ho-firm-2026-fdr05} in partial
2026, and \ppvalue{p2-ho-firm-pooled-fdr05} pooled).
Over complete post-anchor years 2019--2025, $K=5$ versus $K=10$ annual-updating
difference-in-differences contrasts (\Cref{tab:heldout-appendix-annual},
Panel~B) show that at $K=5$ annual SPF updating adds
$+\ppvalue{p2-ho-did-k5-upd-psf-pp}$ percentage points
($p=\ppvalue{p2-ho-did-k5-upd-psf-p}$), beating updating of mean embeddings
($+\ppvalue{p2-ho-did-k5-psf-vs-me-pp}$,
$p=\ppvalue{p2-ho-did-k5-psf-vs-me-p}$) and topics
($+\ppvalue{p2-ho-did-k5-psf-vs-top-pp}$,
$p=\ppvalue{p2-ho-did-k5-psf-vs-top-p}$).
At $K=10$, annual SPF updating adds
$+\ppvalue{p2-ho-1925-roll-minus-fix-psf-pp}$ percentage points (95\% CI
$[-0.02, 0.29]$, $p=\ppvalue{p2-ho-1925-roll-minus-fix-psf-p}$), with the DiD
contrast versus mean embeddings at $\ppvalue{p2-ho-did-k10-psf-vs-me-pp}$
percentage points ($p=\ppvalue{p2-ho-did-k10-psf-vs-me-p}$) and versus topics
at $+\ppvalue{p2-ho-did-k10-psf-vs-top-pp}$ percentage points
($p=\ppvalue{p2-ho-did-k10-psf-vs-top-p}$), reflecting how little annual
re-estimation adds across all ten-factor text bases once the frozen 2017 level
advantage is established.
Across all \ppvalue{p2-bench-donor-n-year-folds} donor year-folds,
sector-residualized $B_{10}$ maintains full column rank
\ppvalue{p2-bench-donor-min-rank} with condition numbers
$\ppvalue{p2-bench-cond-b-min}$--$\ppvalue{p2-bench-cond-b-max}$ (median
$\ppvalue{p2-bench-cond-b-med}$) and singular-value cutoffs
$\sigma_{11}\in[\ppvalue{p2-bench-sigma-k1-min},\ppvalue{p2-bench-sigma-k1-max}]$;
damped $(I-\num{0.5}W_1^\flat)Q$ maintains Grassmann overlap
$\ppvalue{p2-bench-grass-iw-rho05-min}$--$\ppvalue{p2-bench-grass-iw-rho05-max}$
with $(I-W_1^\flat)Q$.

\section{Rank selection, parallel analysis, and conditional
placebos}\label{app:rank-selection}

\begin{figure}[htbp]
  \centering
  \import{images/}{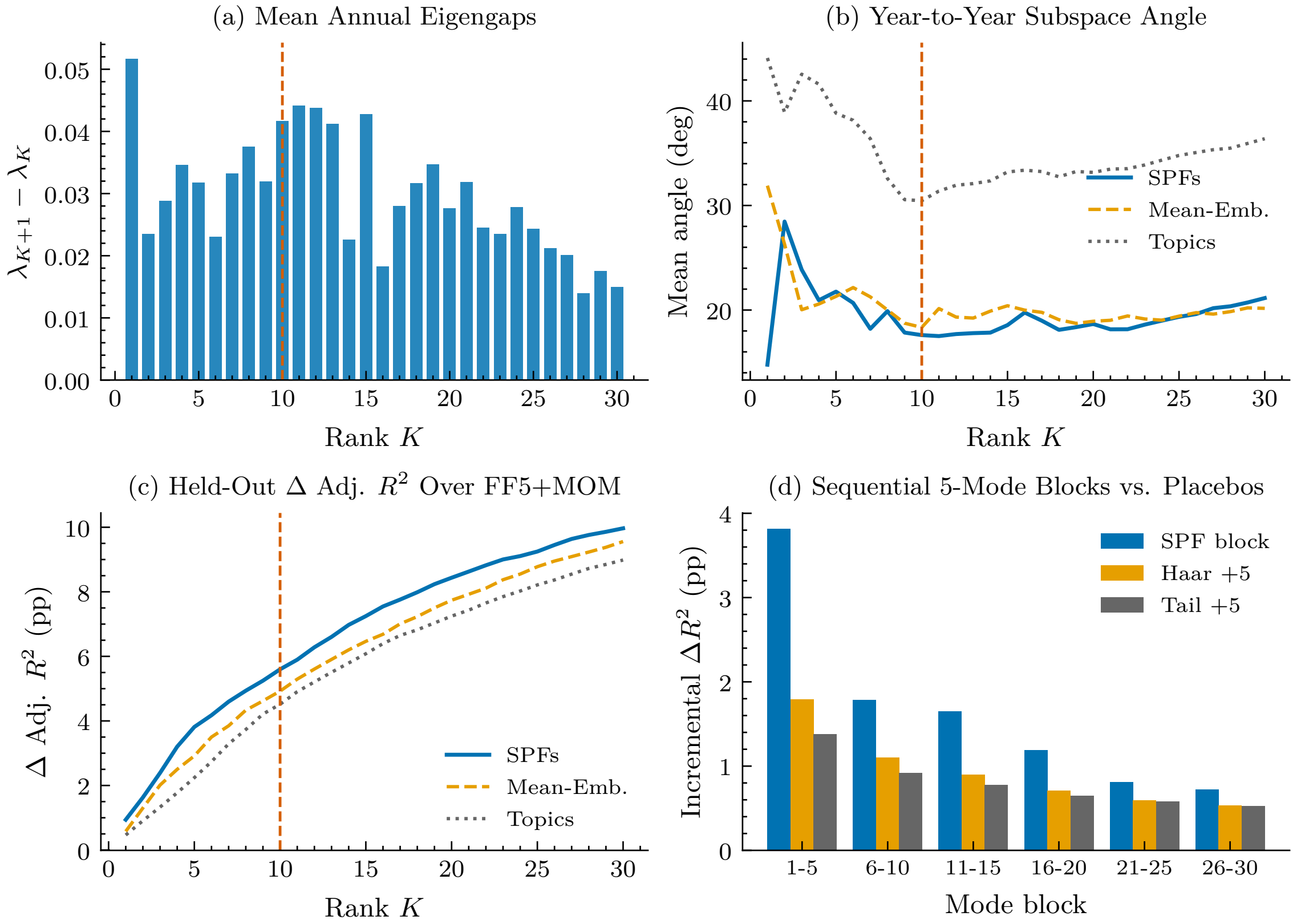}
  \caption[Rank selection, subspace stability, and placebos ($K=1$ to
  $30$)]{Rank selection across $K=1,\dots,30$ (100 firms, 2018--2026): (a) mean
    annual eigengaps $\lambda_{K+1}-\lambda_K$, (b) year-to-year
    principal-angle stability, (c) held-out incremental adjusted $R^2$ over
    FF5+MOM, and (d) sequential five-mode blocks versus conditional Haar-random
  and tail-eigenvector placebos.}
  \label{fig:p2-rank-selection}
\end{figure}

\Cref{fig:p2-rank-selection} and \Cref{tab:heldout-appendix-placebos} audit
dimensionality across $K=1,\dots,30$.
In \ppvalue{p2-rank-eigengap-band-yrs} of 9 formation years, the largest
operator eigengap falls between ranks 8 and 13; across $K\ge 2$ (excluding
$K=1$ at $14.77^\circ$), year-to-year principal-angle subspace stability
reaches its minimum at $K=10$--$11$ ($\ppvalue{p2-rank-angle-k10-deg}^\circ$
at $K=10$, $\ppvalue{p2-rank-angle-k11-deg}^\circ$ at $K=11$).
SPFs beat topics and mean embeddings at every $K=1,\dots,30$, while parallel
analysis detects structure out to ranks \ppvalue{p2-rank-pa-global-kstar}
(global row permutation) and \ppvalue{p2-rank-pa-sector-kstar} (within-sector).
At $K=10$, standalone Haar-random and tail-eigenvector placebos gain
$+\ppvalue{p2-rank-haar-k10-pp}$ and $+\ppvalue{p2-rank-tail-k10-pp}$
percentage points over FF5+MOM, leaving SPF advantages of
$+\num[round-mode=places,round-precision=2]{\fpeval{\ppvalue{p2-ho-full-psf-gain-pp}-\ppvalue{p2-rank-haar-k10-pp}}}$
and
$+\num[round-mode=places,round-precision=2]{\fpeval{\ppvalue{p2-ho-full-psf-gain-pp}-\ppvalue{p2-rank-tail-k10-pp}}}$
percentage points.
Conditional five-mode blocks separate gross incremental gains from net excess
over placebos (e.g., modes 11--15 add $+\ppvalue{p2-rank-blk-11-15-gross-pp}$
gross, $+\ppvalue{p2-rank-blk-11-15-net-pp}$ net above Haar), supporting
$K=10$ as a parsimonious primary rank alongside weaker residual
structure beyond it.

\IfFileExists{generated/heldout_appendix_placebos.tex}{%
  % AUTO-GENERATED by render-paper2-heldout-loadings; edit the producer, not this file.
\begin{table}[htbp]
\centering\scriptsize
\setlength{\tabcolsep}{3pt}
\caption[Sequential five-mode SPF blocks vs.\ conditional Haar-random and tail-eigenvector placebos]{Sequential five-mode SPF blocks vs.\ conditional Haar-random and tail-eigenvector (modes 31--99) placebos across $K \in \{5, 10, 15, 20, 25\}$ ($B=999$ draws; percentage points of five-fold held-out adjusted $R^2$).}
\label{tab:heldout-appendix-placebos}
\resizebox{\linewidth}{!}{%
\begin{tabular}{lrrrrrrrr}
\toprule
Block & Alone & Seq. $\Delta$ & Wild $p$ & Haar mean & Net vs. Haar & Haar $p$ & Tail mean & Tail $p$ \\
\midrule
Modes 1-5 & $+$3.81 & $+$3.81 & 0.001 & $+$1.79 & $+$2.02 & 0.001 & $+$1.37 & 0.001 \\
Modes 6-10 & $+$2.73 & $+$1.79 & 0.001 & $+$1.10 & $+$0.68 & 0.001 & $+$0.92 & 0.001 \\
Modes 11-15 & $+$3.11 & $+$1.65 & 0.001 & $+$0.90 & $+$0.75 & 0.001 & $+$0.78 & 0.001 \\
Modes 16-20 & $+$2.75 & $+$1.19 & 0.001 & $+$0.70 & $+$0.48 & 0.001 & $+$0.65 & 0.001 \\
Modes 21-25 & $+$2.11 & $+$0.81 & 0.001 & $+$0.59 & $+$0.22 & 0.001 & $+$0.58 & 0.001 \\
Modes 26-30 & $+$1.33 & $+$0.72 & 0.001 & $+$0.53 & $+$0.19 & 0.001 & $+$0.52 & 0.001 \\
\bottomrule
\end{tabular}%
}
\end{table}
}{}

\section{Summary of key empirical diagnostics}\label{app:p2-core-diag}

\Cref{tab:p2-core-diagnostics-summary} summarizes encoder, compression,
geometry, and pretraining ablations (frozen 2022, 820 sessions), the
eight-year vintage-matched ChronoBERT panel, the nine-year news-date Qwen3-8B
centroid PCA comparator, \citet{patton_politis_white_2009} resampling
checks, and the price-recap exclusion check; full SDF spanning,
cross-sectional pricing, macro-emergence, and
17-rung diagnostic exhibits appear in
\Cref{app:cov-sdf-port,app:pit,app:macro,app:frozen2022,app:validity}.

\IfFileExists{generated/core_diagnostics_summary_table.tex}{%
  % AUTO-GENERATED by render-paper2-exhibits; edit the producer, not this file.
\begin{table}[htbp]
\centering\scriptsize
\setlength{\tabcolsep}{3pt}
\caption[Summary of core robustness and identification diagnostics]{Summary of core robustness and identification diagnostics. Panel~A condenses the 17-rung encoder, Matryoshka, geometry, and pretraining ladder at $K=10$ (frozen 2022 $\to$ 2023--2026, 820~d; $m=128$/firm, $m=64$ pre-2023 for CLM/MLM); Null is the within-sector permutation mean (vs.\ $-2.27$~pp analytic Haar expectation in \eqref{eq:haar-cov-null}). Panel~B reports 8-year vintage-matched ChronoBERT and 9-year Qwen3-8B centroid PCA ($C_{10}$) rolling comparators with block-bootstrap 95\% CIs. Panel~C reports permutation rank errors and block-length invariance; Panel~D re-evaluates held-out 2019--2025 common variation and next-day rolling-probe alignment ($p_{\mathrm{b}}$ percentile, $p_{\mathrm{s}}$ studentized $L=2$ SBB) after excluding price-recap articles. Full exhibits appear in the online diagnostic appendix.}
\label{tab:p2-core-diagnostics-summary}
\resizebox{\linewidth}{!}{%
\begin{tabular}{@{}lrrrrrr@{}}
\toprule
\multicolumn{7}{@{}l}{\emph{Panel A: Selected rungs of the 17-rung encoder, MRL, geometry, and pretraining ladder ($K=10$, frozen 2022 $\to$ 2023--2026, 820~d)}} \\
\emph{Representation rung} & \emph{Cov.\ $R^2$} & \emph{$B_{10}\mid T_{10}$ raw} & \emph{Null} & \emph{Excess (pp)} & \emph{$p_{\mathrm{cov}}$} & \emph{Ind.\ AUROC} \\
\midrule
Qwen3-8B (4096-d) & 6.64 & 2.57 & $-$2.16 & +4.73 & 0.001 & 0.652 \\
Qwen3-8B MRL (256-d) & 6.35 & 2.51 & $-$2.13 & +4.63 & 0.001 & 0.638 \\
Qwen3-8B MRL (32-d) & 5.69 & 2.25 & $-$2.19 & +4.45 & 0.001 & 0.636 \\
Qwen3-4B (2560-d) & 6.66 & 2.56 & $-$2.17 & +4.74 & 0.001 & 0.651 \\
Qwen3-0.6B (1024-d) & 6.71 & 2.52 & $-$2.15 & +4.67 & 0.001 & 0.648 \\
BGE-large-v1.5 (1024-d) & 6.21 & 2.22 & $-$2.15 & +4.37 & 0.001 & 0.658 \\
BGE-M3 (1024-d) & 6.53 & 2.31 & $-$2.14 & +4.45 & 0.001 & 0.639 \\
EmbeddingGemma-300M (768-d) & 6.46 & 2.55 & $-$2.13 & +4.68 & 0.001 & 0.656 \\
ChronoBERT-2022 (768-d, PIT) & 3.72 & 1.28 & $-$2.14 & +3.42 & 0.001 & 0.608 \\
Qwen3-8B Energy ($\mathcal{E}_g$, 4096-d) & 5.53 & 1.13 & $-$2.15 & +3.28 & 0.001 & 0.669 \\
TF-IDF lexical ($W_{1,g}$, 4096-d) & 5.30 & 1.77 & $-$2.21 & +3.98 & 0.001 & 0.651 \\
CLM causal LM (1152-d, pre-2023) & 6.39 & 1.58 & $-$2.37 & +3.95 & 0.001 & 0.590 \\
MLM-40\% (1152-d, pre-2023) & 5.80 & 0.63 & $-$2.31 & +2.94 & 0.001 & 0.557 \\
\addlinespace
\multicolumn{7}{@{}l}{\emph{Panel B: Chronological PIT ChronoBERT (8y) and rolling Qwen3-8B Centroid PCA ($K=10$, 9y) comparators}} \\
\emph{Causal rolling specification} & \emph{Part.\ $R^2$} & \emph{Raw cov.} & \emph{Null} & \emph{Excess (pp)} & \emph{$p_{\mathrm{cov}}$} & \emph{Raw 95\% CI (pp)} \\
ChronoBERT-PIT (8y): $B_{10}\mid\mathrm{Sectors}$ & 18.51 & 5.49 & $-$1.07 & +6.56 & 0.001 & [4.70, 6.27] \\
ChronoBERT-PIT (8y): $B_{10}\mid\mathrm{Sectors}+T_{10}$ & 17.98 & 2.30 & $-$2.21 & +4.51 & 0.001 & [1.53, 3.03] \\
ChronoBERT-PIT (8y): $T_{10}\mid\mathrm{Sectors}+B_{10}$ & 18.14 & 0.76 & $-$2.61 & +3.37 & 0.001 & [0.15, 1.41] \\
Qwen3-8B Centroid PCA (9y): $C_{10}\mid\mathrm{Sectors}$ & 19.66 & 5.16 & $-$1.18 & +6.35 & 0.001 & [4.37, 6.06] \\
Qwen3-8B (9y): $B_{10}\mid\mathrm{Sectors}+C_{10}$ & 19.07 & 3.01 & $-$2.65 & +5.66 & 0.001 & [2.44, 3.60] \\
Qwen3-8B (9y): $C_{10}\mid\mathrm{Sectors}+B_{10}$ & 17.95 & 0.51 & $-$3.13 & +3.64 & 0.001 & [0.00, 0.98] \\
Paired Qwen3-8B (9y): $B_{10} - C_{10}$ & +1.09 & +2.01 & -- & -- & -- & [+1.60, +2.46] \\
\addlinespace
\multicolumn{7}{@{}l}{\emph{Panel C: Resampling invariance on $B_{10}\mid\mathrm{Sectors}+T_{10}$ Cov.\ $R^2$ (999 perm.\ rank err: 0; PPW $\hat L=77.9$~d)}} \\
Stationary block 95\% CI (pp) & $L=21$: & [2.52, 4.28] & $L=42$: & [2.38, 4.44] & PPW $L=78$: & [2.15, 4.75] \\
\addlinespace
\multicolumn{7}{@{}l}{\emph{Panel D: Price-recap exclusion (31.5\% excluded; $m=100$/firm-yr, zero re-embedding)}} \\
Held-out 2019--2025 ($K=10$, 5-fold) & Fix: 46.03\% & Roll: 45.85\% & Ret.: 103.3\% & vs.\ FF6: +5.83 & vs.\ $T_{10}$: +1.43 & $p=0.001$ \\
Next-day probe: Full-100 ($r_{\mathrm{part}}$) & Raw: +0.227 & Dem.: +0.015 & SPF: $-$0.024 & Joint: $-$0.024 & $p_{\mathrm{b}}=0.002$ & $p_{\mathrm{s}}=0.007$ \\
Next-day probe: 6-split disjoint & Raw: +0.064 & Dem.: +0.029 & SPF: +0.005 & Joint: +0.013 & $p_{\mathrm{b}}=0.074$ & $p_{\mathrm{s}}=0.115$ \\
\bottomrule
\end{tabular}%
}
\end{table}
}{}

\clearpage
\input{targets/arxiv/catalog-boundary}
\section{Proof of sequential Procrustes invariance}\label{app:procrustes-proof}

\begin{proof}[Proof of \Cref{prop:procrustes-invariance}]
  (i) By induction: $\widetilde Z(Y_0)=Z(Y_0)$ depends only on news at or
  before $t_0(Y_0)$; for $Y>Y_0$, both $Z(Y)$ and $\widetilde Z(Y-1)$ are
  measurable at $t_0(Y)$, so the SVD of $Z(Y)^\top\widetilde Z(Y-1)$ and
  $\widehat\Omega(Y)=U(Y)V(Y)^\top$ introduce no return or post-$t_0(Y)$ text
  look-ahead.

  (ii) Under $Z(Y)\mapsto Z(Y)\Omega_Y$ ($\Omega_Y\in\mathcal{O}(K)$), full
  column rank of $X_{Z,-g}$ yields $H_{Z,-g}(Y)\mapsto H_{Z,-g}(Y)\Omega_Y$
  and $f_{Z,t}^{(-g)}\mapsto\Omega_Y^\top f_{Z,t}^{(-g)}$ (likewise under
  $X^+$ since $(X\Omega_Y)^+=\Omega_Y^\top X^+$), preserving the regressor
  span and adjusted $R^2$ in \eqref{eq:heldout-ts-reg}.
  For any control block $R_Y$ and firm permutation $\Pi_m$,
  \begin{equation}\label{eq:app-procrustes-colspace}
    \operatorname{col}\!\left(M_{R_Y}Z(Y)\Omega_Y\right)
    = \operatorname{col}\!\left(M_{R_Y}Z(Y)\right),
  \end{equation}
  \begin{equation}\label{eq:app-procrustes-perm-colspace}
    \operatorname{col}\!\left(M_{R_Y}\Pi_m Z(Y)\Omega_Y\right)
    = \operatorname{col}\!\left(M_{R_Y}\Pi_m Z(Y)\right),
  \end{equation}
  leaving $P_{\mathrm{add},Y}$, partial $R^2$, $\mathrm{Diag}_{Z\mid R}$,
  $\mathrm{Cov}_{Z\mid R}$, and every permutation or bootstrap
  replicate unchanged.

  (iii) Replacing $\widetilde Z(Y)$ by $\widetilde Z(Y)\Omega_0$ across all
  $Y$ maps native-unit returns to $\Omega_0^\top f_{Z,t}^{(-g)}$ and
  $\Omega_0^\top f^{\mathrm{port}}_t$, preserving the multi-year column space
  of $[\mathbf{1},F]$ and leaving pooled partial $F$-statistics, attribution
  shares and alphas, macro $R^2$, $\Delta R^2$, and HAC Wald
  quadratic forms unchanged.
  For test assets $\Omega_0^\top f^{\mathrm{port}}_t$,
  $(\widehat\alpha,\widehat\Sigma_e)\mapsto(\Omega_0^\top\widehat\alpha,\Omega_0^\top\widehat\Sigma_e\Omega_0)$,
  preserving $\widehat\alpha^\top\widehat\Sigma_e^{-1}\widehat\alpha$,
  GRS~$F$, and $\Delta\mathrm{SR}^2$.
  Rescaling each column of $W^{\mathrm{port}}_{Y-1}$ annually by
  $0.5\sum_i|w_{i,k}|$ multiplies returns by a year-dependent diagonal matrix
  $D_Y(\Omega_0)$, preserving within-year spans but not cross-year global
  $\mathcal{O}(K)$ scaling (native-unit sensitivity checks confirm virtually
  identical spanning inference).
\end{proof}

\section{Annual held-out loadings and Varimax basis
interpretation}\label{app:annual-varimax}

\Cref{tab:heldout-appendix-annual} provides the year-by-year five-fold held-out
adjusted $R^2$ panel across 2018--2026 (with exploratory partial 2026),
calibrated firm-level wild-bootstrap discovery counts on native-unit factors,
and $K=5$ versus $K=10$ annual-updating difference-in-differences contrasts
summarized in \Cref{app:heldout-annual}.
\Cref{tab:p2-varimax-interpretation} reports the orthogonal Kaiser Varimax
rotation $L_{2017}=B_{2017}R$ ($R\in O(10)$) of the frozen 2017 basis, listing
Rayleigh reconstruction costs $\bar{\lambda}_j$, effective firm participation
$N_{\mathrm{eff}}$, top positive and negative loading firms, and leading
sector-neutral and dollar-neutral daily macro-factor correlations for the ten
clusters plotted in \Cref{fig:p2-varimax-cumulative}.

\IfFileExists{generated/heldout_appendix_annual.tex}{%
  % AUTO-GENERATED by render-paper2-heldout-loadings; edit the producer, not this file.
\begin{table}[htbp]
\centering\footnotesize
\setlength{\tabcolsep}{4pt}
\caption[Annual five-fold held-out adjusted $R^2$ across 2018--2026]{Annual five-fold held-out adjusted $R^2$ across 2018--2026 (2026 ends April~10), firm-level restricted-null wild-bootstrap discovery counts ($B=19{,}999$), and $K=5$ vs.\ $K=10$ annual-updating difference-in-differences.}
\label{tab:heldout-appendix-annual}
\resizebox{\linewidth}{!}{%
\begin{tabular}{lrrrrrr}
\toprule
Eval. Year & Days & FF5+MOM & +Topics & +MeanEmb & +SPFs & Firms $q<0.05$ \\
\midrule
\multicolumn{7}{l}{\emph{Panel A: Annual 5-fold held-out adjusted $R^2$ (\%, $K=10$) and calibrated firm FDR counts ($B=19{,}999$)}} \\
2018 & 251 & 44.81 & 48.10 & 48.19 & 48.61 & 40/100 \\
2019 & 252 & 37.92 & 40.45 & 40.61 & 41.12 & 39/100 \\
2020 & 253 & 62.58 & 66.65 & 66.93 & 66.84 & 54/100 \\
2021 & 252 & 37.21 & 42.08 & 42.31 & 43.03 & 54/100 \\
2022 & 251 & 49.95 & 56.35 & 56.39 & 57.47 & 77/100 \\
2023 & 250 & 32.76 & 36.52 & 37.01 & 37.89 & 44/100 \\
2024 & 252 & 24.75 & 29.91 & 30.65 & 31.46 & 54/100 \\
2025 & 250 & 36.13 & 41.78 & 42.84 & 44.02 & 65/100 \\
2026 (partial) & 68 & 31.41 & 37.44 & 38.47 & 38.79 & 2/100 \\
\midrule
\textbf{Day-weighted 2018--2026} & 2,079 & 40.47 & 44.99 & 45.40 & \textbf{46.07} & \textbf{95/100} (pooled) \\
\addlinespace
\multicolumn{7}{l}{\emph{Panel B: Annual updating gains and Difference-in-Differences (2019--2025 complete years, pp)}} \\
\emph{Contrast} & \emph{$K=5$ Est.} & \emph{$K=5$ 95\% CI} & \emph{$K=5$ $p$} & \emph{$K=10$ Est.} & \emph{$K=10$ 95\% CI} & \emph{$K=10$ $p$} \\
SPF updating (Annual minus Fixed 2017) & $+$0.614 & [0.43, 0.79] & 0.001 & $+$0.134 & [$-$0.02, 0.29] & 0.087 \\
Mean-Emb. PCA updating & $+$0.015 & [$-$0.12, 0.17] & 0.853 & $+$0.135 & [$-$0.04, 0.31] & 0.123 \\
Topics updating & $+$0.090 & [$-$0.09, 0.29] & 0.367 & $-$0.047 & [$-$0.23, 0.15] & 0.633 \\
DiD: SPF minus Mean-Emb. PCA updating & $+$0.599 & [0.42, 0.76] & 0.001 & $-$0.001 & [$-$0.14, 0.15] & 0.991 \\
DiD: SPF minus Topics updating & $+$0.523 & [0.26, 0.79] & 0.001 & $+$0.181 & [$-$0.03, 0.38] & 0.084 \\
\bottomrule
\end{tabular}%
}
\end{table}
}{}

\IfFileExists{generated/varimax_interpretation.tex}{%
  % AUTO-GENERATED by render-paper2-expanded; edit varimax_exhibits.py.
\begin{table}[htbp]
\centering\scriptsize
\caption[Varimax rotation of the 2017 Spectral Peer Factor basis ($K=10$)]{Varimax orthogonal rotation of the fixed 2017 Spectral Peer Factor basis ($K=10$, $N=100$), ordered by Rayleigh reconstruction cost $\bar{\lambda}_j = r_j^\top \Lambda_{2017} r_j$. $N_{\mathrm{eff}} = 1/\sum_i L_{ij}^4$ reports effective firm participation per mode (mean drops from 27.7 unrotated to 11.0 rotated). Best SN $r$ and Best DN $r$ report the strongest daily Pearson correlation (2018--2026, 2,079 sessions) against FF5+MOM, 10-year Treasury yield changes, VIX log-changes, and WTI crude price changes (excluding the April 2020 negative-oil settlement) for sector-neutral (SN) and dollar-neutral (DN) unit-leverage portfolios.}
\label{tab:p2-varimax-interpretation}
\setlength{\tabcolsep}{3.5pt}
\resizebox{\ifdim\width>\linewidth\linewidth\else\width\fi}{!}{%
\begin{tabular}{@{}llrrllrr@{}}
\toprule
Mode & Economic cluster & $\bar{\lambda}$ & $N_{\mathrm{eff}}$ & Top $(+)$ firms & Top $(-)$ firms & Best SN $r$ & Best DN $r$ \\
\midrule
$V_{1}$ & Banks vs. Tech & 0.111 & 24.4 & JPM, BAC, C & GOOG, MSFT & HML ($+0.55$) & HML ($+0.73$) \\
$V_{2}$ & Oil \& Gas & 0.164 & 6.4 & BP, CVX, SHEL & MANU, SONY & Mkt ($-0.25$) & HML ($+0.57$) \\
$V_{3}$ & Staples vs. Semis & 0.210 & 25.5 & KO, TGT, PEP & INTC, NVDA & HML ($+0.32$) & Mkt ($-0.54$) \\
$V_{4}$ & Automakers & 0.215 & 6.5 & TM, F, GM & ORCL, CRM & HML ($+0.35$) & SMB ($+0.26$) \\
$V_{5}$ & Big Pharma & 0.217 & 6.0 & MRK, PFE, LLY & WMT, YUM & CMA ($+0.26$) & Mkt ($-0.48$) \\
$V_{6}$ & Airlines \& Aero. & 0.250 & 8.6 & UAL, AAL, DAL & QCOM, NVDA & SMB ($+0.29$) & SMB ($+0.35$) \\
$V_{7}$ & India ADRs & 0.258 & 5.9 & INFY, WIT, IBN & AAPL, NFLX & Mkt ($-0.24$) & Mkt ($-0.32$) \\
$V_{8}$ & Telecoms vs. Semis & 0.305 & 13.1 & TMUS, T, CMCSA & AMD, NVDA & Mkt ($-0.34$) & Mkt ($-0.52$) \\
$V_{9}$ & Mining \& Exch. & 0.331 & 6.7 & RIO, BHP, MSCI & DAL, BA & HML ($-0.39$) & Mom ($+0.18$) \\
$V_{10}$ & Payments & 0.341 & 7.4 & V, MA, PYPL & AMD, INTC & Mkt ($-0.24$) & CMA ($-0.26$) \\
\bottomrule
\end{tabular}}
\end{table}
}{}

\section{Rolling cross-sectional covariance, SDF spanning, and portfolio
attribution}\label{app:cov-sdf-port}

\Cref{tab:p2-rolling-common-risk} reports the full nine-year cross-sectional
variance--covariance decomposition \eqref{eq:cov-decomposition} conditioned on
trailing FF5+MOM betas, firm and date fixed effects, Yahoo Finance sectors, 35
operating industries, and matched or full-simplex LDA topics.
\Cref{tab:p2-sdf-spanning} and \Cref{tab:p2-apt-pricing} report the tradeable
sector-neutral factor-mimicking portfolio tests \eqref{eq:tradeable-weights},
confirming lower annual rebalancing turnover
($\ppvalue{p2-sdf-op-turnover-pct}\%$
vs.\ $\ppvalue{p2-sdf-top-turnover-pct}\%$)
and substantial \citet{chamberlain_rothschild_1983} residual eigenvalue
compression, while failing to reject joint zero unconditional pricing alpha
across exact GRS, GMM-HAC, block-wild bootstrap, Shanken-corrected
Fama--MacBeth, and expanding \citet{ledoit_wolf_2004} tangency tests.
(This 2,079-day daily cross-sectional projection with sector controls is
  distinct from the held-out 820-day single-parameter spatial autoregressive
residual filter without sector controls in \citealp{gawronsky_spatial_2027}.)

\IfFileExists{generated/rolling_common_risk.tex}{
  % AUTO-GENERATED by render-paper2-exhibits; edit the producer, not this file.
\begin{table}[htbp]
\centering\scriptsize
\setlength{\tabcolsep}{3pt}
\caption[Nine-year annual rolling panel comparing 32-topic LDA]{Nine-year annual rolling panel comparing 32-topic LDA ($T_K$) and $W_{1,g}$ peer-operator modes ($B_K$) on 100 firms and 2,079 sessions (2018-01-02--2026-04-10). Bases use prior-year news only (128 articles/firm, zero return inputs). Partial $R^2$ splits into firm variance (Diag.) and cross-firm covariance (Cov., pp) with 21-day block-bootstrap 95\% CIs and permutation $p_{\rm cov}$; Panel~C reports annual Procrustes Grassmann overlap and Cov.}
\label{tab:p2-rolling-common-risk}
\resizebox{\linewidth}{!}{%
\begin{tabular}{@{}lrrrrrrr@{}}
\toprule
Model / Contrast & Rank & Part.\ $R^2$ & Diag. & Cov. & Cov.\ 95\% CI & Null Cov. & $p_{\rm cov}$ \\
\midrule
\multicolumn{8}{@{}l}{\emph{Panel A: Primary matched rank $K=10$ (9-year annual rolling panel)}} \\
Topics ($T_{10}$) $\mid$ Sectors & 10.0 & 18.56 & 14.41 & 4.15 & [3.25, 5.13] & $-$1.22 & 0.001 \\
Operator ($B_{10}$) $\mid$ Sectors & 10.0 & 20.75 & 13.58 & 7.17 & [6.06, 8.29] & $-$1.17 & 0.001 \\
\quad Operator minus Topics (equal rank) & 10.0 & 2.19 & $-$0.83 & 3.02 & [2.64, 3.38] & -- & -- \\
\quad Operator $\mid$ Sectors + Topics (primary) & 10.0 & 19.22 & 15.83 & 3.39 & [2.48, 4.20] & $-$2.43 & 0.001 \\
\quad Topics $\mid$ Sectors + Operator (reverse) & 10.0 & 16.99 & 17.32 & $-$0.33 & [$-$1.21, 0.39] & $-$3.08 & 0.001 \\
Joint ($T_{10} + B_{10}$) $\mid$ Sectors & 20.0 & 34.21 & 27.31 & 6.91 & [5.90, 7.94] & $-$2.51 & 0.001 \\
Operator $\mid$ Industries (35) + Topics & 10.0 & 24.10 & 27.01 & $-$2.90 & [$-$3.91, $-$2.01] & $-$6.96 & 0.001 \\
Operator $\mid$ Sectors + Full LDA31 & 10.0 & 22.22 & 23.85 & $-$1.63 & [$-$2.88, $-$0.60] & $-$5.37 & 0.001 \\
\addlinespace
\multicolumn{8}{@{}l}{\emph{Panel B: Low-rank sensitivity $K=5$ (matched annual rolling panel)}} \\
Topics ($T_{5}$) $\mid$ Sectors & 5.0 & 9.25 & 7.28 & 1.97 & [1.43, 2.59] & $-$0.56 & 0.001 \\
Operator ($B_{5}$) $\mid$ Sectors & 5.0 & 10.94 & 6.55 & 4.40 & [3.62, 5.26] & $-$0.61 & 0.001 \\
\quad Operator $\mid$ Sectors + Topics & 5.0 & 11.06 & 7.35 & 3.71 & [3.13, 4.23] & $-$0.88 & 0.001 \\
Operator $\mid$ Industries (35) + Topics & 5.0 & 11.82 & 12.15 & $-$0.33 & [$-$0.89, 0.16] & $-$2.96 & 0.001 \\
Operator $\mid$ Sectors + Full LDA31 & 5.0 & 11.12 & 12.03 & $-$0.92 & [$-$1.62, $-$0.29] & $-$2.73 & 0.001 \\
\addlinespace
\multicolumn{8}{@{}l}{\emph{Panel C: Year-by-year out-of-sample stability ($K=10$, covariance $R^2$ in pp)}} \\
\emph{Eval.\ year (Form.)} & \emph{Days} & \emph{Grassmann} & \emph{$T_{10}$ Cov.} & \emph{$B_{10}$ Cov.} & \emph{$B_{10}\mid T_{10}$ Cov.} & \emph{$B_{10}\mid\mathrm{Ind}+T_{10}$} & \emph{$B_{10}\mid\mathrm{LDA}_{31}$} \\
2018 (2017) & 251 & -- & 3.21 & 4.35 & 2.91 & $-$1.84 & $-$1.01 \\
2019 (2018) & 252 & 0.910 & 2.27 & 4.22 & 2.29 & $-$3.51 & $-$2.20 \\
2020 (2019) & 253 & 0.924 & 6.16 & 9.20 & 0.41 & $-$5.66 & $-$5.45 \\
2021 (2020) & 252 & 0.913 & 5.59 & 7.92 & 1.17 & $-$3.63 & $-$3.88 \\
2022 (2021) & 251 & 0.836 & 6.37 & 10.74 & 7.52 & 0.06 & 1.75 \\
2023 (2022) & 250 & 0.833 & 2.16 & 6.05 & 5.38 & $-$1.42 & $-$0.09 \\
2024 (2023) & 252 & 0.903 & 3.16 & 6.61 & 4.41 & $-$1.25 & $-$1.68 \\
2025 (2024) & 250 & 0.861 & 2.63 & 5.55 & 3.00 & $-$2.95 & 0.10 \\
2026 (2025) & 68 & 0.862 & 2.26 & 5.80 & 5.05 & $-$7.79 & 0.80 \\
\bottomrule
\end{tabular}%
}
\end{table}

}{}

\IfFileExists{generated/sdf_spanning.tex}{
  % AUTO-GENERATED by render-paper2-exhibits; edit the producer, not this file.
\begin{table}[htbp]
\centering\scriptsize
\setlength{\tabcolsep}{3pt}
\caption[Tradeable zero-cost, sector-neutral factor-mimicking portfolios and SDF spanning]{Tradeable zero-cost, sector-neutral factor-mimicking portfolios and SDF spanning (2018--2026). Panel~A reports GRS / Barillas--Shanken ($\Delta\mathrm{SR}^2$, $F$, $p_{\rm GRS}$) and expanding-window Ledoit--Wolf tangency OOS Sharpe ratios (252-day burn-in, 21-day rebalance, $p_{\rm OOS}$). Panel~B summarizes Procrustes-aligned modes (mean annual one-way turnover: 67.1\% operator vs.\ 91.9\% topics).}
\label{tab:p2-sdf-spanning}
\resizebox{\linewidth}{!}{%
\begin{tabular}{@{}lrrrrrrrr@{}}
\toprule
Benchmark + Added Factors & $\mathrm{SR}_0$ & $\mathrm{SR}_1$ & $\Delta\mathrm{SR}^2$ & GRS $F$ & $p_{\rm GRS}$ & $\mathrm{SR}^{\rm OOS}_0$ & $\mathrm{SR}^{\rm OOS}_1$ & $p_{\rm OOS}$ \\
\midrule
\multicolumn{9}{@{}l}{\emph{Panel A: Rotation-invariant SDF spanning and expanding-window OOS tangency Sharpe ratios (2018--2026)}} \\
\multicolumn{9}{@{}l}{\emph{Rank $K=10$}} \\
FF5+MOM + Topics ($T_{10}$) & 0.85 & 1.39 & 1.21 & 0.99 & 0.449 & 0.29 & 0.21 & 0.785 \\
FF5+MOM + Operator ($B_{10}$) & 0.85 & 1.05 & 0.39 & 0.31 & 0.978 & 0.29 & $-$0.13 & 0.068 \\
FF5+MOM + $T_{10}$ + Operator ($B_{10}$) & 1.39 & 1.64 & 0.77 & 0.62 & 0.798 & 0.21 & 0.13 & 0.661 \\
FF5+MOM + $B_{10}$ + Topics ($T_{10}$) & 1.05 & 1.64 & 1.60 & 1.29 & 0.228 & $-$0.13 & 0.13 & 0.308 \\
FF5+MOM + $T_{10}$ + $B_{10}$ & 0.85 & 1.64 & 1.98 & 0.80 & 0.710 & 0.29 & 0.13 & 0.591 \\
\multicolumn{9}{@{}l}{\emph{Rank $K=5$}} \\
FF5+MOM + Topics ($T_{5}$) & 0.85 & 1.25 & 0.83 & 1.36 & 0.237 & 0.29 & 0.41 & 0.656 \\
FF5+MOM + Operator ($B_{5}$) & 0.85 & 1.04 & 0.36 & 0.59 & 0.707 & 0.29 & 0.09 & 0.234 \\
FF5+MOM + $T_{5}$ + Operator ($B_{5}$) & 1.25 & 1.28 & 0.08 & 0.13 & 0.986 & 0.41 & 0.07 & 0.000 \\
FF5+MOM + $B_{5}$ + Topics ($T_{5}$) & 1.04 & 1.28 & 0.55 & 0.89 & 0.485 & 0.09 & 0.07 & 0.929 \\
FF5+MOM + $T_{5}$ + $B_{5}$ & 0.85 & 1.28 & 0.91 & 0.74 & 0.685 & 0.29 & 0.07 & 0.441 \\
\addlinespace
\multicolumn{9}{@{}l}{\emph{Panel B: Individual Procrustes-aligned sector-neutral operator portfolios ($B_{10}$, \$1 long / \$1 short)}} \\
\emph{Mode} & \emph{Ann.\ Ret.} & \emph{Ann.\ Vol.} & \emph{Sharpe} & \emph{FF6 $\alpha$} & \emph{HAC $t$} & \emph{HAC $p$} & & \\
Mode 1 & $-$2.20 & 8.56 & $-$0.26 & $-$0.38 & $-$0.14 & 0.889 &  &  \\
Mode 2 & $-$0.93 & 7.86 & $-$0.12 & $-$0.16 & $-$0.06 & 0.950 &  &  \\
Mode 3 & 0.49 & 9.58 & +0.05 & 1.36 & +0.43 & 0.666 &  &  \\
Mode 4 & $-$0.22 & 9.35 & $-$0.02 & 0.49 & +0.18 & 0.860 &  &  \\
Mode 5 & 4.15 & 9.27 & +0.45 & 3.84 & +1.21 & 0.227 &  &  \\
Mode 6 & $-$1.85 & 8.60 & $-$0.21 & $-$0.91 & $-$0.32 & 0.749 &  &  \\
Mode 7 & $-$2.81 & 8.79 & $-$0.32 & $-$0.94 & $-$0.33 & 0.744 &  &  \\
Mode 8 & $-$0.48 & 11.86 & $-$0.04 & $-$1.79 & $-$0.49 & 0.626 &  &  \\
Mode 9 & 0.19 & 8.87 & +0.02 & $-$0.59 & $-$0.21 & 0.837 &  &  \\
Mode 10 & $-$0.93 & 9.26 & $-$0.10 & $-$0.49 & $-$0.17 & 0.864 &  &  \\
\bottomrule
\end{tabular}%
}
\end{table}

}{}

\IfFileExists{generated/apt_pricing_table.tex}{
  % AUTO-GENERATED by render-paper2-exhibits; edit the producer, not this file.
\begin{table}[htbp]
\centering\scriptsize
\setlength{\tabcolsep}{3pt}
\caption[APT spanning, Fama--MacBeth pricing, and Chamberlain--Rothschild residual diagnostics]{APT spanning, Fama--MacBeth pricing, and Chamberlain--Rothschild residual diagnostics (2018--2026, $T=2{,}079$, $N=100$). Panel~A pairs exact GRS with GMM-HAC, 5-day block-wild bootstrap ($B=1{,}999$), KRS $\Delta\mathrm{SR}^2$, annualized HJ distance ($\hat\delta_{\rm HJ}$), and Ledoit--Wolf OOS Sharpe-difference tests. Panel~B reports Shanken-corrected Fama--MacBeth regressions on predetermined within-sector exposures. Panel~C audits residual eigenvalues, Bai--Ng $IC_{p1}$, Onatski ED, and Pesaran CD.}
\label{tab:p2-apt-pricing}
\resizebox{\linewidth}{!}{%
\begin{tabular}{@{}lrrrrrrr@{}}
\toprule
\multicolumn{8}{@{}l}{\emph{Panel A: Robust SDF spanning on $B_{10}$ and $T_{10}$ (exact GRS vs.\ GMM-HAC, block-wild boot, KRS, HJ)}} \\
\emph{Benchmark + Added} & \emph{GRS $F$} & \emph{$p_{\rm GRS}$} & \emph{$p_{\rm GMM}$} & \emph{$p_{\rm boot}$} & \emph{$p_{\rm KRS}$} & \emph{$\hat\delta_{\rm HJ}$} & \emph{$p^{\rm OOS}_{\rm LW}$} \\
\midrule
FF5+MOM + $T_{10}$ & 0.99 & 0.449 & 0.450 & 0.445 & 0.445 & 0.73 & 0.779 \\
FF5+MOM + $B_{10}$ & 0.31 & 0.978 & 0.975 & 0.974 & 0.974 & 0.19 & 0.068 \\
FF5+MOM+$T_{10}$ + $B_{10}$ & 0.62 & 0.798 & 0.778 & 0.810 & 0.810 & -- & 0.655 \\
FF5+MOM+$B_{10}$ + $T_{10}$ & 1.29 & 0.228 & 0.248 & 0.242 & 0.242 & -- & 0.304 \\
FF5+MOM + $T_{10}+B_{10}$ & 0.80 & 0.710 & 0.761 & 0.696 & 0.696 & 1.08 & 0.594 \\
\addlinespace
\multicolumn{8}{@{}l}{\emph{Panel B: Two-pass Fama--MacBeth (1973) with Shanken (1992) EIV correction (2,079 days, $N=100$)}} \\
\emph{Cross-sectional specification} & \emph{CS $R^2$ (\%)} & \emph{$c_{\rm Sh}$} & \emph{$\hat\lambda_0$ (\%/yr)} & \emph{$t_{\rm Sh}(\lambda_0)$} & \emph{$\max|t_{\rm Sh}|$} & \emph{Wald $\chi^2_{10}$} & \emph{$p_{\rm Sh}(\lambda_F)$} \\
$B_{10}$ on excess returns $r^e$ & 17.5 & 1.002 & +13.3 & +2.06 & 1.34 & 5.63 & 0.845 \\
$B_{10}$ on FF5+MOM residuals & 16.5 & 1.000 & $-$1.6 & $-$1.11 & 0.65 & 0.87 & 1.000 \\
$T_{10}$ on excess returns $r^e$ & 15.2 & 1.005 & +13.3 & +2.05 & 1.40 & 10.26 & 0.418 \\
$T_{10}$ on FF5+MOM residuals & 14.9 & 1.001 & $-$1.6 & $-$1.11 & 0.87 & 1.43 & 0.999 \\
\addlinespace
\multicolumn{8}{@{}l}{\emph{Panel C: Chamberlain--Rothschild (1983) residual eigenvalues and Pesaran CD ($T=2{,}079, N=100$)}} \\
\emph{Residualized panel} & \emph{$\lambda_{\max}/\bar\lambda$} & \emph{Top-1 (\%)} & \emph{Top-5 (\%)} & \emph{BN $IC_{p1}$} & \emph{Onatski} & \emph{Pesaran CD} & \emph{$\overline{|\hat\rho|}$} \\
Raw excess returns $r^e$ & 36.65 & 36.6 & 53.5 & 3 & 4 & 1115.7 & 0.348 \\
FF5+MOM causal residuals & 7.68 & 7.7 & 25.6 & 3 & 3 & 51.9 & 0.057 \\
FF5+MOM + 9 Yahoo Finance Sectors & 7.11 & 7.1 & 24.2 & 1 & 4 & $-$27.7 & 0.052 \\
FF5+MOM + Sectors + $T_{10}$ & 5.54 & 5.5 & 21.1 & 0 & 2 & $-$29.3 & 0.049 \\
FF5+MOM + Sectors + $B_{10}$ & 5.66 & 5.7 & 20.9 & 0 & 1 & $-$29.4 & 0.051 \\
FF5+MOM + Sectors + $T_{10}+B_{10}$ & 5.79 & 5.8 & 19.4 & 0 & 3 & $-$30.2 & 0.048 \\
\bottomrule
\end{tabular}%
}
\end{table}

}{}

\begin{figure}[htbp]
  \centering
  \import{images/}{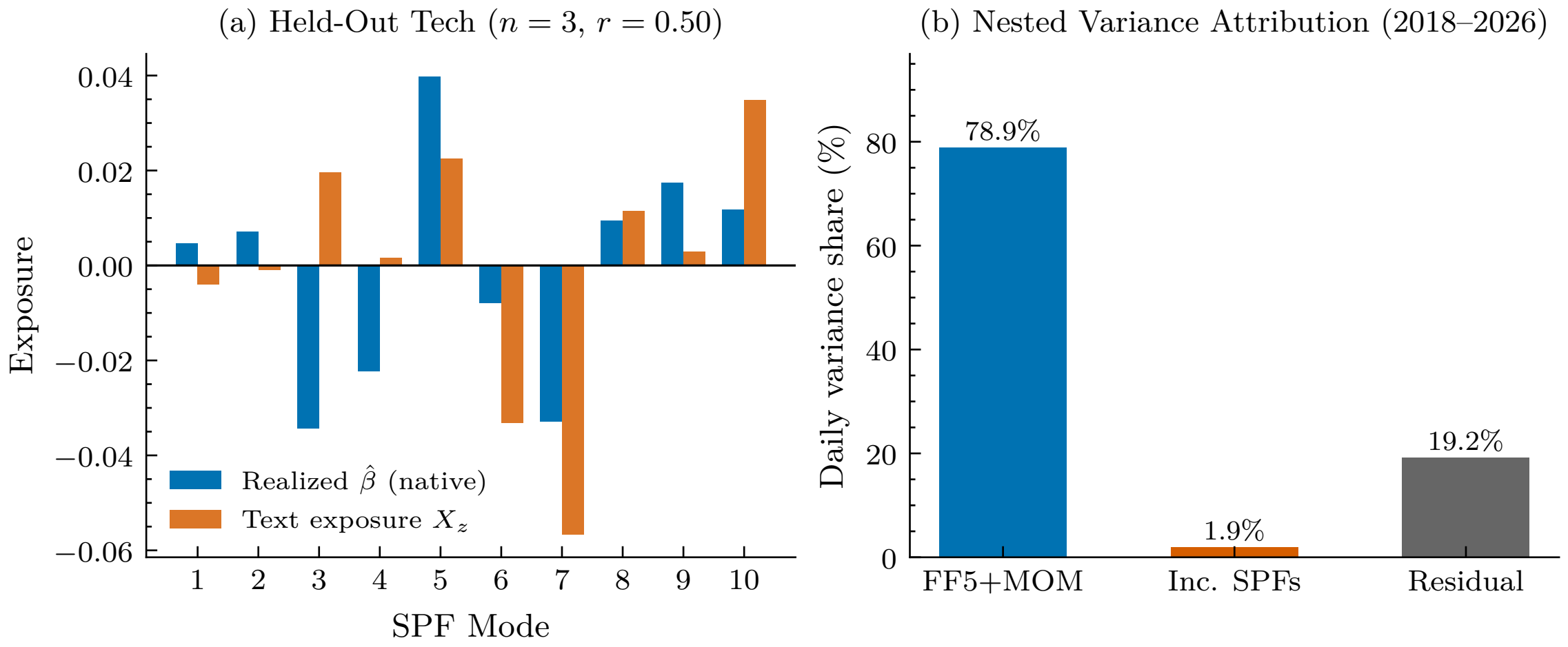}
  \caption[Held-out Technology portfolio variance and pricing
  attribution]{Held-out attribution for the equal-weighted portfolio of
    \ppvalue{p2-ho-port-n-holdings} Technology equities in fold $\mathcal{G}_1$
    against donor-fold SPF portfolios (2018--2026). Left: realized native-unit
    SPF betas vs.\ prior-year exposures $X_z$. Right: daily variance
    split across
  FF5+MOM, incremental SPFs, and residual.}
  \label{fig:p2-portfolio-attribution}
\end{figure}

To illustrate the separation between second-moment variance attribution and
first-moment pricing on an investable portfolio without return self-inclusion,
\Cref{fig:p2-portfolio-attribution} evaluates an equal-weighted portfolio of
the \ppvalue{p2-ho-port-n-holdings} held-out Technology stocks in fold
$\mathcal{G}_1$ against held-out SPF portfolios constructed exclusively from
the other four folds.
Native-unit realized SPF betas align with prior-year text exposures
($r=\ppvalue{p2-ho-port-beta-r}$), incremental SPF variance accounts for
$\ppvalue{p2-ho-port-var-psf-pct}\%$ of daily return variance alongside
$\ppvalue{p2-ho-port-var-ff-pct}\%$ from FF5+MOM and
$\ppvalue{p2-ho-port-var-resid-pct}\%$ residual, while unorthogonalized
annualized alpha moves from $\ppvalue{p2-ho-port-alpha-ref-pct}\%$ to
$\ppvalue{p2-ho-port-alpha-sem-pct}\%$
($\Delta\alpha=\ppvalue{p2-ho-port-delta-alpha-pct}\%$).

\section{Full rolling-probe decomposition across horizons and
encoders}\label{app:probe-full}

\Cref{tab:p2-probe-decomposition} and \Cref{fig:p2-probe-rotation} collect the
full four-panel rolling-probe audit across daily embedding ANOVA (Panel~A),
signed and unsigned six-month rotations across ridge, three-class logistic
regression \citep[Section~7.4]{lopezlira_chatgpt_2026}, Matryoshka $256$-d,
BGE-large-v1.5, and eight-year vintage-isolated ChronoBERT checkpoints
(Panel~B),
contemporaneous calendar-day ($t$) versus next-day ($t{+}1$) Sharpe ratios and
weight cosine stability (Panel~C), and return-space factor attribution to
causal dynamic trailing-SPF portfolios (Panel~D).
Whereas the Matryoshka $256$-d and BGE-large-v1.5 sensitivities evaluate
rolling probes against the primary Qwen3-8B $W_{1,g}$ basis $B_{10}(Y-1)$, the
ChronoBERT-PIT check constructs a vintage-isolated rank-ten SVD of prior-year
ChronoBERT-$(Y-1)$ firm mean embeddings because the rolling-panel cache stores
only Qwen3-8B $W_{1,g}$ bases and evaluating against Qwen3-8B would reintroduce
retrospective pretraining dates.
That proxy makes the Panel~A Top-10 PC $B_{10}$/ID overlap mechanical while
preserving non-trivial out-of-sample rotation and return-attribution tests in
Panels~B and~D; for evaluation year $Y+1$ ($Y\ge 2018$), vintage
\texttt{chronobert-}$Y$ also encodes the prior-year-$Y$ warm-up days entering
the first 126-day windows of year $Y+1$ so each rolling window occupies a
single feature space strictly prior to every year-$(Y+1)$ rebalance date.
Small-sample studentized $L=2$ stationary block-bootstrap calibration at
$T=\ppvalue{p2-probe-mech-t1-n-pairs}$ pairs delivers empirical 5\% i.i.d.\ size
$\ppvalue{p2-probe-sbb-mc-iid-stud}$ versus
$\ppvalue{p2-probe-sbb-mc-iid-perc}$ for unstudentized percentiles; on the
six-split disjoint average, the 95\% studentized CI for paired declines spans
$[\ppvalue{p2-probe-sbb-stud-dj6-drop-clean-ci-lo},+\ppvalue{p2-probe-sbb-stud-dj6-drop-clean-ci-hi}]$
under joint adjustment and
$[\ppvalue{p2-probe-sbb-stud-dj6-drop-psf-ci-lo},+\ppvalue{p2-probe-sbb-stud-dj6-drop-psf-ci-hi}]$
under SPF target adjustment
($p_{\mathrm{stud}}=\ppnum[3]{p2-probe-sbb-stud-dj6-drop-psf-p}$).
Additional implementation checks preserve the primary-split pattern: building
sector controls from the factor-return half alone
($+\ppvalue{p2-probe-mech-t1-ctrl-facsec-raw-pc}$) or omitting evaluation-half
FF5+MOM ($+\ppvalue{p2-probe-mech-t1-ctrl-zeroeval-raw-pc}$) leaves raw
disjoint alignment intact; fixing ridge penalties
$\lambda\in\{\num{0.1},\num{1.0}\}$ raises primary-split disjoint chasing to
$+\ppvalue{p2-probe-mech-t1-fixa01-dj-raw-pc}$ and
$+\ppvalue{p2-probe-mech-t1-fixa1-dj-raw-pc}$ (paired-drop
  $p=\ppnum[3]{p2-probe-mech-t1-fixa01-dj-drop-p}$ and
$\ppnum[3]{p2-probe-mech-t1-fixa1-dj-drop-p}$); inverse-coverage reweighting
for the $\ppvalue{p2-probe-mech-t1-nonews-pct}\%$ no-news firm-days at
$\lambda=\num{0.1}$ matches the unweighted fit
($+\ppvalue{p2-probe-mech-t1-bal-full-raw-pc}$ full,
$+\ppvalue{p2-probe-mech-t1-bal-dj-raw-pc}$ disjoint); and on contemporaneous
calendar-day returns, expanding windows beat six-month rolling probes by
$+\ppnum[2]{p2-probe-c-q8-t0-gap-rawx-rawr-dsr-raw}$ annualized Sharpe.

\IfFileExists{generated/probe_decomposition_table.tex}{
  % AUTO-GENERATED by render-paper2-probe-decomposition; edit the producer, not this file.
\begin{table}[htbp]
\centering\scriptsize
\setlength{\tabcolsep}{2.5pt}
\caption[Rolling-probe decomposition on the 100-firm daily panel]{Rolling-probe decomposition on the 100-firm daily panel (2018-01-02--2026-04-10, 156,814 firm-days; Panels~A--B). Panel~A splits daily embeddings into prior-year identity, frozen $B_{10}(Y-1)$, and within-firm deviations; $B_{10}$/ID is $\operatorname{tr}(P_{B_{10}}\Sigma_{\mathrm{id}})/\operatorname{tr}(\Sigma_{\mathrm{id}})$. Panel~B projects 6-month probe tilts and rotations onto trailing SPF tilts beyond $\mathrm{FF{+}S}$ (signed $\rho$, permutation $p_{\mathrm{perm}}$). Rows marked~${}^\dagger$ use a vintage-isolated ChronoBERT-$(Y-1)$ rank-10 mean-embedding SVD proxy (making Panel~A Top-10 $B_{10}$/ID mechanical).}
\label{tab:p2-probe-decomposition}
\resizebox{\linewidth}{!}{%
\begin{tabular}{@{}lrrrrrr@{}}
\toprule
Encoder / Slice & PC cap. & Prior ID & $B_{10}$ & Within & In-yr ID & $B_{10}$/ID \\
\midrule
\multicolumn{7}{@{}l}{\emph{Panel A: Daily firm-day embedding variance ANOVA (Test~A, \%; prior-year ID \& frozen $B_{10}$)}} \\
Qwen3-8B (4096-d): Total trace & 100.0 & 11.3 & 6.8 & 88.7 & 13.7 & 55.9 \\
\quad Top-5 prior-year PCs & 12.7 & 32.8 & 27.9 & 67.2 & 36.6 & 82.9 \\
\quad Top-10 prior-year PCs & 19.2 & 31.2 & 25.1 & 68.8 & 34.8 & 77.6 \\
\quad Top-25 prior-year PCs & 31.0 & 28.4 & 20.7 & 71.6 & 31.4 & 70.1 \\
\quad Top-50 prior-year PCs & 41.4 & 24.2 & 16.2 & 75.8 & 26.9 & 63.8 \\
Qwen3-8B MRL (256-d): Top-10 PCs & 25.8 & 29.8 & 23.5 & 70.2 & 32.9 & 75.9 \\
BGE-large (1024-d): Top-10 PCs & 23.4 & 28.8 & 22.8 & 71.2 & 32.1 & 76.6 \\
ChronoBERT-PIT mean-SVD${}^\dagger$ (8y): Top-10 PCs & 51.3 & 15.8 & 15.4 & 84.2 & 19.3 & 96.5 \\
\addlinespace
\multicolumn{7}{@{}l}{\emph{Panel B: Rolling 6m probe tilt rotation onto trailing SPF (Test~B, \%; non-overlapping 6m)}} \\
\emph{Probe / Horizon / Encoder} & \emph{$R^2_{\mathrm{SPF}}$} & \emph{$R^2_{\mathrm{FF+S}}$} & \emph{$\Delta R^2_{B_{10}}$} & \emph{95\% CI} & \emph{Part.\ $\rho$} & \emph{$p_{\mathrm{perm}}(\rho)$} \\
Ridge Qwen3-8B, $t{+}1$ (levels) & 7.7 & 19.4 & 7.7 & [5.0, 10.9] & +0.238 & 0.001 \\
Ridge Qwen3-8B, $t{+}1$ (6m rot.) & 6.7 & 20.2 & 6.8 & [3.4, 11.2] & +0.236 & 0.001 \\
Ridge Qwen3-8B, contemp.\ $t$ (rot.) & 6.7 & 13.9 & 8.0 & [4.0, 13.0] & +0.250 & 0.001 \\
Logistic Qwen3-8B, $t{+}1$ (6m rot.) & 6.9 & 20.8 & 8.2 & [5.6, 10.9] & +0.299 & 0.001 \\
Ridge MRL-256, $t{+}1$ (6m rot.) & 7.3 & 15.4 & 7.8 & [4.5, 11.5] & +0.241 & 0.001 \\
Ridge BGE-large, $t{+}1$ (6m rot.) & 6.4 & 18.3 & 7.0 & [3.6, 11.4] & +0.174 & 0.001 \\
Ridge ChronoBERT-PIT mean-SVD${}^\dagger$, $t{+}1$ (rot.) & 4.3 & 12.0 & 5.1 & [1.6, 9.6] & +0.176 & 0.001 \\
Clean $(v,u)$ Qwen3-8B, $t{+}1$ & 2.3 & 8.0 & 2.5 & [1.2, 3.9] & $-$0.043 & 0.896 \\
\bottomrule
\end{tabular}%
}
\end{table}

\begin{table}[htbp]
\ifdefined\ContinuedFloat\ContinuedFloat\else\addtocounter{table}{-1}\fi
\centering\scriptsize
\setlength{\tabcolsep}{2.5pt}
\caption[]{Rolling-probe decomposition (continued: Panels~C--D). Panel~C reports the $2\times 2$ factorial over raw ($x$) vs.\ prior-year demeaned ($v$) embeddings and excess ($r^e$) vs.\ FF5+Sector+$B_{10}$ residualized ($u$) returns at next-day ($t{+}1$) and same-day ($t$) horizons. Panel~D attributes OOS tertile L--S returns to FF5+MOM, static $B_{10}$, and dynamic trailing-SPF portfolios.}
\resizebox{\linewidth}{!}{%
\begin{tabular}{@{}lrrrrrr@{}}
\toprule
\emph{Arm (Horizon, Scheme, Feat., Tgt.)} & \emph{$\cos_{1\mathrm{m}}$} & \emph{$\cos_{6\mathrm{m}}$} & \emph{Hit\%} & \emph{SR ($r^e$)} & \emph{$p_{\mathrm{LW}}$} & \emph{Exp$-$Roll ($p$)} \\
\midrule
\multicolumn{7}{@{}l}{\emph{Panel C: $2\times 2$ factorial weight stability \& OOS tertile L--S Sharpe (Test~C, Qwen3-8B)}} \\
$t{+}1$ Ridge: Roll 6m $(x, r^e)$ & +0.802 & +0.003 & 50.2 & +0.41 & 0.241 & $-$0.77 (0.049) \\
$t{+}1$ Ridge: Roll 6m $(x, u)$ & +0.826 & $-$0.010 & 50.2 & +0.21 & 0.517 & $-$0.42 (0.325) \\
$t{+}1$ Ridge: Roll 6m $(v, r^e)$ & +0.807 & $-$0.003 & 50.1 & +0.25 & 0.469 & $-$0.28 (0.501) \\
$t{+}1$ Ridge: Roll 6m $(v, u)$ & +0.830 & +0.006 & 50.1 & +0.21 & 0.528 & $-$0.30 (0.478) \\
$t{+}1$ Ridge: Expand $(x, r^e)$ & +0.962 & +0.890 & 49.9 & $-$0.37 & 0.323 & -- \\
$t{+}1$ Ridge: Expand $(v, u)$ & +0.971 & +0.892 & 50.0 & $-$0.09 & 0.795 & -- \\
$t{+}1$ Logistic: Roll 6m $(x, r^e)$ & +0.821 & +0.034 & 50.3 & $-$0.25 & 0.478 & +0.04 (0.919) \\
$t{+}1$ Logistic: Roll 6m $(v, u)$ & +0.831 & $-$0.008 & 50.2 & +0.39 & 0.263 & $-$0.67 (0.111) \\
Contemp.\ $t$ Ridge: Roll 6m $(x, r^e)$ & +0.827 & +0.193 & 51.0 & +3.45 & $<$0.001 & +2.35 ($<$0.001) \\
Contemp.\ $t$ Ridge: Roll 6m $(v, u)$ & +0.843 & +0.095 & 50.8 & +2.99 & $<$0.001 & +2.39 ($<$0.001) \\
Contemp.\ $t$ Ridge: Expand $(v, u)$ & +0.928 & +0.838 & 51.3 & +5.38 & $<$0.001 & -- \\
\addlinespace
\multicolumn{7}{@{}l}{\emph{Panel D: Daily OOS probe L--S return attribution (Test~D, Qwen3-8B, Newey--West HAC)}} \\
\emph{Probe / Benchmark} & \emph{$R^2$\%} & \emph{$\Delta R^2$\%} & \emph{$\hat\beta_{\mathrm{dyn}}$} & \emph{$t_{\mathrm{dyn}}$} & \emph{$\hat\alpha_{\mathrm{ann}}$\%} & \emph{$t_\alpha$ ($p$)} \\
$t{+}1$ Raw: FF5+MOM & 14.9 & -- & -- & -- & 4.5 & +1.24 (0.214) \\
$t{+}1$ Raw: FF5+MOM+Static $B_{10}$ & 17.5 & 2.7 & -- & -- & 3.9 & +1.10 (0.272) \\
$t{+}1$ Raw: FF5+MOM+Dyn.\ SPF & 18.5 & 3.6 & +0.48 & +6.24 & 5.5 & +1.57 (0.117) \\
$t{+}1$ Clean $(v,u)$: FF5+MOM+Dyn.\ SPF & 0.9 & 0.0 & +0.04 & +0.57 & 2.5 & +0.85 (0.395) \\
Contemp.\ $t$ Raw: FF5+MOM+Dyn.\ SPF & 9.6 & 2.4 & +0.38 & +4.25 & 36.7 & +9.60 ($<$0.001) \\
Contemp.\ $t$ Clean $(v,u)$: FF5+MOM+Dyn.\ SPF & 1.0 & 0.1 & +0.07 & +0.81 & 30.2 & +7.96 ($<$0.001) \\
\bottomrule
\end{tabular}%
}
\end{table}

}{}

\begin{figure}[htbp]
  \centering
  \import{images/}{probe_rotation_stability\ppfiguresuffix.pgf}
  \caption[Rolling-probe SPF rotation and temporal weight
  stability]{Rolling-probe rotation and weight stability (Qwen3-8B, 2018--2026).
    Panel~A: non-overlapping six-month raw next-day rotations vs.\ trailing
    SPF-implied tilt changes ($\Delta R^2_{B_{10}\mid\mathrm{FF+Sec}}=
      \ppnum[1]{p2-probe-b-q8-t1-rot-dr2-b10-pct}\%$,
      $\rho=\ppnum[3]{p2-probe-b-q8-t1-rot-pcorr-b10}$,
    $p_{\mathrm{perm}}=\ppnum[3]{p2-probe-b-q8-t1-rot-dr2-b10-p}$).
    Panel~B: news-date next-day ($t{+}1$) probe-weight cosine stability over
    lags $h=1,\dots,12$ months for rolling vs.\ expanding probes under raw
  $(x,r^e)$ and cleaned $(v,u)$ specifications.}
  \label{fig:p2-probe-rotation}
\end{figure}

\section{Point-in-time rolling ChronoBERT look-ahead
audit}\label{app:pit}

To audit pretraining-date chronology directly across time, this appendix
repeats the rolling covariance panel, macro-emergence regressions, and SDF
spanning suite using vintage-matched ChronoBERT checkpoints
\citep{he_chronobert_2025}.
For each formation year $Y\in\{2017,\dots,2024\}$, we encode calendar-year $Y$
articles exclusively with \texttt{chronobert-}$Y$, trained solely on text
published through December 31 of year $Y$, and evaluate the frozen $W_{1,g}$
peer-operator basis $B_K^{\mathrm{PIT}}(Y)$ on year-$(Y+1)$ daily FF5+MOM
residual returns
($\num[group-separator={,}]{\ppvalue{p2-pit-n-dates}}$ trading days across
2018--2025).
Because all ChronoBERT checkpoints were trained and publicly released in 2025
\citep{he_chronobert_2025}, this exercise isolates pretraining-text chronology
rather than real-time checkpoint availability during 2018--2024; moreover,
because ChronoBERT is a non-contrastive masked language model, its geometry
provides a conservative lower-bound audit of pretraining chronology
(\Cref{tab:p2-model-ladder}).

\IfFileExists{generated/pit_rolling_appendix.tex}{
  % AUTO-GENERATED by render-paper2-exhibits; edit the producer, not this file.
\begin{table}[htbp]
\centering\scriptsize
\setlength{\tabcolsep}{3pt}
\caption[Eight-year vintage-matched rolling ChronoBERT-2017--2024 panel]{Eight-year vintage-matched rolling ChronoBERT-2017--2024 panel (year~$Y$ uses \texttt{chronobert-}$Y$ trained on text through year-end~$Y$, publicly released in 2025, evaluated on 2018--2025 returns). As a non-contrastive masked language model, ChronoBERT serves as a chronology audit of pretraining-date leakage alongside Qwen3-8B.}
\label{tab:p2-pit-rolling}
\resizebox{\linewidth}{!}{%
\begin{tabular}{@{}lrrrrrrr@{}}
\toprule
Model / Contrast & Rank & Part.\ $R^2$ & Diag. & Cov. & Cov.\ 95\% CI & Null Cov. & $p_{\rm cov}$ \\
\midrule
\multicolumn{8}{@{}l}{\emph{Panel A: 8-year rolling ChronoBERT-2017--2024 PIT covariance $R^2$ (2018--2025, matched to LDA)}} \\
PIT Operator ($B_{10}$) $\mid$ Sectors & 10.0 & 18.51 & 13.02 & 5.49 & [4.70, 6.27] & $-$1.07 & 0.001 \\
PIT Operator ($B_{10}$) $\mid$ Sectors + $T_{10}$ & 10.0 & 17.98 & 15.68 & 2.30 & [1.53, 3.03] & $-$2.21 & 0.001 \\
PIT Operator ($B_{10}$) $\mid$ Ind35 + $T_{10}$ & 10.0 & 23.56 & 27.15 & $-$3.59 & [$-$4.83, $-$2.64] & $-$7.00 & 0.001 \\
PIT Operator ($B_{10}$) $\mid$ Full LDA31 & 10.0 & 21.54 & 24.07 & $-$2.54 & [$-$3.74, $-$1.48] & $-$4.99 & 0.001 \\
PIT Operator ($B_{5}$) $\mid$ Sectors & 5.0 & 9.07 & 6.18 & 2.90 & [2.50, 3.32] & $-$0.47 & 0.001 \\
PIT Operator ($B_{5}$) $\mid$ Sectors + $T_{5}$ & 5.0 & 9.35 & 7.21 & 2.14 & [1.73, 2.57] & $-$0.70 & 0.001 \\
PIT Operator ($B_{5}$) $\mid$ Ind35 + $T_{5}$ & 5.0 & 11.74 & 12.34 & $-$0.60 & [$-$1.24, $-$0.04] & $-$3.05 & 0.001 \\
PIT Operator ($B_{5}$) $\mid$ Full LDA31 & 5.0 & 11.32 & 12.18 & $-$0.86 & [$-$1.69, $-$0.19] & $-$2.31 & 0.001 \\
\addlinespace
\multicolumn{8}{@{}l}{\emph{Panel B: PIT SDF spanning (2018--2025, $K=10$)}} \\
\emph{Specification} & \emph{$\mathrm{SR}_0$} & \emph{$\mathrm{SR}_1$} & \emph{$\Delta\mathrm{SR}^2$} & \emph{GRS $F$} & \emph{$p_{\rm GRS}$} & \emph{$\mathrm{SR}^{\rm OOS}_1$} & \emph{$p_{\rm OOS}$} \\
FF5+MOM + Topics ($T_{10}$) & 0.86 & 1.35 & 1.09 & 0.86 & 0.573 & 0.14 & 0.600 \\
FF5+MOM + Operator ($B_{10}$) & 0.86 & 1.10 & 0.48 & 0.38 & 0.956 & $-$0.02 & 0.286 \\
FF5+MOM + $T_{10}$ + Operator ($B_{10}$) & 1.35 & 1.61 & 0.76 & 0.60 & 0.818 & 0.06 & 0.713 \\
FF5+MOM + $B_{10}$ + Topics ($T_{10}$) & 1.10 & 1.61 & 1.37 & 1.07 & 0.381 & 0.06 & 0.670 \\
FF5+MOM + $T_{10}$ + $B_{10}$ & 0.86 & 1.61 & 1.85 & 0.73 & 0.803 & 0.06 & 0.466 \\
\addlinespace
\multicolumn{8}{@{}l}{\emph{Panel C: Top five macro/text indices by ChronoBERT PIT operator $p$-value (2018--2025)}} \\
\emph{Index} & \emph{$T$} & \emph{$R^2_T$} & \emph{$R^2_B$} & \emph{$q_B$} & \emph{$\Delta R^2_{B\mid T}$} & \emph{$p_{B\mid T}$} & \emph{$q_{B\mid T}$} \\
EPUTRADE: Trade Policy Uncertainty (BBD) & 96 & 18.1 & 10.4 & 0.000 & 2.6 & 0.436 & 0.536 \\
BAA10YM: Moody's Baa--10Y credit spread (bps diff) & 96 & 26.8 & 28.7 & 0.000 & 9.9 & 0.019 & 0.091 \\
VIXCLS: CBOE VIX volatility (log diff) & 96 & 25.0 & 21.7 & 0.019 & 3.3 & 0.089 & 0.257 \\
USEPUINDXM: US Economic Policy Uncertainty (BBD) & 96 & 12.2 & 13.6 & 0.068 & 13.8 & 0.001 & 0.015 \\
DGS10: 10Y Treasury yield (bps diff) & 96 & 10.3 & 10.0 & 0.261 & $-$0.7 & 0.958 & 0.958 \\
\bottomrule
\end{tabular}%
}
\end{table}

}{}

\Cref{tab:p2-pit-rolling} confirms that the rolling covariance and unconditional
spanning results hold under pretraining-date isolation.
The ten PIT peer-operator modes capture $\ppvalue{p2-pit-k10-op-cov}$
percentage points of sector-conditional covariance versus $4.24$ for matched
LDA, and they add $\ppvalue{p2-pit-k10-inc-cov}$ percentage points of raw
incremental covariance beyond sectors and $T_{10}$ ($+4.51$ excess,
$p_{\mathrm{cov}}=\ppvalue{p2-pit-k10-inc-p}$).
Incremental covariance persists within 35 finer industries, across all 31 LDA
topics, and at $K=5$ ($p=\ppvalue{p2-pit-k5-inc-p}$).
Panel~B likewise fails to reject the unconditional FF5+MOM spanning null
($p_{\mathrm{GRS}}=0.956$), while Panel~C reports the top five monthly
macroeconomic correlates under ChronoBERT PIT.

\section{Macroeconomic and geopolitical risk emergence}\label{app:macro}

\begin{figure}[htbp]
  \centering
  \import{images/}{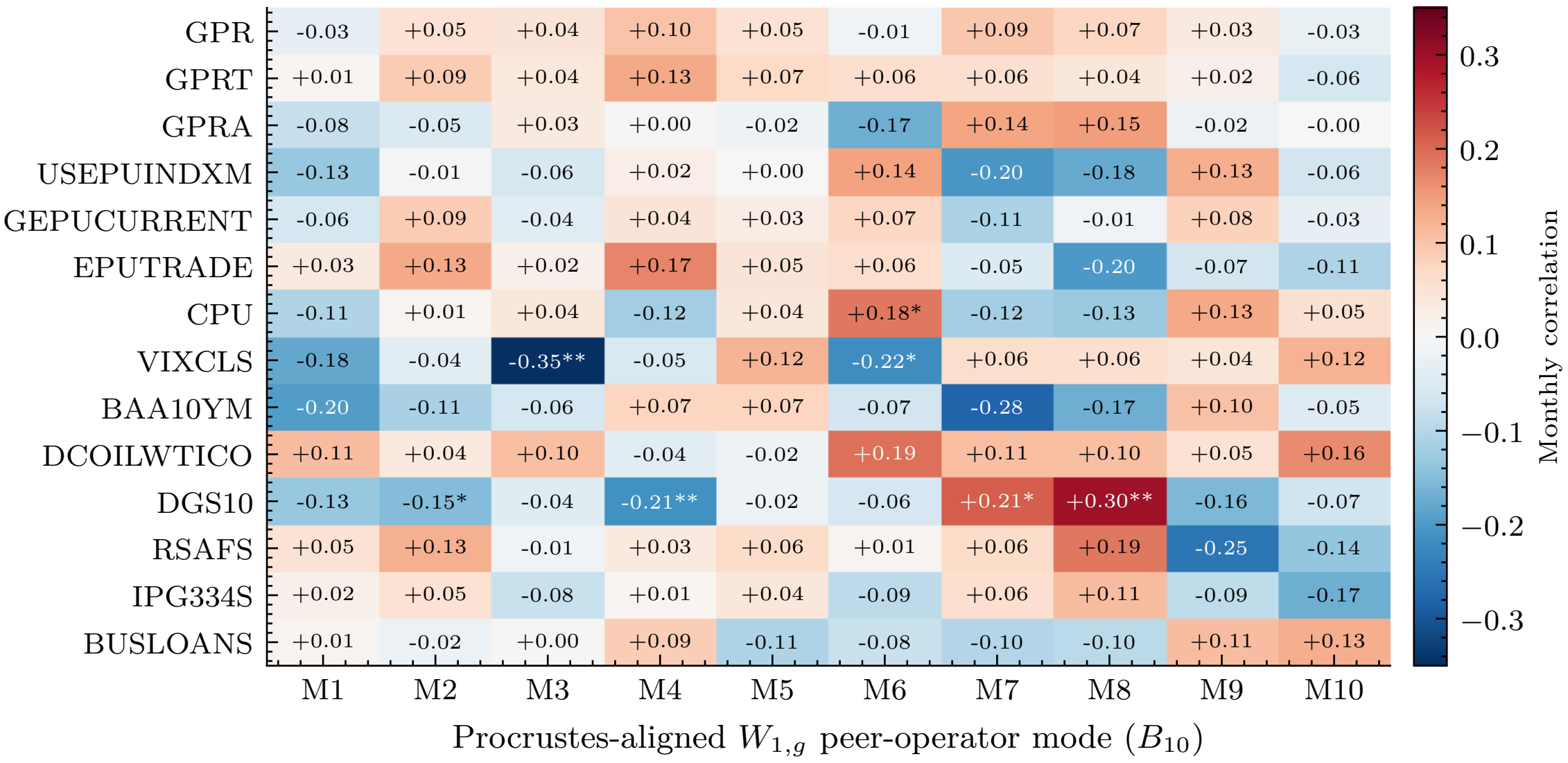}
  \caption[Monthly peer-operator factor correlations with macro risk
  indices]{Monthly Pearson correlations between sequentially Procrustes-aligned
    $B_{10}$ factor realizations (conditioned daily on FF5+MOM and nine sectors)
    and 14 monthly risk-index innovations (2018--2026; $T=99$, $T=93$ for
    \texttt{CPU}). Asterisks denote individual Newey--West HAC significance
  ($^{*}\,p<0.05$, $^{**}\,p<0.01$).}
  \label{fig:p2-macro-heatmap}
\end{figure}

\begin{figure}[htbp]
  \centering
  \import{images/}{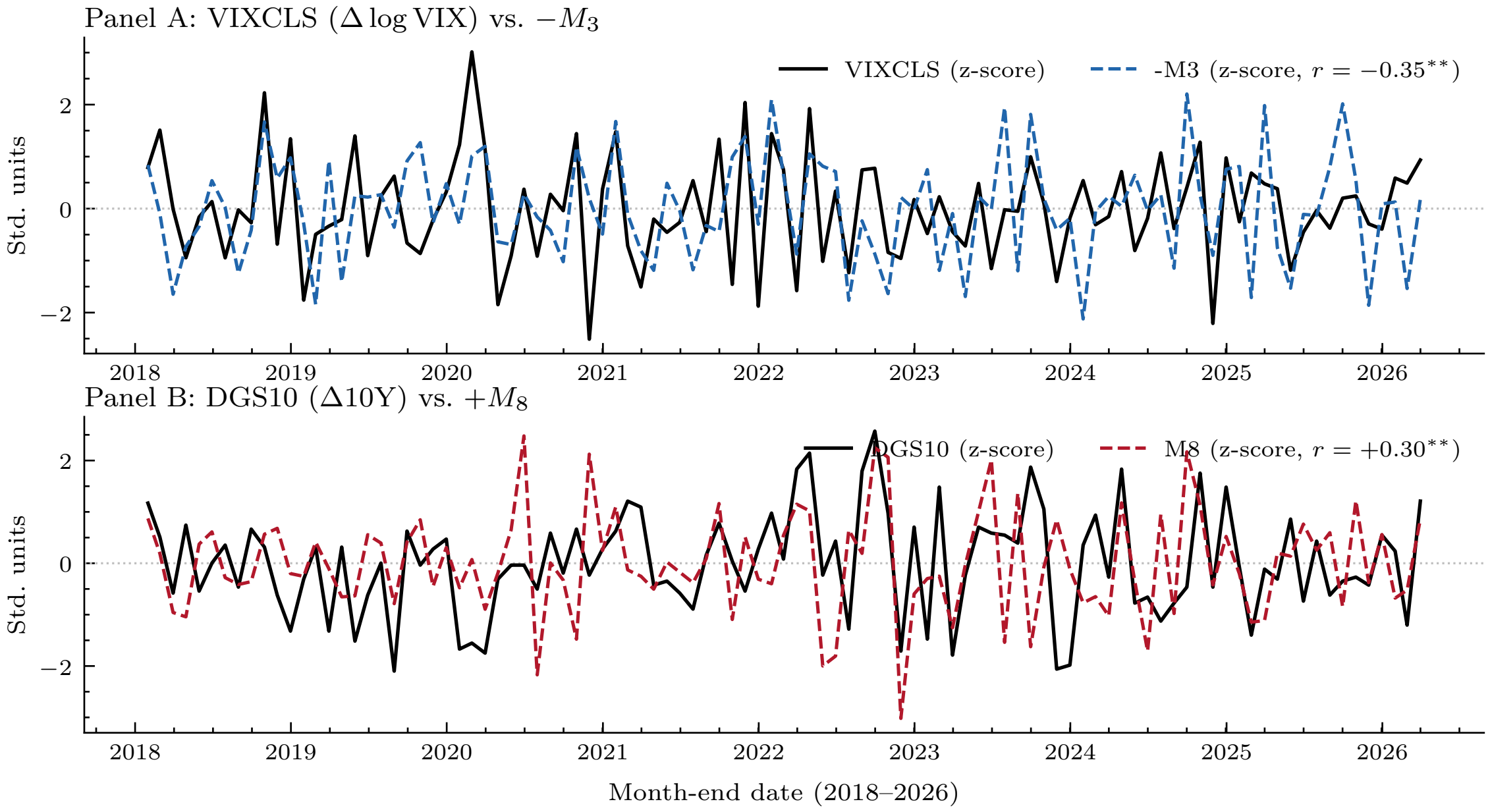}
  \caption[Monthly comovement of headline peer-operator modes with volatility
  and rate innovations]{Standardized monthly series ($T=99$, 2018--2026) for the
    two strongest $p<0.01$ pairs in \Cref{fig:p2-macro-heatmap}: Panel~A,
    \texttt{VIXCLS} ($\Delta\log\mathrm{VIX}$) vs.\ $-M_3$ ($r=-0.35^{**}$);
  Panel~B, \texttt{DGS10} ($\Delta\mathrm{10Y}$) vs.\ $M_8$ ($r=+0.30^{**}$).}
  \label{fig:p2-macro-timeseries}
\end{figure}

\Cref{tab:p2-macro-emergence}, \Cref{fig:p2-macro-heatmap}, and
\Cref{fig:p2-macro-timeseries} report monthly ($T=99$ months; $T=93$ for
\texttt{CPU}) and quarterly ($T=33$ quarters for \texttt{WUIUSA}) regressions
of 15 canonical geopolitical, policy-uncertainty, climate, financial-conditions,
and real-activity innovations on sequentially Procrustes-aligned $T_{10}$ and
$B_{10}$ factor realizations over 2018--2026 using restricted block-Rademacher
wild bootstrap partial $F$-tests ($B=4{,}999$).
While $\ppvalue{p2-apt-macro-inc-p05}$ series exhibit nominal incremental
explanatory power at $p<0.05$ (crude oil, retail sales, and 10-year Treasury
yields), zero series survive 14-series Benjamini--Hochberg false-discovery
control at $q<0.05$ ($\min q=\ppvalue{p2-apt-macro-inc-min-q}$), underscoring
that high-power identification resides in the daily equity covariance panel.

\IfFileExists{generated/macro_emergence.tex}{
  % AUTO-GENERATED by render-paper2-exhibits; edit the producer, not this file.
\begin{table}[htbp]
\centering\scriptsize
\setlength{\tabcolsep}{3pt}
\caption[Macroeconomic, policy-uncertainty, and geopolitical emergence]{Macroeconomic, policy-uncertainty, and geopolitical emergence (2018--2026). Monthly (and quarterly WUI) innovations are regressed on Procrustes-aligned $T_{10}$, $B_{10}$, and nested joint factors ($\Delta R^2_{B\mid T} \ge 0$), conditioned daily on FF5+MOM and 9 sectors. Inference uses restricted block-Rademacher wild-bootstrap partial $F$-tests ($B=4{,}999$) with BH FDR $q$-values across the 14 monthly series.}
\label{tab:p2-macro-emergence}
\resizebox{\linewidth}{!}{%
\begin{tabular}{@{}lrrrrrrrr@{}}
\toprule
Index / Economic Series & $T$ & $R^2_{T}$ & $q_{T}$ & $R^2_{B}$ & $q_{B}$ & $\Delta R^2_{B\mid T}$ & $p_{B\mid T}$ & $q_{B\mid T}$ \\
\midrule
\multicolumn{9}{@{}l}{\emph{Geopolitical}} \\
GPR: Geopolitical Risk Index (Caldara--Iacoviello) & 99 & 4.2 & 0.995 & 5.7 & 0.901 & 10.4 & 0.594 & 0.693 \\
GPRT: Geopolitical Threats (Caldara--Iacoviello) & 99 & 3.3 & 0.995 & 5.9 & 0.901 & 7.9 & 0.812 & 0.812 \\
GPRA: Geopolitical Acts (Caldara--Iacoviello) & 99 & 10.5 & 0.894 & 10.1 & 0.831 & 16.4 & 0.079 & 0.268 \\
\addlinespace
\multicolumn{9}{@{}l}{\emph{Policy Uncertainty}} \\
USEPUINDXM: US Economic Policy Uncertainty (BBD) & 99 & 12.8 & 0.894 & 11.1 & 0.886 & 12.6 & 0.333 & 0.518 \\
GEPUCURRENT: Global Economic Policy Uncertainty (BBD) & 99 & 8.3 & 0.974 & 5.7 & 0.901 & 8.3 & 0.684 & 0.736 \\
EPUTRADE: Trade Policy Uncertainty (BBD) & 99 & 18.0 & 0.308 & 13.6 & 0.625 & 8.6 & 0.478 & 0.610 \\
\addlinespace
\multicolumn{9}{@{}l}{\emph{Climate Policy}} \\
CPU: Climate Policy Uncertainty (Gavriilidis) & 93 & 13.4 & 0.894 & 14.0 & 0.625 & 13.3 & 0.152 & 0.305 \\
\addlinespace
\multicolumn{9}{@{}l}{\emph{Financial Conditions}} \\
VIXCLS: CBOE VIX volatility (log diff) & 99 & 24.3 & 0.330 & 21.4 & 0.382 & 7.2 & 0.479 & 0.610 \\
BAA10YM: Moody's Baa--10Y credit spread (bps diff) & 99 & 25.1 & 0.894 & 23.5 & 0.831 & 19.8 & 0.096 & 0.268 \\
\addlinespace
\multicolumn{9}{@{}l}{\emph{Macro / Real Activity}} \\
DCOILWTICO: WTI crude oil spot (USD/bbl diff) & 99 & 11.5 & 0.995 & 16.1 & 0.886 & 23.5 & 0.025 & 0.180 \\
DGS10: 10Y Treasury yield (bps diff) & 99 & 14.5 & 0.894 & 22.7 & 0.382 & 17.8 & 0.039 & 0.180 \\
RSAFS: Advance retail sales (log growth) & 99 & 6.1 & 0.974 & 15.1 & 0.534 & 23.0 & 0.034 & 0.180 \\
IPG334S: Computer \& electronic IP (log growth) & 99 & 5.8 & 0.995 & 9.8 & 0.892 & 18.2 & 0.193 & 0.337 \\
BUSLOANS: Commercial \& industrial loans (log growth) & 99 & 11.0 & 0.894 & 12.9 & 0.886 & 20.7 & 0.129 & 0.301 \\
\addlinespace
\multicolumn{9}{@{}l}{\emph{Quarterly Policy Uncertainty}} \\
WUIUSA: World Uncertainty Index US (Ahir--Bloom--Furceri) (Q) & 33 & 26.1 & 0.270 & 24.0 & 0.278 & 26.4 & 0.500 & 0.500 \\
\bottomrule
\end{tabular}%
}
\end{table}

}{}

\section{Encoder specifications, spectral profile, and PCoA
benchmarks}\label{app:frozen2022}

This appendix reports three core diagnostic tables on the frozen 2022 anchor
corpus ($\num[group-separator={,}]{\ppvalue{p2-ho-ref-total-articles}}$
  articles evaluated over $\ppvalue{p2-common-risk-dates}$ trading days from
\ppvalue{p2-common-risk-date-start} to \ppvalue{p2-common-risk-date-end}):
the mode-by-mode spectral explainability profile (\Cref{tab:p2-mode-spectrum}),
the encoder capacity and Matryoshka compression specifications
(\Cref{tab:p2-model-ladder}), and the directed peer operator benchmarked
against distance-based PCoA comparators and all 31 LDA topics
(\Cref{tab:p2-common-risk-contrasts}).

\IfFileExists{generated/mode_spectrum.tex}{
  % AUTO-GENERATED by render-paper2-exhibits; edit the producer, not this file.
\begin{table}[htbp]
\centering\scriptsize
\setlength{\tabcolsep}{3pt}
\caption[Top ten unsupervised $W_{1,g}$ peer-operator modes on frozen 2022 Qwen3-8B clouds]{Top ten unsupervised $W_{1,g}$ peer-operator modes on frozen 2022 Qwen3-8B clouds (100 firms, 128 articles/firm), ordered by reconstruction cost $\lambda_k$. Sector and Ind.\ $R^2$ align with 9 sectors and 35 industries (static Yahoo Finance snapshot); correlations use pre-2023 FF5+MOM betas and $\log V_{\mathrm{sys}}$; Cov.\ gives 2023--2026 sector-conditional covariance share (pp); Poles list top three $+$ / $-$ firms.}
\label{tab:p2-mode-spectrum}
\resizebox{\linewidth}{!}{%
\begin{tabular}{@{}rrrrrrrrrrl@{}}
\toprule
$k$ & $\lambda_k$ & Sec.\ $R^2$ & Ind.\ $R^2$ & $\rho_{\rm MKT}$ & $\rho_{\rm HML}$ & $\rho_{\rm RMW}$ & $\rho_{\rm SMB}$ & $\rho_{\log V}$ & Cov. & Top $+$ / $-$ Pole Firms \\
\midrule
1 & 0.099 & 0.802 & 0.925 & +0.08 & +0.68 & $-$0.59 & $-$0.09 & +0.18 & 0.74 & BP,SHEL,XOM / GOOG,META,NFLX \\
2 & 0.147 & 0.732 & 0.948 & $-$0.05 & $-$0.08 & $-$0.13 & +0.21 & $-$0.04 & 0.89 & SHEL,BP,XOM / HDB,IBN,BCS \\
3 & 0.171 & 0.483 & 0.877 & +0.29 & $-$0.01 & $-$0.27 & +0.28 & +0.30 & 1.35 & TM,HMC,INTC / KO,JNJ,PFE \\
4 & 0.207 & 0.756 & 0.955 & $-$0.14 & $-$0.08 & +0.04 & +0.02 & $-$0.21 & 1.10 & PFE,AZN,MRK / YUM,MCD,CMG \\
5 & 0.222 & 0.589 & 0.884 & $-$0.02 & +0.30 & +0.11 & +0.50 & +0.10 & 1.42 & UAL,AAL,DAL / AMD,INTC,CVX \\
6 & 0.242 & 0.141 & 0.697 & $-$0.31 & $-$0.14 & +0.06 & $-$0.03 & $-$0.29 & 0.97 & INFY,WIT,IBN / F,MS,TM \\
7 & 0.298 & 0.629 & 0.866 & $-$0.36 & $-$0.16 & +0.10 & $-$0.15 & $-$0.39 & 1.07 & TM,HMC,GM / UAL,AAL,DAL \\
8 & 0.337 & 0.576 & 0.823 & $-$0.27 & $-$0.10 & $-$0.16 & $-$0.30 & $-$0.22 & 0.45 & NFLX,DIS,CMCSA / AMD,INTC,AAL \\
9 & 0.386 & 0.533 & 0.864 & +0.18 & $-$0.22 & +0.07 & +0.09 & +0.09 & 1.39 & BHP,RIO,JD / F,GM,TM \\
10 & 0.395 & 0.187 & 0.909 & +0.14 & +0.07 & $-$0.24 & $-$0.08 & +0.18 & 0.44 & V,MA,AXP / AMD,INTC,RIO \\
\bottomrule
\end{tabular}%
}
\end{table}

}{}

\IfFileExists{generated/model_ladder.tex}{
  % AUTO-GENERATED by render-paper2-exhibits; edit the producer, not this file.
\begin{table}[htbp]
\centering\scriptsize
\setlength{\tabcolsep}{3pt}
\caption[Encoder architecture, capacity, Matryoshka, geometry, and pretraining ladder]{Encoder, capacity, Matryoshka, geometry, lexical, and pretraining ladder on 2023--2026 FF5+MOM residuals (100 firms). Panels~A--B use frozen 2022 news ($m=128$/firm); Panel~C adds ChronoBERT-2022 ($m=128$) and cached pre-2023 CLM/MLM checkpoints ($m=64$). Columns report $K=10$ cross-firm covariance $R^2$ (pp) unless noted ($B_{10}\mid\mathrm{Sec}$, PCoA, $B_{10}\mid\mathrm{Sec}+T_{10}$, $p_{\rm cov}$, $\mid\mathrm{Ind}+T_{10}$, $K=5$), plus 35-industry text AUROC.}
\label{tab:p2-model-ladder}
\resizebox{\linewidth}{!}{%
\begin{tabular}{@{}lrrrrrrr@{}}
\toprule
Encoder / Geometry & $B_{10}$ Cov. & PCoA & $B_{10}\mid T_{10}$ & $p_{\rm cov}$ & $\mid\mathrm{Ind}+T_{10}$ & $K=5$ & AUROC \\
\midrule
\multicolumn{8}{@{}l}{\emph{Panel A: Contrastive embedding architectures, capacity, and Matryoshka widths ($W_{1,g}$, $m=128$)}} \\
Qwen3-8B (4096-d) & 6.64 & 6.20 & 2.57 & 0.001 & $-$3.37 & 3.23 & 0.652 \\
Qwen3-8B MRL (1024-d) & 6.70 & 6.16 & 2.73 & 0.001 & $-$3.47 & 3.23 & 0.653 \\
Qwen3-8B MRL (256-d) & 6.35 & 5.59 & 2.51 & 0.001 & $-$3.78 & 3.30 & 0.638 \\
Qwen3-8B MRL (64-d) & 6.37 & 5.53 & 2.67 & 0.001 & $-$3.56 & 2.57 & 0.648 \\
Qwen3-8B MRL (32-d) & 5.69 & 5.29 & 2.25 & 0.001 & $-$2.86 & 2.54 & 0.636 \\
Qwen3-4B (2560-d) & 6.66 & 6.30 & 2.56 & 0.001 & $-$3.14 & 3.39 & 0.651 \\
Qwen3-0.6B (1024-d) & 6.71 & 6.11 & 2.52 & 0.001 & $-$3.30 & 3.18 & 0.648 \\
BGE-large-v1.5 (1024-d) & 6.21 & 5.80 & 2.22 & 0.001 & $-$3.32 & 2.61 & 0.658 \\
BGE-M3 (1024-d) & 6.53 & 5.77 & 2.31 & 0.001 & $-$2.71 & 2.85 & 0.639 \\
EmbeddingGemma-300M (768-d) & 6.46 & 5.79 & 2.55 & 0.001 & $-$2.69 & 2.86 & 0.656 \\
\addlinespace
\multicolumn{8}{@{}l}{\emph{Panel B: Alternative geometry (Energy $\mathcal{E}_g$) and matched lexical baseline (TF-IDF, $m=128$)}} \\
Qwen3-8B Energy ($\mathcal{E}_g$, 4096-d) & 5.53 & 5.02 & 1.13 & 0.001 & $-$4.65 & 2.00 & 0.669 \\
TF-IDF lexical ($W_{1,g}$, 4096-d) & 5.30 & 5.12 & 1.77 & 0.001 & $-$3.57 & 1.96 & 0.651 \\
\addlinespace
\multicolumn{8}{@{}l}{\emph{Panel C: Non-contrastive PIT and pretraining-objective diagnostics (pre-2023)}} \\
ChronoBERT-2022 (768-d, PIT) & 3.72 & 4.04 & 1.28 & 0.001 & $-$3.19 & 1.67 & 0.608 \\
CLM causal LM (1152-d, pre-2023) & 6.39 & 6.95 & 1.58 & 0.001 & $-$3.42 & 2.70 & 0.590 \\
MLM-30\% (1152-d, pre-2023) & 6.01 & 5.71 & 1.05 & 0.001 & $-$3.87 & 2.24 & 0.555 \\
MLM-40\% (1152-d, pre-2023) & 5.80 & 5.63 & 0.63 & 0.001 & $-$4.17 & 2.61 & 0.557 \\
MLM-50\% (1152-d, pre-2023) & 5.98 & 5.82 & 0.97 & 0.001 & $-$3.69 & 2.66 & 0.561 \\
\bottomrule
\end{tabular}%
}
\end{table}

}{}

\IfFileExists{generated/common_risk_contrasts.tex}{
  % AUTO-GENERATED by render-paper2-exhibits; edit the producer, not this file.
\begin{table}[htbp]
\centering\scriptsize
\setlength{\tabcolsep}{3pt}
\caption[Full 31-topic robustness and PCoA comparators on matched 2022 formation clouds]{Full 31-topic robustness and PCoA comparators on matched 2022 formation clouds. Op.\ $\mid$ LDA31 adds the 10 operator modes beyond all 31 centered LDA topics and sectors (within-sector permutation $p_{\rm cov}$). PCoA rows compare $W_{1,g}$, $W_2$, and Centroid coordinates for Qwen3-8B and ChronoBERT-2022.}
\label{tab:p2-common-risk-contrasts}
\resizebox{\linewidth}{!}{%
\begin{tabular}{@{}lllrrrrr@{}}
\toprule
Encoder & Basis & Geom. & Partial $R^2$ & 95\% interval & Diag. & Cov. & $p_{\rm cov}$ \\
\midrule
\multicolumn{8}{@{}l}{\emph{Panel A: Sector-by-date controls}} \\
Qwen3-8B & Operator & $W_{1,g}$ & 21.13 & [20.04, 22.20] & 14.48 & 6.64 & 0.001 \\
Qwen3-8B & PCoA & Centroid & 19.99 & [19.16, 20.78] & 15.02 & 4.98 & 0.001 \\
Qwen3-8B & PCoA & $W_2$ & 19.94 & [18.89, 20.87] & 14.09 & 5.85 & 0.001 \\
Qwen3-8B & PCoA & $W_{1,g}$ & 20.26 & [19.19, 21.23] & 14.06 & 6.20 & 0.001 \\
ChronoBERT-2022 (PIT) & PCoA & Centroid & 16.72 & [15.89, 17.54] & 13.42 & 3.31 & 0.001 \\
ChronoBERT-2022 (PIT) & PCoA & $W_2$ & 17.02 & [16.06, 17.88] & 13.59 & 3.43 & 0.001 \\
ChronoBERT-2022 (PIT) & PCoA & $W_{1,g}$ & 17.76 & [16.76, 18.64] & 13.72 & 4.04 & 0.001 \\
Qwen3-8B & Op. minus PCoA & $W_{1,g}$ & 0.87 & [0.57, 1.19] & 0.43 & 0.44 & -- \\
Qwen3-8B + LDA32 & Op. $\mid$ LDA31 & $W_{1,g} \mid \mathrm{LDA}_{31}$ & 19.97 & [19.19, 20.72] & 24.03 & $-$4.06 & 0.038 \\
\addlinespace
\multicolumn{8}{@{}l}{\emph{Panel B: Finer industry-by-date sensitivity}} \\
Qwen3-8B + LDA32 & Operator & $W_{1,g}$ & 22.34 & [21.18, 23.53] & 22.55 & $-$0.21 & 0.001 \\
Qwen3-8B & PCoA & $W_{1,g}$ & 23.14 & [21.87, 24.39] & 23.17 & $-$0.03 & 0.001 \\
\bottomrule
\end{tabular}%
}
\end{table}

}{}

On Qwen3-Embedding-8B (\Cref{tab:p2-common-risk-contrasts}), the directed
$W_{1,g}$ peer operator outperforms global $W_{1,g}$ PCoA by $+0.87$ percentage
points in partial $R^2$ and
$+\num[round-mode=places,round-precision=2]{\fpeval{\ppvalue{p2-lad-qwen8b-4096-op-cov}-\ppvalue{p2-lad-qwen8b-4096-pcoa-cov}}}$
percentage points in cross-firm covariance, while $W_{1,g}$ PCoA beats both
Euclidean $W_2$ ($5.85$) and centroid ($4.98$) PCoA.
Conditioning simultaneously on all 31 centered LDA topics alongside nine
sectors retains $\ppvalue{p2-op-given-lda31-cov-excess-pct}$ percentage points
of excess cross-firm covariance
($p_{\mathrm{cov}}=\ppvalue{p2-op-given-lda31-cov-p}$).

\section{Residual stationarity, tail-dependence, and block-length
diagnostics}\label{app:validity}

\Cref{tab:p2-diagnostics-validity} audits the statistical assumptions
underlying each headline estimator and resampling procedure.
Panel~A confirms that $\ppvalue{p2-apt-macro-stationary-count}$ of
$\ppvalue{p2-apt-macro-total-count}$ macro innovation series (13 of 14 monthly,
with \texttt{IPG334S} failing ADF at $p=0.298$, plus quarterly \texttt{WUIUSA})
pass joint ADF and KPSS stationarity checks while several uncertainty and real
series exhibit residual serial correlation or ARCH clustering, motivating our
restricted block-Rademacher wild bootstrap partial $F$-tests in
\Cref{tab:p2-macro-emergence}.
Panel~B shows that all ten daily $B_{10}$ mimicking portfolios are stationary
(ADF $p<0.001$) yet exhibit strong ARCH clustering ($10/10$ at $p\le 0.001$)
and heavy tails (median excess kurtosis $\ppvalue{p2-apt-mode-kurt-med}$),
explaining why exact Gaussian GRS must be corroborated by GMM-HAC and
block-wild bootstrap GRS in \Cref{tab:p2-apt-pricing}, while recording zero
rank mismatches across all 999 within-sector permutations.
Panel~C evaluates \citet{patton_politis_white_2009} automatic block selection
($\hat L=\ppvalue{p2-apt-ppw-block}$ trading days) alongside
$L\in\{10,21,42\}$ days and pivotal intervals, verifying that the incremental
$B_{10}\mid\mathrm{Sectors}+T_{10}$ covariance gain remains strictly positive
across the entire block-length sweep.

\IfFileExists{generated/diagnostics_validity_table.tex}{
  % AUTO-GENERATED by render-paper2-exhibits; edit the producer, not this file.
\begin{table}[htbp]
\centering\scriptsize
\setlength{\tabcolsep}{3pt}
\caption[Inferential-validity and residual diagnostics]{Inferential-validity and residual diagnostics (2018--2026). Panel~A reports stationarity (ADF, KPSS), ACF(1), Ljung--Box(4), and ARCH-LM(4) for transformed monthly and quarterly macro innovations and $B_{10}$ OLS residuals. Panel~B summarizes stationarity, ARCH clustering, excess kurtosis across daily $B_{10}$ portfolios, and 999 within-sector permutation rank checks. Panel~C checks block-length invariance around PPW $\hat L$.}
\label{tab:p2-diagnostics-validity}
\resizebox{\linewidth}{!}{%
\begin{tabular}{@{}lrrrrrr@{}}
\toprule
\multicolumn{7}{@{}l}{\emph{Panel A: Macro innovation stationarity and OLS residual diagnostics ($B_{10}$ regressions)}} \\
\emph{Macro series} & \emph{$T$} & \emph{ADF $p$} & \emph{KPSS $p$} & \emph{ACF(1)} & \emph{Res.\ LB $p$} & \emph{Res.\ ARCH $p$} \\
\midrule
GPR & 99 & $<0.001$ & 0.100 & $-$0.29 & 0.020 & 0.173 \\
GPRT & 99 & $<0.001$ & 0.100 & $-$0.30 & 0.017 & 0.027 \\
GPRA & 99 & $<0.001$ & 0.100 & $-$0.25 & 0.054 & 0.625 \\
USEPUINDXM & 99 & $<0.001$ & 0.100 & $-$0.29 & 0.043 & 0.300 \\
GEPUCURRENT & 99 & $<0.001$ & 0.100 & $-$0.30 & 0.012 & 0.864 \\
EPUTRADE & 99 & $<0.001$ & 0.100 & $-$0.38 & 0.001 & 0.015 \\
CPU & 93 & $<0.001$ & 0.100 & $-$0.39 & 0.020 & 0.361 \\
VIXCLS & 99 & $<0.001$ & 0.100 & $-$0.27 & 0.128 & 0.937 \\
BAA10YM & 99 & $<0.001$ & 0.100 & +0.12 & 0.024 & 1.000 \\
DCOILWTICO & 99 & $<0.001$ & 0.100 & +0.12 & 0.095 & $<0.001$ \\
DGS10 & 99 & $<0.001$ & 0.100 & +0.06 & 0.815 & 0.040 \\
RSAFS & 99 & $<0.001$ & 0.100 & $-$0.02 & 0.091 & $<0.001$ \\
IPG334S & 99 & 0.298 & 0.100 & $-$0.02 & 0.433 & 0.092 \\
BUSLOANS & 99 & $<0.001$ & 0.100 & +0.57 & $<0.001$ & 0.010 \\
WUIUSA & 33 & 0.002 & 0.100 & +0.23 & 0.278 & 0.022 \\
\addlinespace
\multicolumn{7}{@{}l}{\emph{Panel B: Daily $B_{10}$ mimicking portfolio stationarity, kurtosis, and FF6 residuals ($T=2{,}079$)}} \\
\emph{Summary across 10 modes} & \emph{Min} & \emph{Median} & \emph{Max} & \emph{Count $p<0.05$} & \emph{Perm.\ rank err} & \emph{Perm.\ $p$} \\
Portfolio ADF $p$-value & 0.000 & 0.000 & 0.000 & 10/10 & 0 & 0.001 \\
Portfolio KPSS $p$-value & 0.010 & 0.100 & 0.100 & 1/10 & -- & -- \\
FF6 residual Ljung--Box(5) $p$ & 0.008 & 0.180 & 0.851 & 2/10 & -- & -- \\
FF6 residual ARCH-LM(5) $p$ & 0.000 & 0.000 & 0.001 & 10/10 & -- & -- \\
FF6 residual excess kurtosis & 1.033 & 3.071 & 18.245 & -- & -- & -- \\
\addlinespace
\multicolumn{7}{@{}l}{\emph{Panel C: Stationary block-length sweep on $B_{10}\mid\mathrm{Sectors}+T_{10}$ Cov.\ $R^2$ (PPW $\hat L = 77.9$ days)}} \\
\emph{Block length $L$} & \emph{Obs.\ (pp)} & \emph{Boot mean} & \emph{Boot SE} & \emph{Percentile 95\% CI} & \emph{Pivotal 95\% CI} & \emph{Tag} \\
$L = 10$ days & 3.39 & 3.40 & 0.38 & [2.69, 4.17] & [2.60, 4.08] & Sweep \\
$L = 21$ days & 3.39 & 3.42 & 0.46 & [2.52, 4.28] & [2.49, 4.26] & Baseline \\
$L = 42$ days & 3.39 & 3.39 & 0.53 & [2.38, 4.44] & [2.33, 4.40] & Sweep \\
$L = 78$ days & 3.39 & 3.42 & 0.67 & [2.15, 4.75] & [2.02, 4.62] & PPW \\
\bottomrule
\end{tabular}%
}
\end{table}

}{}

\section{Spectral geometry of the Spectral Peer
Factors}\label{app:spectral-maps}

\begin{figure}[htbp]
  \centering
  \import{images/}{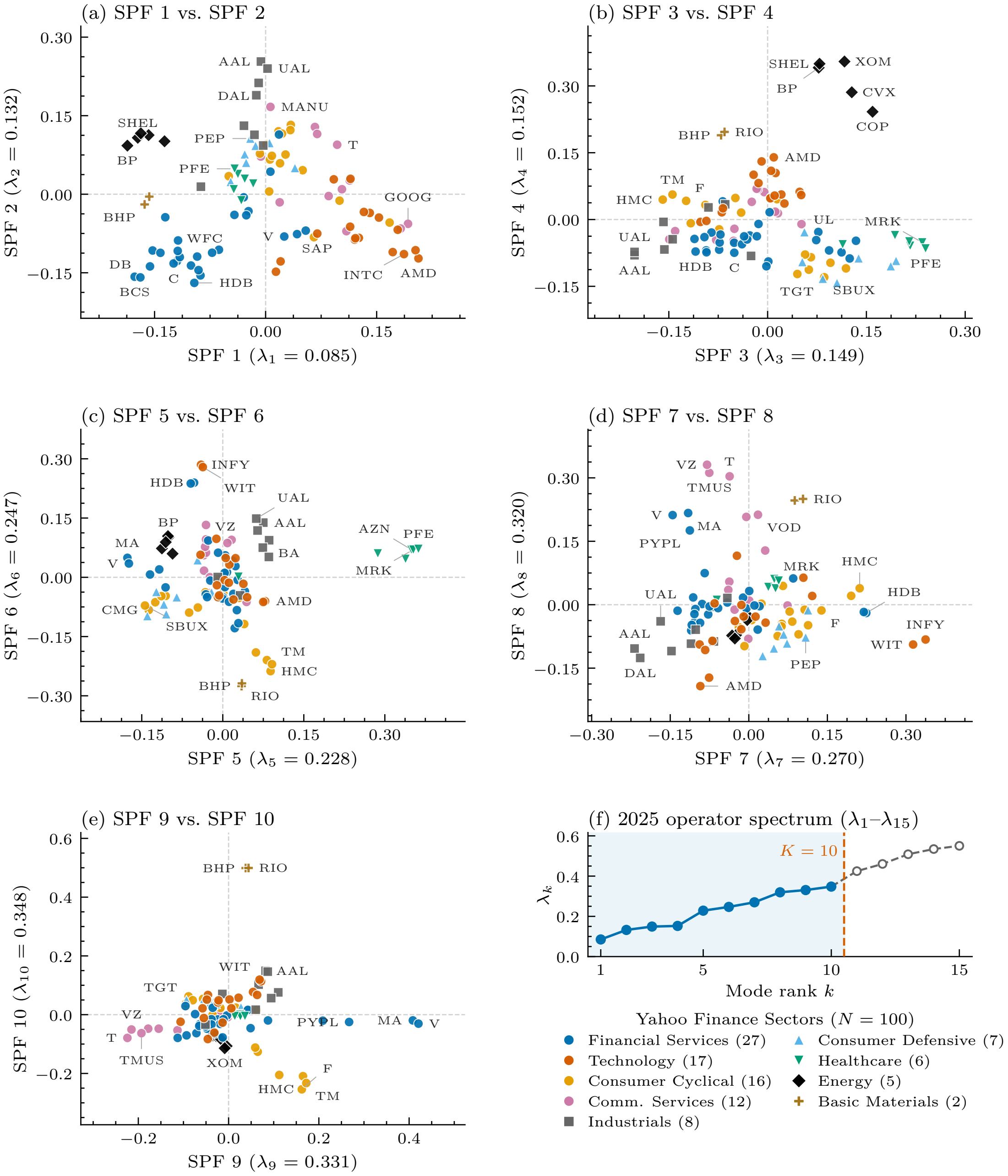}
  \caption[Pairwise spectral coordinates and eigenvalue spectrum of the 2025
  Spectral Peer Factors]{Unrotated 2025 $W_{1,g}$ peer-operator
    eigenvectors across 100 firms (Panels~(a)--(e): SPF~1--2 through SPF~9--10)
    and the leading 15 reconstruction-cost eigenvalues
    $\lambda_k=\|(I-W_{2025})z_k\|_2^2$
  with the $K=10$ cutoff and sector legend (Panel~(f)).}
  \label{fig:p2-psf-spectral-pairs}
\end{figure}

\Cref{fig:p2-psf-spectral-pairs} visualizes the ten original unrotated 2025
$W_{1,g}$ peer-operator eigenvectors across all 100 firms, colored by Yahoo
Finance sector.
Displaying the unrotated eigenvectors ensures that each coordinate's exact
operator reconstruction cost $\|(I - W_{2025})z_k\|_2^2$ equals its labeled
eigenvalue $\lambda_k$, whereas sequential Procrustes-aligned coordinates are
retained solely for longitudinal cross-year panels.
Low-rank modes in Panels~(a) and~(b) separate broad cross-sector blocks,
contrasting semiconductors and digital platforms against integrated energy and
banking, airlines against regional banks, and pharmaceuticals against
integrated energy and consumer retail.
Intermediate and higher-order modes in Panels~(c)--(e) isolate finer
within-sector and cross-sector peer structures such as pharmaceuticals,
Indian IT services and banks, telecommunications, payment networks,
diversified miners, and automakers.
Panel~(f) displays the corresponding reconstruction-cost spectrum
$\lambda_1,\dots,\lambda_{15}$ alongside the retained $K=10$ cutoff.

\end{document}